\documentclass[12pt]{article}

\usepackage[margin=1in]{geometry}
\usepackage{amsmath,amssymb,amsfonts,amsthm,mathtools}
\usepackage{bm}
\usepackage{bbm}
\usepackage{booktabs}
\usepackage{tabularx}
\usepackage{graphicx}
\usepackage{xcolor}
\usepackage{float}
\usepackage{enumitem}
\usepackage{needspace}
\usepackage{setspace}
\usepackage{natbib}
\usepackage[colorlinks=true,allcolors=blue]{hyperref}

\numberwithin{equation}{section}

\newtheorem{assumption}{Assumption}
\newtheorem{proposition}{Proposition}
\newtheorem{lemma}{Lemma}[section]
\newtheorem{theorem}{Theorem}
\newtheorem{corollary}{Corollary}

\newtheoremstyle{italicremark}
  {6pt}
  {6pt}
  {\itshape}
  {}
  {\bfseries\itshape}
  {.}
  {0.5em}
  {}
\theoremstyle{italicremark}

\DeclareMathOperator{\E}{E}
\DeclareMathOperator{\Var}{Var}
\DeclareMathOperator{\Cov}{Cov}
\DeclareMathOperator{\Prb}{Pr}

\newcommand{\ind}[1]{\mathbbm{1}\{#1\}}
\newcommand{\R}{\mathbb{R}}
\newcommand{\pto}{\overset{p}{\to}}
\newcommand{\dto}{\overset{d}{\to}}

\newcommand{\dd}{\mathrm{d}}

\title{\LARGE\bf Quantile Treatment Effects by Propensity Score Matching\thanks{To facilitate applied use, we provide an R companion package, \texttt{psmqte}, with propensity-score matching routines for QTE, QTT, ATE, and ATT, together with diagnostics and examples. The development version of the companion package is available at \url{https://github.com/Li-Lu-SoB/psmqte}.} }
\author{{\large 
Antonio F. Galvao\thanks{%
Department of Economics, Michigan State University, East Lansing, MI 48824, USA.
E-mail: agalvao@msu.edu.} } \and {\large Ulrich Hounyo\thanks{%
Department of Economics, University at Albany -- State University of New
York, Albany, NY 12222, USA. E-mail: khounyo@albany.edu. }} \and {\large 
Li Lu\thanks{%
School of Business -- SUNY Geneseo, Geneseo, NY, 14454. E-mail:
llu@geneseo.edu.} }}
\date{December 8, 2026}

\newcommand{\MainLemmaNumber}{0}
\newcommand{\UseMainLemmaNumber}[1]{\edef\MainLemmaNumber{\getrefnumber{#1}}}
\theoremstyle{plain}
\newtheorem{restatedlemma}{Lemma}

\hypersetup{pdftitle={Quantile Treatment Effects by Propensity Score Matching},pdfauthor={Antonio F. Galvao; Ulrich Hounyo; Li Lu}}

\begin{document}

\maketitle

\begin{abstract}
Propensity-score matching is among the most widely used tools in applied causal inference, but its sampling theory has largely focused on average effects, while many empirical questions concern how treatment shifts different parts of the outcome distribution. We derive limit theory for nearest-neighbor matching estimators of quantile treatment effects and quantile treatment effects on the treated by using propensity-score matches to estimate counterfactual distribution functions and then inverting these estimates. With a fixed number of matches, we characterize the variance and show how estimating the propensity score changes it. For effects on the treated, local changes in treatment-assignment probabilities also change the composition of the treated population and hence its target quantiles. The resulting additional variance term is absent from the overall quantile effect, so estimating the propensity score may either increase or decrease the asymptotic variance for effects on the treated. We also study a growing number of matches and develop practical analytical standard errors and simultaneous confidence bands. We illustrate the methods with an application to inherited family control.
\end{abstract}

\vspace{0.25cm}



\section{Introduction}
\label{sec:introduction}

Average treatment effects and average treatment effects on the treated, hereafter ATE and ATT, respectively, are among the central objects in empirical work under selection on observables. They summarize mean effects for the overall population and the treated population, respectively, and have motivated a large econometric literature on regression adjustment, inverse probability weighting, and matching (see, e.g., \citet{Rubin1974}, \citet{RosenbaumRubin1983}, \citet{HeckmanIchimuraTodd1998}, \citet{RobinsRotnitzkyZhao1994}, \citet{Hahn1998}, \citet{HiranoImbensRidder2003}, \citet{AbadieImbens2006}). In many applications, however, the average provides only a partial description of treatment effects. Labor-market programs may primarily affect low earners, educational interventions may have heterogeneous effects across achievement levels, and governance changes may affect selected parts of the performance distribution. Answering such questions requires distributional treatment-effect analysis rather than mean comparisons (see, e.g., \citet{Lehmann1975}, \citet{Doksum1974}, \citet{HeckmanSmithClements1997}, \citet{DiNardoFortinLemieux1996}, \citet{koenker2001quantile}, \citet{AbadieAngristImbens2002}, \citet{ChernozhukovHansen2005,Firpo2007}).

This paper studies quantile treatment effects (QTE) and quantile treatment effects on the treated (QTT) under unconfoundedness using a propensity-score matching estimator.\footnote{Throughout the paper, QTE refers to differences between marginal quantiles of the two potential-outcome distributions, while QTT refers to the corresponding comparison within the treated population. These are marginal distributional treatment effects rather than quantiles of individual treatment effects; see \citet{Firpo2007}.} 
Moving from averages to QTE and QTT changes both the estimand and the inferential problem. Existing distributional approaches provide important benchmarks: \citet{Firpo2007} develops efficient propensity-score weighting estimators for QTE and QTT; \citet{DonaldHsu2014} estimate entire potential-outcome counterfactual cumulative distribution functions (CDFs) and quantile processes by normalized inverse-probability weighting (IPW) with a nonparametric series propensity score; and \citet{ChernozhukovFernandezValMelly2013} develop regression-based inference for counterfactual CDFs and their functionals.\footnote{In IPW estimators, the fitted propensity score enters
through weights that vary smoothly when the score is bounded away from zero and one. For regression-based counterfactuals, the population counterfactual CDF is obtained by integrating a conditional outcome distribution over a covariate distribution. Under regularity conditions in these papers, first-order approximations account for estimation of these inputs. At positive outcome densities, linearization of the inverse CDF then translates distributional error into quantile error.}

We use nearest-neighbor propensity-score matching to estimate
counterfactual CDFs, which are then inverted to obtain QTE and QTT.
Propensity-score matching reduces the covariate vector to a scalar
balancing score and provides a transparent framework for comparing
treated and control units (see, e.g., \citet{RosenbaumRubin1983},
\citet{Austin2009}, and \citet{Stuart2010}). Our analysis builds on \citet{AbadieImbens2016}, who study matching
estimators of average treatment effects. Moving from means to quantiles
requires joint limits for the matched CDFs, control of their increments
near the target quantiles, and an analysis of their inverse processes.
Estimating the propensity score introduces a further difficulty:
the selected matches can change discontinuously as the fitted score changes.
These features motivate our analysis of pointwise and simultaneous
inference for QTE and QTT. Related quantile matching methods include
the double-score approach of \citet{YangZhang2023}, which combines
propensity and prognostic scores; our analysis concerns matching on a
scalar parametric propensity score.

This paper makes several different contributions to the literature. Our first result concerns the benchmark with a fixed number of matches. We consider matching estimators for QTE and QTT using the true propensity score. In this simple case, the matched empirical CDFs admit linear representations whose variances separate heterogeneity across score values from the additional indicator variation from using a fixed number of matches. A local inverse-CDF argument then gives the QTE and QTT limits and establishes their asymptotic normality. Because matching uses a scalar score, the expected score distance between an observation and its selected match is of order at most $M/N$, where $M$ is the number of matches
and $N$ is the sample size. The conditional-CDF Lipschitz condition then
bounds the root-$N$ aggregate matching discrepancy by $O_p(M/\sqrt N)$,
which is negligible for fixed $M$ and when $M=o(\sqrt N)$. Our second set of results examines the case where the QTE and QTT estimators consider matching on the estimated propensity score. Estimation of the propensity score is standard and uses a maximum likelihood estimator (MLE). Also, because nearest-neighbor identities are discontinuous in the fitted score, the formal estimated-score theory uses a computable rounded first-step estimator, obtained by rounding the estimated propensity-score coefficients to a known grid (\citet{CattaneoCrumpJansson2012}; \citet{AndreouWerker2012}). 
For QTE, we first establish the joint limit of the QTE estimator and the likelihood score. Given this result,  we show that the first-step estimation weakly reduces the variance of the QTE estimator, relative to the benchmark of using the true propensity score. We highlight that the quantile analysis involves joint limits for the matched CDFs, control of their increments near the target quantiles, and inversion of those CDFs. For QTT, local changes in treatment-assignment probabilities also change the composition of the treated population and hence its target quantiles. Accounting for this change in the treated-population target introduces an additional term in the asymptotic variance, so the net adjustment has no general sign restriction. These results extend the variance-adjustment mechanism of
\citet{AbadieImbens2016} to quantile treatment effects and characterize
its dependence on conditional outcome distributions, densities at the
target quantiles, and, for QTT, changes in the composition of the
treated population. Our third contribution concerns feasible inference for QTE and QTT. Building on limiting results, we develop analytical variance estimators that account for repeated use of observations as matches, the covariance adjustment from estimating the propensity score, and the additional term due to changes in the treated-population target for QTT. The construction combines outcome-density estimates at the estimated quantiles with local variance and covariance estimates based on nearby propensity scores within each treatment group. The number of observations used for these local estimates increases with the sample size even when the matching count remains fixed. Under the stated regularity conditions, we establish consistency of the adjusted variance estimators. When the limiting variance is positive, the resulting standard errors yield asymptotically valid pointwise confidence intervals for the rounded-score procedure, with the sample-size limit taken before the rounding parameter tends to zero. Our fourth result concerns a growing number of matches. Using the results on one-dimensional matching distances and repeated use of observations in \citet{HeHan2024}, we show that the additional variance component from a finite number of matches disappears when $M_N\to\infty$ while $M_N=o(\sqrt N)$. Under the additional restriction that conditional outcome probabilities at the target quantiles depend on the covariates only through the propensity score, the limiting QTE variance coincides with the semiparametric benchmark of \citet{Firpo2007}. This is a benchmark under a restrictive sufficiency condition, not a general efficiency claim for propensity-score matching. Our final contribution establishes weak convergence of the matched
distribution and quantile-effect processes. Their covariance functions, which describe dependence across outcome thresholds and quantile indices,
account for repeated use of observations as matches and estimation of the propensity score.
Under additional conditions on the estimated covariance function and
multiplier process, we construct simultaneous confidence bands without
selecting new matches.

The analysis assumes that the propensity-score model used for matching is correctly specified. This requirement is substantive: if the estimated index does not converge to a valid balancing score, conditioning on that index need not eliminate differences in the covariate distribution across treatment arms, and the resulting matched empirical distributions need not identify the target counterfactual distributions. The results therefore do not provide robustness to propensity-score misspecification and should not be interpreted as doubly robust. This restriction lets us isolate three sources of first-order variation: nearest-neighbor distances and repeated use of matches, estimation of the propensity-score parameter, and inversion of the estimated counterfactual distribution functions.

Monte Carlo experiments examine the finite-sample behavior of the proposed methods using designs adapted from \citet{AbadieImbens2016} and \citet{HeHan2024}. The comparisons vary the number of matches and benchmark matching against normalized IPW using the same parametric propensity score and a series-logit specification motivated by \citet{DonaldHsu2014}. Paired experiments assess the effects of first-step rounding and the neighborhoods used to estimate nuisance quantities, meaning additional quantities needed for inference, such as conditional variances, covariances, and CDFs. Across the correctly specified score designs, the reported adjusted pointwise coverage is close to nominal, while simultaneous bands on the evaluation grid are somewhat conservative in several designs.

An empirical application revisits inherited family control and firm performance using the data of \citet{PerezGonzalez2006} and the covariate-selection framework of \citet{LuWhite2014}. The same setting is studied by \citet{FirpoGalvaoHounyoLu2026}, who address uncertainty across propensity-score specifications; the present application illustrates inference for sampling uncertainty of the matching estimators under a fixed specification. The primary QTE and QTT estimates are negative across the reported quantiles. Nominal simultaneous confidence bands on the reported quantile grid exclude zero for QTE at upper quantiles, whereas the QTT bands include zero throughout the grid. Sparse treated observations in a low-score region limit the information available for the conditional-CDF estimates used to construct the QTE bands.

{
Our work relates to several strands of literature. The first is the nearest-neighbor matching literature, especially \citet{AbadieImbens2006,AbadieImbens2008,AbadieImbens2011,AbadieImbens2012,AbadieImbens2016}, \citet{HeHan2024}, and the recent diverging-match bootstrap result of \citet{LinHan2026}. The second is the semiparametric literature on distributional treatment effects and counterfactual distributions, including \citet{Hahn1998,HiranoImbensRidder2003,Firpo2007,ChernozhukovFernandezValMelly2013}. \citet{DonaldHsu2014} is particularly close in estimand and inference for entire CDF and quantile curves: they use normalized IPW and a series propensity score to estimate potential-outcome CDF and quantile processes, whereas we analyze a nearest-neighbor matching procedure for which repeated use of observations and discontinuous changes in the selected matches after score estimation create different variance and proof problems. The paper is also related to weighting and balancing methods. \citet{GrahamPintoEgel2012} propose inverse probability tilting for missing-data moment models, and \citet{GrahamPintoEgel2016} develop auxiliary-to-study tilting for data-combination problems that include ATT and counterfactual-distribution applications. These methods offer robustness or efficiency properties not claimed for the matching estimator studied here. Finally, our analysis complements recent work on distributional matching and robust causal estimation, including, e.g., \citet{SantAnnaSongXu2022,BussoDiNardoMcCrary2014,BodoryCamponovoHuberLechner2020,OtsuRai2017,Adusumilli2022,XuOtsu2025,YangZhang2023,ZhangZheng2020,JiangLiuPhillipsZhang2024}. Our objective is not to introduce a new matching rule, but to develop distributional asymptotic and inference results for the propensity-score nearest-neighbor estimator studied here.
}

The remainder of the paper is organized as follows. Section~\ref{sec:matching} introduces the model, parameters, and assumptions. Section~\ref{sec:true_score_benchmark} defines the matching estimators and develops the true-score benchmark. Section~\ref{subsec:estimated_matching} studies matching on an estimated propensity score. Section~\ref{sec:variance} develops analytical variance estimators. Section~\ref{sec:divergingM} analyzes a diverging number of matches. Section~\ref{sec:uniform} establishes uniform inference. Section~\ref{sec:montecarlo} reports Monte Carlo evidence, and Section~\ref{sec:empirical} presents the empirical application. Appendices~\ref{app:main-pointwise}--\ref{app:main-uniform} give the proofs of the main results. The Supplemental Appendix, included after Appendix~\ref{app:main-uniform}, contains proofs of the auxiliary lemmas and further implementation and numerical details.

\section{Model, parameters, and assumptions}\label{sec:matching}

\subsection{Model and parameters of interest}\label{subsec:model_parameters}
The model is a standard one in the program evaluation literature, where the focus of the analysis is often the effect of a binary treatment. 
Consider a sample of $N$ units, indexed by $i=1,\ldots,N$.
Let $W_i\in\{0,1\}$ be treatment status, $X_i\in\R^k$ a vector of
pre-treatment covariates, and $Y_i(1),Y_i(0)$ the potential outcomes. The
observed outcome is 
\begin{equation*}
Y_i=W_iY_i(1)+(1-W_i)Y_i(0). 
\end{equation*}
Unindexed variables denote a generic population draw. The indicator $\ind{A}$ equals one when
$A$ holds and zero otherwise; write $B_y=\ind{Y\le y}$ and
$B_i(y)=\ind{Y_i\le y}$ for outcome-threshold indicators.
Let $N_w=\sum_i\ind{W_i=w}$ be the size of treatment arm $w$, for
$w=0,1$, $p(x)=\Prb(W=1\mid X=x)$ the propensity score, $P=p(X)$ its
population value, and $\pi=\Prb(W=1)=\E [P]$ the population treated share.
All vectors are columns; primes denote transposes,
$\|\cdot\|$ is the Euclidean norm, and
$\Cov(U,V)=\E[(U-\E U)(V-\E V)']$ for random column vectors $U,V$.
Unsubscripted expectations and probabilities refer to the true data-generating
law, and sums over $i$ run from $1$ to $N$.
For $w=0,1$, define the conditional cumulative distribution function and conditional variance of $B_y$ by
\begin{equation}\label{eq:CCDF}
 m_w(y,p)=\Prb(Y\le y\mid W=w,P=p),\qquad
 v_w(y,p)=m_w(y,p)\{1-m_w(y,p)\}.
\end{equation}

The propensity score balances the covariates:
$X\perp W\mid P$. Thus, conditional on the same value of $P$, treated
and control units have the same distribution of $X$
(\citet{RosenbaumRubin1983}).
Together with unconfoundedness and overlap in
Assumption~\ref{ass:sampling}, this gives
$(Y(1),Y(0))\perp W\mid P$. The observed-outcome identity then yields
\[
 m_w(y,p)
 =\Prb\{Y(w)\le y\mid W=w,P=p\}
 =\Prb\{Y(w)\le y\mid P=p\},\qquad w=0,1,
\]
for almost every $p$ in the score support. The marginal and treated-population potential-outcome CDFs are
\[
 F_w(y)=\E[m_w(y,P)],\qquad
 F_{w\mid W=1}(y)=\frac{\E[P m_w(y,P)]}{\pi},
\]
where $m_w(y,P)$ is given in equation \eqref{eq:CCDF}.  The treated-population expression uses
$\Prb(W=1\mid P)=P$ to weight the score distribution by the
probability of treatment. Their generalized inverses are: $q_{w\tau}=\inf\{y:F_w(y)\ge\tau\}$ and
$q_{w\tau\mid W=1}=\inf\{y:F_{w\mid W=1}(y)\ge\tau\}$, for
$\tau\in(0,1)$. Following \citet{Firpo2007}, the QTE and QTT of interest are
\begin{equation}\label{eq:pop_parameters}
 \Delta_\tau=q_{1\tau}-q_{0\tau},\qquad
 \Delta_{\tau\mid W=1}=q_{1\tau\mid W=1}-q_{0\tau\mid W=1}.
\end{equation}
These are differences between potential-outcome quantiles.\footnote{Differences
in means coincide with means of differences, but differences in quantiles
generally do not coincide with quantiles of differences. The QTE parameter
studied here is therefore a marginal distributional contrast.}
The treated CDF
$F_{1\mid W=1}$ is observed; $F_{0\mid W=1}$ is counterfactual.

\subsection{Assumptions}

This section provides conditions under which the matching 
estimators considered below have a limiting normal distribution. These conditions are maintained throughout the paper.

\begin{assumption}[Sampling, unconfoundedness, and overlap]\label{ass:sampling}
The observations $(Y_i,W_i,X_i)$ are iid,
$(Y(1),Y(0))\perp W\mid X$, and
$\underline p\le p(X)\le\overline p$ almost surely, for constants
$0<\underline p<\overline p<1$.
\end{assumption}

Random sampling supplies independent observations. Unconfoundedness identifies
the potential outcome distributions from observed outcomes conditional on $X$;
overlap ensures that both treatment arms are represented throughout the score
support and bounds the population treatment odds.

\begin{assumption}[Propensity-score regularity]\label{ass:pscore}
$P$ has interval support $[\underline p,\overline p]$ and a continuous
density on that support. Matching ties have probability zero, and $M$, the number of matches per unit,
is fixed as $N\to\infty$.
\end{assumption}

The continuous scalar score and common support allow nearby matches in either treatment group. No positive lower bound on the marginal score density is imposed here.
Keeping $M$ fixed retains an additional variance component from using a finite number of matches;
Section~\ref{sec:divergingM} considers increasing $M$.

\begin{assumption}[Conditional distribution regularity]\label{ass:cdf_smooth}
Near every target quantile, $m_w(y,p)$ is jointly continuous and uniformly
Lipschitz in $p$, for $w=0,1$. The conditional distribution of $Y$ given
$(W=w,P=p)$ has an outcome density there that is bounded and jointly
continuous in $(y,p)$.
\end{assumption}

The Lipschitz condition bounds the difference between the conditional CDF at an observation and at a selected match:
\begin{equation}
 |m_w(y,P_j)-m_w(y,P_i)|\le C|P_j-P_i|,
 \label{eq:cdf_lipschitz_basic}
\end{equation}
where $C$ is a finite constant independent of $i,j$, and $y$ in the stated
neighborhood. The conditional density condition controls the probability of
indicator changes when an outcome threshold moves by $O(N^{-1/2})$.

\begin{assumption}[Quantile regularity]\label{ass:quantile}
Each target quantile is unique. The CDFs $F_w$ and $F_{w\mid W=1}$ are
continuously differentiable near their respective target quantiles, with
finite, strictly positive densities at those quantiles. Write
$f_w^Y(y)=\partial F_w(y)/\partial y$ and
$f_{w\mid W=1}^Y(y)=\partial F_{w\mid W=1}(y)/\partial y$.
\end{assumption}

Uniqueness identifies the quantile, while a positive continuous density gives
a regular local inverse of its CDF. The density converts a first-order CDF
error into a quantile error and therefore appears in each variance formula
below. Assumptions~\ref{ass:sampling}--\ref{ass:quantile} give the QTE and QTT estimators using a true-score benchmark without imposing a parametric propensity-score model. Later we allow for estimated propensity scores.

\section{The true-score benchmark}\label{sec:true_score_benchmark}
In this section, we study the benchmark case where (infeasible) QTE and QTT estimators use the true propensity score.

\subsection{Matching estimators}\label{subsec:parameters_matching}

Here we define the matching estimators for the parameters of interest in \eqref{eq:pop_parameters}. Let $P_i=p(X_i)$ and $M\ge1$ be an integer. The superscript $*$
denotes matching on this true propensity score.
On $\mathcal E_{N,M}=\{\min(N_0,N_1)\ge M\}$, each observation $i$
is matched to the $M$ distinct observations in the opposite treatment arm
with the smallest distances from $P_i$.\footnote{If either group contains
fewer than $M$ observations, the requested matching is unavailable. On such
samples, define each estimated CDF below as $\ind{y\ge0}$, the CDF of a point
mass at zero, and set its quantiles and the number of times each observation is used as a match to zero. This
convention specifies the statistics on samples where matching cannot be
carried out; it does not assert that the outcomes equal zero. Under the
overlap condition in Assumption~\ref{ass:sampling}, the probability of such
samples decreases exponentially for fixed $M$ and for $M=M_N=o(N)$, so the
convention leaves the stated large-sample limits unchanged.}
To resolve ties, use \emph{lexicographic order}, abbreviated by the subscript
$\mathrm{lex}$: compare distances first, then observation indices. For
nonnegative distances $a,b$ and indices $\ell,j$, write
$(a,\ell)\le_{\mathrm{lex}}(b,j)$ when $a<b$, or when $a=b$ and
$\ell\le j$. Equal distances are ordered by observation index.
The set of selected matches is
\[
 J_M(i)=\left\{j:\ W_j=1-W_i,\quad
 \sum_{\ell:\,W_\ell=1-W_i}
 \ind{(|P_\ell-P_i|,\ell)\le_{\mathrm{lex}}(|P_j-P_i|,j)}
 \le M\right\}.
\]
{This rule selects exactly $M$ matches.} Matching is with replacement:
the same observation may be selected as a match for several other observations.
These matching assignments, meaning the selected matches for each observation,
can be represented as a directed graph: observations are its vertices,
and an arrow $i\to j$ records $j\in J_M(i)$. This representation is the
matching graph. The subscript $T$ below denotes a treated-population
quantity. The matching frequency of an observation is the number of times it is used as a match. Define the frequencies for the full sample and for matching treated observations by
\[
 K_M(i)=\sum_{\ell=1}^N\ind{i\in J_M(\ell)},\qquad
 K_{M,T}(i)=\sum_{\ell=1}^N W_\ell\ind{i\in J_M(\ell)}.
\]
Here $K_M(i)$ counts all uses of observation $i$ as a match---the arrows
ending at $i$---and $K_{M,T}(i)$ counts uses as a match for treated observations.
Thus $K_{M,T}(i)=K_M(i)$ for controls and is zero for treated units.
The true-score matching CDF estimators are
\[
\begin{aligned}
 \widehat F_{wN}^*(y)
 &=\frac1N\sum_{i=1}^N
 \left[\ind{W_i=w}B_i(y)+\ind{W_i=1-w}
       \frac1M\sum_{j\in J_M(i)}B_j(y)\right]\\
 &=\frac1N\sum_{i=1}^N
       \ind{W_i=w}\left(1+\frac{K_M(i)}M\right)B_i(y),\\
 \widehat F_{1\mid W=1,N}(y)
 &=\frac1{N_1}\sum_{i=1}^N W_iB_i(y),\\
 \widehat F_{0\mid W=1,N}^*(y)
 &=\frac1{N_1}\sum_{i=1}^N(1-W_i)\frac{K_{M,T}(i)}M B_i(y).
\end{aligned}
\]
The weights of each CDF sum to one: each observation selects exactly $M$ matches. Their generalized inverses are $\widehat q_{w\tau}^*$,
$\widehat q_{1\tau\mid W=1}$, and $\widehat q_{0\tau\mid W=1}^*$.
Consequently, the matching QTE and QTT estimators are, respectively
\begin{equation}\label{eq:inf_estimators}
 \widehat\Delta_\tau^*=\widehat q_{1\tau}^*-\widehat q_{0\tau}^*,
 \qquad
 \widehat\Delta_{\tau\mid W=1}^*
 =\widehat q_{1\tau\mid W=1}-\widehat q_{0\tau\mid W=1}^*.
\end{equation}

\subsection{Large sample properties}\label{subsec:Largesampleproperties}

Now we establish the limiting properties of the estimators in \eqref{eq:inf_estimators}. To do so, define the fixed-$M$ variance coefficients that account for matching frequencies
\[
\begin{aligned}
 a_1(p)&=\frac1p+\frac1{2M}\left(\frac1p-p\right),&
 a_0(p)&=\frac1{1-p}+\frac1{2M}\left(\frac1{1-p}-(1-p)\right),\\
 b_0(p)&=\frac{p^2}{1-p}+\frac pM+\frac{p^2}{2M(1-p)}.
\end{aligned}
\]
At fixed thresholds $(y_1,y_0)$, the full-population CDF covariance
components are
\[
\begin{aligned}
 \Gamma_{ww}(y_w)&=\Var\{m_w(y_w,P)\}
                     +\E[v_w(y_w,P)a_w(P)],\qquad w=0,1,\\
 \Gamma_{10}(y_1,y_0)&=\Cov\{m_1(y_1,P),m_0(y_0,P)\}.
\end{aligned}
\]
Writing $\psi_{wT}(y,p)=m_w(y,p)-F_{w\mid W=1}(y)$, the corresponding
treated-population components are
\[
\begin{aligned}
 \Omega_{11}(y_1)
 &=\pi^{-2}\E[P\{v_1(y_1,P)+\psi_{1T}(y_1,P)^2\}],\\
 \Omega_{00}(y_0)
 &=\pi^{-2}\E[P\psi_{0T}(y_0,P)^2]
       +\pi^{-2}\E[v_0(y_0,P)b_0(P)],\\
 \Omega_{10}(y_1,y_0)
 &=\pi^{-2}\E[P\psi_{1T}(y_1,P)\psi_{0T}(y_0,P)].
\end{aligned}
\]

These variance formulas characterize the residual variation in the outcome indicators conditional on the scalar propensity score $P$, rather than on the full covariate vector $X$. Units with the same score can still have different covariates $X$ and
different conditional probabilities $\Prb\{Y(w)\le y\mid X\}$. Moreover, $m_w(y,P)$ averages those probabilities over covariate values sharing that score. The balancing property equates covariate distributions across treatment arms at a given
score, but does not require identical outcome probabilities at every such
covariate value. When the score is estimated from the same sample, these
covariate--outcome relationships can affect the covariance between the
first-step estimation error and the matching estimator. Sections~\ref{sec:qte_estimated}--\ref{sec:qtt_estimated} express
this contribution through conditional covariances between $X$ and the
outcome probabilities conditional on the full covariate vector.

\begin{proposition}[True-score matching estimators of QTE and QTT]\label{prop:true_score_qte_qtt}
Under Assumptions \ref{ass:sampling}--\ref{ass:quantile}, as $N\to\infty$,
\[
 \sqrt N(\widehat\Delta_\tau^*-\Delta_\tau)\dto N(0,V_\tau^*),
 \qquad
 \sqrt N(\widehat\Delta_{\tau\mid W=1}^*-\Delta_{\tau\mid W=1})
       \dto N(0,V_{\tau\mid W=1}^*),
\]
where
\begin{equation}\label{eq:varVst}
 V_\tau^*=
 \frac{\Gamma_{11}(q_{1\tau})}{f_1^Y(q_{1\tau})^2}
 +\frac{\Gamma_{00}(q_{0\tau})}{f_0^Y(q_{0\tau})^2}
 -\frac{2\Gamma_{10}(q_{1\tau},q_{0\tau})}
       {f_1^Y(q_{1\tau})f_0^Y(q_{0\tau})},
\end{equation} 
\begin{equation}\label{eq:varVstW1}
 V_{\tau\mid W=1}^*
 =\frac{\Omega_{11}(q_{1\tau\mid W=1})}
          {f_{1\mid W=1}^Y(q_{1\tau\mid W=1})^2}
   +\frac{\Omega_{00}(q_{0\tau\mid W=1})}
          {f_{0\mid W=1}^Y(q_{0\tau\mid W=1})^2}
 -\frac{2\Omega_{10}(q_{1\tau\mid W=1},q_{0\tau\mid W=1})}
 {f_{1\mid W=1}^Y(q_{1\tau\mid W=1})
  f_{0\mid W=1}^Y(q_{0\tau\mid W=1})}.
\end{equation}
Equivalently, the first variance is
\begin{equation*}
 V_\tau^*
 =\Var\left\{
 \frac{m_0(q_{0\tau},P)-\tau}{f_0^Y(q_{0\tau})}
 -\frac{m_1(q_{1\tau},P)-\tau}{f_1^Y(q_{1\tau})}\right\}
 \quad+\sum_{w=0}^1
 \frac{\E[v_w(q_{w\tau},P)a_w(P)]}{f_w^Y(q_{w\tau})^2}.
\end{equation*}
\end{proposition}

Proposition \ref{prop:true_score_qte_qtt} establishes the limiting normality of the estimators. We note that the corresponding variances, $V_\tau^*$ and $V_{\tau\mid W=1}^*$, combine heterogeneity in the conditional CDFs with residual Bernoulli variation from $B_i(y)$. The coefficients $a_w$ and $b_0$ account
for repeated use of matched observations, including its finite-$M$ contribution. The factor
$\pi^{-2}$ in the QTT covariance components reflects normalization by $N_1$
when sampling errors are scaled by $\sqrt N$. We discuss practical estimation of the variances and inference in Section \ref{sec:variance} below.

\section{Matching on an estimated propensity score}\label{subsec:estimated_matching}

The results above consider infeasible estimators. Now we turn our attention to matching estimators that use an estimated propensity score. 
Let $p(x;\theta)=F(x'\theta)$, where $\Theta\subset\R^k$ is the parameter
space, $\theta\in\Theta$, $F:\R\to(0,1)$ is a known strictly increasing
link, and $f=F'$. Under the correct specification, a true parameter
$\theta^*\in\Theta$ satisfies $p(x)=p(x;\theta^*)$. The symbols $F,f$
without treatment subscripts denote the link and its derivative, rather than
outcome distributions. The treatment-assignment maximum likelihood estimator
(MLE) is
\begin{equation}\label{eq:mle}
 \widehat\theta_N=\arg\max_{\theta\in\Theta}
 \sum_{i=1}^N
 \left[W_i\log F(X_i'\theta)+(1-W_i)\log\{1-F(X_i'\theta)\}\right].
\end{equation}
For $\theta\in\Theta$, put
$d_{ij}(\theta)=|F(X_j'\theta)-F(X_i'\theta)|$. With the same distance-and-index
ordering as above, the set of matches selected using the fitted score is
\[
 J_M(i,\theta)=\left\{j:\ W_j=1-W_i,\quad
 \sum_{\ell:\,W_\ell=1-W_i}
 \ind{(d_{i\ell}(\theta),\ell)\le_{\mathrm{lex}}(d_{ij}(\theta),j)}
 \le M\right\}.
\]
For distinct distances, the indicator in this expression reduces to
$\ind{d_{i\ell}(\theta)\le d_{ij}(\theta)}$. Define
\[
 K_{M,\theta}(i)=\sum_{\ell=1}^N\ind{i\in J_M(\ell,\theta)},\qquad
 K_{M,T,\theta}(i)=\sum_{\ell=1}^N W_\ell\ind{i\in J_M(\ell,\theta)}.
\]
The estimated-score CDFs are therefore
\[
\begin{aligned}
 \widehat F_{wN}(y;\theta)
 &=\frac1N\sum_i\ind{W_i=w}\left(1+\frac{K_{M,\theta}(i)}M\right)B_i(y),\\
 \widehat F_{0\mid W=1,N}(y;\theta)
 &=\frac1{N_1}\sum_i(1-W_i)\frac{K_{M,T,\theta}(i)}M B_i(y).
\end{aligned}
\]
Their generalized inverses are
$\widehat q_{w\tau}(\theta)=\inf\{y:\widehat F_{wN}(y;\theta)\ge\tau\}$
and $\widehat q_{0\tau\mid W=1}(\theta)
=\inf\{y:\widehat F_{0\mid W=1,N}(y;\theta)\ge\tau\}$.
The observed treated CDF and its quantile {do not depend on $\theta$}, so the QTE and QTT estimators are given by
\begin{equation}\label{eq:fes_estimators}
 \widehat\Delta_\tau(\theta) =\widehat q_{1\tau}(\theta)-\widehat q_{0\tau}(\theta),\qquad
 \widehat\Delta_{\tau\mid W=1}(\theta)
 =\widehat q_{1\tau\mid W=1}-\widehat q_{0\tau\mid W=1}(\theta).
\end{equation}
At $\theta=\theta^*$ these definitions recover the true-score estimators.
The convention for samples with too few observations in either treatment group applies to them as well.

Using the unrounded MLE in equation \eqref{eq:mle} gives the estimators:
$\widehat\Delta_\tau=\widehat\Delta_\tau(\widehat\theta_N)$ and
$\widehat\Delta_{\tau\mid W=1}
=\widehat\Delta_{\tau\mid W=1}(\widehat\theta_N)$.
The formal theory concerns a computable rounded MLE defined next.
The primary Monte Carlo results, empirical pointwise inference, and
empirical finite-grid bands use that rounded first step. The unrounded-MLE
implementation is reported as a sensitivity comparison.


Estimating the propensity score changes which observations are selected as matches and introduces
sampling variation shared with the matched outcomes. We examine this
dependence through changes in assignment probabilities on the
$N^{-1/2}$ scale, keeping the joint distribution of potential outcomes and
covariates fixed. The overall quantile effect then remains unchanged,
whereas the composition and target quantiles of the treated population
can change. A rounded likelihood estimator allows these local calculations
to account for a score estimated from the same observations.\footnote{Local
likelihood comparisons and asymptotic discretization are also used in
\citet{AndreouWerker2012} and \citet{AbadieImbens2016}. The local likelihood
and rounded-substitution statements used below are given in
Lemmas~\ref{lem:main-local-score} and~\ref{lem:main-rounded-transfer}.}

Let $P^\theta$ denote the sampling law under which the marginal
distribution of $(Y(1),Y(0),X)$ is fixed and
$\Prb_\theta(W=1\mid X)=p(X;\theta)$, with treatment conditionally
independent of potential outcomes. Write $\E_\theta,\Prb_\theta$ for
expectation and probability under this law, and $P_\theta=p(X;\theta)$
for its propensity-score random variable. The outcome CDF conditional on the full covariate vector
\[
 \mu_w(y,x)=\Prb\{Y(w)\le y\mid X=x\}
\]
is invariant to $\theta$, whereas
$m_{w,\theta}(y,p)=\Prb_\theta(Y\le y\mid W=w,P_\theta=p)$ can change.
The overall QTE remains fixed. The treated-population target instead
uses
\[
 \pi(\theta)=\E[p(X;\theta)],\qquad
 F_{w\mid W=1,\theta}(y)
 =\frac{\E[p(X;\theta)\mu_w(y,X)]}{\pi(\theta)}.
\]
Let $q_{w\tau\mid W=1}(\theta)$ be its quantile and
$\Delta_{\tau\mid W=1}(\theta)$ the corresponding contrast.

\subsection{Local conditions and the rounded first step}

The first-step estimator is obtained from the treatment-assignment likelihood.
Its random fluctuation is governed by the derivative of the individual
Bernoulli log likelihood, a $k$-vector denoted by $s_\theta$. The scaled sum
$\mathcal S_N(\theta)$ is the corresponding aggregate likelihood score, and
$I_\theta$ is the information per observation:
\[
\begin{aligned}
 s_\theta(Y,W,X)
 &=Xf(X'\theta)\frac{W-p(X;\theta)}
                       {p(X;\theta)\{1-p(X;\theta)\}},\\
 \mathcal S_N(\theta)&=N^{-1/2}\sum_i s_\theta(Y_i,W_i,X_i),\\
 I_\theta&=\E\left[
 \frac{f(X'\theta)^2XX'}{p(X;\theta)\{1-p(X;\theta)\}}\right].
\end{aligned}
\]
The expectation in $I_\theta$ is over the fixed marginal law of $X$.
Under $P^\theta$, $s_\theta$ has mean zero and covariance $I_\theta$.\footnote{The
conditional Bernoulli moments give $\E_\theta[s_\theta\mid X]=0$ and
$\E_\theta[s_\theta s_\theta'\mid X]
=\frac{f(X'\theta)^2XX'}{p(X;\theta)\{1-p(X;\theta)\}}$.
Averaging the second identity over $X$ gives $I_\theta$. The first also
gives $\E_\theta[a(X)s_\theta]=0$ for every bounded measurable scalar
function $a$, whenever the stated moments are finite.}
Although $Y$ is included in its argument to use the common observation
$(Y,W,X)$, the likelihood score is a function of $(W,X)$. It is distinct
from the scalar propensity score $P_\theta$.

\begin{assumption}[Parametric propensity-score regularity]\label{ass:parametric_ps}
The model is correctly specified: $p(X)=F(X'\theta^*)$ almost surely.
$\theta^*$ is interior to compact $\Theta$, $X$ is bounded, and
$\E[XX']$ is nonsingular. On the compact index range generated by
$(X,\Theta)$, $F$ is twice continuously differentiable and $f=F'>0$.
$I_{\theta^*}$ is finite and nonsingular.
\end{assumption}

Correct specification links the likelihood to the true treatment-assignment probabilities. The
interior parameter, bounded covariates, and smooth link give regular local
likelihood behavior; the rank and information conditions ensure that each
parameter direction is identified. These conditions are additional to the
true-score assumptions and are needed for the estimated-score results.
For the local comparisons below, $\|g\|_{L_1(\R)}=\int_{\R}|g(t)|\,dt$
and $\|r\|_{L_2(P^\theta)}=\{\E_\theta|r|^2\}^{1/2}$ are the norms used
to compare densities and conditional moments.

\begin{assumption}[Local score and distributional regularity]\label{ass:local_ps}
For every compact $\mathcal H\subset\R^k$, put
$\theta_N(h)=\theta^*+h/\sqrt N$ and $P_{N,h}=F\{X'\theta_N(h)\}$.
Let $\mathcal Y$ be a compact union of neighborhoods of the target
quantiles, and abbreviate
$m_{w,N,h}=m_{w,\theta_N(h)}$. Write $g_{P,N,h}$ and $g_P$ for the densities
of $P_{N,h}$ and $P$, respectively. The following conditions hold uniformly
over $h\in\mathcal H$ for all sufficiently large $N$.
\begin{enumerate}[label=(\roman*)]
\item $P_{N,h}$ has a continuous density on an interval in a fixed compact
subset of $(0,1)$. Its density, set to zero outside its support, satisfies
$\sup_h\|g_{P,N,h}-g_P\|_{L_1(\R)}=o(1)$. The two arm densities
have common support, with ratios admitting continuous extensions over that support that are bounded above and away from zero.
\item $m_{w,N,h}(y,p)$ is jointly continuous and uniformly Lipschitz
in $p$ near the target quantiles. Conditional outcome densities,
Bernoulli covariance functions
$m_{w,N,h}(y\wedge z,p)-m_{w,N,h}(y,p)m_{w,N,h}(z,p)$ for $y,z\in\mathcal Y$,
and $\Cov_{\theta_N(h)}\{X,\mu_w(y,X)\mid P_{N,h}=p\}$ are uniformly
bounded and equicontinuous in $p$; $y\wedge z=\min(y,z)$.
\item Let $\mathcal R_0$ consist of the scalar components of
$1,X,XX',B_y,XB_y,XX'B_y$, $y\in\mathcal Y$, and let
\[
 \mathfrak A=\{1,F,1-F,f,f/F,f/(1-F)\}.
\]
Each entry of $\mathfrak A$ is a function of the scalar index, with $1$
denoting the constant function and quotients taken pointwise.
For $\vartheta\in\Theta$, put
$r_\vartheta=a(X'\vartheta)r_0(Y,W,X)$. With versions of the conditional expectations chosen on a common domain so that their difference below is well defined,
\[
 \sup_{h,r_0,a}
 \left\|
 \E_{\theta_N(h)}[r_{\theta_N(h)}\mid W,P_{N,h}]
 -\E[r_{\theta^*}\mid W,P]
 \right\|_{L_2(P^{\theta_N(h)})}=o(1).
\]
The supremum includes $r_0\in\mathcal R_0$, $a\in\mathfrak A$,
and indicator thresholds in $\mathcal Y$.
\item For QTT, $(y,\theta)\mapsto F_{w\mid W=1,\theta}(y)$ is
continuously differentiable near the target quantiles, with its
$y$-derivative uniformly bounded
away from zero there. The local quantile maps
$q_{w\tau\mid W=1}(\theta)$ are continuously differentiable.
\end{enumerate}
\end{assumption}

Assumption \ref{ass:local_ps}(i) preserves the one-dimensional matching-distance and matching-frequency bounds under local parameter changes.
Setting densities to zero outside their supports makes the $L_1$ comparison meaningful even if the support moves.
Assumption \ref{ass:local_ps}(ii) controls conditional indicator moments and their covariances with
the likelihood score. Equicontinuity requires a common continuity bound that tends to zero as the change in the propensity score tends to zero. Assumption \ref{ass:local_ps}(iii) requires convergence of the conditional
moments used in the joint limits, including the link and derivative weights.
Assumption \ref{ass:local_ps}(iv) additionally permits differentiation of the treated-population
quantiles. These are conditions on deterministic local changes in treatment-assignment probabilities;
Supplemental Appendix~\ref{OA-oa:primitive} supplies primitive sufficient conditions.
{
The conditional-moment stability in part~(iii) is a separate regularity
condition and does not follow from a smooth likelihood.
}
Stronger arm-density conditions for nuisance estimation and growing
neighborhoods are stated in Sections~\ref{sec:variance} and~\ref{sec:divergingM}.

The rounded first step places each coordinate of $\widehat\theta_N$ on a
known grid. For $\delta>0$ and $r=1,\ldots,k$, set
\[
 \bar\theta_{N,r}(\delta)
 =\frac{\delta}{\sqrt N}
   \left\lfloor\frac{\sqrt N\,\widehat\theta_{N,r}}{\delta}
                    +\frac12\right\rfloor,
\]
where $\lfloor a\rfloor$ is the largest integer no greater than $a$.
Let $\bar\theta_N(\delta)$ collect these $k$ rounded coordinates.
Thus $\delta/\sqrt N$ is the coordinatewise grid spacing, with a fixed
rule at grid midpoints. Use a fixed known point of $\Theta$ if the rounded
vector leaves $\Theta$; the probability of using this substitute tends to zero.
The rounding error satisfies
\[
 \|\bar\theta_N(\delta)-\widehat\theta_N\|
 \le \sqrt k\,\delta/(2\sqrt N)
\]
with probability approaching one. The sampling-distribution results in
Theorems~\ref{thm:estimated_qte} and~\ref{thm:estimated_qtt}
use an iterated limit: $N\to\infty$ for each fixed $\delta>0$,
followed by $\delta\downarrow0$.\footnote{At fixed $\delta>0$, the
coefficient spacing $\delta/\sqrt N$ vanishes, but its value after
multiplication by $\sqrt N$ remains $\delta$. The iterated result therefore
does not assert a Gaussian limit for each fixed positive $\delta$, or
justify replacing the stated order of limits by an arbitrary sequence
$\delta=\delta_N\downarrow0$.}


\begin{proposition}[Root-$N$ parameter proximity does not control matching statistics]\label{prop:score_proximity_not_graph_main}
For the logit link, deterministic triangular arrays of bounded
two-dimensional covariates and parameters
$\|\vartheta_N-\theta_N\|=O(N^{-1/2})$ can have scores bounded away
from zero and one, no matching ties, and, for $M=1$,
\[
 \sqrt N\{\widehat F_{0\mid W=1,N}(y;\vartheta_N)
          -\widehat F_{0\mid W=1,N}(y;\theta_N)\}\longrightarrow\sqrt2.
\]
\end{proposition}

This proposition separates proximity of parameter estimates from proximity
of the resulting matching statistics. Its deterministic construction leaves
the asymptotic behavior of unrounded-MLE matching under iid sampling open.
The conclusions below concern the rounded estimator and the stated iterated
limit; extending them to unrounded-MLE matching requires control of changes
in which observations are selected as matches.

\subsection{Estimated-score QTE}\label{sec:qte_estimated}

The propensity-score estimate and the matching estimator use the same
observations, so their sampling fluctuations are generally dependent.
Under Assumptions~\ref{ass:sampling} and~\ref{ass:parametric_ps}, the MLE
has the first-order expansion $\sqrt N(\widehat\theta_N-\theta^*)
 =I_{\theta^*}^{-1}\mathcal S_N(\theta^*)+o_p(1).$
The joint limit of the true-score matching estimator and the likelihood
score identifies the covariance between matching error and first-step
estimation error. This covariance determines the QTE variance adjustment.
For QTT, the corresponding calculation also accounts for changes in the treated-population target. We study this case in the next section.

The QTE adjustment depends on covariate--outcome association remaining within
a propensity-score stratum. Define the $k$-dimensional covariance vectors
\[
\begin{aligned}
 c_1(y)&=\E\left[\frac{f(X'\theta^*)}{P}
          \Cov\{X,\mu_1(y,X)\mid P\}\right],\\
 c_0(y)&=\E\left[\frac{f(X'\theta^*)}{1-P}
          \Cov\{X,\mu_0(y,X)\mid P\}\right],
\end{aligned}
\]
\[
 c_\tau=\frac{c_1(q_{1\tau})}{f_1^Y(q_{1\tau})}
        +\frac{c_0(q_{0\tau})}{f_0^Y(q_{0\tau})}.
\]
Under Assumptions~\ref{ass:sampling}--\ref{ass:parametric_ps} and
Assumption~\ref{ass:local_ps}(i)--(iii), define the scalar $Z_\tau$ and
$k$-vector $S$ by the joint Gaussian limit 
\[
 \begin{pmatrix}
 \sqrt N(\widehat\Delta_\tau^*-\Delta_\tau)\\
 \mathcal S_N(\theta^*)
 \end{pmatrix}
 \dto
 \begin{pmatrix}Z_\tau\\S\end{pmatrix}
 \sim N_{k+1}\!\left(
 0,\begin{pmatrix}V_\tau^*&-c_\tau'\\-c_\tau&I_{\theta^*}\end{pmatrix}
 \right).
\]
Thus $Z_\tau$ is the limiting sampling fluctuation of the true-score QTE,
while $S$ is the limit of the scaled likelihood score. In particular,
$\Var(Z_\tau)=V_\tau^*$, $\Var(S)=I_{\theta^*}$, and
$\Cov(S,Z_\tau)=-c_\tau$. The sign combines the inverse-CDF coefficients
$(-1/f_1^Y,1/f_0^Y)$ with the treated- and control-CDF score covariance
vectors $c_1$ and $-c_0$, evaluated at their respective target quantiles.

\begin{theorem}[Estimated-score matching estimator of QTE]\label{thm:estimated_qte}
Suppose Assumptions \ref{ass:sampling}--\ref{ass:parametric_ps} and
Assumption \ref{ass:local_ps}(i)--(iii) hold. For $\delta>0$, define
\begin{equation}\label{eq:varVtadj}
    V_{\tau,\mathrm{adj}}=V_\tau^*-c_\tau'I_{\theta^*}^{-1}c_\tau.
\end{equation}
Using the joint Gaussian pair $(Z_\tau,S)$ defined above, let $Z_{\tau,\mathrm{adj}}=Z_\tau+c_\tau'I_{\theta^*}^{-1}S$.
Then $Z_{\tau,\mathrm{adj}}\sim N(0,V_{\tau,\mathrm{adj}})$, and 
\[
 T_{N,\delta}=\sqrt N\{\widehat\Delta_\tau(\bar\theta_N(\delta))
                         -\Delta_\tau\} \ \rightsquigarrow\ N(0,V_{\tau,\mathrm{adj}})
\]
In addition, for every bounded Lipschitz function $b:\R\to\R$,
\[
 \lim_{\delta\downarrow0}\limsup_{N\to\infty}
 \left|\E[b(T_{N,\delta})]-\E[b(Z_{\tau,\mathrm{adj}})]\right|=0.
\]
Here bounded Lipschitz means that $\sup_{x\in\R}|b(x)|<\infty$ and
$|b(x)-b(z)|\le L_b|x-z|$ for all $x,z\in\R$ and some finite
constant $L_b$.
The unstandardized conclusion permits $V_{\tau,\mathrm{adj}}=0$.
If $V_{\tau,\mathrm{adj}}>0$, then
$T_{N,\delta}/\sqrt{V_{\tau,\mathrm{adj}}}$ has the standard-normal
limit in the same iterated sense.
\end{theorem}

The function $b$ is used to compare distributions, and $b(T_{N,\delta})$
denotes its value at the scaled estimation error. The expectation
criterion states the Gaussian approximation with $N\to\infty$ first
and $\delta\downarrow0$ second.
Theorem~\ref{thm:estimated_qte} shows that first-step estimation weakly
reduces the asymptotic QTE variance. The adjustment vanishes when the
true-score QTE fluctuation is uncorrelated with the likelihood score,
that is, when $c_\tau=0$.

\subsection{Estimated-score QTT}\label{sec:qtt_estimated}

Changes in assignment probabilities alter the composition of the
treated population. Let $\nabla_\theta$ denote the column vector of
parameter derivatives. The treated-population CDF derivative at the true
parameter is
\[
 \dot F_{wT}(y)
 =\left.\nabla_\theta F_{w\mid W=1,\theta}(y)\right|_{\theta=\theta^*}
 =\frac1\pi\E\left[
 f(X'\theta^*)X\{\mu_w(y,X)-F_{w\mid W=1}(y)\}\right].
\]
The subtraction of $F_{w\mid W=1}(y)$ accounts for differentiation
of the treated-share normalization $\pi(\theta)$. Differentiating
$F_{w\mid W=1,\theta}\{q_{w\tau\mid W=1}(\theta)\}=\tau$ under
Assumption~\ref{ass:local_ps}(iv) yields
\[
 f_{w\mid W=1}^Y(q_{w\tau\mid W=1})
 \left.\nabla_\theta q_{w\tau\mid W=1}(\theta)\right|_{\theta=\theta^*}
 +\dot F_{wT}(q_{w\tau\mid W=1})=0.
\]
Consequently, the $k$-vector
$d_{\tau T}=\left.\nabla_\theta\Delta_{\tau\mid W=1}(\theta)
\right|_{\theta=\theta^*}$ measures the local change in the QTT target:
\begin{equation*}
 d_{\tau T}
 =-\frac{\dot F_{1T}(q_{1\tau\mid W=1})}
          {f_{1\mid W=1}^Y(q_{1\tau\mid W=1})}
   +\frac{\dot F_{0T}(q_{0\tau\mid W=1})}
          {f_{0\mid W=1}^Y(q_{0\tau\mid W=1})}.
\end{equation*}
Define also
\[
 \widetilde\eta_{0T}(y)=\frac1\pi\E\left[
 \frac{f(X'\theta^*)}{1-P}\Cov\{X,\mu_0(y,X)\mid P\}\right],
 \qquad
 c_{\tau T}=d_{\tau T}
 -\frac{\widetilde\eta_{0T}(q_{0\tau\mid W=1})}
        {f_{0\mid W=1}^Y(q_{0\tau\mid W=1})}.
\]
Under Assumptions~\ref{ass:sampling}--\ref{ass:local_ps}, the scalar
$Z_{\tau T}$ is defined jointly with the same likelihood-score limit $S$ by
\[
 \begin{pmatrix}
 \sqrt N(\widehat\Delta_{\tau\mid W=1}^*-\Delta_{\tau\mid W=1})\\
 \mathcal S_N(\theta^*)
 \end{pmatrix}
 \dto\begin{pmatrix}Z_{\tau T}\\S\end{pmatrix}
 \sim N_{k+1}\!\left(
  0,\begin{pmatrix}
   V_{\tau\mid W=1}^*&c_{\tau T}'\\
   c_{\tau T}&I_{\theta^*}
  \end{pmatrix}
 \right).
\]

This limit is centered Gaussian, with
$\Var(Z_{\tau T})=V_{\tau\mid W=1}^*$ and
$\Cov(S,Z_{\tau T})=c_{\tau T}$. The conditional-covariance vector
$\widetilde\eta_{0T}(y)$ arises because matching imputes
$m_0(y,P)=\E[\mu_0(y,X)\mid P]$, while the likelihood score depends on $X$.
The target derivative $d_{\tau T}$ separately records the change in the
composition of the treated population.

\begin{theorem}[Estimated-score matching estimator of QTT]\label{thm:estimated_qtt}
Under Assumptions \ref{ass:sampling}--\ref{ass:local_ps}, put
\begin{equation}\label{eq:varVtW1adj}
 V_{\tau\mid W=1,\mathrm{adj}}
 =V_{\tau\mid W=1}^*
  -c_{\tau T}'I_{\theta^*}^{-1}c_{\tau T}
  +d_{\tau T}'I_{\theta^*}^{-1}d_{\tau T}.
\end{equation} 
The unstandardized conclusion permits a zero variance; standardization by the true limiting standard deviation additionally requires this variance to be positive.
The unstandardized error satisfies
\[
 \sqrt N\{\widehat\Delta_{\tau\mid W=1}(\bar\theta_N(\delta))
                -\Delta_{\tau\mid W=1}\}
 \ \rightsquigarrow\ N(0,V_{\tau\mid W=1,\mathrm{adj}})
\]
in the iterated bounded-Lipschitz sense of
Theorem \ref{thm:estimated_qte}. Under the additional positivity condition,
errors divided by their true limiting standard deviation have the standard-normal limit in the same
iterated sense.
\end{theorem}

The distinction between the two effects is visible in their adjusted
Gaussian limits, which can be represented as
\[
 Z_{\tau,\mathrm{adj}}=Z_\tau+c_\tau'I_{\theta^*}^{-1}S,\qquad
 Z_{\tau T,\mathrm{adj}}
 =Z_{\tau T}+(d_{\tau T}-c_{\tau T})'I_{\theta^*}^{-1}S.
\]
The QTT adjustment can have either sign because it includes the effect of changes in the treated-population target when treatment probabilities change locally.
These Gaussian representations describe the rounded estimators in the
iterated limit stated above.

\begin{proposition}[Nonnegativity of the adjusted variances]\label{prop:adjusted_variance_nonnegative}
Under Assumptions \ref{ass:sampling}--\ref{ass:local_ps},
\[
 c_\tau'I_{\theta^*}^{-1}c_\tau\le V_\tau^*,\qquad
 c_{\tau T}'I_{\theta^*}^{-1}c_{\tau T}\le V_{\tau\mid W=1}^*.
\]
The QTE inequality is an equality exactly when $Z_\tau$ belongs to the
linear span of $S$. Both adjusted variances are nonnegative.
\end{proposition}

The results in Proposition \ref{prop:adjusted_variance_nonnegative} show that both
adjusted variances are nonnegative. For QTE, the variance reduction
is bounded by the true-score variance: $0\le V_{\tau,\mathrm{adj}}\le V_\tau^*$. For QTT, the difference from the true-score variance is $V_{\tau\mid W=1,\mathrm{adj}}-V_{\tau\mid W=1}^*
 =d_{\tau T}'I_{\theta^*}^{-1}d_{\tau T}
  -c_{\tau T}'I_{\theta^*}^{-1}c_{\tau T}.$
The covariance term subtracts from the true-score variance, while the term due to changes in the treated-population target adds to it. Their net effect has no general sign
restriction, even though the resulting adjusted variance is nonnegative.

\section{Variance estimation}\label{sec:variance}

Next we turn our attention to practical inference.
The distributional results established above lead to natural estimators of standard errors once the matching variation, the covariance with the estimated likelihood score, and the QTT target derivative are estimated. The construction below applies to both fixed and growing match counts. It separates the $M$ matches from the opposite treatment group used for the point estimate from the $Q_N$ same-arm neighbors used for local variances and covariances.

Fix a quantile index $\tau$, a match count $M$, and an evaluation parameter $\vartheta_N\in\Theta$. The formal results use $\vartheta_N=\bar\theta_N(\delta)$, and all matching assignments and nuisance estimates below use this same parameter. Set $\widehat P_i=F(X_i'\vartheta_N)$, $\widehat f_i=f(X_i'\vartheta_N)$, and $\widehat\pi=N_1/N$. Estimate the information per observation by
\[
 \widehat I=\widehat I(\vartheta_N)=\frac1N\sum_i\frac{\widehat f_i^2X_iX_i'}{\widehat P_i(1-\widehat P_i)}.
\]
Use $A=Q$ for QTE and $A=T$ for QTT. The corresponding quantiles are $\widehat q_w^Q=\widehat q_{w\tau}(\vartheta_N)$, $\widehat q_1^T=\widehat q_{1\tau\mid W=1}$, and $\widehat q_0^T=\widehat q_{0\tau\mid W=1}(\vartheta_N)$; subsequent notation suppresses the common parameter argument. Abbreviate $K_i=K_{M,\vartheta_N}(i)$ and $K_{T,i}=K_{M,T,\vartheta_N}(i)$. Their CDF and density weights are
\[
 \omega_{wi}^Q=\frac{\ind{W_i=w}}N(1+K_i/M),\qquad
 \omega_{1i}^T=\frac{W_i}{N_1},\qquad
 \omega_{0i}^T=\frac{(1-W_i)K_{T,i}}{MN_1}.
\]
Thus $\widehat F_w^A(y)=\sum_i\omega_{wi}^A B_i(y)$ is the corresponding matching CDF. Choose a bounded density kernel $\mathcal K:\R\to[0,\infty)$ with $\int_{\R}\mathcal K(u)\,du=1$, and a positive bandwidth $b=b_{Y,N}\downarrow0$ with $Nb\to\infty$. Define $\mathcal K_b(u)=b^{-1}\mathcal K(u/b)$ and
\[
 \widehat f_w^Y(y)=\sum_i\omega_{wi}^Q\mathcal K_b(Y_i-y),\qquad
 \widehat f_{w\mid W=1}^Y(y)=\sum_i\omega_{wi}^T\mathcal K_b(Y_i-y).
\]
Below, $\widehat f_w^Q=\widehat f_w^Y(\widehat q_w^Q)$ and $\widehat f_w^T=\widehat f_{w\mid W=1}^Y(\widehat q_w^T)$ abbreviate the outcome densities at the estimated quantiles; $\widehat f_i$ is the link derivative. Assumption~\ref{ass:variance}(i) requires consistency of these weighted estimates at their estimated thresholds.

\paragraph{Matching variation.}
The local variance and covariance estimates use nearby observations within a specified treatment arm. For $w=0,1$, define the eligible index sets
\[
 \mathcal C_w=\{j\in\{1,\ldots,N\}:W_j=w\},\qquad
 \mathcal C_w^{(-i)}=\mathcal C_w\setminus\{i\},
\]
and put $\widehat d_{ij}=d_{ij}(\vartheta_N)=|\widehat P_j-\widehat P_i|$, using the score distance from Section~\ref{subsec:estimated_matching}. For an integer $L\ge1$, when the relevant eligible set has at least $L$ members, define
\[
\begin{aligned}
 H_{L,w}(i,\vartheta_N)
 &=\left\{j\in\mathcal C_w:
 \sum_{\ell\in\mathcal C_w}
 \ind{(\widehat d_{i\ell},\ell)\le_{\mathrm{lex}}(\widehat d_{ij},j)}\le L\right\},\\
 H_{L,w}^{(-i)}(i,\vartheta_N)
 &=\left\{j\in\mathcal C_w^{(-i)}:
 \sum_{\ell\in\mathcal C_w^{(-i)}}
 \ind{(\widehat d_{i\ell},\ell)\le_{\mathrm{lex}}(\widehat d_{ij},j)}\le L\right\}.
\end{aligned}
\]
The sums give each candidate's rank under the lexicographic distance-and-index order of Section~\ref{subsec:parameters_matching}. Each neighborhood contains exactly $L$ observations whenever its eligible set has at least $L$ members; unavailable cases use the values specified below for samples with too few eligible observations. In $H_{L,w}^{(-i)}$, observation $i$ is excluded before ranking, so it is replaced by another eligible observation whenever necessary.

Take $Q_N\ge2$ and put $H_{Q_N}(i)=H_{Q_N,W_i}(i,\vartheta_N)$. Observation $i$ is eligible for this variance neighborhood; tied scores are still ordered by observation index.\footnote{Whenever both neighborhoods are available, including rather than excluding observation $i$ changes at most one selected observation. For a scalar variable bounded in absolute value by $C<\infty$, the two local means therefore differ by at most $2C/Q_N$. This discrepancy tends to zero under Assumption~\ref{ass:variance}(iii), while the stated convention determines the finite-sample calculation.} Define
\[
\begin{aligned}
 \widehat Z_i^A&=-\sum_{w=0}^1\ind{W_i=w}\frac{B_i(\widehat q_w^A)}{\widehat f_w^A},&
 \overline Z_{Ai}&=\frac1{Q_N}\sum_{j\in H_{Q_N}(i)}\widehat Z_j^A,\\
 \widehat s_{Ai,Q}^2&=\frac1{Q_N-1}\sum_{j\in H_{Q_N}(i)}(\widehat Z_j^A-\overline Z_{Ai})^2.
\end{aligned}
\]
Here $\widehat Z_i^A$ is the negative observed outcome indicator divided by its estimated outcome density at the corresponding quantile, and $\overline Z_{Ai}$ is its same-arm neighborhood mean. Thus $\widehat s_{Ai,Q}^2$ estimates the conditional variance of the scaled indicator at the score of observation $i$. Define the contrasts between each observation and its matches by
\[
 \begin{aligned}
 \widehat D_i^Q&=(2W_i-1)\left(\widehat Z_i^Q-\frac1M\sum_{j\in J_M(i,\vartheta_N)}\widehat Z_j^Q\right),\\
 \widehat D_i^T&=W_i\left(\widehat Z_i^T-\frac1M\sum_{j\in J_M(i,\vartheta_N)}\widehat Z_j^T\right).
 \end{aligned}
\]
Their full-sample and treated-sample means are $\overline D^Q=N^{-1}\sum_i\widehat D_i^Q$ and $\overline D^T=N_1^{-1}\sum_i\widehat D_i^T$, respectively. 

The variance estimates for equations \eqref{eq:varVst} and \eqref{eq:varVstW1} that account for the matching assignments and repeated use of observations as matches, before the first-step adjustment, are
\begin{align}
 \widehat V_\tau^*
 &=\frac1N\sum_i(\widehat D_i^Q-\overline D^Q)^2
 +\frac1N\sum_i\left[\left(\frac{K_i}M\right)^2+
 \left(2-\frac1M\right)\frac{K_i}M\right]\widehat s_{Qi,Q}^2,
 \label{eq:variance_known_qte}\\
 \widehat V_{\tau\mid W=1}^*
 &=\frac{N}{N_1^2}\sum_iW_i(\widehat D_i^T-\overline D^T)^2
 +\frac{N}{N_1^2}\sum_i(1-W_i)\frac{K_{T,i}(K_{T,i}-1)}{M^2}\widehat s_{Ti,Q}^2.
 \label{eq:variance_known_qtt}
\end{align}
\paragraph{First-step adjustment.}
The first-step covariance uses local relationships between the covariates and outcome indicators. For bars indexed by $(w,i)$, define the local averages componentwise by
\[
 \overline r_{w,i}=\frac1{Q_N}
 \sum_{j\in H_{Q_N,w}^{(-i)}(i,\vartheta_N)}r_j,
 \qquad r_j=X_j,\ B_j(y),\ \text{or }X_jB_j(y).
\]
Thus $\overline X_{w,i}$, $\overline B_{w,i}(y)$, and $\overline{XB}_{w,i}(y)$ use the same $Q_N$ eligible observations. Define $p_1(p)=p$, $p_0(p)=1-p$, and
\[
 \widehat C_{w,i}(y)=\frac{Q_N}{Q_N-1}
 \{\overline{XB}_{w,i}(y)-\overline X_{w,i}\overline B_{w,i}(y)\},\qquad
 \widehat c_w(y)=\frac1N\sum_i\frac{\widehat f_i}{p_w(\widehat P_i)}\widehat C_{w,i}(y).
\]
For QTT, estimate the $k$-vector derivative $\dot F_{wT}(y)$ defined in Section~\ref{sec:qtt_estimated} by
\[
 \widehat{\dot F}_{wT}(y)=\frac1{\widehat\pi}
 \left\{\frac1N\sum_i\frac{\ind{W_i=w}\widehat f_iX_i B_i(y)}{p_w(\widehat P_i)}
 -\widehat F_w^T(y)\frac1N\sum_i\widehat f_iX_i\right\}.
\]
The corresponding estimated covariance and target-derivative vectors are
\[
 \begin{aligned}
 \widehat c_\tau&=\sum_{w=0}^1\frac{\widehat c_w(\widehat q_w^Q)}{\widehat f_w^Q},&
 \widehat d_{\tau T}&=-\frac{\widehat{\dot F}_{1T}(\widehat q_1^T)}{\widehat f_1^T}
                    +\frac{\widehat{\dot F}_{0T}(\widehat q_0^T)}{\widehat f_0^T},\\
 \widehat{\widetilde\eta}_{0T}(y)&=\widehat c_0(y)/\widehat\pi,&
 \widehat c_{\tau T}&=\widehat d_{\tau T}
              -\frac{\widehat c_0(\widehat q_0^T)}{\widehat\pi\widehat f_0^T}.
 \end{aligned}
\]
In particular, the control covariance weight is $\widehat f_i/(1-\widehat P_i)$, without an additional $\widehat P_i$.

These formulas are evaluated on the event that $\min(N_0,N_1)\ge\max(M,Q_N+1)$, all outcome-density denominators are positive, and $\widehat I$ is invertible. On its complement, unavailable neighborhoods and undefined estimates are assigned empty sets and zero, respectively, and the raw adjusted variances defined below are set to zero before the stated lower bound is applied. Unavailable divisions and inverses are not evaluated. The reported standard error uses the positive lower bound specified below. The construction is identical for $M=M_N$; subscripts $\infty$ then record its limiting regime.

The corresponding adjusted variance estimators, for variances in \eqref{eq:varVtadj} and \eqref{eq:varVtW1adj}, are
\begin{equation}
\begin{aligned}
 \widehat V_{\tau,\mathrm{adj}}
 &=\widehat V_\tau^*-\widehat c_\tau'\widehat I^{-1}\widehat c_\tau,\\
 \widehat V_{\tau\mid W=1,\mathrm{adj}}
 &=\widehat V_{\tau\mid W=1}^*
   -\widehat c_{\tau T}'\widehat I^{-1}\widehat c_{\tau T}
   +\widehat d_{\tau T}'\widehat I^{-1}\widehat d_{\tau T}.
\end{aligned}
\label{eq:variance_estimators_main}
\end{equation}
These estimate variances on the $\sqrt N$ scale.\footnote{For QTT, the factor $N/N_1^2=1/(N\widehat\pi^2)$ in both terms of \eqref{eq:variance_known_qtt} already accounts for normalization by the treated sample size. Converting either adjusted estimate to a sampling variance therefore divides it by $N$. An additional treated-share adjustment would count the same normalization twice.} A superscript $(\delta)$ indicates that the entire construction uses the rounded parameter $\bar\theta_N(\delta)$.

\begin{assumption}[Regularity for variance estimation]\label{ass:variance}
The following conditions hold uniformly along bounded deterministic local sequences $\theta_N=\theta^*+h_N/\sqrt N$ in Assumption~\ref{ass:local_ps}.
\begin{enumerate}[label=(\roman*)]
\item The weighted outcome-density estimators defined above, evaluated at the matching quantiles, are consistent under $P^{\theta_N}$. Their targets are the positive marginal densities for QTE and the corresponding local treated-population densities for QTT.
\item The arm score densities are uniformly bounded above and away from zero on their common interval support. For every $r_0\in\mathcal R_0$ of Assumption~\ref{ass:local_ps}, the conditional moments $\E_{\theta_N}[r_0\mid W=w,P_{\theta_N}=p]$ are uniformly bounded and have a common continuity modulus in $(y,p)$ on the target neighborhoods and full score support.
\item The number of neighbors used to estimate variances and covariances satisfies $\log N=o(Q_N)$ and $Q_N=o(\sqrt N)$; neighborhoods are constructed as above.
\item $\widehat I(\theta_N)\pto I_{\theta^*}$, whose limit is nonsingular.
\end{enumerate}
\end{assumption}

Part~(i) requires consistency at the estimated quantiles, where the density determines the scale of quantile uncertainty; bandwidth rates alone do not establish it. Part~(ii) makes same-arm local moments estimable at the score of every sample observation, including observations in the other treatment group. In part~(iii), $Q_N$ grows fast enough to average local sampling noise while its upper bound keeps these neighborhoods sufficiently narrow. Part~(iv) ensures that the inverse information in the covariance adjustment is stable; the displayed information estimator satisfies it under Assumption~\ref{ass:parametric_ps}.

\begin{proposition}[Consistency of the analytical variance estimators]\label{prop:variance_consistency}
Under Assumptions~\ref{ass:sampling}--\ref{ass:variance},
for every fixed $\delta>0$,
\[
 \widehat V_{\tau,\mathrm{adj}}^{(\delta)}\pto V_{\tau,\mathrm{adj}},\qquad
 \widehat V_{\tau\mid W=1,\mathrm{adj}}^{(\delta)}\pto V_{\tau\mid W=1,\mathrm{adj}}.
\]
\end{proposition}

Consistency for each fixed rounding constant $\delta$ also gives the corresponding iterated consistency as $N\to\infty$ and then $\delta\downarrow0$. Let $\widehat V$ denote either raw adjusted variance estimate and report $\widehat{\operatorname{se}}=\sqrt{\max(\widehat V,\underline v_N)/N}$, where $\underline v_N>0$ and $\underline v_N\downarrow0$. This lower bound accommodates negative finite-sample estimates and remains consistent at zero; a nondegenerate normal limit after division by an estimated standard error requires a positive limiting variance.

\section{Diverging number of matches}\label{sec:divergingM}

Increasing the number of matches removes the additional variance component from using a finite number of matches \citep{HeHan2024}. The cost is a larger matching discrepancy: the score-density bounds below give expected score distances between observations and their selected matches of order $M_N/N$, so the Lipschitz CDF condition bounds the root-$N$ aggregate discrepancy by $O_p(M_N/\sqrt N)$. The growth restriction below balances the reduction in variation from using a finite number of matches against this larger discrepancy.

\subsection{Assumptions and limiting distributions}\label{subsec:divM_conditions}

Consider the following assumption.
\begin{assumption}[Diverging matches and regular propensity-score densities]\label{ass:divergingM}
The match count satisfies $M_N\to\infty$ and $M_N=O(N^\nu)$ for some $\nu<1/2$. Under the local sampling laws in Assumption~\ref{ass:local_ps}, the conditional distributions of $P_{\theta_N}=p(X;\theta_N)$ given $W=w$, where $\theta_N=\theta^*+h/\sqrt N$, have a common compact interval support in $(0,1)$ and continuous densities $g_{w,N,h}$ under $P^{\theta_N}$. For every compact set of directions $\mathcal H\subset\R^k$, there are constants $0<\underline g<\overline g<\infty$ such that
\[
 \underline g\le g_{w,N,h}(p)\le\overline g
 \quad(w=0,1,\ h\in\mathcal H)
\]
on the full support for all sufficiently large $N$.
\end{assumption}

The condition $M_N\to\infty$ averages away the additional variation from using a finite number of matches, whereas $M_N=o(\sqrt N)$ makes the aggregate matching discrepancy negligible at the $\sqrt N$ scale.\footnote{For example, $M_N=\lfloor N^{1/3}\rfloor$ satisfies the growth restriction. At the true propensity score under a deterministic local sampling law, the stated density and Lipschitz conditions give a sample-average score distance between observations and their selected matches $O_p(N^{-2/3})$ and a root-$N$ aggregate matching discrepancy $O_p(N^{-1/6})$. Both vanish, while the number of matches grows.} The separate density bounds ensure that both treatment groups supply nearby matches throughout their common support. Their uniformity over bounded local directions accommodates estimation of the propensity score. These bounds are stronger than the density-ratio conditions sufficient for fixed-$M$ distribution theory; local overlap already bounds the arm probabilities away from zero.

Define $\Gamma_{11}^{\infty},\Gamma_{00}^{\infty},\Omega_{00}^{\infty}$ and the variances $V_{\tau,\infty}^*,V_{\tau\mid W=1,\infty}^*$ by the formulas in Proposition~\ref{prop:true_score_qte_qtt} and Section~\ref{sec:true_score_benchmark}, with the corresponding replacements
\[
 a_1(p)\mapsto\frac1p,\qquad
 a_0(p)\mapsto\frac1{1-p},\qquad
 b_0(p)\mapsto\frac{p^2}{1-p}.
\]
The components $\Gamma_{10},\Omega_{11},\Omega_{10}$ are unchanged. The adjustment vectors also retain their definitions in Section~\ref{subsec:estimated_matching}.

\begin{theorem}[Diverging-$M_N$ QTE and QTT]\label{thm:divergingM_qte_qtt}
Suppose Assumptions~\ref{ass:sampling}, \ref{ass:cdf_smooth}, \ref{ass:quantile}, \ref{ass:parametric_ps}, \ref{ass:local_ps}, and~\ref{ass:divergingM} hold. Construct both estimators with $M=M_N$ at $\bar\theta_N(\delta)$.
For either estimand, let $\widehat\Delta_{N,M_N}^{(\delta)}$,
$\Delta$, and $V$ denote its estimator, target, and adjusted variance
defined below. The variance identities permit $V=0$; for the
standardized limit, assume $V>0$.
The adjusted variances are nonnegative and satisfy
\begin{equation}
\begin{aligned}
 V_{\tau,\infty,\mathrm{adj}}
 &=V_{\tau,\infty}^*-c_\tau'I_{\theta^*}^{-1}c_\tau,\\
 V_{\tau\mid W=1,\infty,\mathrm{adj}}
 &=V_{\tau\mid W=1,\infty}^*
 -c_{\tau T}'I_{\theta^*}^{-1}c_{\tau T}
 +d_{\tau T}'I_{\theta^*}^{-1}d_{\tau T}.
\end{aligned}
\label{eq:diverging_adjusted_main}
\end{equation}
Under the stated positivity condition, with $\Phi$ denoting the
standard normal CDF, for every $z\in\R$,
\[
 \lim_{\delta\downarrow0}\limsup_{N\to\infty}
 \left|\Prb\!\left\{\frac{\sqrt N(\widehat\Delta_{N,M_N}^{(\delta)}-\Delta)}{\sqrt V}\le z\right\}-\Phi(z)\right|=0.
\]
\end{theorem}

Increasing the number of matches changes the variance attributable to the matching assignments and repeated use of observations as matches but leaves the first-step covariance and QTT target derivative unchanged. The QTE adjustment therefore remains nonpositive, while the QTT adjustment can have either sign.

\subsection{Variance estimation}\label{subsec:divM_variance}

Use the same analytical formulas as Section~\ref{sec:variance}, with $M=M_N$ in every set of selected matches, matching quantile, and weighted density. Retain the exact finite-$M_N$ correction coefficients. The number $Q_N$ of neighbors used for variance and covariance estimation need not equal $M_N$.

\begin{assumption}[Variance estimation with diverging neighborhoods]\label{ass:diverging_var}
Assumptions~\ref{ass:variance} and~\ref{ass:divergingM} hold, with Assumption~\ref{ass:variance}(i) applied to the $M_N$ matching estimators and their corresponding local density targets. In addition, $Q_N=O(N^{\nu_Q})$ for some $\nu_Q<1/2$.
\end{assumption}

This condition retains the density and local-moment requirements of Assumption~\ref{ass:variance} for the actual growing-match estimator. The additional polynomial bound on $Q_N$ controls the width of the neighborhoods used for conditional moments uniformly over sample observations. The lower rate $\log N=o(Q_N)$ is inherited from Assumption~\ref{ass:variance}; $Q_N$ and $M_N$ may grow at different rates.

\begin{theorem}[Consistent variance estimation with diverging $M_N$]\label{thm:divergingM_variance}
Under Assumptions~\ref{ass:sampling}, \ref{ass:cdf_smooth},
\ref{ass:quantile}, \ref{ass:parametric_ps}, \ref{ass:local_ps},
\ref{ass:divergingM}, and~\ref{ass:diverging_var}, use the estimators of
Section~\ref{sec:variance} evaluated at $\bar\theta_N(\delta)$ with
$M=M_N$. Then, for every fixed $\delta>0$,
\[
 \widehat V_{\tau,\infty,\mathrm{adj}}^{(\delta)}\pto V_{\tau,\infty,\mathrm{adj}},\qquad
 \widehat V_{\tau\mid W=1,\infty,\mathrm{adj}}^{(\delta)}\pto V_{\tau\mid W=1,\infty,\mathrm{adj}}.
\]
\end{theorem}

With positive limiting variance, these results justify studentization in the same iterated sense as Theorem~\ref{thm:divergingM_qte_qtt}.

\subsection{Comparison with efficiency bounds}\label{subsec:divM_efficiency}

Let $V_\tau^{\mathrm{eff}}$ and $V_{\tau\mid W=1}^{\mathrm{eff}}$ denote the unrestricted semiparametric bounds of \citet[Theorem~3]{Firpo2007}; Appendix~\ref{oa:proof-diverging-efficiency} gives their influence-function expressions.

\begin{corollary}[Conditional equality with Firpo's variance bound]\label{cor:efficiency}
Under Assumptions~\ref{ass:sampling}, \ref{ass:cdf_smooth},
\ref{ass:quantile}, \ref{ass:parametric_ps}, \ref{ass:local_ps},
and~\ref{ass:divergingM}, the QTE and QTT conclusions below use separate
restrictions. For QTE, suppose, for
$w=0,1$,
\[
 \Prb\{Y(w)\le q_{w\tau}\mid X\}
 =\Prb\{Y(w)\le q_{w\tau}\mid P\}.
\]
For QTT, suppose instead, for $w=0,1$,
\[
 \Prb\{Y(w)\le q_{w\tau\mid W=1}\mid X\}
 =\Prb\{Y(w)\le q_{w\tau\mid W=1}\mid P\}.
\]
The QTE restriction implies $c_\tau=0$ and
$V_{\tau,\infty,\mathrm{adj}}=V_\tau^{\mathrm{eff}}$.
The QTT restriction implies
$\widetilde\eta_{0T}(q_{0\tau\mid W=1})=0$,
$c_{\tau T}=d_{\tau T}$, and
\[
 V_{\tau\mid W=1,\infty,\mathrm{adj}}
 =V_{\tau\mid W=1,\infty}^*
 =V_{\tau\mid W=1}^{\mathrm{eff}}.
\]
\end{corollary}

These are variance equalities under the stated restrictions on conditional outcome probabilities at the target quantiles.\footnote{The restrictions apply at the two outcome thresholds used for the chosen quantile effect. They do not require the entire conditional distribution of $Y(w)$ given $X$ to be determined by $P$. The reference bound also allows an unrestricted assignment mechanism; restricting that mechanism to a specified parametric family can change the efficiency bound.}

\section{Uniform inference over quantile indices}\label{sec:uniform}

Many empirical questions concern a range of the outcome distribution: for example, whether QTE is negative from the lower quartile to the upper quartile. A pointwise confidence interval controls uncertainty at one prespecified quantile. Inspecting several such intervals does not by itself provide a confidence statement for the whole range. Simultaneous bands account for dependence between estimates at different quantiles and use one critical value for a QTE or QTT curve over the chosen range.

Fix a compact interior interval $\mathcal T=[\tau_L,\tau_U]\subset(0,1)$. Write $r=M$ for fixed matches and $r=\infty$ for the diverging-match regime, with $M_r=M$ and $M_r=M_N$, respectively. For the target index $a\in\{\Delta,T\}$, set $\Delta_\Delta(\tau)=\Delta_\tau$ and $\Delta_T(\tau)=\Delta_{\tau\mid W=1}$; let $\widehat\Delta_a^r(\tau;\theta)$ be the corresponding matching estimator with $M_r$ matches at parameter $\theta$. All estimated-score sampling limits below use $\bar\theta_N(\delta)$ and take $N\to\infty$ before $\delta\downarrow0$.

\subsection{Distributional limits}

A quantile curve is the map $\tau\mapsto q_\tau$: it gives the population outcome threshold at each probability level $\tau$. The quantiles defined in Section~\ref{subsec:model_parameters} generate four such curves,
\[
 \tau\mapsto q_{1\tau},\qquad
 \tau\mapsto q_{0\tau},\qquad
 \tau\mapsto q_{1\tau\mid W=1},\qquad
 \tau\mapsto q_{0\tau\mid W=1}.
\]
The first two describe the potential-outcome distributions in the overall population; the last two describe those distributions in the treated population. Subtracting the two curves within each population gives the QTE and QTT curves, respectively.

\begin{assumption}[Uniform quantile regularity]\label{ass:uniform}
For $w=0,1$, the curves $\tau\mapsto q_{w\tau}$ and
$\tau\mapsto q_{w\tau\mid W=1}$ are continuous on $\mathcal T$ and lie
inside compact outcome intervals on which Assumption~\ref{ass:cdf_smooth}
holds uniformly. The corresponding densities $f_w^Y$ and
$f_{w\mid W=1}^Y$ are continuous and uniformly bounded away from zero and
infinity along these curves. For QTT, there is a neighborhood
$\mathcal U\subset\Theta$ of $\theta^*$ such that
$(y,\theta)\mapsto F_{w\mid W=1,\theta}(y)$ is continuously differentiable
on an open set containing
\[
 \{(q_{w\tau\mid W=1}(\theta),\theta):
       \tau\in\mathcal T,\ \theta\in\mathcal U\},\qquad w=0,1,
\]
with its $y$-derivative uniformly bounded away from zero there. The maps
$(\tau,\theta)\mapsto q_{w\tau\mid W=1}(\theta)$ have continuous first
derivatives on $\mathcal T\times\mathcal U$, and $\tau\mapsto d_{\tau T}$
is continuous on $\mathcal T$.
\end{assumption}

The compact quantile range keeps the analysis away from tail quantiles. Uniform conditional smoothness controls the matching error over this entire range, and the positive density bound makes inversion stable at every quantile.\footnote{For a continuous CDF perturbation $h$ of $F_w$, the derivative of quantile inversion is $\tau\mapsto-h(q_{w\tau})/f_w^Y(q_{w\tau})$. If $|h(y)|\le\varepsilon$ uniformly on the relevant outcome interval, for $\varepsilon>0$, this derivative has magnitude at most $\varepsilon/\inf_{\tau\in\mathcal T}f_w^Y(q_{w\tau})$ at every $\tau\in\mathcal T$. The QTT expression uses $f_{w\mid W=1}^Y$ at the corresponding quantile curve.} For QTT, the additional differentiability conditions control the movement of the treated-population target as the assignment parameter changes.

To specify the dependence across quantiles, define the conditional covariance of two outcome indicators by
\[
 \zeta_w(y,y';p)=m_w(y\wedge y',p)-m_w(y,p)m_w(y',p),
 \qquad y\wedge y'=\min(y,y').
\]
Use $a_w^M=a_w$ and $b_0^M=b_0$ from Section~\ref{sec:true_score_benchmark}, and the limits $a_1^\infty(p)=p^{-1}$, $a_0^\infty(p)=(1-p)^{-1}$, and $b_0^\infty(p)=p^2/(1-p)$. The two-threshold extensions of the CDF covariance components are
\begin{align*}
 \Gamma_{ww}^r(y,y')
 &=\Cov\{m_w(y,P),m_w(y',P)\}
       +\E[\zeta_w(y,y';P)a_w^r(P)],\quad w=0,1,\\
 \Gamma_{10}^r(y,y')&=\Cov\{m_1(y,P),m_0(y',P)\},\\
 \Omega_{11}^r(y,y')&=\pi^{-2}\E\!\left[
 P\{\zeta_1(y,y';P)+\psi_{1T}(y,P)\psi_{1T}(y',P)\}\right],\\
 \Omega_{00}^r(y,y')&=\pi^{-2}\E\!\left[
 P\psi_{0T}(y,P)\psi_{0T}(y',P)+\zeta_0(y,y';P)b_0^r(P)\right],\\
 \Omega_{10}^r(y,y')&=\pi^{-2}\E[P\psi_{1T}(y,P)\psi_{0T}(y',P)].
\end{align*}
Here $\psi_{wT}(y,p)=m_w(y,p)-F_{w\mid W=1}(y)$ as in Section~\ref{sec:true_score_benchmark}, and the reversed cross-covariances satisfy $\Gamma_{01}^r(y,y')=\Gamma_{10}^r(y',y)$ and $\Omega_{01}^r(y,y')=\Omega_{10}^r(y',y)$. Thus, with $s_1=-1$ and $s_0=1$, the true-score quantile-process covariance functions are
\begin{align}
 K_\Delta^r(\tau,\tau')
 &=\sum_{w,v=0}^1
 \frac{s_ws_v\,\Gamma_{wv}^r(q_{w\tau},q_{v\tau'})}
      {f_w^Y(q_{w\tau})f_v^Y(q_{v\tau'})},\label{eq:uniform-qte-kernel-main}\\
 K_T^r(\tau,\tau')
 &=\sum_{w,v=0}^1
 \frac{s_ws_v\,\Omega_{wv}^r(q_{w\tau\mid W=1},q_{v\tau'\mid W=1})}
      {f_{w\mid W=1}^Y(q_{w\tau\mid W=1})
       f_{v\mid W=1}^Y(q_{v\tau'\mid W=1})}.
       \label{eq:uniform-qtt-kernel-main}
\end{align}
Their diagonal values are the true-score pointwise variances in Sections~\ref{sec:true_score_benchmark} and~\ref{sec:divergingM}.

The process space $\ell^\infty(\mathcal T)$ consists of bounded real functions on $\mathcal T$, with norm $\|z\|_\infty=\sup_{\tau\in\mathcal T}|z(\tau)|$. Let $\mathrm{BL}_1$ consist of maps $g:\ell^\infty(\mathcal T)\to[-1,1]$ satisfying $|g(z)-g(z')|\le\|z-z'\|_\infty$. For processes $Z_N,Z$ taking values in this space, write
\[
 d_{\mathrm{BL}}^*(Z_N,Z)
 =\sup_{g\in\mathrm{BL}_1}|\E^*g(Z_N)-\E g(Z)|,
\]
where $\E^*$ is outer expectation, defined using measurable upper bounds when ordinary expectation may be unavailable; $\Prb^*$ similarly denotes outer probability. This distance specifies process convergence even when a sample process is not measurable as an $\ell^\infty(\mathcal T)$-valued map. The limiting Gaussian processes are tight Borel random elements: they are measurable random functions whose distributions place arbitrarily high probability on compact sets.

For the following process result, Assumption~\ref{ass:local_ps} is imposed with $\mathcal Y$ containing neighborhoods of all four quantile ranges as $\tau$ varies over $\mathcal T$.

\begin{theorem}[Uniform QTE and QTT processes]\label{thm:uniform_qte_qtt}
Suppose Assumptions~\ref{ass:sampling}, \ref{ass:cdf_smooth},
\ref{ass:quantile}, \ref{ass:parametric_ps}, \ref{ass:local_ps},
and~\ref{ass:uniform} hold. Impose Assumption~\ref{ass:pscore} for fixed
$M$, or Assumption~\ref{ass:divergingM} for $M_N\to\infty$ with
$M_N=O(N^\nu)$, $\nu<1/2$. For
$\mathbb Z_{a,N,\delta}^r=\sqrt N\{\widehat\Delta_a^r(\cdot;\bar\theta_N(\delta))
-\Delta_a\}$, there are mean-zero Gaussian limits $\mathbb Z_a^r$ such that
\[
 \lim_{\delta\downarrow0}\limsup_{N\to\infty}
 d_{\mathrm{BL}}^*(\mathbb Z_{a,N,\delta}^r,\mathbb Z_a^r)=0,
 \qquad a=\Delta,T.
\]
Their covariance functions are
\begin{align*}
 K_{\Delta,\mathrm{adj}}^r(\tau,\tau')
 &=K_\Delta^r(\tau,\tau')-c_\tau'I_{\theta^*}^{-1}c_{\tau'},\\
 K_{T,\mathrm{adj}}^r(\tau,\tau')
 &=K_T^r(\tau,\tau')-c_{\tau T}'I_{\theta^*}^{-1}c_{\tau'T}
                         +d_{\tau T}'I_{\theta^*}^{-1}d_{\tau'T}.
\end{align*}
\end{theorem}

\subsection{Multiplier confidence bands}

The multiplier construction combines estimated CDF contributions using the observed matching assignments. Evaluate all quantities at $\vartheta_N=\bar\theta_N(\delta)$ and use the weights, densities, and neighborhoods defined in Section~\ref{sec:variance}, now with $M=M_r$. For a positive integer neighborhood size $J_N$, estimate each conditional CDF by
\[
 \widehat m_{w,i}(y)=\frac1{J_N}
 \sum_{j\in H_{J_N,w}^{(-i)}(i,\vartheta_N)}B_j(y),
 \qquad J_N\to\infty,\quad \frac{J_N}{N}\to0,\quad
 \frac{\log N}{J_N}\to0.
\]
The conditional-CDF neighborhood size $J_N$ may differ from $Q_N$ and from the number $M_r$ of matches. Abbreviate $K_i=K_{M_r,\vartheta_N}(i)$ and $K_{T,i}=K_{M_r,T,\vartheta_N}(i)$. The estimated CDF contributions are
\begin{align*}
 \widehat\phi_{wi}^r(y)
 &=\widehat m_{w,i}(y)-\widehat F_w^Q(y)
  +\ind{W_i=w}(1+K_i/M_r)\{B_i(y)-\widehat m_{w,i}(y)\},\\
 \widehat\phi_{1T,i}(y)
 &=\frac{W_i}{\widehat\pi}\{B_i(y)-\widehat F_1^T(y)\},\\
 \widehat\phi_{0T,i}^r(y)
 &=\frac{W_i}{\widehat\pi}\{\widehat m_{0,i}(y)-\widehat F_0^T(y)\}
   +\frac{(1-W_i)K_{T,i}}{\widehat\pi M_r}
       \{B_i(y)-\widehat m_{0,i}(y)\}.
\end{align*}
The first line applies to $w=0,1$. The last line retains variation in the composition of the treated group as well as variation in its matched controls. With $\widehat s_i=s_{\vartheta_N}(Y_i,W_i,X_i)$, define the estimated observation contributions used in the quantile-effect multiplier process
\begin{align*}
 \widehat\psi_{\Delta i}^r(\tau)
 &=-\frac{\widehat\phi_{1i}^r(\widehat q_1^Q)}{\widehat f_1^Q}
   +\frac{\widehat\phi_{0i}^r(\widehat q_0^Q)}{\widehat f_0^Q}
   +\widehat c_\tau'\widehat I^{-1}\widehat s_i,\\
 \widehat\psi_{Ti}^r(\tau)
 &=-\frac{\widehat\phi_{1T,i}(\widehat q_1^T)}{\widehat f_1^T}
   +\frac{\widehat\phi_{0T,i}^r(\widehat q_0^T)}{\widehat f_0^T}
   +(\widehat d_{\tau T}-\widehat c_{\tau T})'
                                      \widehat I^{-1}\widehat s_i,\\
 \widetilde\psi_{ai}^r(\tau)
 &=\widehat\psi_{ai}^r(\tau)-N^{-1}\sum_{j=1}^N\widehat\psi_{aj}^r(\tau),
 \qquad a=\Delta,T.
\end{align*}
Here the quantiles $\widehat q_w^A$ and density values $\widehat f_w^A$ depend on $\tau$, as in Section~\ref{sec:variance}. These formulas require $\min(N_0,N_1)\ge\max(M_r,Q_N+1,J_N+1)$, invertible $\widehat I$, and positive outcome-density denominators throughout $\mathcal T$. On the complement of this event, set the contributions to the multiplier process and any otherwise undefined point estimates to zero without evaluating unavailable divisions or inverses.

For independent $\xi_i\sim N(0,1)$, independent of the sample, put
\begin{align*}
 \widehat{\mathbb Z}_a^{*,r}(\tau)
 &=N^{-1/2}\sum_i\xi_i\widetilde\psi_{ai}^r(\tau),\\
 \widehat K_a^{*,r}(\tau,\tau')
 &=N^{-1}\sum_i\widetilde\psi_{ai}^r(\tau)\widetilde\psi_{ai}^r(\tau'),\qquad
 \widehat s_a^r(\tau)^2=\max\{\widehat K_a^{*,r}(\tau,\tau),\underline v_N\},
\end{align*}
where $\underline v_N>0$ and $\underline v_N\downarrow0$. The superscript $*$ here identifies the Gaussian multiplier construction, and $\widehat K_a^{*,r}$ is its exact conditional covariance function. The matching assignments and estimated nuisance quantities are held fixed while the Gaussian multipliers are redrawn. The same $\widehat s_a^r$ studentizes the multiplier and sampling processes.

For each observation and quantile, let $\psi_{ai}^r(\tau)$ be the centered population-based comparison contribution, called the \emph{oracle contribution}, obtained from the same displayed formulas by replacing the estimated conditional and marginal CDFs, quantiles, outcome densities, treatment share, information matrix, and adjustment vectors by their population values under $P^{\vartheta_N}$, while retaining the observed matching assignments, indicators, and likelihood scores and applying the same sample centering. These population quantities are evaluated in a fixed neighborhood $\mathcal V$ of $\theta^*$, chosen within $\mathcal U$ for QTT, where $I_\theta$ is nonsingular and all four population outcome-density values are uniformly bounded away from zero on $\mathcal T$; set the oracle contributions to zero outside $\mathcal V$. Supplemental Appendix Section~\ref{OA-oa:uniform-arrays} lists the substitutions explicitly. Define the empirical increment semimetric by
\[
 \rho_{aN}(\tau,\tau')^2
 =N^{-1}\sum_i\{\widetilde\psi_{ai}^r(\tau)-\widetilde\psi_{ai}^r(\tau')\}^2.
\]
It measures the change in estimated contributions between two quantile indices through their empirical mean squared difference.

{
Supplemental Appendix~\ref{OA-oa:uniform-arrays} establishes measurability
and conditional separability of the displayed construction, meaning that its values can be described through a countable set of indices conditional on the sample. The
approximation and oscillation conditions below are additional
requirements on the estimated contributions, including all substituted estimates.
}

\begin{assumption}[Feasible multiplier approximation]\label{ass:uniform_feasible}
For each fixed $\delta>0$, under the original sampling law and for each $a=\Delta,T$, the contributions above, with the stated values on exceptional samples, satisfy the following.
\begin{enumerate}[label=(\roman*),nosep]
\item The neighborhoods used for conditional-moment estimation obey the $Q_N$ rates in Assumption~\ref{ass:variance}(iii) and the stated $J_N$ rates. The four weighted outcome-density estimators are uniformly consistent along the estimated quantile curves for the population density values in the oracle contributions. Moreover,
\[
 \begin{aligned}
 \sup_{\tau\in\mathcal T}
 \left[N^{-1}\sum_i|\widetilde\psi_{ai}^r(\tau)-\psi_{ai}^r(\tau)|^2\right]^{1/2}&=o_p(1),\\
 \sup_{\tau,\tau'\in\mathcal T}
 |\widehat K_a^{*,r}(\tau,\tau')-K_{a,\mathrm{adj}}^r(\tau,\tau')|&=o_p(1).
 \end{aligned}
\]
Uniform convergence of the covariance function over all quantile pairs is a separate requirement, and possibly nonmeasurable suprema use outer probability.
\item The multiplier processes have measurable, conditionally separable versions. For every $\varepsilon>0$,
\[
 \lim_{\eta\downarrow0}\limsup_{N\to\infty}
 \Prb^*\!\left[
 \E_\xi\!\left\{\sup_{\rho_{aN}(\tau,\tau')\le\eta}
 |\widehat{\mathbb Z}_a^{*,r}(\tau)-\widehat{\mathbb Z}_a^{*,r}(\tau')|\right\}
 >\varepsilon\right]=0,
\]
where $\E_\xi$ denotes expectation over the multipliers conditional on the sample.
\item The limiting variances $K_{a,\mathrm{adj}}^r(\tau,\tau)$ are bounded away from zero on $\mathcal T$. For the chosen $\alpha\in(0,1)$, the supremum
$\sup_{\tau\in\mathcal T}|\mathbb Z_a^r(\tau)|/\sqrt{K_{a,\mathrm{adj}}^r(\tau,\tau)}$
has a CDF continuous at its lower $(1-\alpha)$ quantile, strictly below $1-\alpha$ at every smaller argument and strictly above it at every larger argument.
\end{enumerate}
\end{assumption}

Part~(i) controls nuisance estimation and identifies dependence across all quantile pairs; agreement of pointwise variances alone is insufficient.\footnote{For illustration, let $U,V$ have standard normal marginal distributions. If $V=U$, then $\Prb\{\max(|U|,|V|)\le c\}=2\Phi(c)-1$ for $c\ge0$. If $U$ and $V$ are independent, the same probability is $\{2\Phi(c)-1\}^2$, where $\Phi$ is the standard normal CDF. Thus identical marginal variances can produce different critical values for a simultaneous band.} {
The local-moment results in Supplemental Appendix~\ref{OA-oa:variance-local-moments}
provide ingredients under their stated regularity conditions. If the empirical second moments of the oracle contributions are uniformly bounded in probability over
$\mathcal T$, approximation of those contributions in empirical $L_2$ norm uniformly over quantiles transfers any verified uniform limit of their covariance function to the estimated contributions. Uniform covariance convergence over all quantile pairs remains an explicit requirement.
Part~(ii) controls conditional fluctuations of the multiplier process between quantile indices that are close in the empirical semimetric, and part~(iii) permits stable division by estimated standard deviations and gives a uniquely determined limiting
critical value. Together, uniform covariance convergence over all quantile pairs and positive limiting
variances make the convention of setting the contributions to zero on exceptional samples asymptotically irrelevant.
Supplemental Appendix~\ref{OA-oa:uniform-feasible-conditions} explains these
requirements and gives a sufficient entropy condition for part~(ii), bounding the number of functions needed to approximate the indexed class at a given precision.
}

\begin{theorem}[Feasible multiplier bands]\label{thm:feasible_uniform_bands}
Under Theorem~\ref{thm:uniform_qte_qtt} and
Assumption~\ref{ass:uniform_feasible}, let $\widehat c_{a,1-\alpha}^r$
be the lower conditional $(1-\alpha)$ quantile of
$\sup_{\tau\in\mathcal T}|\widehat{\mathbb Z}_a^{*,r}(\tau)/\widehat s_a^r(\tau)|$.
For each $a=\Delta,T$, the bands
\[
 \widehat\Delta_a^r(\tau;\bar\theta_N(\delta))
 \ \pm\ \widehat c_{a,1-\alpha}^r\,\widehat s_a^r(\tau)/\sqrt N
\]
cover the entire curve on $\mathcal T$ with probability tending to
$1-\alpha$ in the iterated limit. Outer and inner coverage probabilities
have this same limit.
\end{theorem}

For a chosen target and matching-count regime, Theorem~\ref{thm:feasible_uniform_bands} controls the event that every value of the selected effect curve lies between the band endpoints at once. For example, an upper endpoint below zero throughout $\mathcal T$ supports a simultaneous conclusion that the corresponding marginal quantile effects are negative over that range. Coverage for both QTE and QTT, or for several matching counts together, would require joint calibration over that larger collection.

In computation, choose a fixed grid of $G$ quantile indices, $\mathcal T_G=\{\tau_1,\ldots,\tau_G\}\subset\mathcal T$. For each Gaussian multiplier draw, calculate the maximum standardized absolute fluctuation over $\mathcal T_G$, and use the empirical $(1-\alpha)$ quantile of these maxima as the common critical value. The grid calibration concerns all selected points; connecting the endpoints between them does not establish coverage between the grid points. A finite number of draws approximates the exact conditional critical value. The coverage limit also lets $\delta\downarrow0$ after $N\to\infty$: although the coefficient spacing $\delta/\sqrt N$ shrinks at fixed $\delta$, the theorem retains this additional limit in the rounding constant.

\section{Monte Carlo evidence}\label{sec:montecarlo}
\subsection{Designs and implementation}\label{subsec:mc_designs}
In this section we conduct numerical experiments to assess finite sample performance of the proposed methods in terms of accuracy, first-step variance corrections, and simultaneous inference. Six Gaussian-outcome designs adapted from \citet{AbadieImbens2016} and \citet{HeHan2024} vary the outcome coefficients, covariate distribution, and assignment model. Designs 1, 2, 4, 5, and 6 have a correctly specified logit likelihood. Design 3 uses a misspecified but one-to-one transformation of the treatment index and serves as a balancing-score diagnostic; it is excluded from the principal inference summaries. Further details on the simulation designs and Monte Carlo results appear in Supplemental Appendix~\ref{OA-oa:numerical}. Supplemental Appendix~\ref{OA-oa:mc-designs} gives the equations and limitations concerning the propensity-score density assumptions. Correct likelihood specification alone does not verify every regularity condition.

Each design uses 2,000 independent samples at each $N\in\{512,1024,2048,4096,8192\}$. Point estimation uses $M\in\{2^j:j=0,1,\ldots,\lfloor(\log_2N)/2\rfloor\}$; inference uses one match, the grid choices nearest $N^{1/3}$ and $2N^{1/3}$, and the grid maximum. Pointwise summaries use the three quartiles. Simultaneous coverage is evaluated at $N=8192$ on $\mathcal T_G=\{0.10,0.15,\ldots,0.90\}$ with 499 Gaussian draws per replication. Population QTE and QTT values used as simulation benchmarks are computed by deterministic integration and inversion.

The primary procedure rounds the logit coefficients with $\delta=0.01$ and recomputes every score-dependent quantity. It uses $Q_N=\lfloor N^{1/3}\rfloor$ for variance and covariance estimation and $J_N=\max\{20,\lfloor N^{1/3}\rfloor\}$ for conditional CDFs. These counts are distinct from $M$. Paired calculations use the unrounded MLE, $\delta=0.001$, and a comparison using four neighbors for variance and covariance estimation. Supplemental Appendix~\ref{OA-oa:mc-tuning} specifies densities and implementation. All 60,000 samples enter the experiment; no sample was replaced, and numerical lower bounds and limits on neighborhood sizes imposed by the number of eligible observations were inactive.\footnote{For a coverage estimate $\widehat p$ based on $R$ independent replications, the Monte Carlo standard error is $\{\widehat p(1-\widehat p)/R\}^{1/2}$. At $R=2000$ and coverage 0.95 this is approximately 0.0049. For a paired comparison, the standard error is calculated from the within-replication difference in coverage indicators. Averaging reported coverage over quantiles does not create independent additional replications.}

\subsection{Accuracy and first-step adjustment}\label{subsec:mc_M}\label{subsec:mc_adjustment}
The empirical biases of the QTE and QTT estimators are approximately zero. The results are provided in Supplemental Appendix Table \ref{OA-tab:mc_pointwise_summary}. The root mean squared error (RMSE) profiles in Supplemental Appendix Figure~\ref{OA-fig:mc_rmse_grid_final} improve with sample size, with most gains from increasing $M$ occurring between one and moderate numbers of matches. Supplemental Appendix Table~\ref{OA-tab:mc_M_tradeoff} shows that, at $N=8192$, increasing $M$ from $1$ to $16$ yields average percentage RMSE reductions of 15.4 percent for QTE and 21.7 percent for QTT; the corresponding reductions at $M=32$ are 15.8 and 22.4 percent. These percentages average reductions computed within each combination of correctly specified design and reported quartile. The within-replication 95th percentiles of the score distances for treated observations, averaged over replications and the same designs, rise from 0.0003 to 0.0026 and 0.0049, respectively. Precision and score distance to selected matches should therefore be assessed together. The grid maximum is a finite-sample choice, not a sequence asserted to meet the diverging-match rate condition.

Table~\ref{tab:mc_score_adjustment} isolates the main theoretical mechanism. In Designs 1, 4, and 5, first-step estimation reduces estimated QTE variance by approximately 27, 26, and 35 percent; treating the fitted score as known produces coverage near 0.98. QTT has both a covariance subtraction and an addition due to changes in the treated-population target. These nearly cancel in Design 6, whereas the net correction is appreciably negative in Designs 1, 4, and 5. Adjusted 95 percent coverage averaged over the three quartiles ranges from 0.9505 to 0.9600 for QTE and from 0.9513 to 0.9573 for QTT.
\begin{table}[htbp]
\centering
\caption{First-step variance adjustments at $N=8192$ and $M=32$}
\label{tab:mc_score_adjustment}
{\footnotesize
\setlength{\tabcolsep}{4pt}
\begin{tabular}{l l r r r r r}
\toprule
Design & Target & Covariance term & Target term & Net change (\%) & \shortstack[r]{Unadjusted\\coverage} & \shortstack[r]{Adjusted\\coverage}  \\
\midrule
D1 & QTE & 6.333 & 0.000 & -26.74 & 0.9823 & 0.9600 \\
D1 & QTT & 8.094 & 1.826 & -22.85 & 0.9813 & 0.9573 \\
D2 & QTE & 0.000 & 0.000 & 0.00 & 0.9505 & 0.9505 \\
D2 & QTT & 0.011 & 0.011 & 0.00 & 0.9517 & 0.9517 \\
D4 & QTE & 5.547 & 0.000 & -26.15 & 0.9810 & 0.9535 \\
D4 & QTT & 8.255 & 1.842 & -24.36 & 0.9777 & 0.9513 \\
D5 & QTE & 11.070 & 0.000 & -34.65 & 0.9840 & 0.9527 \\
D5 & QTT & 13.062 & 2.049 & -29.40 & 0.9807 & 0.9525 \\
D6 & QTE & 0.002 & 0.000 & -0.02 & 0.9588 & 0.9588 \\
D6 & QTT & 3.724 & 3.728 & 0.02 & 0.9558 & 0.9558 \\
\bottomrule
\end{tabular}
}
\begin{minipage}{0.97\textwidth}
\footnotesize\emph{Notes:} The covariance term is the averaged nonnegative quadratic form subtracted from the known-score component. The target term is the averaged QTT quadratic form associated with changes in the treated-population target and added back; it is zero for QTE. Both are variances on the $\sqrt N$ scale. Net change is $100(\overline{V}_{\mathrm{adj}}/\overline{V}^{*}-1)$, using averages over replications and $\tau\in\{0.25,0.50,0.75\}$. The last two columns are 95 percent pointwise coverage with and without the first-step adjustment, for the same rounded matching estimates. Entries are rounded to the displayed precision.
\end{minipage}
\end{table}

At $N=8192$, $M=32$, and $\tau=0.50$, replacing the unrounded MLE by the rounded first step changes coverage by between $-0.15$ and $0.05$ percentage points. The average fraction of observations whose sets of selected matches change is nevertheless about 2.0--2.8 percent in Designs 1, 4, 5, and 6. Supplemental Appendix~\ref{OA-oa:mc-rounding} reports Monte Carlo standard errors for the paired differences and results using a smaller coefficient-grid spacing. These comparisons assess sensitivity without establishing asymptotic equivalence between matching estimators using the rounded and unrounded MLEs.

\subsection{Weighting comparison and simultaneous inference}\label{subsec:mc_ipw}\label{subsec:mc_uniform_results}
At the median and $N=8192$, the RMSE ratio of matching with $M=16$ to normalized inverse probability weighting (IPW) using the identical rounded score ranges from 0.992 to 1.020 for QTE and from 0.998 to 1.032 for QTT. A degree-three series-logit comparison estimator, motivated by \citet{DonaldHsu2014}, gives modest gains in several reported design and estimand combinations but higher median QTT RMSE in Design 2. Supplemental Appendix Table~\ref{OA-tab:mc_method_rmse} reports the comparisons. This fixed polynomial specification is a finite-sample benchmark and does not establish a general efficiency ranking.

At $M=32$, 95 percent simultaneous coverage on $\mathcal T_G$ ranges from 0.9545 to 0.9605 for QTE and from 0.9590 to 0.9740 for QTT. Bands use the diagonal variances of the covariance estimate computed from the estimated observation contributions for both studentization and width; pointwise intervals use the analytical variance.\footnote{On a fixed grid, write $\widetilde\psi_i$ for the vector of centered contributions for observation $i$. The observation-level Gaussian multiplier sum and a Gaussian vector with covariance $N^{-1}\sum_i\widetilde\psi_i\widetilde\psi_i'$ have the same conditional distribution. The code uses the latter representation with 499 draws. For nominal coverage $1-\alpha$, the critical value is the order statistic with rank $\lceil(499+1)(1-\alpha)\rceil$ of the simulated standardized suprema. The matching assignments remain fixed across multiplier draws.} Supplemental Appendix Table~\ref{OA-tab:mc_uniform_psm} reports the coverage, and Supplemental Appendix~\ref{OA-oa:mc-uniform-diagnostics} gives covariance diagnostics and sensitivity comparisons. Several QTT bands are conservative. A preselected 81-point-grid comparison yields larger critical values and widths, with imprecise coverage differences. These findings concern the stated finite grids, finite draw count, and small coefficient-grid spacing.

\section{Empirical application}\label{sec:empirical}
\subsection{Design and implementation}
We study inherited family control in the CEO-succession setting of \citet{PerezGonzalez2006}, with the covariates considered by \citet{LuWhite2014} and \citet{Lu2015}. The outcome is the change in the three-year average of industry- and performance-adjusted operating return on assets (OROA), from before to after the transition. Treatment indicates an incoming CEO related by blood or marriage to the departing CEO, founder, or a large shareholder. The sample contains 335 complete observations: 122 family successions and 213 unrelated successions. The logit includes an intercept, prior industry-adjusted OROA, officers' and directors' ownership, and an indicator for an above-median family-director share. Supplemental Appendix~\ref{OA-oa:empirical-sensitivity} defines the recorded variables and reports descriptive statistics.

QTE compares marginal potential-outcome quantiles in the overall population; QTT makes the comparison within the treated population. A negative value means that the corresponding OROA-change quantile is lower under family succession. It does not identify a firm's individual effect or impose rank preservation. A causal interpretation maintains unconfoundedness given the selected covariates, overlap, and correct propensity-score specification.

All primary estimates and intervals use the rounded logit first step with $\delta=0.01$. Matching counts are $M=1,6,13$, with $M=13$ primary; the baseline neighborhood sizes for conditional variances/covariances and conditional CDFs are $Q_N=6$ and $J_N=20$, respectively. No observation is trimmed. Analytical intervals retain finite-$M$ corrections, and bands use the covariance function estimated from the observation contributions. The unrounded-MLE comparison has identical sets of selected matches and all 102 point estimates across matching counts, targets, and grid quantiles; the largest analytical-standard-error change is $2.03\times10^{-6}$. This is a sensitivity finding for this sample, not a general equivalence result.

Scores form two clusters associated with the family-director indicator. The lower-score cluster has 14 treated and 159 control observations, and the other has 108 treated and 54 controls. At $M=13$, absolute standardized mean differences for prior OROA, ownership, and family directors change from $(0.026,0.423,1.657)$ before matching to $(0.030,0.041,0.000)$ under QTE weights and $(0.013,0.099,0.000)$ under QTT weights. The counterfactual QTT distribution uses 178 controls, with the reciprocal of the sum of squared normalized weights equal to 62.4, the number of equally weighted observations giving the same weight concentration. These diagnostics describe balance and concentration, not independent sample sizes or evidence that all confounding is removed.

\subsection{Distributional estimates}
Table~\ref{tab:empirical_main} reports the nine deciles. Both sets of estimates are negative. The QTE estimates at $\tau=0.8$ and $0.9$ are $-0.0285$ and $-0.0578$, and their pointwise intervals exclude zero; every displayed QTT interval includes zero.
\begin{table}[htbp]
\centering
\caption{Family-CEO quantile effects and pointwise intervals ($M=13$)}
\label{tab:empirical_main}
\small
\begin{tabular}{ccccc}
\toprule
$\tau$ & QTE & 95\% pointwise CI & QTT & 95\% pointwise CI \\
\midrule
0.1 & $-0.0080$ & $[-0.0442,\,0.0282]$ & $-0.0187$ & $[-0.0563,\,0.0189]$\\
0.2 & $-0.0072$ & $[-0.0336,\,0.0192]$ & $-0.0184$ & $[-0.0452,\,0.0084]$\\
0.3 & $-0.0225$ & $[-0.0501,\,0.0050]$ & $-0.0214$ & $[-0.0462,\,0.0035]$\\
0.4 & $-0.0206$ & $[-0.0462,\,0.0051]$ & $-0.0181$ & $[-0.0426,\,0.0064]$\\
0.5 & $-0.0163$ & $[-0.0401,\,0.0074]$ & $-0.0049$ & $[-0.0281,\,0.0183]$\\
0.6 & $-0.0120$ & $[-0.0349,\,0.0108]$ & $-0.0020$ & $[-0.0243,\,0.0203]$\\
0.7 & $-0.0180$ & $[-0.0413,\,0.0054]$ & $-0.0156$ & $[-0.0402,\,0.0090]$\\
0.8 & $-0.0285$ & $[-0.0499,\,-0.0072]$ & $-0.0236$ & $[-0.0506,\,0.0035]$\\
0.9 & $-0.0578$ & $[-0.0832,\,-0.0323]$ & $-0.0390$ & $[-0.0782,\,0.0001]$\\
\bottomrule
\end{tabular}
\par\smallskip
\begin{minipage}{0.96\textwidth}
\footnotesize\emph{Notes:} Rounded logit first step, $\delta=0.01$; matching with replacement; $N=335$, $N_1=122$, and $N_0=213$. The table reports all nine deciles. Intervals use the analytical variance formulas, retaining the finite-$M$ terms and the estimand-specific first-step adjustments, with $Q_N=6$. No lower bound on the estimated densities or variances is active. Values retain the units of the recorded OROA change and are rounded to four decimals. These are pointwise intervals for the implemented estimator with a positive rounding constant; simultaneous grid bands use the same rounded first step.
\end{minipage}
\end{table}

The 95 percent bands on $\mathcal T_G=\{0.10,0.15,\ldots,0.90\}$ use {
499 Gaussian multiplier draws and
} critical values 2.7333 for QTE and 2.8042 for QTT at $M=13$. QTE bands exclude zero at $\tau=0.85$ and $0.90$, with endpoints $[-0.0737,-0.0055]$ and $[-0.0971,-0.0184]$; the band at $0.80$ is $[-0.0625,0.0055]$. All QTT grid bands include zero. The same exclusion pattern holds for $M=1$ and $6$, although estimates and isolated pointwise exclusions vary. Calibration is separate for each target and matching count and does not test equality across quantiles or between QTE and QTT.

{
The lower-score cluster contains 14 treated observations. With the baseline $J_N=20$, the treated conditional CDF at each control observation in this cluster therefore uses six treated neighbors from the higher-score cluster; at each treated observation it uses seven, because the observation itself is excluded. To assess the use of neighbors from the other cluster, we repeat the band calculation with $J_N=10$ and $8$, holding the rounded fit, $M$, $Q_N$, density estimates, and quantile grid fixed. Both choices eliminate the use of neighbors from the other score cluster for conditional-CDF estimation in this sample. With 9,999 common Gaussian multiplier draws, the QTE bands continue to exclude zero at $\tau=0.85$ and $0.90$, and the QTT bands include zero throughout the grid, for every $M\in\{1,6,13\}$. Point estimates and analytical intervals are unchanged. Supplemental Appendix~\ref{OA-oa:empirical-J-sensitivity} reports the comparison. These findings support stability to the neighborhood choices examined, while the small treated group continues to limit the information available for local conditional-CDF estimation.
} The related analysis of \citet{FirpoGalvaoHounyoLu2026} addresses uncertainty across propensity-score specifications; the present application uses one fixed specification.

\section{Conclusion}\label{sec:conclusion}
This paper develops limit theory for propensity-score matching estimators of QTE and QTT with fixed and growing numbers of matches. The analysis combines the properties of matching distances and matching frequencies, propensity-score estimation, and quantile inversion. Estimating the score weakly reduces the asymptotic QTE variance. For QTT, an additional term due to changes in the treated-population target allows the variance adjustment to have either sign. We also provide analytical variance estimators and simultaneous confidence bands for the rounded-score procedure under the stated assumptions. The simulations illustrate how the number of matches and the neighborhoods used to estimate conditional moments affect finite-sample performance. The inherited-control application yields negative point estimates at all nine reported deciles. Nominal simultaneous confidence bands on the reported quantile grid exclude zero at two upper QTE grid points, while QTT bands include zero throughout the grid; sparse treated observations limit the information available for local conditional-CDF estimation. The results extend propensity-score matching theory to distributional treatment effects and provide corresponding tools for inference.

\clearpage

\appendix
\section*{Appendix}
\addcontentsline{toc}{section}{Appendix}

This appendix gives the proofs of the propositions, theorems, and corollary in the main text. The lemmas used in the arguments are stated before their first use, with their proofs given in the cited sections of the Supplemental Appendix. We begin with the true-score limits, using a decomposition of the matching CDF error into variation across scores, centered outcome variation, and a matching discrepancy. The subsequent proofs account for estimation of the propensity score and establish the results on variance estimation, a growing number of matches, and uniform inference.

\section{Proofs of the pointwise distribution results}\label{app:main-pointwise}

Matching sets and statistics use the tie rule and the convention in Section~\ref{sec:true_score_benchmark} for samples with too few observations in a treatment group. Write
$(P^\theta)^{\otimes N}$ for the law of $N$ independent observations
under $P^\theta$.

\subsection{Proposition~\ref{prop:true_score_qte_qtt}: true-score QTE and QTT}
\label{app:proof-true-score}

The first step in proving Proposition~\ref{prop:true_score_qte_qtt} is
to control matching discrepancies and the weights on outcomes used more than once as matches.
The following lemma gives these bounds for a fixed true score and for
deterministic local scores. Its fixed-score conclusions apply here;
the local extension is used in the estimated-score proofs. A proof is
given in
\hyperref[OA-oa:proof-main-matching-cdf]{Supplemental Appendix~\ref*{OA-oa:scalar-matching}}.

\begin{lemma}[Scalar matching bounds]\label{lem:main-matching-cdf}
Suppose Assumptions~\ref{ass:sampling}--\ref{ass:pscore} hold
for the fixed true score.
For the deterministic local statement, also impose
Assumptions~\ref{ass:parametric_ps} and~\ref{ass:local_ps}(i), and let
$\theta_N=\theta^*+h_N/\sqrt N$ with bounded deterministic $h_N$.
All local assertions concern sufficiently large $N$. The sample law
is then $P^{\theta_N}$, and every score,
matching set, matching frequency, and expectation in the formulas below is
evaluated at $\theta_N$. Let $p_1(p)=p$, $p_0(p)=1-p$,
$\rho_w(p)=p_{1-w}(p)/p_w(p)$, and let $a_w,b_0$ be the coefficients
in Section~\ref{sec:true_score_benchmark}. Take a bounded continuous $g$ on the
score support; in the local statement, $g$ may be replaced by a
uniformly bounded, equicontinuous sequence $g_N$ on the common compact
score range. Convergence to an expectation that depends on sample size through the local law means
that the difference from that expectation is $o_p(1)$.

For $w=0,1$ and every fixed integer $s\ge1$,
\[
\begin{gathered}
 D_{Nw}:=\frac1{\sqrt N}\sum_{i:W_i=1-w}\frac1M
                 \sum_{j\in J_M(i)}|P_j-P_i|=o_p(1),\\
 \sup_{N,i}\E\{(1+K_M(i)/M)^s\}<\infty,\qquad
 \frac1N\sum_i(1+K_M(i)/M)^s=O_p(1),\\
 \frac{\max_i(1+K_M(i)/M)}{\sqrt N}=o_p(1).
\end{gathered}
\]
The weighted averages of matching frequencies satisfy
\[
\begin{aligned}
 \frac1N\sum_i\ind{W_i=w}\frac{K_M(i)}M g(P_i)
    &\pto\E[p_w(P)\rho_w(P)g(P)],\\
 \frac1N\sum_i\ind{W_i=w}(1+K_M(i)/M)^2g(P_i)
    &\pto\E[a_w(P)g(P)],\\
 \frac1N\sum_i(1-W_i)(K_{M,T}(i)/M)^2g(P_i)
    &\pto\E[b_0(P)g(P)].
\end{aligned}
\]
\end{lemma}

Overlap bounds the treatment odds, so the preceding matching bounds
do not require a positive lower bound on the marginal score density.
To obtain the quantile limits in Proposition~\ref{prop:true_score_qte_qtt},
the next lemma combines these bounds with the conditional density
regularity in Assumption~\ref{ass:cdf_smooth} and the positive target
densities in Assumption~\ref{ass:quantile}. It provides the local CDF
control and inverse expansion used below. Its proof accompanies the
restated lemma in
\hyperref[OA-oa:proof-main-local-inversion]{Supplemental Appendix~\ref*{OA-oa:local-inversion}}.

\begin{lemma}[Local CDF inversion]\label{lem:main-local-inversion}
Suppose Assumptions~\ref{ass:sampling}--\ref{ass:quantile} hold
for the fixed true score.
For a bounded deterministic local sequence
$\theta_N=\theta^*+h_N/\sqrt N$, also impose
Assumptions~\ref{ass:parametric_ps} and~\ref{ass:local_ps}(i)--(iii).
For the local QTT statement, impose
Assumption~\ref{ass:local_ps}(iv) as well. In either local case,
Assumption~\ref{ass:pscore} may instead be replaced by
Assumption~\ref{ass:divergingM}, with $M=M_N$.
Take any of the four CDF estimators in Section~\ref{sec:true_score_benchmark}.
Write $\widehat F_N$ for the estimator, $F_N$ for its population CDF,
$q_N$ for the population $\tau$-quantile, $\widehat q_N$ for its
estimated quantile, and $f_N^Y$ for its population density. In the
local cases these objects are evaluated under $P^{\theta_N}$ at its
true score; in particular, for QTT,
$F_N=F_{w\mid W=1,\theta_N}$ and
$q_N=q_{w\tau\mid W=1}(\theta_N)$.
Let $Z_N(y)=\sqrt N\{\widehat F_N(y)-F_N(y)\}$.
Then, for every finite $T$,
\[
 \sup_{|t|\le T}|Z_N(q_N+t/\sqrt N)-Z_N(q_N)|=o_p(1),\qquad
 \sqrt N(\widehat q_N-q_N)=O_p(1).
\]
The largest jump of $\widehat F_N$ in a fixed sufficiently small
neighborhood of $q_N$ is $o_p(N^{-1/2})$, and
\[
 \sqrt N(\widehat q_N-q_N)
 =-\frac{Z_N(q_N)}{f_N^Y(q_N)}+o_p(1).
\]
\end{lemma}

\Needspace{10\baselineskip}
\begin{proof}[Proof of Proposition~\ref{prop:true_score_qte_qtt}]
First consider the CDF errors at fixed thresholds $y_1,y_0$ in the
neighborhoods specified by Assumption~\ref{ass:cdf_smooth}. Throughout
this proof, superscripts $Q$ and $T$ label full-population and
treated-population quantities used for QTE and QTT, respectively.
Assumption~\ref{ass:sampling} and the balancing
property identify $m_w(y,P)$ as the conditional CDF of $Y(w)$ given $P$.
In particular,
\[
 \E[m_w(y,P)]=F_w(y),\qquad
 \E[Wm_w(y,P)]=\E[Pm_w(y,P)]=\pi F_{w\mid W=1}(y).
\]
These identities provide the centering used below.

To account for repeated use of observations as matches, condition on
\[
 \mathcal G_N=\sigma\{(W_i,P_i):i=1,\ldots,N\},
\]
the sigma field generated by all treatment indicators and true scores,
that is, the information obtained by holding these values fixed.
The matching sets and matching frequencies are then fixed, while the outcomes
remain random and conditionally independent across observations by iid
sampling. Set $e_{wi}(y)=B_i(y)-m_w(y,P_i)$. For indices with
$W_i=w$, these residuals have conditional mean zero, conditional variance
$v_w(y,P_i)$, and absolute value at most one. All identities are first
established on
$\mathcal E_{N,M}=\{\min(N_0,N_1)\ge M\}$, where every observation has $M$ selected matches. Assumptions~\ref{ass:sampling}--\ref{ass:pscore} imply
$N_1/N\pto\pi\in(0,1)$ and fixed $M$, so
$\Prb(\mathcal E_{N,M})\to1$; the prescribed values outside this event do not change the limits.

\emph{Full-population CDFs.}
For any scalar values $z_j$, the definition of the matching frequency gives
the exact identity
\[
 \sum_{i:W_i=1-w}\frac1M\sum_{j\in J_M(i)}z_j
 =\sum_{j:W_j=w}\frac{K_M(j)}M z_j.
\]
Substitute $B_j(y)=m_w(y,P_j)+e_{wj}(y)$ in the matching estimator
and, for each observation in the opposite treatment group, add and subtract
$m_w(y,P_i)$. Re-indexing the residuals with the preceding identity
gives
\[
\begin{aligned}
 G_{wN}^{Q}(y)&:=\sqrt N\{\widehat F_{wN}^*(y)-F_w(y)\}
       =A_{wN}^{Q}(y)+U_{wN}^{Q}(y)+R_{wN}(y),\\
 A_{wN}^{Q}(y)&=N^{-1/2}\sum_i\{m_w(y,P_i)-F_w(y)\},\\
 U_{wN}^{Q}(y)&=N^{-1/2}\sum_i\ind{W_i=w}
                         (1+K_M(i)/M)e_{wi}(y),\\
 R_{wN}(y)&=N^{-1/2}\sum_{i:W_i=1-w}\frac1M
              \sum_{j\in J_M(i)}\{m_w(y,P_j)-m_w(y,P_i)\}.
\end{aligned}
\]
Here $A_{wN}^{Q}$ records sample variation in the conditional CDFs,
$U_{wN}^{Q}$ is the centered outcome contribution, and $R_{wN}$ is
the discrepancy from matching observations whose scores differ. Assumption~\ref{ass:cdf_smooth} gives
$|R_{wN}(y)|\le C D_{Nw}=o_p(1)$ by the fixed-score part of
Lemma~\ref{lem:main-matching-cdf}, which requires
Assumptions~\ref{ass:sampling}--\ref{ass:pscore}.

The probability limits of weighted averages of matching frequencies in that lemma apply to the bounded continuous
function $p\mapsto v_w(y_w,p)$ supplied by
Assumption~\ref{ass:cdf_smooth}. Hence
\[
\begin{aligned}
 \Var\{U_{wN}^{Q}(y_w)\mid\mathcal G_N\}
 &=\frac1N\sum_i\ind{W_i=w}(1+K_M(i)/M)^2v_w(y_w,P_i)\\
 &\pto\E[v_w(y_w,P)a_w(P)],\\
 \Cov\{U_{1N}^{Q}(y_1),U_{0N}^{Q}(y_0)\mid\mathcal G_N\}&=0.
\end{aligned}
\]
The last equality holds because the two residual sums use disjoint
treatment arms. For any fixed linear combination of the two
residual sums, its individual summands are bounded in absolute value
by a fixed multiple of $(1+K_M(i)/M)/\sqrt N$. The maximal-weight
bound in Lemma~\ref{lem:main-matching-cdf} therefore makes the
conditional Lindeberg sum zero on an event whose probability tends
to one. The conditional Lindeberg--Feller theorem gives a centered
Gaussian limit for the residual pair, with the diagonal covariance
just displayed.

The pair of $A_{wN}^{Q}$ terms is a sum of bounded, centered iid
vectors, so its Gaussian limit has covariance entries
$\Cov\{m_w(y_w,P),m_v(y_v,P)\}$, for $w,v=0,1$.
To combine the two pairs, take arbitrary fixed linear combinations
$A_N$ and $U_N$ of their respective components, and denote the variances
of their Gaussian limits by $\sigma_A^2$ and $\sigma_U^2$.
The conditional characteristic function of $U_N$ converges in
probability, and hence in $L_1$ by boundedness, to that of
$N(0,\sigma_U^2)$. Since $A_N$ is $\mathcal G_N$-measurable,
\[
\begin{aligned}
 \E e^{\mathrm i(uA_N+vU_N)}
 &=\E\!\left[e^{\mathrm iuA_N}
        \E(e^{\mathrm ivU_N}\mid\mathcal G_N)\right]\\
 &\longrightarrow
 \exp\{-\tfrac12(u^2\sigma_A^2+v^2\sigma_U^2)\},
 \qquad u,v\in\R,
\end{aligned}
\]
where $\mathrm i^2=-1$. Thus the two pairs have independent Gaussian
limits, which justifies adding their covariance matrices. For
$y=(y_1,y_0)$, the limiting CDF covariance is
\[
\begin{aligned}
 \Sigma_Q(y)&=
 \begin{pmatrix}
 \Var\{m_1(y_1,P)\}&\Cov\{m_1(y_1,P),m_0(y_0,P)\}\\
 \Cov\{m_1(y_1,P),m_0(y_0,P)\}&\Var\{m_0(y_0,P)\}
 \end{pmatrix}\\
 &\quad+\operatorname{diag}\!\left(
 \E[v_1(y_1,P)a_1(P)],\E[v_0(y_0,P)a_0(P)]\right),
\end{aligned}
\]
where $\operatorname{diag}(a,b)$ is the diagonal matrix with entries
$a,b$. Its entries are precisely $\Gamma_{11},\Gamma_{00},\Gamma_{10}$
in Section~\ref{sec:true_score_benchmark}.

\Needspace{10\baselineskip}
\emph{Treated-population CDFs.}
Let $\widehat\pi=N_1/N$ and recall
$\psi_{wT}(y,p)=m_w(y,p)-F_{w\mid W=1}(y)$. Define
\[
\begin{aligned}
 G_{1N}^{T}(y)&=\sqrt N\{\widehat F_{1\mid W=1,N}(y)-F_{1\mid W=1}(y)\},\\
 G_{0N}^{T}(y)&=\sqrt N\{\widehat F_{0\mid W=1,N}^*(y)-F_{0\mid W=1}(y)\},\\
 A_{wN}^{T}(y)&=\frac1{\pi\sqrt N}\sum_iW_i\psi_{wT}(y,P_i),
       \qquad w=0,1,\\
 U_{1N}^{T}(y)&=\frac1{\pi\sqrt N}\sum_iW_ie_{1i}(y),\\
 U_{0N}^{T}(y)&=\frac1{\pi\sqrt N}\sum_i(1-W_i)
                                  \frac{K_{M,T}(i)}M e_{0i}(y).
\end{aligned}
\]
Centering the CDF numerators by $N_1F_{w\mid W=1}(y)$ and applying
the same identity for sums over selected matches now yields
\[
\begin{aligned}
 G_{1N}^{T}(y)&=\frac\pi{\widehat\pi}
                    \{A_{1N}^{T}(y)+U_{1N}^{T}(y)\},\\
 G_{0N}^{T}(y)&=\frac\pi{\widehat\pi}
                    \{A_{0N}^{T}(y)+U_{0N}^{T}(y)\}
                    +\frac{R_{0N}(y)}{\widehat\pi}.
\end{aligned}
\]
The same $R_{0N}$ appears because the observations being matched in this term are exactly the treated observations. The conditional-mean terms are centered since
\[
 \E[W\psi_{wT}(y,P)]
 =\E[Pm_w(y,P)]-\pi F_{w\mid W=1}(y)=0.
\]
Their joint iid CLT therefore has covariance
$\pi^{-2}\E[P\psi_T(y,P)\psi_T(y,P)']$, where
$\psi_T(y,p)=(\psi_{1T}(y_1,p),\psi_{0T}(y_0,p))'$;
here $W^2=W$ and $\E(W\mid P)=P$.
For the residuals, the law of large numbers and
Lemma~\ref{lem:main-matching-cdf} give
\[
\begin{aligned}
 \Var\{U_{1N}^{T}(y_1)\mid\mathcal G_N\}
 &=\frac1{N\pi^2}\sum_iW_i v_1(y_1,P_i)
   \pto\frac1{\pi^2}\E[Pv_1(y_1,P)],\\
 \Var\{U_{0N}^{T}(y_0)\mid\mathcal G_N\}
 &=\frac1{N\pi^2}\sum_i(1-W_i)(K_{M,T}(i)/M)^2v_0(y_0,P_i)\\
 &\pto\frac1{\pi^2}\E[v_0(y_0,P)b_0(P)].
\end{aligned}
\]
Their conditional covariance is again zero. Since
$K_{M,T}(i)\le K_M(i)$, the same maximal-weight argument verifies
conditional Lindeberg. In particular, all four $A_{wN}^{T}$ and
$U_{wN}^{T}$ terms are $O_p(1)$. Together with
$\widehat\pi\pto\pi>0$ and $R_{0N}=o_p(1)$, the exact identities
above consequently give
\[
 G_{wN}^{T}(y)=A_{wN}^{T}(y)+U_{wN}^{T}(y)+o_p(1),
 \qquad w=0,1.
\]
\Needspace{6\baselineskip}
The conditional characteristic-function argument used for QTE applies
to these terms as well. The resulting covariance matrix is
\[
\begin{aligned}
 \Sigma_T(y)&=\frac1{\pi^2}\E[P\psi_T(y,P)\psi_T(y,P)']\\
 &\quad+\frac1{\pi^2}\operatorname{diag}\!\left(
       \E[Pv_1(y_1,P)],\E[v_0(y_0,P)b_0(P)]\right),
\end{aligned}
\]
whose entries are $\Omega_{11},\Omega_{00},\Omega_{10}$. The two CDF
limits established so far are therefore
\[
\begin{aligned}
 (G_{1N}^{Q}(y_1),G_{0N}^{Q}(y_0))'&\dto N_2(0,\Sigma_Q(y)),\\
 (G_{1N}^{T}(y_1),G_{0N}^{T}(y_0))'&\dto N_2(0,\Sigma_T(y)).
\end{aligned}
\]

\emph{Quantile inversion and the stated variances.}
Put $q_w=q_{w\tau}$, $f_w=f_w^Y(q_w)$,
$q_{wT}=q_{w\tau\mid W=1}$, and
$f_{wT}=f_{w\mid W=1}^Y(q_{wT})$.
Assumption~\ref{ass:quantile} makes these densities positive.
The fixed-score part of Lemma~\ref{lem:main-local-inversion}, under
Assumptions~\ref{ass:sampling}--\ref{ass:quantile}, applies to each
of the four CDF estimators. Subtracting the control-quantile expansion
from the treated-quantile expansion gives
\[
\begin{aligned}
 \sqrt N(\widehat\Delta_\tau^*-\Delta_\tau)
 &=-G_{1N}^{Q}(q_1)/f_1+G_{0N}^{Q}(q_0)/f_0+o_p(1),\\
 \sqrt N(\widehat\Delta_{\tau\mid W=1}^*-\Delta_{\tau\mid W=1})
 &=-G_{1N}^{T}(q_{1T})/f_{1T}+G_{0N}^{T}(q_{0T})/f_{0T}+o_p(1).
\end{aligned}
\]
Thus the inverse-CDF derivative supplies the coefficients
$\ell_Q=(-1/f_1,1/f_0)'$ and $\ell_T=(-1/f_{1T},1/f_{0T})'$.
Applying these linear combinations to the CDF limits proves
\[
\begin{aligned}
 \sqrt N(\widehat\Delta_\tau^*-\Delta_\tau)
       &\dto N(0,V_\tau^*),\\
 \sqrt N(\widehat\Delta_{\tau\mid W=1}^*-\Delta_{\tau\mid W=1})
       &\dto N(0,V_{\tau\mid W=1}^*),
\end{aligned}
\]
where expansion of the quadratic forms yields
\[
\begin{aligned}
 V_\tau^*=\ell_Q'\Sigma_Q(q_1,q_0)\ell_Q
 &=\frac{\Gamma_{11}(q_{1\tau})}{f_1^Y(q_{1\tau})^2}
   +\frac{\Gamma_{00}(q_{0\tau})}{f_0^Y(q_{0\tau})^2}\\
 &\quad-\frac{2\Gamma_{10}(q_{1\tau},q_{0\tau})}
                   {f_1^Y(q_{1\tau})f_0^Y(q_{0\tau})},\\
 V_{\tau\mid W=1}^*=\ell_T'\Sigma_T(q_{1T},q_{0T})\ell_T
 &=\frac{\Omega_{11}(q_{1T})}{f_{1T}^2}
   +\frac{\Omega_{00}(q_{0T})}{f_{0T}^2}
   -\frac{2\Omega_{10}(q_{1T},q_{0T})}{f_{1T}f_{0T}}.
\end{aligned}
\]
\Needspace{7\baselineskip}
Finally, continuity at the quantiles gives
$\E[m_w(q_{w\tau},P)]=F_w(q_{w\tau})=\tau$.
The between-score covariance and residual-variance parts of $\Sigma_Q$ therefore give
\[
\begin{aligned}
 V_\tau^*
 &=\Var\left\{
 \frac{m_0(q_{0\tau},P)-\tau}{f_0^Y(q_{0\tau})}
 -\frac{m_1(q_{1\tau},P)-\tau}{f_1^Y(q_{1\tau})}\right\}\\
 &\quad+\sum_{w=0}^1
 \frac{\E[v_w(q_{w\tau},P)a_w(P)]}{f_w^Y(q_{w\tau})^2},
\end{aligned}
\]
which is the alternative variance expression in the proposition.
\end{proof}

\subsection{Proposition~\ref{prop:score_proximity_not_graph_main}: parameter proximity}
\label{app:parameter-proximity}

A deterministic logit construction suffices. A parameter change on the root-$N$ local scale shifts the control scores across many nearest-neighbor
boundaries, although the covariates remain bounded and all matches are
unique. The construction establishes the proposition's existence claim;
it does not impose iid sampling.

\begin{proof}[Proof of Proposition~\ref{prop:score_proximity_not_graph_main}]
Let $N=2n$, with $n$ treated units $T_i$ and $n$ controls $C_j$.
Set $a=1/4$, $h_n=1/(4n)$, $r_n=\lfloor\sqrt n\rfloor$, and
\[
 p_{Ti}=a+(i-1)h_n+h_n/4,\qquad
 p_{Cj}=a+(j-1)h_n,\qquad p'_{Cj}=p_{Cj}+r_nh_n.
\]
These scores lie in $[1/4,3/4]$ for large $n$. For the logit inverse
$\ell(p)=\log\{p/(1-p)\}$, take
\[
\begin{aligned}
 \theta_N&=(1,0)',&\vartheta_N&=(1,N^{-1/2})',\\
 X_{Ti}&=(\ell(p_{Ti}),0)',&
 X_{Cj}&=(\ell(p_{Cj}),\sqrt N\{\ell(p'_{Cj})-\ell(p_{Cj})\})'.
\end{aligned}
\]
Because $\ell'$ is bounded on this score range and
$\sqrt N r_nh_n=O(1)$, the covariates are uniformly bounded, whereas
$\|\vartheta_N-\theta_N\|=N^{-1/2}$.
Under $\theta_N$, $T_i$ uniquely matches to $C_i$. Under
$\vartheta_N$, its score is unchanged and the control scores become
$p'_{Cj}$, giving the unique match $C_{i-r_n}$ for $i>r_n$ and
$C_1$ otherwise. The quarter-spacing offset excludes all
opposite-arm distance ties in both matching directions.

Let $m_n=\lfloor n/2\rfloor$, set $Y_{Cj}=0$ for $j\le m_n$
and $Y_{Cj}=1$ otherwise, and set all treated outcomes to zero.
For $y=1/2$ and large $n$ with $m_n+r_n<n$,
\[
 \widehat F_{0\mid W=1,N}(y;\theta_N)=\frac{m_n}{n},\qquad
 \widehat F_{0\mid W=1,N}(y;\vartheta_N)=\frac{m_n+r_n}{n}.
\]
It follows that
\[
 \sqrt N\{\widehat F_{0\mid W=1,N}(y;\vartheta_N)
          -\widehat F_{0\mid W=1,N}(y;\theta_N)\}
 =\sqrt2\frac{\lfloor\sqrt n\rfloor}{\sqrt n}\longrightarrow\sqrt2.
\]
\end{proof}

\subsection{Theorem~\ref{thm:estimated_qte}: estimated-score QTE}
\label{oa:proof-estimated-qte}

For an estimated propensity score, the limit follows from the joint
behavior of the local inverse-CDF expansion and the likelihood score. Throughout this subsection and
the following two, write $I=I_{\theta^*}$,
$\theta_N=\theta^*+h_N/\sqrt N$, and
$H_N=\sqrt N(\widehat\theta_N-\theta^*)$ for deterministic bounded
$h_N\to h$. Thus $H_N$ is the scaled first-step estimation error.
Under
Assumptions~\ref{ass:sampling}--\ref{ass:parametric_ps} and
\ref{ass:local_ps}(i)--(iii), Lemma~\ref{lem:main-local-inversion}
gives, {under $P^{\theta_N}$ at its true score},
\[
 \sqrt N\{\widehat q_{w\tau}(\theta_N)-q_{w\tau}\}
 =-\frac{\sqrt N\{\widehat F_{wN}(q_{w\tau};\theta_N)-\tau\}}
              {f_w^Y(q_{w\tau})}+o_p(1).
\]
The following lemma supplies the joint CDF--score limit and the
likelihood expansion needed for Theorem~\ref{thm:estimated_qte}.
Assumption~\ref{ass:parametric_ps} gives the likelihood expansion;
parts~(i)--(iii) of Assumption~\ref{ass:local_ps} preserve the matching
bounds, control conditional covariances, and identify their limits.
Outcome residuals and the residual part of the likelihood score enter
the same conditional covariance block. The statement and its proof
appear together in
\hyperref[OA-oa:proof-main-local-score]{Supplemental Appendix~\ref*{OA-oa:joint-cdf-score}}.

\begin{lemma}[Joint local CDF--score and likelihood limits]
\label{lem:main-local-score}
The likelihood conclusions below require
Assumptions~\ref{ass:sampling} and~\ref{ass:parametric_ps}.
For the joint CDF conclusions, also impose Assumptions~\ref{ass:pscore},
\ref{ass:cdf_smooth}, and \ref{ass:local_ps}(i)--(iii).
For $M=M_N$, replace Assumption~\ref{ass:pscore} by
Assumption~\ref{ass:divergingM} in this second set of conditions.

Under $P^{\theta_N}$, the likelihood and MLE satisfy
\[
\begin{aligned}
 \mathcal S_N(\theta_N)&\dto N(0,I),\qquad
 H_N=h_N+I^{-1}\mathcal S_N(\theta_N)+o_p(1),\\
 \log\frac{d(P^{\theta^*})^{\otimes N}}{d(P^{\theta_N})^{\otimes N}}
 &=-h_N'\mathcal S_N(\theta_N)-\tfrac12h_N'Ih_N+o_p(1),
\end{aligned}
\]
with remainders uniform on compact sets of local directions.
For fixed $y=(y_1,y_0)$ in the maintained threshold neighborhoods,
define
\[
\begin{aligned}
 G_{wN}^{Q}(y_w)
   &=\sqrt N\{\widehat F_{wN}(y_w;\theta_N)-F_w(y_w)\},\\
 G_{wN}^{T}(y_w)
   &=\sqrt N\{\widehat F_{w\mid W=1,N}(y_w;\theta_N)
                         -F_{w\mid W=1,\theta_N}(y_w)\},\\
 G_N^{A}(y)&=(G_{1N}^{A}(y_1),G_{0N}^{A}(y_0))',\qquad A\in\{Q,T\}.
\end{aligned}
\]
{Here $\widehat F_{1\mid W=1,N}(y;\theta_N)
=\widehat F_{1\mid W=1,N}(y)$, since the observed treated CDF
does not depend on the matching parameter.} Let $\Sigma_Q(y)$ have diagonal entries
$\Gamma_{11}(y_1),\Gamma_{00}(y_0)$ and off-diagonal entry
$\Gamma_{10}(y_1,y_0)$, and define $\Sigma_T(y)$ analogously from
$\Omega$. In the growing-$M_N$ case, use the corresponding entries
$\Gamma_{wv}^{\infty},\Omega_{wv}^{\infty}$ from
Section~\ref{sec:divergingM}. Define the $k\times2$ matrices
\[
 C_Q(y)=(c_1(y_1),-c_0(y_0)),\qquad
 C_T(y)=(\dot F_{1T}(y_1),\dot F_{0T}(y_0)-\widetilde\eta_{0T}(y_0)).
\]
Under the joint CDF conditions, for $A=Q,T$,
\[
 \begin{pmatrix}G_N^{A}(y)\\\mathcal S_N(\theta_N)\end{pmatrix}
 \dto N\!\left(0,
 \begin{pmatrix}\Sigma_A(y)&C_A(y)'\\ C_A(y)&I\end{pmatrix}\right),
\]
jointly for each finite collection of thresholds and along every such
local sequence. The matrices $C_Q,C_T$, and $I$ are the same in the
fixed- and growing-$M$ cases.
\end{lemma}

The estimated-score argument next evaluates the statistic at the
rounded first-step estimate. Rounding
reduces this substitution to finitely many deterministic local changes in the sampling distribution on each
compact set. The next lemma gives the required transfer and also applies
to the process limits in Appendix~\ref{app:main-uniform}. It is restated
and proved in
\hyperref[OA-oa:proof-main-rounded-transfer]{Supplemental Appendix~\ref*{OA-oa:discrete}}.

\begin{lemma}[Rounded substitution]\label{lem:main-rounded-transfer}
Let $\mathbb D=\R^q$ or $\ell^\infty(\mathcal T)^q$, for a positive
integer $q$, with its Euclidean or supremum norm. Write
$\mathrm{BL}_1(\mathbb D)$ for functions bounded by one with
Lipschitz constant at most one, $\E^*$ and $\E_*$ for outer and inner
expectation, where $\E_*U=-\E^*(-U)$, and $\|\cdot\|$ for the
operator norm of a linear map from $\R^k$ to $\mathbb D$.
Let $(Z,H)$ be a centered tight Borel Gaussian pair,
$H\sim N(0,I^{-1})$, with $I$ positive definite. Suppose bounded
linear maps $K,D:\R^k\to\mathbb D$ satisfy
$R:=Z-KH\perp H$, where $\perp$ denotes independence.
Let $r_{N,\delta}$ be coordinatewise nearest rounding to
$\delta\mathbb Z^k-\sqrt N\theta^*$, with the fixed tie rule of
Section~\ref{subsec:estimated_matching}, and assume
$T_{N,\delta}=T_N\{r_{N,\delta}(H_N)\}$ except on an event of
probability $o(1)$. Suppose, for every deterministic bounded $h_N\to h$,
\[
 (T_N(h_N),H_N)\rightsquigarrow(Z+(D-K)h,H).
\]
In a function space this means joint convergence in outer
bounded-Lipschitz distance with asymptotic measurability; ordinary
joint weak convergence suffices in finite dimensions.
Then, for every fixed $\delta>0$,
\[
\begin{multlined}
 \limsup_{N\to\infty}\sup_{b\in\mathrm{BL}_1(\mathbb D)}
 \max\!\Bigl\{
 |\E^*b(T_{N,\delta})-\E b(R+DH)|,
 |\E_*b(T_{N,\delta})-\E b(R+DH)|\Bigr\}\\
 \le\|D-K\|\sqrt k\,\delta/2.
\end{multlined}
\]
For a single bounded Lipschitz $b$, the corresponding bound is
$\operatorname{Lip}(b)\|D-K\|\sqrt k\,\delta/2$.
\end{lemma}
The rounding bound has a direct interpretation. On a bounded set of
first-step errors, a fixed grid spacing gives finitely many rounding cells, each containing the errors rounded to the same grid value.
The deterministic local limit and the joint first-step limit can
therefore be applied cell by cell. In the Gaussian calculation, a
cell with rounded value $h$ satisfies
\[
 Z+(D-K)h=R+DH+(D-K)(h-H).
\]
On that cell, $\|h-H\|\le\sqrt{k}\,\delta/2$, which gives the
displayed Lipschitz bound. Tightness of $H_N$ controls the probability
outside the bounded set. The proof in Supplemental Appendix~\ref{OA-oa:discrete}
also treats the shift of the rounding grid and the boundaries of the cells.
\begin{proof}[Proof of Theorem~\ref{thm:estimated_qte}]
Assumptions~\ref{ass:sampling}--\ref{ass:parametric_ps} and
\ref{ass:local_ps}(i)--(iii) verify the conditions for the local-sequence conclusions of
Lemmas~\ref{lem:main-local-inversion} and~\ref{lem:main-local-score}.
The marginal QTE target is unchanged in the family of sampling laws that vary treatment probabilities while holding the joint distribution of potential outcomes and covariates fixed.
Thus, under $P^{\theta_N}$,
\begin{equation}
 T_N(h_N):=\sqrt N\{\widehat\Delta_\tau(\theta_N)-\Delta_\tau\}
 =-\frac{G_{1N}^{Q}(q_{1\tau})}{f_1^Y(q_{1\tau})}
  +\frac{G_{0N}^{Q}(q_{0\tau})}{f_0^Y(q_{0\tau})}+o_p(1).
 \label{eq:pa_qte_bahadur}
\end{equation}
The score covariance of this contrast is
\[
 C_Q(q_{1\tau},q_{0\tau})
 \begin{pmatrix}-1/f_1^Y(q_{1\tau})\\1/f_0^Y(q_{0\tau})\end{pmatrix}
 =-\frac{c_1(q_{1\tau})}{f_1^Y(q_{1\tau})}
  -\frac{c_0(q_{0\tau})}{f_0^Y(q_{0\tau})}=-c_\tau.
\]
The variance calculation in Proposition~\ref{prop:true_score_qte_qtt}
and the joint local lemma therefore give
\begin{equation}
 \begin{pmatrix}T_N(h_N)\\\mathcal S_N(\theta_N)\end{pmatrix}
 \dto N\!\left(0,
 \begin{pmatrix}V_\tau^*&-c_\tau'\\-c_\tau&I\end{pmatrix}\right).
 \label{eq:pa_qte_joint_local}
\end{equation}
Write
\[
 L_N=\frac{d(P^{\theta^*})^{\otimes N}}
           {d(P^{\theta_N})^{\otimes N}},\qquad
 L_h=\exp\{-h'S-h'Ih/2\}.
\]
Lemma~\ref{lem:main-local-score} gives joint convergence of the pair
in \eqref{eq:pa_qte_joint_local} and $L_N$ to $(Z_\tau,S,L_h)$.
Since $L_N\ge0$ and $\E_{\theta_N}L_N=\E L_h=1$, the likelihood
ratios are uniformly integrable. Thus the limit under $P^{\theta^*}$
is obtained by weighting the centered Gaussian law by $L_h$.
The Gaussian moment formula makes this change of law explicit: for
$t\in\R$ and $u\in\R^k$, with $\mathrm i^2=-1$,
\[
\begin{aligned}
 \E\!\left[e^{\mathrm i(tZ_\tau+u'S)}L_h\right]
 &=\exp\!\left\{\mathrm i t c_\tau'h-\mathrm i u'Ih\right.\\
 &\hspace{1.2cm}\left.
 -\tfrac12\bigl(t^2V_\tau^*-2t\,u'c_\tau+u'Iu\bigr)\right\}.
\end{aligned}
\]
Hence the new means are $c_\tau'h$ and $-Ih$, respectively, and the
covariance matrix remains that in \eqref{eq:pa_qte_joint_local}.
Combining this with $H_N=h_N+I^{-1}\mathcal S_N(\theta_N)+o_p(1)$
gives, under $P^{\theta^*}$,
\begin{equation}
 (T_N(h_N),H_N)\dto(Z_\tau+c_\tau'h,H),\qquad
 H=I^{-1}S\sim N(0,I^{-1}),\quad
 \Cov(H,Z_\tau)=-I^{-1}c_\tau.
 \label{eq:pa_qte_true_local}
\end{equation}
The statement holds for every bounded deterministic $h_N\to h$,
as required by the rounded-substitution lemma.

For $R_\tau=Z_\tau+c_\tau'H$,
\[
\begin{aligned}
 \Cov(H,R_\tau)&=-I^{-1}c_\tau+I^{-1}c_\tau=0,\\
 \Var(R_\tau)&=V_\tau^*+2c_\tau'\Cov(H,Z_\tau)
                         +c_\tau'I^{-1}c_\tau\\
 &=V_\tau^*-c_\tau'I^{-1}c_\tau=V_{\tau,\mathrm{adj}}.
\end{aligned}
\]
Joint Gaussianity gives $R_\tau\perp H$. Apply
Lemma~\ref{lem:main-rounded-transfer} to
\eqref{eq:pa_qte_true_local} with $Kh=-c_\tau'h$ and $Dh=0$.
The MLE expansion in Lemma~\ref{lem:main-local-score} and
interiority in Assumption~\ref{ass:parametric_ps} make the event requiring a fixed substitute parameter negligible; outside it, the rounded first step has the required
representation on the shifted rounding grid. For every bounded Lipschitz $b$,
\[
 \limsup_{N\to\infty}
 |\E b(T_{N,\delta})-\E b(R_\tau)|
 \le\operatorname{Lip}(b)\|c_\tau\|\sqrt k\,\delta/2.
\]
Since $R_\tau\sim N(0,V_{\tau,\mathrm{adj}})$, letting
$\delta\downarrow0$ gives exactly the asserted iterated limit.
If $V_{\tau,\mathrm{adj}}>0$, apply the same bound to
$x\mapsto b(x/\sqrt{V_{\tau,\mathrm{adj}}})$ to obtain the
$N(0,1)$ limit after division by the true limiting standard deviation.
\end{proof}

\subsection{Theorem~\ref{thm:estimated_qtt}: estimated-score QTT}
\label{oa:proof-estimated-qtt}

The QTT argument also tracks the change in the treated-population target.
Lemmas~\ref{lem:main-local-inversion} and~\ref{lem:main-local-score}
give the local inverse-CDF and likelihood limits under
Assumptions~\ref{ass:sampling}--\ref{ass:local_ps}; part~(iv) of
Assumption~\ref{ass:local_ps} controls the moving quantiles. Write
$q_{wN}=q_{w\tau\mid W=1}(\theta_N)$,
$f_{wN}=\partial_yF_{w\mid W=1,\theta_N}(q_{wN})$, and let
$q_{wT},f_{wT}$ denote their values at $\theta^*$. The final substitution
uses Lemma~\ref{lem:main-rounded-transfer}, as in the QTE argument.

\begin{proof}[Proof of Theorem~\ref{thm:estimated_qtt}]
Fix a bounded deterministic sequence $h_N\to h$. Under $P^{\theta_N}$,
Lemma~\ref{lem:main-local-inversion} gives
\begin{equation}
\begin{aligned}
 T_{T,N}(h_N)
 &:=\sqrt N\{\widehat\Delta_{\tau\mid W=1}(\theta_N)
                    -\Delta_{\tau\mid W=1}(\theta_N)\}\\
 &=-G_{1N}^{T}(q_{1N})/f_{1N}
       +G_{0N}^{T}(q_{0N})/f_{0N}+o_p(1).
\end{aligned}
 \label{eq:pa_qtt_local_bahadur}
\end{equation}
Assumptions~\ref{ass:quantile} and~\ref{ass:local_ps}(iv) imply
$q_{wN}-q_{wT}=O(N^{-1/2})$ and $f_{wN}\to f_{wT}>0$.
The local increment bound in Lemma~\ref{lem:main-local-inversion}
then permits replacing $q_{wN}$ by $q_{wT}$ in $G_{wN}^{T}$, which
remains centered at $F_{w\mid W=1,\theta_N}(q_{wT})$.
{
Let $\mathbb G_{wT}(y)$ denote the Gaussian limit of
$G_{wN}^{T}(y)$ under $P^{\theta_N}$, jointly with the likelihood-score
limit $S$. The CDF--score covariances in
Lemma~\ref{lem:main-local-score} are
\[
\begin{aligned}
 \Cov\{S,\mathbb G_{1T}(y)\}&=\dot F_{1T}(y),\\
 \Cov\{S,\mathbb G_{0T}(y)\}
   &=\dot F_{0T}(y)-\widetilde\eta_{0T}(y).
\end{aligned}
\]
Their conditional-moment calculation is given in
Supplemental Appendix~\ref{OA-oa:joint-cdf-score}.
}
The score covariance of the contrast is
\[
 -\frac{\dot F_{1T}(q_{1T})}{f_{1T}}
 +\frac{\dot F_{0T}(q_{0T})-\widetilde\eta_{0T}(q_{0T})}{f_{0T}}
 =d_{\tau T}-\frac{\widetilde\eta_{0T}(q_{0T})}{f_{0T}}=c_{\tau T}.
\]
Thus Lemma~\ref{lem:main-local-score}, under
Assumptions~\ref{ass:sampling}--\ref{ass:parametric_ps} and
\ref{ass:local_ps}(i)--(iii), yields
\begin{equation}
 \begin{pmatrix}T_{T,N}(h_N)\\\mathcal S_N(\theta_N)\end{pmatrix}
 \dto N\!\left(0,
 \begin{pmatrix}V_{\tau\mid W=1}^*&c_{\tau T}'\\c_{\tau T}&I\end{pmatrix}\right).
 \label{eq:pa_qtt_joint_local}
\end{equation}

Bounded $X$, overlap, and the smooth link in
Assumption~\ref{ass:parametric_ps} permit differentiating
\[
\begin{aligned}
 F_{w\mid W=1,\theta}(y)
 &=\frac{\E[p(X;\theta)\mu_w(y,X)]}{\E[p(X;\theta)]},\\
 \left.\nabla_\theta F_{w\mid W=1,\theta}(y)\right|_{\theta^*}
 &=\frac1\pi\E\!\left[f(X'\theta^*)X
       \{\mu_w(y,X)-F_{w\mid W=1}(y)\}\right]=\dot F_{wT}(y).
\end{aligned}
\]
Implicit differentiation under Assumption~\ref{ass:local_ps}(iv) gives
\begin{equation}
 \nabla_\theta q_{w\tau\mid W=1}(\theta^*)
 =-\frac{\dot F_{wT}(q_{wT})}{f_{wT}}.
 \label{eq:pa_qtt_quantile_derivative}
\end{equation}
Subtracting the two derivatives gives the change in the treated-population target
\begin{equation}
 \sqrt N\{\Delta_{\tau\mid W=1}(\theta_N)
                    -\Delta_{\tau\mid W=1}(\theta^*)\}
 =d_{\tau T}'h_N+o(1)=d_{\tau T}'h+o(1).
 \label{eq:pa_qtt_target_drift}
\end{equation}
{
Re-centering at the true-parameter target therefore gives
\[
\begin{aligned}
 &\sqrt N\{\widehat\Delta_{\tau\mid W=1}(\theta_N)
                    -\Delta_{\tau\mid W=1}(\theta^*)\}\\
 &\qquad=T_{T,N}(h_N)+d_{\tau T}'h_N+o(1).
\end{aligned}
\]
}
The likelihood-ratio change of measure for the joint Gaussian limit in Lemma~\ref{lem:main-local-score}
shifts the means in \eqref{eq:pa_qtt_joint_local} by
$-c_{\tau T}'h$ and $-Ih$. Combining this change of measure with the change in the target
and $H_N=h_N+I^{-1}\mathcal S_N(\theta_N)+o_p(1)$ gives, under
$P^{\theta^*}$,
\begin{equation}
\begin{aligned}
 &\left(\sqrt N\{\widehat\Delta_{\tau\mid W=1}(\theta_N)
                       -\Delta_{\tau\mid W=1}\},H_N\right)\\
 &\hspace{1cm}\dto
 (Z_{\tau T}+(d_{\tau T}-c_{\tau T})'h,H),\qquad
 \Cov(H,Z_{\tau T})=I^{-1}c_{\tau T}.
\end{aligned}
 \label{eq:pa_qtt_true_local}
\end{equation}
For $R_{\tau T}=Z_{\tau T}-c_{\tau T}'H$, joint Gaussianity gives
\[
 R_{\tau T}\perp H,\qquad
 \Var(R_{\tau T})=V_{\tau\mid W=1}^*-c_{\tau T}'I^{-1}c_{\tau T}.
\]
The first-step expansion and interiority verify the substitution on the shifted rounding grid as in Theorem~\ref{thm:estimated_qte}.
Lemma~\ref{lem:main-rounded-transfer}, with
$Kh=c_{\tau T}'h$ and $Dh=d_{\tau T}'h$, therefore gives the limit
\[
\begin{aligned}
 Z_{\tau T,\mathrm{adj}}
 &=R_{\tau T}+d_{\tau T}'H
   =Z_{\tau T}+(d_{\tau T}-c_{\tau T})'I^{-1}S,\\
 \Var(Z_{\tau T,\mathrm{adj}})
 &=V_{\tau\mid W=1}^*-c_{\tau T}'I^{-1}c_{\tau T}
                         +d_{\tau T}'I^{-1}d_{\tau T}.
\end{aligned}
\]
For $T_{T,N,\delta}=\sqrt N\{\widehat\Delta_{\tau\mid W=1}
(\bar\theta_N(\delta))-\Delta_{\tau\mid W=1}\}$ and bounded Lipschitz $b$,
the bound is
\[
 \limsup_{N\to\infty}
 |\E b(T_{T,N,\delta})-\E b(Z_{\tau T,\mathrm{adj}})|
 \le\operatorname{Lip}(b)\|d_{\tau T}-c_{\tau T}\|
                              \sqrt k\,\delta/2.
\]
Letting $\delta\downarrow0$ proves the iterated normal limit.
For a positive limiting variance, rescaling $b$ proves the
conclusion after division by the true limiting standard deviation.
\end{proof}

\subsection{Proposition~\ref{prop:adjusted_variance_nonnegative}: nonnegative variances}
\label{app:proof-nonnegative}

Under Assumptions~\ref{ass:sampling}--\ref{ass:local_ps}, the centered joint
limits in Lemmas~\ref{lem:main-local-inversion} and
\ref{lem:main-local-score} give
\[
 \Var(S)=I>0,\qquad
 \Cov(S,Z_\tau)=-c_\tau,\qquad
 \Cov(S,Z_{\tau T})=c_{\tau T}.
\]
The inequalities follow from the variances left after projection on $S$.

\begin{proof}[Proof of Proposition~\ref{prop:adjusted_variance_nonnegative}]
Set $R_\tau=Z_\tau+c_\tau'I^{-1}S$ and
$R_{\tau T}=Z_{\tau T}-c_{\tau T}'I^{-1}S$. Their second moments give
\[
 0\le\E [R_\tau^2]=V_\tau^*-c_\tau'I^{-1}c_\tau,\qquad
 0\le\E [R_{\tau T}^2]
   =V_{\tau\mid W=1}^*-c_{\tau T}'I^{-1}c_{\tau T}.
\]
Equality in the first inequality is equivalent to
$R_\tau=0$ almost surely, or $Z_\tau=-c_\tau'I^{-1}S$.
Conversely, $Z_\tau=a'S$ for a deterministic vector $a$ implies
$Ia=\Cov(S,Z_\tau)=-c_\tau$, establishing the span characterization.
Finally,
\[
 V_{\tau,\mathrm{adj}}=\E [R_\tau^2]\ge0,\qquad
 V_{\tau\mid W=1,\mathrm{adj}}
 =\E [R_{\tau T}^2+d_{\tau T}'I^{-1}d_{\tau T}]\ge0,
\]
since Assumption~\ref{ass:parametric_ps} makes $I^{-1}$ positive definite.
\end{proof}

\section{Analytical variances and growing matching neighborhoods}\label{app:main-variance-diverging}

For the deterministic local calculations, write
\[
 \theta_N=\theta^*+h_N/\sqrt N,\qquad
 P_{iN}=p(X_i;\theta_N),\qquad
 K_i=K_{M,\theta_N}(i),\qquad K_{T,i}=K_{M,T,\theta_N}(i),
\]
{where $h_N$ is bounded and nonrandom.
Write $I=I_{\theta^*}$ and $\widehat\pi=N_1/N$.}
Each sample in the local sequence consists of iid observations with law $P^{\theta_N}$;
probabilities and stochastic orders refer to this law until the rounded
parameter is substituted. The labels $A=Q,T$ continue to distinguish
full-population and treated-population quantities.

\subsection{Proposition~\ref{prop:variance_consistency}: analytical variance consistency}
\label{oa:proof-variance-consistency}

The variance estimators combine local conditional moments with
averages weighted by matching frequencies. Under Assumptions~\ref{ass:sampling}--\ref{ass:local_ps},
Lemmas~\ref{lem:main-matching-cdf} and~\ref{lem:main-local-inversion}
give the moments of matching frequencies, matching-discrepancy bounds, and root-$N$
quantile rates. The likelihood part of Lemma~\ref{lem:main-local-score},
under Assumptions~\ref{ass:sampling} and~\ref{ass:parametric_ps},
gives first-step tightness.

The next lemma controls local conditional moments and estimated
thresholds. Assumption~\ref{ass:variance}(ii)--(iii) bounds neighborhood
bias and sampling error; the threshold bound allows the weights to
depend on outcomes. Its proof appears in
\hyperref[OA-oa:proof-main-variance-local-inputs]{Supplemental Appendix~\ref*{OA-oa:variance-local-moments}}.

\begin{lemma}[Local moments and moving thresholds]\label{lem:main-variance-local-inputs}
Consider an iid sample from the local sequence at the true propensity score $P_{iN}$ for its deterministic local parameter.
For part~(i), assume Assumptions~\ref{ass:sampling},
\ref{ass:parametric_ps}, and~\ref{ass:variance}(ii)--(iii). Let
$\mathcal R_0$ be the class in Assumption~\ref{ass:local_ps}, with
thresholds in the stated compact neighborhoods, and define
\[
 R_{w,N}(r_0,p)=\E_{\theta_N}[r_0(Y,W,X)\mid W=w,P_{\theta_N}=p].
\]
For part~(ii), let $q_N$ be deterministic and assume that the marginal outcome density under the local sampling law is uniformly bounded on a fixed neighborhood
of $q_N$, that $\widehat q_N-q_N=O_p(N^{-1/2})$, and that the
sample-dependent weights $A_{Ni}\ge0$ satisfy
$N^{-1}\sum_iA_{Ni}^s=O_p(1)$ for some fixed $s>1$.
For uniform versions, require the respective constants, continuity
moduli, and stochastic bounds to be uniform over the bounded local
sequences under consideration. Then the following conclusions hold
under their respective premises:
\begin{enumerate}[label=(\roman*)]
\item The local averages excluding the evaluation observation satisfy
\[
 \max_{i,w}\sup_{r_0\in\mathcal R_0}
 \left|\frac1{Q_N}\sum_{j\in H_{Q_N,w}^{(-i)}(i,\theta_N)}
 r_0(Y_j,W_j,X_j)-R_{w,N}(r_0,P_{iN})\right|=o_p(1).
\]
The same bound holds with $H_{Q_N,w}^{(-i)}$ replaced by $H_{Q_N,w}$.
Local variances of $B_y$ and covariances of $(X,B_y)$ are uniformly
consistent over the same thresholds.
\item For any fixed finite collection of such thresholds and weights,
\[
 \frac1N\sum_i A_{Ni}
   |\ind{Y_i\le\widehat q_N}-\ind{Y_i\le q_N}|=o_p(1).
\]
\end{enumerate}
\end{lemma}

Repeated use of the same observations as matches induces dependence between matched contrasts. The following
quadratic expansions account for this dependence conditional on treatment
labels and scores. Lemma~\ref{lem:main-matching-cdf} and overlap verify
the matching premises for fixed $M$. The proof, which also covers growing
$M$, appears in
\hyperref[OA-oa:proof-main-quadratic-matching]{Supplemental Appendix~\ref*{OA-oa:variance-quadratic}}.

\begin{lemma}[Quadratic matching averages]\label{lem:main-quadratic-matching}
In an iid sample from the local sequence, let $M\ge1$ be a deterministic integer and let
$Z_i=\zeta_N(Y_i,W_i,X_i)$ for a nonrandom uniformly bounded function
$\zeta_N$. At the true propensity score for this local sampling law define
$z_w(p)=\E_{\theta_N}[Z_i\mid W_i=w,P_{iN}=p]$,
$\sigma_i^2=\Var_{\theta_N}(Z_i\mid W_i,P_{iN})$, and
$h_i=z_1(P_{iN})-z_0(P_{iN})$. Suppose $z_w$ is uniformly Lipschitz,
$\widehat\pi$ converges to a positive limit,
$\Prb_{\theta_N}\{\min(N_0,N_1)\ge M\}\to1$, and
\[
\begin{gathered}
 \frac1N\sum_i\frac1M\sum_{j\in J_M(i,\theta_N)}
 |P_{jN}-P_{iN}|=o_p(1),\\
 \frac1N\sum_i(1+K_i/M)^2=O_p(1),\qquad
 \max_i(1+K_i/M)=o_p(\sqrt N).
\end{gathered}
\]
On samples with fewer than $M$ observations in either arm, use empty sets of selected matches and set the statistics below to zero. On the remaining samples,
set
\[
 \begin{aligned}
 D_i&=(2W_i-1)\left(Z_i-\frac1M\sum_{j\in J_M(i,\theta_N)}Z_j\right),&
 \bar D&=\frac1N\sum_iD_i,&\bar h&=\frac1N\sum_i h_i,\\
 D_i^T&=W_i\left(Z_i-\frac1M\sum_{j\in J_M(i,\theta_N)}Z_j\right),&
 \bar D_T&=\frac1{N_1}\sum_iD_i^T,&
 \bar h_T&=\frac1{N_1}\sum_iW_i h_i.
 \end{aligned}
\]
Then
\[
\begin{aligned}
 \frac1N\sum_i(D_i-\bar D)^2
 &=\frac1N\sum_i(h_i-\bar h)^2
   +\frac1N\sum_i(1+K_i/M^2)\sigma_i^2+o_p(1),\\
 \frac{N}{N_1^2}\sum_iW_i(D_i^T-\bar D_T)^2
 &=\frac1{N\widehat\pi^2}\sum_i
 \left[W_i(h_i-\bar h_T)^2+
 \{W_i+(1-W_i)K_{T,i}/M^2\}\sigma_i^2\right]+o_p(1).
\end{aligned}
\]
\end{lemma}

For fixed $\delta$, a bounded neighborhood on the root-$N$ parameter scale contains finitely
many rounded local parameters. Likelihood-ratio bounds then transfer
consistency and tightness along deterministic local sequences to the rounded first step.
The following lemma is proved in
\hyperref[OA-oa:proof-main-rounded-consistency]{Supplemental Appendix~\ref*{OA-oa:variance-rounded}}.

\begin{lemma}[Transfer of consistency to a rounded parameter]\label{lem:main-rounded-consistency}
In the family of local sampling laws defined in Section~\ref{subsec:estimated_matching}, suppose
Assumptions~\ref{ass:sampling} and~\ref{ass:parametric_ps} hold and
$\sqrt N(\widehat\theta_N-\theta^*)=O_{P^{\theta^*}}(1)$.
Let $\mathcal E_N(\theta)\ge0$ be jointly measurable, with the stated values on exceptional samples included in its definition, and fix
$\delta>0$. Consider either of the following separate premises, each
required for every bounded deterministic sequence $h_N$, with
$\theta_N=\theta^*+h_N/\sqrt N$:
\[
 \text{(i)}\quad\mathcal E_N(\theta_N)=o_{P^{\theta_N}}(1),
 \qquad
 \text{(ii)}\quad\mathcal E_N(\theta_N)=O_{P^{\theta_N}}(1).
\]
The corresponding conclusions under the original law are
\[
 \text{(i)}\quad\mathcal E_N\{\bar\theta_N(\delta)\}=o_{P^{\theta^*}}(1),
 \qquad
 \text{(ii)}\quad\mathcal E_N\{\bar\theta_N(\delta)\}=O_{P^{\theta^*}}(1).
\]
\end{lemma}

\begin{proof}[Proof of Proposition~\ref{prop:variance_consistency}]
Fix a bounded deterministic local sequence. The proposition's
Assumptions~\ref{ass:sampling}--\ref{ass:variance} verify the matching,
moment, and first-step premises above. Put
\[
 q_{w,N}^Q=q_{w\tau},\quad q_{w,N}^T=q_{w\tau\mid W=1}(\theta_N),\quad
 f_{w,N}^Q=f_w^Y(q_{w\tau}),\quad
 f_{w,N}^T=f_{w\mid W=1,\theta_N}^Y(q_{w,N}^T).
\]
These scales have positive limits by Assumptions~\ref{ass:quantile}
and~\ref{ass:local_ps}(iv).

\emph{Matching variation.}
For $A=Q,T$, use the population quantiles and outcome density values at those quantiles to define
\begin{equation}
 \begin{aligned}
 Z_{iN}^A&=-\sum_{w=0}^1\ind{W_i=w}\frac{B_i(q_{w,N}^A)}{f_{w,N}^A},\qquad
 z_{w,N}^A(p)=-\frac{m_{w,\theta_N}(q_{w,N}^A,p)}{f_{w,N}^A},\\
 \sigma_{iN,A}^2&=\frac{v_{W_i,\theta_N}(q_{W_i,N}^A,P_{iN})}{(f_{W_i,N}^A)^2},
 \end{aligned}
 \label{eq:var-ZQ-def}
\end{equation}
where $v_{w,\theta_N}=m_{w,\theta_N}(1-m_{w,\theta_N})$.
The transforms are bounded, and their conditional means are uniformly
Lipschitz by Assumption~\ref{ass:local_ps}(ii). Overlap and
Lemma~\ref{lem:main-matching-cdf} verify the remaining premises of
Lemma~\ref{lem:main-quadratic-matching}. Set
$h_{iN}^A=z_{1,N}^A(P_{iN})-z_{0,N}^A(P_{iN})$,
$\overline h_N^Q=N^{-1}\sum_i h_{iN}^Q$, and
$\overline h_{T,N}^T=N_1^{-1}\sum_iW_i h_{iN}^T$.
The variance corrections in
\eqref{eq:variance_known_qte}--\eqref{eq:variance_known_qtt} use
\[
\begin{aligned}
 1+\frac K{M^2}+\left(\frac KM\right)^2+
 \left(2-\frac1M\right)\frac KM&=\left(1+\frac KM\right)^2,\\
 \frac{K_T}{M^2}+\frac{K_T(K_T-1)}{M^2}&=\left(\frac{K_T}M\right)^2.
\end{aligned}
\]
Thus the estimators using these population quantities, denoted by
$\mathrm{or}$, satisfy
\[
\begin{aligned}
 \widehat V_{Q,N}^{\mathrm{or}}
 &=\frac1N\sum_i(h_{iN}^Q-\overline h_N^Q)^2
   +\frac1N\sum_i(1+K_i/M)^2\sigma_{iN,Q}^2+o_p(1),\\
 \widehat V_{T,N}^{\mathrm{or}}
 &=\frac1{N\widehat\pi^2}\sum_i
 \left[W_i(h_{iN}^T-\overline h_{T,N}^T)^2+
 \{W_i+(1-W_i)(K_{T,i}/M)^2\}\sigma_{iN,T}^2\right]+o_p(1).
\end{aligned}
\]
Let $q_w^A,f_w^A$ denote the quantiles and their corresponding outcome density values evaluated at $\theta^*$, and define
\[
 z_w^A(p)=-\frac{m_w(q_w^A,p)}{f_w^A},\qquad
 s_w^{A2}(p)=\frac{v_w(q_w^A,p)}{(f_w^A)^2},\qquad
 h_A(p)=z_1^A(p)-z_0^A(p).
\]
Assumption~\ref{ass:local_ps}(iii) gives $L_2$ convergence of the conditional moments under the local sampling law; part~(ii) and the quantile rate allow the
moving QTT thresholds. Overlap transfers convergence across arms:
for a squared conditional-moment error $e_w(X)^2$,
$\E_{\theta_N}[\ind{W=w}e_w(X)^2]\ge c\E[e_w(X)^2]$ for some $c>0$.
The empirical mean square of each bounded error $e_{iN}$ under the local sampling law is
therefore $o_p(1)$, and the moments of matching frequencies give
\[
 \frac1N\sum_i(1+K_i/M)^2|e_{iN}|
 \le\left\{\frac1N\sum_i(1+K_i/M)^4\right\}^{1/2}
      \left\{\frac1N\sum_i e_{iN}^2\right\}^{1/2}=o_p(1).
\]
Continuity of the limiting moments and
$\max_i|P_{iN}-P_i|=O(N^{-1/2})$ permit their evaluation at $P_{iN}$.
The triangular-array law of large numbers and the probability limits of weighted averages of matching frequencies in
Lemma~\ref{lem:main-matching-cdf} now yield
\begin{align}
 \widehat V_{Q,N}^{\mathrm{or}}&\pto
 \Var\{h_Q(P)\}+\E\{a_1(P)s_1^{Q2}(P)+a_0(P)s_0^{Q2}(P)\}
 =V_\tau^*,\label{eq:var-ZQ-limit}\\
 \widehat V_{T,N}^{\mathrm{or}}&\pto\frac1{\pi^2}\E\left[
 P\{h_T(P)-\tau_Z^T\}^2+Ps_1^{T2}(P)+b_0(P)s_0^{T2}(P)\right]
 =V_{\tau\mid W=1}^*,\label{eq:var-ZT-limit}
\end{align}
where $\tau_Z^T=\E[h_T(P)\mid W=1]=-\tau/f_1^T+\tau/f_0^T$.
The final equalities are the variance decompositions established in
Proposition~\ref{prop:true_score_qte_qtt}.

\emph{Estimated thresholds and moments.}
Lemma~\ref{lem:main-local-inversion} gives root-$N$ quantile consistency,
and Assumption~\ref{ass:variance}(i) gives density consistency, so the reciprocals of the estimated outcome densities are bounded in probability. The outcome-density bound in
Assumption~\ref{ass:local_ps}(ii) and the moments of matching frequencies verify
Lemma~\ref{lem:main-variance-local-inputs}(ii), so for each required
nonnegative polynomial weight $A_{Ni}$ in normalized matching frequencies,
\[
 \frac1N\sum_i A_{Ni}|\widehat Z_i^A-Z_{iN}^A|=o_p(1).
\]
Here the error in the reciprocal density estimate multiplies an $O_p(1)$ average weight.
Reindexing the sums over selected matches uses $1+K_i/M$ for QTE and
$\widehat\pi^{-1}\{W_i+(1-W_i)K_{T,i}/M\}$ for QTT, giving an
$o_p(1)$ average absolute error in the matched contrasts. Boundedness
in probability and $|a^2-b^2|\le(|a|+|b|)|a-b|$ give the same
conclusion for centered squares. Lemma~\ref{lem:main-variance-local-inputs}(i)
gives uniform consistency of the conditional variances, whose correction
weights have bounded empirical averages in probability. Consequently
\[
 \widehat V_\tau^*-\widehat V_{Q,N}^{\mathrm{or}}=o_p(1),\qquad
 \widehat V_{\tau\mid W=1}^*-\widehat V_{T,N}^{\mathrm{or}}=o_p(1).
\]

\emph{First-step adjustment.}
Unconfoundedness and balancing in Assumption~\ref{ass:sampling} give
\[
 C_{w,N}(y,p):=\Cov_{\theta_N}(X,B_y\mid W=w,P_{\theta_N}=p)
 =\Cov_{\theta_N}\{X,\mu_w(y,X)\mid P_{\theta_N}=p\}.
\]
Lemma~\ref{lem:main-variance-local-inputs}(i), the moment convergence
in Assumption~\ref{ass:local_ps}(iii), and the continuity modulus in
Assumption~\ref{ass:variance}(ii) imply
\[
 \widehat c_w(\widehat q_w^A)
 =\frac1N\sum_i\frac{f(X_i'\theta_N)}{p_w(P_{iN})}
        C_{w,N}(q_{w,N}^A,P_{iN})+o_p(1)
 \pto c_w(q_w^A).
\]
Assumptions~\ref{ass:variance}(iv) and~\ref{ass:parametric_ps} give
$\widehat I^{-1}\pto I_{\theta^*}^{-1}$. For the QTT derivative,
\[
 \E_{\theta_N}\left[
 \frac{\ind{W=w}f(X'\theta_N)XB_y}{p_w(P_{\theta_N})}\right]
 =\E[f(X'\theta_N)X\mu_w(y,X)].
\]
The summands are bounded by Assumption~\ref{ass:parametric_ps} and
overlap. A triangular-array law of large numbers, threshold replacement,
and $\widehat F_w^T(\widehat q_w^T)\pto\tau$ from
Lemma~\ref{lem:main-local-inversion} therefore give
\[
 \widehat{\dot F}_{wT}(\widehat q_w^T)
 \pto\frac1\pi\E[f(X'\theta^*)X\{\mu_w(q_w^T,X)-\tau\}]
 =\dot F_{wT}(q_w^T).
\]
Using the target derivative in Assumption~\ref{ass:local_ps}(iv),
the definitions in Section~\ref{sec:variance} yield
\[
 \widehat c_\tau\pto c_\tau,\qquad
 \widehat d_{\tau T}\pto d_{\tau T},\qquad
 \widehat c_{\tau T}\pto d_{\tau T}
       -\frac{c_0(q_0^T)}{\pi f_0^T}=c_{\tau T}.
\]
Together with \eqref{eq:var-ZQ-limit}--\eqref{eq:var-ZT-limit}, these imply
\[
\begin{aligned}
 \widehat V_{\tau,\mathrm{adj}}(\theta_N)
 &\pto V_\tau^*-c_\tau'I_{\theta^*}^{-1}c_\tau=V_{\tau,\mathrm{adj}},\\
 \widehat V_{\tau\mid W=1,\mathrm{adj}}(\theta_N)
 &\pto V_{\tau\mid W=1}^*-c_{\tau T}'I_{\theta^*}^{-1}c_{\tau T}
       +d_{\tau T}'I_{\theta^*}^{-1}d_{\tau T}
       =V_{\tau\mid W=1,\mathrm{adj}}.
\end{aligned}
\]

Overlap and $Q_N=o(N)$ make samples with too few observations in a treatment group negligible;
the positive density and information limits make the other events requiring exceptional-sample definitions negligible. Apply Lemma~\ref{lem:main-rounded-consistency}
to the sum of the two absolute variance errors with their stated values on exceptional samples. The preceding
argument holds along every bounded deterministic local sequence, and
Lemma~\ref{lem:main-local-score} gives first-step tightness. Hence, for
every fixed $\delta>0$,
\[
 \widehat V_{\tau,\mathrm{adj}}^{(\delta)}\pto V_{\tau,\mathrm{adj}},\qquad
 \widehat V_{\tau\mid W=1,\mathrm{adj}}^{(\delta)}
       \pto V_{\tau\mid W=1,\mathrm{adj}}.
\]
For either limit $V\ge0$, the reported lower bound preserves consistency since
\[
 |\max(\widehat V,\underline v_N)-V|
 \le|\widehat V-V|+\underline v_N.
\]
\end{proof}

\subsection{Theorem~\ref{thm:divergingM_qte_qtt}: growing-match distributions}
\label{oa:proof-diverging-limit}

For a growing number of matches, Assumption~\ref{ass:divergingM} controls
distances and moments of normalized matching frequencies, with $M_N=o(\sqrt N)$ making
the root-$N$ matching discrepancy vanish. The local conditions in
Assumption~\ref{ass:local_ps}(i)--(ii) transfer these bounds to CDF
increments. The next lemma gives the bounds used in
Theorem~\ref{thm:divergingM_qte_qtt}; its proof appears in
\hyperref[OA-oa:proof-diverging-geometry]{Supplemental Appendix~\ref*{OA-oa:proof-diverging-geometry}}.

\begin{lemma}[Matching distances and frequencies with a growing number of matches]\label{lem:main-diverging-geometry}
Suppose Assumptions~\ref{ass:sampling}, \ref{ass:parametric_ps},
\ref{ass:local_ps}(i)--(ii), and~\ref{ass:divergingM} hold, and let
$M=M_N$. For $w=0,1$, put
\[
 p_1(p)=p,\quad p_0(p)=1-p,\quad
 \rho_w(p)=\frac{p_{1-w}(p)}{p_w(p)},\quad
 a_{w,\infty}(p)=\frac1{p_w(p)},\quad
 b_{0,\infty}(p)=\frac{p^2}{1-p}.
\]
Let $s\ge1$ be fixed, let $j\in\{1,2\}$, and let $g_N$ be any uniformly bounded,
equicontinuous deterministic sequence on the common compact score
range. The suprema over $y$ below range over the compact target
neighborhoods. With the stated definitions on exceptional samples, the
following conclusions hold uniformly along bounded deterministic local
sequences, with a finite constant $C_s$ for each bound on their directions:
\[
\begin{gathered}
 D_{N,w}:=\frac1{\sqrt N}\sum_{i:W_i=1-w}\frac1M
                 \sum_{j\in J_M(i,\theta_N)}|P_{jN}-P_{iN}|=o_p(1),\\
 \sup_y\frac1{\sqrt N}\sum_{i:W_i=1-w}\frac1M
   \sum_{j\in J_M(i,\theta_N)}
   |m_{w,\theta_N}(y,P_{jN})-m_{w,\theta_N}(y,P_{iN})|=o_p(1),\\
 \sup_i\E_{\theta_N}(1+K_i/M)^s\le C_s,\qquad
   \frac1N\sum_i(1+K_i/M)^s=O_p(1),\\
   \frac{\max_i(1+K_i/M)}{\sqrt N}=o_p(1).
\end{gathered}
\]
Moreover,
\[
 \frac1N\sum_i\ind{W_i=w}g_N(P_{iN})(K_i/M)^j
 -\E_{\theta_N}\!\left[
 p_w(P_{\theta_N})g_N(P_{\theta_N})\rho_w(P_{\theta_N})^j
 \right]=o_p(1),
\]
and
\[
\begin{aligned}
 &\frac1N\sum_i\ind{W_i=w}(1+K_i/M)^2g_N(P_{iN})
 -\E_{\theta_N}[a_{w,\infty}(P_{\theta_N})g_N(P_{\theta_N})]=o_p(1),\\
 &\frac1N\sum_i(1-W_i)(K_{T,i}/M)^2g_N(P_{iN})
 -\E_{\theta_N}[b_{0,\infty}(P_{\theta_N})g_N(P_{\theta_N})]=o_p(1).
\end{aligned}
\]
\end{lemma}

Lemmas~\ref{lem:main-local-inversion} and~\ref{lem:main-local-score}
apply with Assumption~\ref{ass:divergingM} in place of
Assumption~\ref{ass:pscore}. Assumptions~\ref{ass:cdf_smooth}--\ref{ass:local_ps}
supply the conditional-moment limits, inversion, and QTT target
derivative. Rounded substitution is then provided by
Lemma~\ref{lem:main-rounded-transfer}.

\begin{proof}[Proof of Theorem~\ref{thm:divergingM_qte_qtt}]
Fix a bounded deterministic local sequence with $h_N\to h$.
Lemma~\ref{lem:main-diverging-geometry}, applied at the actual sequence
$M_N$, gives negligible matching discrepancies and the maximal-weight
bound for conditional Lindeberg. Assumption~\ref{ass:local_ps}(iii)
identifies the limiting conditional moments. For $A=Q,T$, let
$q_w^Q=q_{w\tau}$, $q_w^T=q_{w\tau\mid W=1}$, with outcome density values at the corresponding quantiles
$f_w^Q,f_w^T$, and set
\[
 \ell_A(P)=\frac{m_0(q_0^A,P)-\tau}{f_0^A}
            -\frac{m_1(q_1^A,P)-\tau}{f_1^A}.
\]
The CDF decomposition and inversion used in
Proposition~\ref{prop:true_score_qte_qtt}, now with the probability limits for quadratic matching-frequency averages when the number of matches grows, give
\[
\begin{aligned}
 V_{\tau,\infty}^*
 &=\E[\ell_Q(P)^2]
   +\E\left[\frac{v_1(q_1^Q,P)}{P(f_1^Q)^2}
             +\frac{v_0(q_0^Q,P)}{(1-P)(f_0^Q)^2}\right],\\
 V_{\tau\mid W=1,\infty}^*
 &=\frac1{\pi^2}\E\left[
 P\ell_T(P)^2+\frac{Pv_1(q_1^T,P)}{(f_1^T)^2}
       +\frac{P^2v_0(q_0^T,P)}{(1-P)(f_0^T)^2}\right].
\end{aligned}
\]
Here $\E\ell_Q(P)=0$ and $\E[P\ell_T(P)]=0$ by the quantile
definitions. These formulas give the stated replacements
$a_1\mapsto1/P$, $a_0\mapsto1/(1-P)$, and $b_0\mapsto P^2/(1-P)$.
The probability limits involving the first power of normalized matching frequencies preserve the CDF--score covariances in
Lemma~\ref{lem:main-local-score}. Applying the inverse-CDF coefficients
therefore gives the score covariance vectors
\[
\begin{aligned}
 b_Q&=-\frac{c_1(q_1^Q)}{f_1^Q}-\frac{c_0(q_0^Q)}{f_0^Q}=-c_\tau,\\
 b_T&=-\frac{\dot F_{1T}(q_1^T)}{f_1^T}
       +\frac{\dot F_{0T}(q_0^T)-\widetilde\eta_{0T}(q_0^T)}{f_0^T}
       =c_{\tau T}.
\end{aligned}
\]

Write $\Delta_A(\theta)$ for the target, $\widehat\Delta_{A,N}(\theta)$
for its $M_N$ estimator, and
$Z_{A,N}=\sqrt N\{\widehat\Delta_{A,N}(\theta_N)-\Delta_A(\theta_N)\}$.
Put $V_Q^*=V_{\tau,\infty}^*$ and $V_T^*=V_{\tau\mid W=1,\infty}^*$.
Under $P^{\theta_N}$, Lemmas~\ref{lem:main-local-inversion} and
\ref{lem:main-local-score} yield
\[
 (Z_{A,N},\mathcal S_N(\theta_N))\dto
 N\!\left(0,\begin{pmatrix}V_A^*&b_A'\\b_A&I\end{pmatrix}\right).
\]
The target derivatives are $d_Q=0$ and $d_T=d_{\tau T}$, by QTE
invariance and \eqref{eq:pa_qtt_quantile_derivative}--\eqref{eq:pa_qtt_target_drift}.
The change-of-law calculation in Theorems~\ref{thm:estimated_qte}
and~\ref{thm:estimated_qtt} therefore gives, under $P^{\theta^*}$,
\[
 \left(\sqrt N\{\widehat\Delta_{A,N}(\theta_N)-\Delta_A(\theta^*)\},H_N\right)
 \dto(Z_A+(d_A-b_A)'h,H),
\]
where $H_N=\sqrt N(\widehat\theta_N-\theta^*)$,
$\Var(Z_A)=V_A^*$, $\Var(H)=I^{-1}$, and
$\Cov(H,Z_A)=I^{-1}b_A$. Hence
\[
 R_A=Z_A-b_A'H\perp H,\qquad
 \Var(R_A)=V_A^*-b_A'I^{-1}b_A\ge0.
\]
First-step tightness and interiority make the event requiring a fixed substitute parameter negligible as in Theorem~\ref{thm:estimated_qte}.
Lemma~\ref{lem:main-rounded-transfer}, with $Kh=b_A'h$ and $Dh=d_A'h$,
gives the iterated limit $R_A+d_A'H$, of variance
$\Var(R_A)+d_A'I^{-1}d_A$. Thus
\[
\begin{aligned}
 V_{\tau,\infty,\mathrm{adj}}
 &=V_{\tau,\infty}^*-c_\tau'I^{-1}c_\tau\ge0,\\
 V_{\tau\mid W=1,\infty,\mathrm{adj}}
 &=V_{\tau\mid W=1,\infty}^*
   -c_{\tau T}'I^{-1}c_{\tau T}+d_{\tau T}'I^{-1}d_{\tau T}\ge0,
\end{aligned}
\]
which proves \eqref{eq:diverging_adjusted_main}. For positive $V$,
rescale by $\sqrt V$ and approximate half-line indicators by bounded
Lipschitz functions. Continuity of $\Phi$ gives, for every $z\in\R$,
\[
 \lim_{\delta\downarrow0}\limsup_{N\to\infty}
 \left|\Prb\left\{
 \frac{\sqrt N(\widehat\Delta_{N,M_N}^{(\delta)}-\Delta)}{\sqrt V}
       \le z\right\}-\Phi(z)\right|=0.
\]
\end{proof}

\subsection{Theorem~\ref{thm:divergingM_variance}: variance consistency with growing matches}
\label{oa:proof-diverging-variance}

The growing-match argument uses the quadratic expansions in
Lemma~\ref{lem:main-quadratic-matching} with the moments and probability limits of weighted averages of matching frequencies in Lemma~\ref{lem:main-diverging-geometry}.
Assumption~\ref{ass:diverging_var} retains the local-moment and density
conditions needed for Lemma~\ref{lem:main-variance-local-inputs}.
The quantile rate and substitution of the rounded estimator follow from
Lemmas~\ref{lem:main-local-inversion} and~\ref{lem:main-rounded-consistency},
with first-step tightness supplied by Lemma~\ref{lem:main-local-score}.

\begin{proof}[Proof of Theorem~\ref{thm:divergingM_variance}]
For a bounded deterministic local sequence, use the transform
\eqref{eq:var-ZQ-def} with $M=M_N$. Lemma~\ref{lem:main-diverging-geometry}
verifies the distance, moment, and maximal-weight premises of
Lemma~\ref{lem:main-quadratic-matching}. The variance-correction
identities in the proof of Proposition~\ref{prop:variance_consistency}
hold for every integer $M$, so its two oracle expansions apply to
the actual sequence $M_N$. Assumption~\ref{ass:local_ps}(iii) and
the same weighted $L_2$ bound identify the limits of moments under the local sampling law.
Using $h_A,s_w^{A2},\tau_Z^T$ defined there, the probability limits of weighted averages of matching frequencies with a growing number of matches give
\[
\begin{aligned}
 \widehat V_{Q,N}^{\mathrm{or}}
 &\pto\Var\{h_Q(P)\}
       +\E\left[\frac{s_1^{Q2}(P)}P+
                 \frac{s_0^{Q2}(P)}{1-P}\right]
       =V_{\tau,\infty}^*,\\
 \widehat V_{T,N}^{\mathrm{or}}
 &\pto\frac1{\pi^2}\E\left[
 P\{h_T(P)-\tau_Z^T\}^2+Ps_1^{T2}(P)
                       +\frac{P^2}{1-P}s_0^{T2}(P)\right]
       =V_{\tau\mid W=1,\infty}^*.
\end{aligned}
\]

Assumption~\ref{ass:diverging_var} supplies consistent densities for
the $M_N$ estimators, consistent information, and
$\log N=o(Q_N)$, $Q_N/N\to0$. The conclusion for a growing number of matches in
Lemma~\ref{lem:main-local-inversion} gives root-$N$ quantile rates,
while Lemma~\ref{lem:main-diverging-geometry} bounds every fixed
empirical moment of normalized matching frequencies. These verify the local-moment
and moving-threshold premises used in
Proposition~\ref{prop:variance_consistency}, giving
\[
 \widehat V_{\tau,\infty}^*-\widehat V_{Q,N}^{\mathrm{or}}=o_p(1),\qquad
 \widehat V_{\tau\mid W=1,\infty}^*
      -\widehat V_{T,N}^{\mathrm{or}}=o_p(1).
\]
The conditional-covariance and target-derivative identities in that
proof also apply under Assumption~\ref{ass:local_ps} and the conditions
of Assumption~\ref{ass:variance} retained by
Assumption~\ref{ass:diverging_var}.
Hence
\[
 (\widehat c_\tau,\widehat c_{\tau T},\widehat d_{\tau T},\widehat I^{-1})
 \pto(c_\tau,c_{\tau T},d_{\tau T},I_{\theta^*}^{-1}).
\]
Substitution in the adjusted variance formulas gives the local limits
\[
\begin{aligned}
 V_{\tau,\infty}^*-c_\tau'I_{\theta^*}^{-1}c_\tau
     &=V_{\tau,\infty,\mathrm{adj}},\\
 V_{\tau\mid W=1,\infty}^*
 -c_{\tau T}'I_{\theta^*}^{-1}c_{\tau T}
 +d_{\tau T}'I_{\theta^*}^{-1}d_{\tau T}
     &=V_{\tau\mid W=1,\infty,\mathrm{adj}}.
\end{aligned}
\]
Overlap and $M_N,Q_N=o(N)$ make samples with too few eligible observations negligible; the density and information limits make the remaining events requiring exceptional-sample definitions negligible. Lemma~\ref{lem:main-rounded-consistency} applies
to the sum of the absolute variance errors with their stated values on exceptional samples, using first-step
tightness from Lemma~\ref{lem:main-local-score}. For every fixed $\delta>0$,
\[
 \widehat V_{\tau,\infty,\mathrm{adj}}^{(\delta)}
       \pto V_{\tau,\infty,\mathrm{adj}},\qquad
 \widehat V_{\tau\mid W=1,\infty,\mathrm{adj}}^{(\delta)}
       \pto V_{\tau\mid W=1,\infty,\mathrm{adj}}.
\]
\end{proof}

\subsection{Corollary~\ref{cor:efficiency}: equality with the efficiency bounds}
\label{oa:proof-diverging-efficiency}

To compare the variances in Theorem~\ref{thm:divergingM_qte_qtt} with
the unrestricted bounds, use the influence functions of
\citet[Theorem~3]{Firpo2007}. Assumptions~\ref{ass:sampling} and
\ref{ass:quantile} identify the quantiles and give positive outcome density values at the target quantiles.
For the quantiles $q_w^A$ and densities $f_w^A$ under the original sampling law, $A=Q,T$, put
\[
 g_w^A(Y)=-\frac{\ind{Y\le q_w^A}-\tau}{f_w^A},\qquad
 \overline g_w^A(X)=\E[g_w^A(Y)\mid X,W=w].
\]
Suppressing their arguments, the influence functions are
\begin{align}
 \phi_Q&=\overline g_1^Q-\overline g_0^Q
   +\frac W P(g_1^Q-\overline g_1^Q)
   -\frac{1-W}{1-P}(g_0^Q-\overline g_0^Q),\label{eq:pd_firpo_qte_eif}\\
 \phi_T&=\frac W\pi(g_1^T-\overline g_1^T)
   -\frac{(1-W)P}{\pi(1-P)}(g_0^T-\overline g_0^T)
   +\frac W\pi(\overline g_1^T-\overline g_0^T),\label{eq:pd_firpo_qtt_eif}
\end{align}
with bounds $V_\tau^{\mathrm{eff}}=\E\phi_Q^2$ and
$V_{\tau\mid W=1}^{\mathrm{eff}}=\E\phi_T^2$.

\begin{proof}[Proof of Corollary~\ref{cor:efficiency}]
The quantile identities give $\E\overline g_w^Q=0$ and
$\E[P\overline g_w^T]=0$. Conditional centering given $(X,W)$
and the zero product of opposite-arm residuals yield
\[
\begin{aligned}
 V_\tau^{\mathrm{eff}}
 &=\Var(\overline g_1^Q-\overline g_0^Q)
   +\E\left[\frac{\Var(g_1^Q\mid X,W=1)}P+
             \frac{\Var(g_0^Q\mid X,W=0)}{1-P}\right],\\
 V_{\tau\mid W=1}^{\mathrm{eff}}
 &=\frac1{\pi^2}\E\left[
 P(\overline g_1^T-\overline g_0^T)^2
 +P\Var(g_1^T\mid X,W=1)
 +\frac{P^2}{1-P}\Var(g_0^T\mid X,W=0)\right].
\end{aligned}
\]
Under the stated restriction for target $A$, unconfoundedness gives
\[
 \overline g_w^A(X)=-\frac{m_w(q_w^A,P)-\tau}{f_w^A},\qquad
 \Var(g_w^A\mid X,W=w)=\frac{v_w(q_w^A,P)}{(f_w^A)^2}.
\]
Substitution yields the corresponding $V_{\tau,\infty}^*$ or
$V_{\tau\mid W=1,\infty}^*$ formula in
Theorem~\ref{thm:divergingM_qte_qtt}'s proof. Moreover,
\[
 \Cov\{X,\mu_w(q_w^A,X)\mid P\}
 =\Cov\{X,m_w(q_w^A,P)\mid P\}=0.
\]
For QTE, $c_1(q_1^Q)=c_0(q_0^Q)=c_\tau=0$, giving
$V_{\tau,\infty,\mathrm{adj}}=V_{\tau,\infty}^*=V_\tau^{\mathrm{eff}}$.
For QTT, $\widetilde\eta_{0T}(q_0^T)=0$ and $c_{\tau T}=d_{\tau T}$,
so the two information-matrix terms cancel:
\[
 V_{\tau\mid W=1,\infty,\mathrm{adj}}
 =V_{\tau\mid W=1,\infty}^*
 -d_{\tau T}'I^{-1}d_{\tau T}+d_{\tau T}'I^{-1}d_{\tau T}
 =V_{\tau\mid W=1}^{\mathrm{eff}}.
\]
\end{proof}

\section{Proofs of the uniform-inference results}\label{app:main-uniform}

As in Section~\ref{sec:uniform}, $r=M$ denotes a fixed number $M_r=M$ of matches
and $r=\infty$ denotes a growing number $M_r=M_N$ of matches. Superscripts $r$
specify the matching regime. The CDF index $A=Q,T$ distinguishes
the full and treated populations; the corresponding effect index
$a=\Delta,T$ distinguishes QTE and QTT. Uniform norms are over the
displayed outcome or quantile index set.

\subsection{Theorem~\ref{thm:uniform_qte_qtt}: uniform process limits}
\label{oa:proof-uniform-processes}

The scalar matching bounds in Lemmas~\ref{lem:main-matching-cdf}
and~\ref{lem:main-diverging-geometry} control the CDF remainders
for fixed and growing numbers of matches. The following result combines
these bounds with indicator-process equicontinuity to obtain the
joint CDF--score limit. Its proof appears in
\hyperref[OA-oa:proof-main-functional-cdf]{Supplemental Appendix~\ref*{OA-oa:matched-cdf-fclt}}.

\begin{lemma}[Local functional limits for matching CDFs]
\label{lem:main-functional-cdf}
Fix $A\in\{Q,T\}$ and $r\in\{M,\infty\}$. Suppose
Assumptions~\ref{ass:sampling}, \ref{ass:cdf_smooth},
\ref{ass:parametric_ps}, and~\ref{ass:uniform} hold. Require
Assumption~\ref{ass:local_ps}(i)--(iii) for $A=Q$ and
Assumption~\ref{ass:local_ps}(i)--(iv) for $A=T$, together with
Assumption~\ref{ass:pscore} for $r=M$ or
Assumption~\ref{ass:divergingM} for $r=\infty$.
Let $\theta_N=\theta^*+h_N/\sqrt N$, with $h_N$ a bounded deterministic
sequence, and evaluate matching at $\theta_N$ under $P^{\theta_N}$.
The outcome set $\mathcal Y$ in Assumption~\ref{ass:local_ps} contains
compact neighborhoods of all four quantile ranges on $\mathcal T$.
For $w=0,1$, define
\[
\begin{aligned}
 \mathbb G_{wN}^{r,Q}(y)
   &=\sqrt N\{\widehat F_{wN}^{r}(y;\theta_N)-F_w(y)\},\\
 \mathbb G_{wN}^{r,T}(y)
   &=\sqrt N\{\widehat F_{w\mid W=1,N}^{r}(y;\theta_N)
                            -F_{w\mid W=1,\theta_N}(y)\}.
\end{aligned}
\]
Then, in joint outer bounded-Lipschitz distance with asymptotic
measurability, uniformly over local directions in each compact subset
of $\R^k$,
\[
 (\mathbb G_{0N}^{r,A},\mathbb G_{1N}^{r,A},\mathcal S_N(\theta_N))
 \rightsquigarrow(\mathbb G_0^{r,A},\mathbb G_1^{r,A},S)
 \quad\text{in }\ell^\infty(\mathcal Y)^2\times\R^k.
\]
The limit is centered Gaussian with {continuous paths in the outcome index} and
$S\sim N(0,I_{\theta^*})$. Its CDF covariance functions are
$\Gamma_{wv}^r$ for $A=Q$ and $\Omega_{wv}^r$ for $A=T$, as defined
in Section~\ref{sec:uniform}; its CDF--score covariances are
\[
\begin{aligned}
 \Cov\{S,\mathbb G_1^{r,Q}(y)\}&=c_1(y),&
 \Cov\{S,\mathbb G_0^{r,Q}(y)\}&=-c_0(y),\\
 \Cov\{S,\mathbb G_1^{r,T}(y)\}&=\dot F_{1T}(y),&
 \Cov\{S,\mathbb G_0^{r,T}(y)\}
     &=\dot F_{0T}(y)-\widetilde\eta_{0T}(y).
\end{aligned}
\]
\end{lemma}

Assumptions~\ref{ass:quantile} and~\ref{ass:uniform} provide the
positive density bounds needed to pass from CDFs to quantiles.
The following inverse derivative covers CDFs with jumps and retains
joint convergence with the score. Its proof appears in
\hyperref[OA-oa:proof-main-uniform-inverse]{Supplemental Appendix~\ref*{OA-oa:uniform-inverse}}.

\begin{lemma}[Uniform derivative of quantile inversion]
\label{lem:main-uniform-inverse}
Let $G$ be a CDF and let the interior of a compact interval $\mathcal Y$
contain $q_\tau=G^{-1}(\tau)$ for every $\tau\in\mathcal T$.
Suppose $G$ is continuously differentiable near $\mathcal Y$, with
$g=G'$ bounded above and away from zero along the quantile curve.
Write $C(\mathcal Y)$ for the continuous real functions on $\mathcal Y$
and $\|u\|_{\mathcal Y}=\sup_{y\in\mathcal Y}|u(y)|$.
In the deterministic setting, let $G_N$ be CDFs, $t_N\downarrow0$,
and $h\in C(\mathcal Y)$ satisfy
$\|(G_N-G)/t_N-h\|_{\mathcal Y}\to0$.
For the stochastic assertion, let $\widehat G_N$ be random CDFs
and $V_N\in\R^d$ a statistic of fixed dimension such that
\[
 (\sqrt N(\widehat G_N-G),V_N)
 \rightsquigarrow(\mathbb G,V)
 \quad\text{in }\ell^\infty(\mathcal Y)\times\R^d,
\]
where $\mathbb G$ has continuous paths.
Then the deterministic inverse expansion is
\[
 \sup_{\tau\in\mathcal T}
 \left|\frac{G_N^{-1}(\tau)-q_\tau}{t_N}
                  +\frac{h(q_\tau)}{g(q_\tau)}\right|\to0,
\]
and the stochastic inverse limit is
\[
 (\sqrt N(\widehat G_N^{-1}-G^{-1}),V_N)
 \rightsquigarrow(-\mathbb G(q_\cdot)/g(q_\cdot),V)
 \quad\text{in }\ell^\infty(\mathcal T)\times\R^d.
\]
\end{lemma}

Lemmas~\ref{lem:main-local-score} and~\ref{lem:main-rounded-transfer}
provide the likelihood change of law and substitution of the rounded
first-step estimate, respectively.

\begin{proof}[Proof of Theorem~\ref{thm:uniform_qte_qtt}]
Fix $r$ and $\theta_N=\theta^*+h_N/\sqrt N$, with deterministic
$h_N\to h$. Assumptions~\ref{ass:sampling}, \ref{ass:cdf_smooth},
\ref{ass:parametric_ps}, \ref{ass:local_ps}(i)--(iii), and
\ref{ass:uniform} give Lemma~\ref{lem:main-functional-cdf},
with Assumption~\ref{ass:pscore} for fixed $M$ or
\ref{ass:divergingM} for growing $M_N$; QTT also uses
\ref{ass:local_ps}(iv). Assumptions~\ref{ass:quantile} and
\ref{ass:uniform} verify Lemma~\ref{lem:main-uniform-inverse}.

For QTT and $w=0,1$, the uniform differentiability in
Assumptions~\ref{ass:local_ps}(iv) and~\ref{ass:uniform} gives
\[
\begin{aligned}
 \sqrt N\{F_{w\mid W=1,\theta_N}(y)-F_{w\mid W=1}(y)\}
 &=\dot F_{wT}(y)'h_N+o(1),\\
 \sqrt N\{q_{w\tau\mid W=1}(\theta_N)-q_{w\tau\mid W=1}\}
 &=-\frac{\dot F_{wT}(q_{w\tau\mid W=1})'h_N}
                 {f_{w\mid W=1}^Y(q_{w\tau\mid W=1})}+o(1).
\end{aligned}
\]
Applying the inverse derivative at the base CDF and subtracting
the second line cancels the deterministic change in the target:
\[
 \sqrt N\{\widehat q_{w\tau\mid W=1}^{r}(\theta_N)
                         -q_{w\tau\mid W=1}(\theta_N)\}
 =-\frac{\mathbb G_{wN}^{r,T}(q_{w\tau\mid W=1})}
               {f_{w\mid W=1}^Y(q_{w\tau\mid W=1})}+o_p(1)
\]
uniformly on $\mathcal T$. For QTE the CDF and quantile targets
are invariant. Thus, writing $\Delta_\Delta(\tau;\theta)=\Delta_\tau$
and $\Delta_T(\tau;\theta)=\Delta_{\tau\mid W=1}(\theta)$, under
$P^{\theta_N}$,
\[
\begin{aligned}
 \mathbb U_{aN}^r
 &:=\sqrt N\{\widehat\Delta_a^r(\cdot;\theta_N)
                                -\Delta_a(\cdot;\theta_N)\},\\
 (\mathbb U_{aN}^r,\mathcal S_N(\theta_N))
 &\rightsquigarrow(\mathbb Z_{a,0}^r,S),\qquad a=\Delta,T,
\end{aligned}
\]
where
\[
\begin{aligned}
 \mathbb Z_{\Delta,0}^r(\tau)
 &=-\frac{\mathbb G_1^{r,Q}(q_{1\tau})}{f_1^Y(q_{1\tau})}
   +\frac{\mathbb G_0^{r,Q}(q_{0\tau})}{f_0^Y(q_{0\tau})},\\
 \mathbb Z_{T,0}^r(\tau)
 &=-\frac{\mathbb G_1^{r,T}(q_{1\tau\mid W=1})}
              {f_{1\mid W=1}^Y(q_{1\tau\mid W=1})}
   +\frac{\mathbb G_0^{r,T}(q_{0\tau\mid W=1})}
              {f_{0\mid W=1}^Y(q_{0\tau\mid W=1})}.
\end{aligned}
\]
Their covariance functions are
\eqref{eq:uniform-qte-kernel-main}--\eqref{eq:uniform-qtt-kernel-main}.
The CDF--score covariances in Lemma~\ref{lem:main-functional-cdf}
give
\[
 \Cov\{S,\mathbb Z_{a,0}^r(\tau)\}=b_a(\tau),\qquad
 b_\Delta(\tau)=-c_\tau,\quad b_T(\tau)=c_{\tau T}.
\]
Put $d_\Delta(\tau)=0$ and $d_T(\tau)=d_{\tau T}$.
The uniform target expansion is
$\sqrt N\{\Delta_a(\cdot;\theta_N)-\Delta_a\}
=d_a(\cdot)'h_N+o(1)$.

Let $I=I_{\theta^*}$ and $H_N=\sqrt N(\widehat\theta_N-\theta^*)$.
Lemma~\ref{lem:main-local-score} gives
$H_N=h_N+I^{-1}\mathcal S_N(\theta_N)+o_p(1)$ and convergence
of the sample likelihood ratio from $P^{\theta_N}$ to $P^{\theta^*}$
to $L=\exp(-h'S-h'Ih/2)$. The sample ratios and $L$
have mean one, so uniform integrability justifies the change of law
by truncation, for both outer and inner expectations.
Likelihood-ratio reweighting of the Gaussian limit shifts the process mean by $-b_a(\cdot)'h$
and the score mean by $-Ih$. Hence, under $P^{\theta^*}$,
\[
\begin{aligned}
 \mathbb T_{aN}^r(h_N)
 &:=\sqrt N\{\widehat\Delta_a^r(\cdot;\theta_N)-\Delta_a\},\\
 (\mathbb T_{aN}^r(h_N),H_N)
 &\rightsquigarrow
       (\mathbb Z_{a,0}^r+\{d_a-b_a\}'h,H),
       \qquad H\sim N(0,I^{-1}),
\end{aligned}
\]
with $\Cov\{\mathbb Z_{a,0}^r(\tau),H\}=b_a(\tau)'I^{-1}$.
Therefore $\mathbb E_a^r:=\mathbb Z_{a,0}^r-b_a(\cdot)'H$
is independent of $H$ by joint Gaussianity, and
\[
 \Cov\{\mathbb E_a^r(\tau),\mathbb E_a^r(\tau')\}
 =K_a^r(\tau,\tau')-b_a(\tau)'I^{-1}b_a(\tau').
\]
Mean-square continuity of the Gaussian quantile limits makes $b_a$
continuous; Assumption~\ref{ass:uniform} gives continuity of $d_a$.
They are bounded on compact $\mathcal T$, so
$\mathcal K_a h=b_a(\cdot)'h$ and
$\mathcal D_a h=d_a(\cdot)'h$ are bounded linear maps.
First-step tightness and interiority in
Assumption~\ref{ass:parametric_ps} give the identity for the shifted rounding grid
outside an event of probability $o(1)$, common to every $\tau$,
as in the proof of Theorem~\ref{thm:estimated_qte}.
Lemma~\ref{lem:main-rounded-transfer} now gives the centered,
continuous, tight Borel Gaussian limit
$\mathbb Z_a^r=\mathbb E_a^r+d_a(\cdot)'H$ and the bound
\[
 \limsup_{N\to\infty}
 d_{\mathrm{BL}}^*(\mathbb Z_{a,N,\delta}^r,\mathbb Z_a^r)
 \le \frac{\sqrt k\,\delta}{2}
             \sup_{\tau\in\mathcal T}\|d_a(\tau)-b_a(\tau)\|,
\]
with the same bound for inner expectations.
Independence of $\mathbb E_a^r$ and $H$ yields
\[
\begin{aligned}
 \Cov\{\mathbb Z_\Delta^r(\tau),\mathbb Z_\Delta^r(\tau')\}
 &=K_\Delta^r(\tau,\tau')-c_\tau'I^{-1}c_{\tau'},\\
 \Cov\{\mathbb Z_T^r(\tau),\mathbb Z_T^r(\tau')\}
 &=K_T^r(\tau,\tau')-c_{\tau T}'I^{-1}c_{\tau'T}
                         +d_{\tau T}'I^{-1}d_{\tau'T}.
\end{aligned}
\]
These are the claimed adjusted covariance functions. Letting $\delta\downarrow0$
in the rounding bound establishes the stated iterated process limit.
\end{proof}

\subsection{Theorem~\ref{thm:feasible_uniform_bands}: simultaneous confidence bands}
\label{oa:proof-uniform-bands}

{
Conditional on the sample, the multiplier process is Gaussian.
At each fixed rounding constant, the uniform covariance convergence condition in
Assumption~\ref{ass:uniform_feasible}(i) gives finite-dimensional
convergence, and the conditional oscillation condition in part~(ii)
gives tightness. These are the direct approximation inputs in the
next lemma. Its proof appears in
\hyperref[OA-oa:proof-main-multiplier-process]{Supplemental Appendix~\ref*{OA-oa:uniform-multiplier-clt}}.
}

\begin{lemma}[Conditional Gaussian multiplier approximation]
\label{lem:main-multiplier-process}
Suppose the conditions of Theorem~\ref{thm:uniform_qte_qtt} and
Assumption~\ref{ass:uniform_feasible}(i)--(ii) hold. Fix
$\delta>0$, $a\in\{\Delta,T\}$, and $r\in\{M,\infty\}$.
Let $\mathrm{BL}_1$ be the class of functions on
$\ell^\infty(\mathcal T)$ bounded by one with Lipschitz constant
at most one, let $\E_\xi$ denote expectation conditional on the sample,
and let $\mathbb Z_a^r$ be the Gaussian limit in
Theorem~\ref{thm:uniform_qte_qtt}. Then, under $P^{\theta^*}$,
\[
 \sup_{g\in\mathrm{BL}_1}
 \left|\E_\xi g(\widehat{\mathbb Z}_a^{*,r})
                       -\E g(\mathbb Z_a^r)\right|=o_p(1)
 \quad\text{in outer probability}.
\]
\end{lemma}

\begin{proof}[Proof of Theorem~\ref{thm:feasible_uniform_bands}]
Fix $a,r$ and abbreviate
$\widehat s=\widehat s_a^r$,
$\widehat{\mathbb Z}^{*}=\widehat{\mathbb Z}_a^{*,r}$, and
$\widehat c=\widehat c_{a,1-\alpha}^r$.
Let $s(\tau)^2=K_{a,\mathrm{adj}}^r(\tau,\tau)$ and let $G$ be the
CDF of $T_{\mathrm{sup}}=\sup_{\tau\in\mathcal T}
|\mathbb Z_a^r(\tau)/s(\tau)|$, with $c=G^{-1}(1-\alpha)$.
Subscripts $\xi$ refer to the multiplier law conditional on the sample.

At each fixed $\delta$, Assumption~\ref{ass:uniform_feasible}(i),(iii)
gives uniform convergence of the covariance diagonal to $s^2$ and
$\inf_\tau s(\tau)>0$. The lower bound is then inactive with probability
tending to one, and the probability of using the zero values prescribed on exceptional samples tends to zero.
Consequently,
\[
 \|\widehat s-s\|_\infty+
 \|1/\widehat s-1/s\|_\infty=o_p(1).
\]
Lemma~\ref{lem:main-multiplier-process} gives conditional tightness.
For $\widehat S^*=\sup_\tau
|\widehat{\mathbb Z}^{*}(\tau)/\widehat s(\tau)|$,
\[
\begin{multlined}
 \left|\widehat S^*-\sup_\tau
          |\widehat{\mathbb Z}^{*}(\tau)/s(\tau)|\right|\\
 \le\|\widehat{\mathbb Z}^{*}\|_\infty
             \|1/\widehat s-1/s\|_\infty=o_{P_\xi}(1)
\end{multlined}
\]
in outer probability. Conditional convergence and continuity of the
supremum map give $\widehat S^*\rightsquigarrow_\xi T_{\mathrm{sup}}$
in probability. The estimated observation contributions are step functions on a finite common partition
(Supplemental Appendix~\ref{OA-oa:uniform-arrays}). Including interval and
endpoint values makes $\widehat S^*$ and its conditional quantile measurable. For continuity points $t_-<c<t_+$ arbitrarily
close to $c$, Assumption~\ref{ass:uniform_feasible}(iii) gives
\[
 G(t_-)<1-\alpha<G(t_+),\qquad
 \Prb(t_-<\widehat c\le t_+)\longrightarrow1.
\]
Consequently $\widehat c\pto c$ at each fixed $\delta$, and
continuity at the lower quantile gives $G(c)=1-\alpha$.

For the sampling process, Theorem~\ref{thm:uniform_qte_qtt} gives
iterated tightness. For $R,\varepsilon>0$,
\[
\begin{aligned}
 &\Prb^*\{\|\mathbb Z_{a,N,\delta}^r\|_\infty
          \|1/\widehat s-1/s\|_\infty>\varepsilon\}\\
 &\quad\le\Prb^*\{\|\mathbb Z_{a,N,\delta}^r\|_\infty>R\}
   +\Prb^*\{\|1/\widehat s-1/s\|_\infty>\varepsilon/R\}.
\end{aligned}
\]
Take $N\to\infty$, then $\delta\downarrow0$, and then $R\to\infty$.
The product vanishes. Consequently, the statistic
\[
 S_{N,\delta}:=\sup_{\tau\in\mathcal T}
 |\mathbb Z_{a,N,\delta}^r(\tau)/\widehat s(\tau)|
\]
converges to $T_{\mathrm{sup}}$ in the iterated outer and inner
bounded-Lipschitz sense.

The band covers the entire curve on the event
$\mathcal C_{N,\delta}=\{S_{N,\delta}\le\widehat c\}$.
Writing $\Prb_*(A)=1-\Prb^*(A^c)$, for $\varepsilon>0$,
\[
\begin{aligned}
 \Prb_*(S_{N,\delta}\le c-\varepsilon)
       -\Prb(|\widehat c-c|>\varepsilon)
       &\le\Prb_*(\mathcal C_{N,\delta}),\\
 \Prb^*(\mathcal C_{N,\delta})
       &\le\Prb^*(S_{N,\delta}\le c+\varepsilon)
                         +\Prb(|\widehat c-c|>\varepsilon).
\end{aligned}
\]
Take the iterated sampling limits and then let $\varepsilon\downarrow0$
through continuity points $c\pm\varepsilon$ of $G$.
Since $G(c)=1-\alpha$ and inner probability is bounded by outer
probability, both coverage limits follow:
\[
\begin{aligned}
 \lim_{\delta\downarrow0}\limsup_{N\to\infty}
   |\Prb^*(\mathcal C_{N,\delta})-(1-\alpha)|&=0,\\
 \lim_{\delta\downarrow0}\limsup_{N\to\infty}
   |\Prb_*(\mathcal C_{N,\delta})-(1-\alpha)|&=0.
\end{aligned}
\]
\end{proof}

\clearpage

\phantomsection
\section*{Supplemental Appendix}
\addcontentsline{toc}{section}{Supplemental Appendix}
\small

This appendix supplies the technical lemmas and numerical details supporting
the main paper. The principal distributional, variance, and uniform-inference
proofs appear in the main paper's mathematical appendix. Here, Sections
\ref{OA-app:proofs}--\ref{OA-app:estimated_qte} establish the common matching,
inverse-CDF, and local-experiment results; Sections
\ref{OA-app:variance}--\ref{OA-app:divergingM} treat estimation of conditional moments and outcome densities, and growing
matching neighborhoods; Section \ref{OA-app:uniform} supplies the functional and
multiplier arguments. Section \ref{OA-oa:numerical} records simulation designs,
additional numerical results, and empirical diagnostics.

\setcounter{section}{0}
\setcounter{assumption}{0}
\setcounter{theorem}{0}
\setcounter{proposition}{0}
\setcounter{corollary}{0}
\setcounter{remark}{0}
\setcounter{table}{0}
\setcounter{figure}{0}
\setcounter{lemma}{0}
\setcounter{equation}{0}
\renewcommand{\theHsection}{supp.\arabic{section}}
\renewcommand{\theHassumption}{supp.\arabic{assumption}}
\renewcommand{\theHtheorem}{supp.\arabic{theorem}}
\renewcommand{\theHproposition}{supp.\arabic{proposition}}
\renewcommand{\theHcorollary}{supp.\arabic{corollary}}
\renewcommand{\theHremark}{supp.\arabic{remark}}
\renewcommand{\theHtable}{supp.\arabic{table}}
\renewcommand{\theHfigure}{supp.\arabic{figure}}
\renewcommand{\theHsubsection}{\theHsection.\arabic{subsection}}
\renewcommand{\theHsubsubsection}{\theHsubsection.\arabic{subsubsection}}
\renewcommand{\theHequation}{\theHsection.\arabic{equation}}
\renewcommand{\theHlemma}{\theHsection.\arabic{lemma}}
\renewcommand{\thesection}{OA.\Alph{section}}
\renewcommand{\thesubsection}{\thesection.\arabic{subsection}}
\renewcommand{\theequation}{\thesection.\arabic{equation}}
\renewcommand{\theassumption}{OA.\arabic{assumption}}
\renewcommand{\thetheorem}{OA.\arabic{theorem}}
\renewcommand{\theproposition}{OA.\arabic{proposition}}
\renewcommand{\thecorollary}{OA.\arabic{corollary}}
\renewcommand{\theremark}{OA.\arabic{remark}}
\renewcommand{\thetable}{OA.\arabic{table}}
\renewcommand{\thefigure}{OA.\arabic{figure}}

\section{Matching geometry and local CDF inversion}\label{OA-app:proofs}\label{OA-oa:matching-details}

The scalar matching bounds control score differences between observations and
their matches, and the weights induced by using observations more than once. Together with local CDF
inversion, they give main Lemmas~\ref{lem:main-matching-cdf}
and~\ref{lem:main-local-inversion}, used in the proof of
Proposition~\ref{prop:true_score_qte_qtt}.
Write $P=p(X)$, $\pi=\Prb(W=1)$, and $N_w=\sum_i\ind{W_i=w}$.
The sets of matches $J_M(i)$ and matching frequencies $K_M(i),K_{M,T}(i)$ follow
the tie rule and definitions for samples with too few observations in main
Section~\ref{sec:true_score_benchmark}. A matching frequency counts the number of times an observation is selected as a match; it differs from the number of matches selected for each observation. If $L_N=o(N)$ is the largest required
neighborhood size (including an extra observation when the observation at which the estimate is evaluated is
excluded), overlap gives $\Prb\{\min(N_0,N_1)<L_N\}\le C e^{-cN}$,
uniformly on compact local parameter sets, for constants $C,c>0$.
Exact matching identities below hold on the complementary event;
auxiliary arrays are set to zero on exceptional samples. The letter $C$
denotes a finite bound whose value may change between displays.

\subsection{Scalar matching geometry}\label{OA-oa:scalar-matching}

\begin{lemma}[Consequences of scalar propensity-score matching geometry]\label{OA-lem:matching_geometry}
Under main Assumptions \ref{ass:sampling}--\ref{ass:pscore},
write $p_w(p)=p^w(1-p)^{1-w}$ and $\rho_w(p)=p_{1-w}(p)/p_w(p)$.
Let $a_w,b_0$ be the coefficients in main Section~\ref{sec:true_score_benchmark}.
For each bounded continuous $g$ and $w=0,1$:
\begin{enumerate}[label=(\roman*)]
\item $N^{-1/2}\sum_{i:W_i=1-w}M^{-1}
       \sum_{j\in J_M(i)}|P_j-P_i|=o_p(1)$.
\item $\sup_{N,i}\E[K_M(i)^r\mid W_i=w]<\infty$ for every fixed
integer $r\ge1$. Consequently,
$N^{-1}\sum_i(1+K_M(i)/M)^r=O_p(1)$ and
$\max_i(1+K_M(i)/M)/\sqrt N=o_p(1)$.
\item The full-population limits of matching-weight averages are
\[
\begin{aligned}
 N^{-1}\sum_i\ind{W_i=w}\frac{K_M(i)}M g(P_i)
     &\pto\E[g(P)p_w(P)\rho_w(P)],\\
 N^{-1}\sum_i\ind{W_i=w}(1+K_M(i)/M)^2g(P_i)
     &\pto\E[g(P)a_w(P)].
\end{aligned}
\]
\item The corresponding limit for the counterfactual treated-population weights is
\[
 N^{-1}\sum_i(1-W_i)(K_{M,T}(i)/M)^2g(P_i)
     \pto\E[g(P)b_0(P)],
\]
\end{enumerate}
\end{lemma}

\begin{proof}
Let $g_P$ be the marginal score density and $g_w$ its arm-conditional
density. Bayes' rule gives
\begin{equation}
 g_1(p)=p g_P(p)/\pi,\qquad
 g_0(p)=(1-p)g_P(p)/(1-\pi).
 \label{OA-eq:proof_A1_conditional_density}
\end{equation}
The ratios extend continuously over the common interval support:
\begin{equation}
 \frac{g_1(p)}{g_0(p)}
 =\frac p{1-p}\frac{1-\pi}{\pi},\qquad
 \frac{g_0(p)}{g_1(p)}
 =\frac{1-p}p\frac{\pi}{1-\pi}.
 \label{OA-eq:proof_A1_density_ratios}
\end{equation}
Overlap bounds both ratios above and away from zero. Together with the
continuous score density in Assumption~\ref{ass:pscore}, these
bounds verify the scalar-density conditions of Lemma~S.11 in the
supplementary material to \citet{AbadieImbens2016}.
The distance and moment bounds can be established directly under the
same conditions.

\emph{Distances.}
Condition on $(N_0,N_1)=(n_0,n_1)$ with $n_w\ge M$.
First draw an additional independent observation from the same treatment group as the candidate matches. Pool this observation
with the $n_w$ candidates, and write their ordered scores as
$U_{(1)}<\cdots<U_{(n_w+1)}$. If the additional observation has rank $r$, its
$M$th-neighbor distance is bounded by
\[
 U_{(\min(n_w+1,r+M))}-U_{(\max(1,r-M))}.
\]
Conditional on the ordered scores, exchangeability makes its rank
uniform on $\{1,\ldots,n_w+1\}$. In the sum over these ranks, each
successive spacing is counted at most $2M$ times. Hence the expected
$M$th-neighbor distance is at most $2M L/(n_w+1)$, where
$L=\overline p-\underline p$. The score density in the opposite treatment group is bounded
by a constant times the density in the matching group, so integration transfers
this bound to an observation from the opposite group. Its average distance to the $M$
selected matches is no larger than its $M$th-neighbor distance. Writing $D_{Nw}$
for the expression in (i) therefore gives
\begin{equation}
 \E[D_{Nw}\mid N_0,N_1]
 \le \frac{C M N_{1-w}}{\sqrt N\,(N_w+1)}.
 \label{OA-eq:proof_A1_D_cond_bound}
\end{equation}
On $\min(N_0,N_1)\ge cN$, this is $O(N^{-1/2})$ for fixed $M$.
The complement has exponentially small probability under overlap;
the distance statistic, defined to be zero when matching is unavailable, is bounded by $L\sqrt N$. Thus
$\E D_{Nw}=o(1)$, proving (i).

\emph{Moments of matching frequencies.}
When both groups contain enough observations for matching, conditional on the scores of the candidate matches and all treatment
labels, an observation's matching frequency is binomial with $N_{1-w}$ trials and probability $A_i$ that an independent observation from the opposite group selects it as a match. This is its catchment
probability. Observations selecting the candidate of rank $r$ have scores between
the candidates of ranks $r-M$ and $r+M$, with support endpoints used
when a rank is outside the sample. Bounded density ratios and the
probability integral transform bound $A_i$ by a constant times a sum
of at most $2M$ adjacent uniform spacings. For every fixed integer
$j\ge1$, their moments give
$\E[A_i^j\mid N_0,N_1,W_i=w]\le C_j(N_w+1)^{-j}$.
The binomial factorial-moment formula yields
\[
 \E[K_M(i)^r\mid N_0,N_1,W_i=w]
 \le C_r\sum_{j=1}^r\{N_{1-w}/(N_w+1)\}^j.
\]
On the event that both arms have size at least $cN$, this bound is
constant. On its exponentially unlikely complement, $K_M(i)\le N$
suffices. This proves the uniform moments in (ii), and Markov's
inequality gives the empirical-moment bound. For $r>2$,
\[
 \Prb\{\max_i(1+K_M(i)/M)>\varepsilon\sqrt N\}
 \le C_r\varepsilon^{-r}N^{1-r/2}\longrightarrow0.
\]

For completeness, the first two limits of averages involving matching frequencies underlying (iii) are
\begin{align}
 \frac1{N_w}\sum_{i:W_i=w}g(P_i)\frac{K_M(i)}M
 &\pto\E[g(P)\rho_w(P)\mid W=w],
 \label{OA-eq:proof_A1_count_first}\\
 \frac1{N_w}\sum_{i:W_i=w}g(P_i)\left(\frac{K_M(i)}M\right)^2
 &\pto\E\left[g(P)
 \left\{\frac{\rho_w(P)}M+\frac{2M+1}{2M}\rho_w(P)^2\right\}
 \,\middle|\,W=w\right],
 \label{OA-eq:proof_A1_count_second}
\end{align}
where
\[
 \rho_1(p)=(1-p)/p,\qquad \rho_0(p)=p/(1-p).
\]
These limits of weighted averages also appear in Lemma~S.11(i)--(ii), Section~S.1
(p.~21), of the supplementary material to \citet{AbadieImbens2016}.
We establish them here for the present score model.

Condition on the group sizes $n=N_w$ and $m=N_{1-w}$. Select an observation in group $w$
by its index $i$, condition on its score $P_i=p$, and
let $R_i$ be its random rank among the ordered scores in that group
$P_{(1)}<\cdots<P_{(n)}$. For $M<R_i\le n-M$, the probability
that an independent observation in the opposite group selects observation $i$ as a match is
\[
 A_i=\int_{(P_{(R_i-M)}+p)/2}^{(p+P_{(R_i+M)})/2}
                  g_{1-w}(u)\,\dd u.
\]
At an interior point with $g_w(p)>0$, the interior-rank event has
probability tending to one, and the two adjacent gaps between ordered scores satisfy
\[
 \bigl(ng_w(p)\{p-P_{(R_i-M)}\},\,
       ng_w(p)\{P_{(R_i+M)}-p\}\bigr)
 \dto (G_-,G_+),
\]
where $G_-$ and $G_+$ are independent gamma variables with shape $M$
and rate one. To see this, count the scores of candidate matches in disjoint left and
right intervals of lengths $t/(ng_w(p))$. Their multinomial cell
probabilities are $t/n+o(n^{-1})$, giving independent Poisson count
limits and hence the displayed limits for the $M$th distances.
Continuity of both densities and the treatment-share law of large
numbers then give
\[
 mA_i\dto\rho_w(p)U,\qquad
 U=(G_-+G_+)/2,\qquad
 \E U=M,\quad \E U^2=M(2M+1)/2.
\]
Conditional on the observations in group $w$, $K_M(i)$ is binomial with parameters
$(m,A_i)$. Its limit, conditional on $(p,U)$, is therefore Poisson
with mean $\rho_w(p)U$. After averaging over $U$, the first two moments of this limit
conditional on $p$, divided by $M$ and $M^2$, are
\[
 \rho_w(p),\qquad
 \frac{\rho_w(p)}M+\frac{2M+1}{2M}\rho_w(p)^2.
\]
An observation in group $w$ has $g_w(P_i)>0$ and an interior score with probability one.
Thus this argument identifies the joint limit of its score and matching frequency without a positive lower bound on $g_w$. The higher-moment
bounds in part~(ii) give uniform integrability, including for bounded
signed $g$. Consequently the expectations of
\[
 T_{N,s}=\frac1N\sum_i\ind{W_i=w}g(P_i)
                   \{K_M(i)/M\}^s,\qquad s=1,2,
\]
converge to $\Prb(W=w)$ times the respective right-hand sides of
\eqref{OA-eq:proof_A1_count_first}--\eqref{OA-eq:proof_A1_count_second}.

It remains to control fluctuations around those expectations.
Let $T_{N,s}^{(j)}$ and $K_i^{(j)}$ denote the same statistics after
replacing observation $j$ by an independent copy. On the common
event that both samples have enough observations in each group, sets of matches can change for observation
$j$ and for observations matched to $j$ in either sample. Their number
is at most $1+K_j+K_j^{(j)}$, so
\[
 \sum_i|K_i-K_i^{(j)}|\le2M\{1+K_j+K_j^{(j)}\}.
\]
For $0<\varepsilon<1/4$, restrict both samples' maximal matching frequencies
to be at most $N^\varepsilon$. Boundedness of $g$ and
$|x^2-z^2|\le|x-z|(x+z)$ give
$|T_{N,s}-T_{N,s}^{(j)}|\le C N^{-1+2\varepsilon}$ there.
This bound also covers the changed coefficient
$\ind{W_j=w}g(P_j)$ in the replaced observation's summand.
The complement has probability at most
$C_qN^{1-q\varepsilon}+Ce^{-cN}$ for every fixed integer $q$,
by part~(ii) and the arm-size bound. Globally,
$|T_{N,s}|\le CN$, because $\sum_iK_i=MN$ whenever matching is
available and the matching frequencies are defined to be zero otherwise. The
Efron--Stein inequality therefore yields
\[
 \Var(T_{N,s})
 \le\frac12\sum_{j=1}^N\E\{(T_{N,s}-T_{N,s}^{(j)})^2\}
 \le C N^{-1+4\varepsilon}+C_qN^{4-q\varepsilon}
      +CN^3e^{-cN}=o(1),
\]
on choosing $q\varepsilon>4$. Dividing by
$N_w/N\pto\Prb(W=w)>0$ proves
\eqref{OA-eq:proof_A1_count_first}--\eqref{OA-eq:proof_A1_count_second}. Multiplication by
$N_w/N\to\Prb(W=w)$ gives, for treated observations, the coefficients
$1-p$ and $(1-p)/M+(2M+1)(1-p)^2/(2Mp)$; for controls they are
$p$ and $p/M+(2M+1)p^2/\{2M(1-p)\}$. Expanding $(1+K_M/M)^2$
therefore gives
\[
\begin{aligned}
 p+2(1-p)+\frac{1-p}M+\frac{(2M+1)(1-p)^2}{2Mp}
     &=a_1(p),\\
 (1-p)+2p+\frac pM+\frac{(2M+1)p^2}{2M(1-p)}
     &=a_0(p).
\end{aligned}
\]
For controls $K_{M,T}=K_M$, so the second control coefficient is
$b_0(p)$. This proves the remaining assertion.
\end{proof}

For the local extension, $\theta\in\Theta\subset\R^k$ indexes the
assignment experiment in main Section~\ref{subsec:estimated_matching}.
Under $P^\theta$, $W\mid X$ is Bernoulli with probability
$p(X;\theta)=F(X'\theta)$, where $F$ is the link function; the joint
law of $(Y(0),Y(1),X)$ is fixed. The symbols $\E_\theta$ and
$\Prb_\theta$ refer to that law;
unsubscripted moments refer to $P^{\theta^*}$.
The notation $o_{P^\theta}(1)$ denotes convergence to zero in probability
under $P^\theta$. At a deterministic local parameter $\theta_N$, write
\[
 P_{iN}=p(X_i;\theta_N),\qquad
 K_i=K_{M,\theta_N}(i),\qquad K_{T,i}=K_{M,T,\theta_N}(i).
\]
The following statement combines the fixed-score bounds with their local
extension and is Lemma~\ref{lem:main-matching-cdf} of the main paper.

\UseMainLemmaNumber{lem:main-matching-cdf}
\begin{restatedlemma}[Scalar matching bounds; restated]
\label{OA-oa:proof-main-matching-cdf}
Suppose Assumptions~\ref{ass:sampling}--\ref{ass:pscore} hold
for the fixed true score.
For the deterministic local statement, also impose
Assumptions~\ref{ass:parametric_ps} and~\ref{ass:local_ps}(i), and let
$\theta_N=\theta^*+h_N/\sqrt N$ with bounded deterministic $h_N$.
All local assertions concern sufficiently large $N$. The sample law
is then $P^{\theta_N}$, and every score,
matching set, matching frequency, and expectation in the formulas below is
evaluated at $\theta_N$. Let $p_1(p)=p$, $p_0(p)=1-p$,
$\rho_w(p)=p_{1-w}(p)/p_w(p)$, and let $a_w,b_0$ be the coefficients
in Section~\ref{sec:true_score_benchmark}. Take a bounded continuous $g$ on the
score support; in the local statement, $g$ may be replaced by a
uniformly bounded, equicontinuous sequence $g_N$ on the common compact
score range. Convergence to an expectation under the local sampling distribution below means
that the difference from that expectation is $o_p(1)$.

For $w=0,1$ and every fixed integer $s\ge1$,
\[
\begin{gathered}
 D_{Nw}:=\frac1{\sqrt N}\sum_{i:W_i=1-w}\frac1M
                 \sum_{j\in J_M(i)}|P_j-P_i|=o_p(1),\\
 \sup_{N,i}\E\{(1+K_M(i)/M)^s\}<\infty,\qquad
 \frac1N\sum_i(1+K_M(i)/M)^s=O_p(1),\\
 \frac{\max_i(1+K_M(i)/M)}{\sqrt N}=o_p(1).
\end{gathered}
\]
The weighted averages of matching frequencies satisfy
\[
\begin{aligned}
 \frac1N\sum_i\ind{W_i=w}\frac{K_M(i)}M g(P_i)
    &\pto\E[p_w(P)\rho_w(P)g(P)],\\
 \frac1N\sum_i\ind{W_i=w}(1+K_M(i)/M)^2g(P_i)
    &\pto\E[a_w(P)g(P)],\\
 \frac1N\sum_i(1-W_i)(K_{M,T}(i)/M)^2g(P_i)
    &\pto\E[b_0(P)g(P)].
\end{aligned}
\]
\end{restatedlemma}

\begin{proof}
{Under Assumptions~\ref{ass:sampling}--\ref{ass:pscore},
Lemma~\ref{OA-lem:matching_geometry} supplies the fixed-score
distance bound, empirical-moment and maximal-weight bounds,
and the three limits of weighted averages involving matching frequencies.
Integrating its bound on conditional moments of the matching frequencies over treatment
status gives the unconditional moments in the statement.}

For the local statement, Assumption~\ref{ass:parametric_ps}
keeps the scores in a common overlap interval and bounds the ratio
of the two arm-score densities. These are the ingredients used in
the distance and fixed-order moment bounds just cited.
Writing $g_{P,N}$ for the local marginal score density and $g_P$
for its fixed-law counterpart, Assumption~\ref{ass:local_ps}(i) gives
\[
 \varepsilon_N=\tfrac12\int|g_{P,N}-g_P|\,\dd p=o(1).
\]
The local-matching calculation in the proof of
Lemma~\ref{OA-lem:joint_local_indicator_score} couples the two score
samples, bounds the expected proportion of observations with affected matches by
$\varepsilon_N+C_s\varepsilon_N^{1-1/s}$, and transfers first and
second averages involving matching frequencies by truncation. That calculation uses
Assumptions~\ref{ass:sampling}--\ref{ass:pscore},
\ref{ass:parametric_ps}, and~\ref{ass:local_ps}(i),
not the additional CDF conditions of the joint-limit lemma.
Its finite uniform-norm approximation applies to each bounded
equicontinuous $g_N$. Expanding $(1+K_i/M)^2$ gives the full-population limit of squared-matching-weight averages for $w=0,1$, while $K_{T,i}=K_i$ for control observations gives the corresponding limit for the counterfactual treated-population weights.
Total-variation convergence transfers their
expectations under the local sampling distributions. The moment and maximal-weight arguments
above apply with the same constants for all sufficiently large $N$;
this proves every local assertion.
\end{proof}

\subsection{CDF decompositions, moments, and fixed-threshold limits}

For the CDF calculations, write $B_y=\ind{Y\le y}$ and
$B_i(y)=\ind{Y_i\le y}$. The conditional CDF and its Bernoulli variance are
\[
 m_w(y,p)=\Prb(Y\le y\mid W=w,P=p),\qquad
 v_w(y,p)=m_w(y,p)\{1-m_w(y,p)\}.
\]
The marginal and treated-population CDFs are $F_w$ and
$F_{w\mid W=1}$, with densities $f_w^Y$ and $f_{w\mid W=1}^Y$.
Set $\psi_{wT}(y,p)=m_w(y,p)-F_{w\mid W=1}(y)$ for the centered
conditional CDF in the treated population. Set
$e_{wi}(y)=B_i(y)-m_w(y,P_i)$; its arm-$w$ contributions below carry
the indicator $\ind{W_i=w}$.
Put $\widehat\pi=N_1/N$ and define
\[
\begin{aligned}
 D_{wN}(y)
 &=N^{-1/2}\sum_i\{m_w(y,P_i)-F_w(y)\}\\
 &\quad+N^{-1/2}\sum_i\ind{W_i=w}(1+K_M(i)/M)e_{wi}(y),\\
 D_{1T,N}(y)
 &=\widehat\pi^{-1}N^{-1/2}\sum_i W_i
                 \{B_i(y)-F_{1\mid W=1}(y)\},\\
 D_{0T,N}(y)
 &=\widehat\pi^{-1}N^{-1/2}
   \left[\sum_i W_i\{m_0(y,P_i)-F_{0\mid W=1}(y)\}
       +\sum_i(1-W_i)\frac{K_{M,T}(i)}M e_{0i}(y)\right].
\end{aligned}
\]
An inverse treatment share is defined as zero when $N_1=0$, consistently
with the stated definitions on such samples. Re-indexing matched observations gives
the exact identities
\begin{align}
 \sqrt N\{\widehat F_{wN}^*(y)-F_w(y)\}
 &=D_{wN}(y)+R_{wN}(y),
 \label{OA-eq:cor1_full_cdf_expansion}\\
 \sqrt N\{\widehat F_{1\mid W=1,N}(y)-F_{1\mid W=1}(y)\}
 &=D_{1T,N}(y),\notag\\
 \sqrt N\{\widehat F_{0\mid W=1,N}^*(y)-F_{0\mid W=1}(y)\}
 &=D_{0T,N}(y)+R_{0T,N}(y),
 \label{OA-eq:cor1_treated_cdf_expansion}
\end{align}
where
\[
\begin{aligned}
 R_{wN}(y)&=N^{-1/2}\sum_{i:W_i=1-w}\frac1M
       \sum_{j\in J_M(i)}\{m_w(y,P_j)-m_w(y,P_i)\},\\
 R_{0T,N}(y)&=\widehat\pi^{-1}N^{-1/2}\sum_{i:W_i=1}\frac1M
       \sum_{j\in J_M(i)}\{m_0(y,P_j)-m_0(y,P_i)\}.
\end{aligned}
\]
Main Assumption \ref{ass:cdf_smooth} and Lemma
\ref{OA-lem:matching_geometry}(i) make these remainders $o_p(1)$,
uniformly over each maintained threshold neighborhood.

\begin{lemma}[Moments of leading terms weighted by matching frequencies]\label{OA-lem:graph_array_moments}
For each sample size, consider iid observations with uniformly bounded, centered projection summands
and treatment probabilities bounded away from zero and one.
Conditional on $\mathcal G_N=\sigma\{(W_i,P_i):i\le N\}$, suppose
the outcome residuals are independent, centered, and uniformly bounded.
Assume the weights determined by matching frequencies are $\mathcal G_N$-measurable and have uniformly
bounded moments of every fixed order. Take fixed linear combinations
of the leading CDF terms, with bounded deterministic coefficients and
population treatment-share denominators. For the covariance conclusion,
also assume joint Gaussian convergence of these terms and any central
sequence formed from bounded, centered iid score summands.

Each such fixed-denominator CDF combination has uniformly bounded fourth
moment. \mbox{Replacing} the population treatment share in a centered leading
QTT term by its empirical counterpart changes that term by $o_{L_2}(1)$.
Under the joint convergence assumption, the second moments and
cross-covariances converge to those of the Gaussian limit.
\end{lemma}

\begin{proof}
Write a fixed combination as
$\Psi_N=A_N+N^{-1/2}\sum_i a_{iN}e_{iN}$, where $A_N$ is a
normalized centered bounded iid sum and, conditional on $\mathcal G_N$,
$e_{iN}$ are independent, centered, and bounded. Fixed inverse
densities and population treatment shares are included in $a_{iN}$.
Expansion of the conditional fourth moment gives
\[
 \E|\Psi_N|^4\le C\left[
 1+\E\left\{N^{-1}\sum_i a_{iN}^2\right\}^2
      +N^{-2}\sum_i\E|a_{iN}|^4\right]\le C',
\]
because $(N^{-1}\sum_i a_{iN}^2)^2\le N^{-1}\sum_i|a_{iN}|^4$.
The same bound holds for each bounded-score central-sequence coordinate.
For a local treatment probability $\pi_N$, binomial fourth moments and
exponential concentration give
\[
 \E|\widehat\pi^{-1}-\pi_N^{-1}|^4=O(N^{-2}).
\]
Indeed, on $N_1\ge cN$ the inverse difference is bounded by
$C|\widehat\pi-\pi_N|$; on the complement the inverse is at most $N$
and the probability is exponentially small. If $A_{T,N}$ is the
normalized centered numerator, Cauchy--Schwarz yields
\[
 \E|(\widehat\pi^{-1}-\pi_N^{-1})A_{T,N}|^2
 \le
 \{\E|\widehat\pi^{-1}-\pi_N^{-1}|^4
       \E|A_{T,N}|^4\}^{1/2}=O(N^{-1}).
\]
Fourth-moment bounds ensure uniform integrability of the relevant
products. Joint weak convergence therefore gives moment convergence,
and the $L_2$ replacement transfers it to the random-denominator terms.
These conclusions concern the leading CDF statistics, not moments
of raw quantile estimators inferred from a probabilistic remainder.
\end{proof}

\begin{lemma}[True-score CDF limits]\label{OA-lem:true_cdf_array}
Under main Assumptions~\ref{ass:sampling}--\ref{ass:cdf_smooth},
fix $y=(y_1,y_0)$ in the maintained threshold neighborhoods. Let
$\Gamma(y)$ and $\Omega(y)$ be the covariance matrices defined in
main Section~\ref{subsec:Largesampleproperties}, with component order $(1,0)$.
Then
\[
 \begin{pmatrix}D_{1N}(y_1)\\D_{0N}(y_0)\end{pmatrix}
       \dto N_2\{0,\Gamma(y)\},\qquad
 \begin{pmatrix}D_{1T,N}(y_1)\\D_{0T,N}(y_0)\end{pmatrix}
       \dto N_2\{0,\Omega(y)\}.
\]
The limits hold jointly for every fixed finite collection of thresholds,
and the corresponding finite-sample covariance matrices converge.
\end{lemma}

\begin{proof}
Condition on $\mathcal G_N=\sigma\{(W_i,P_i):i\le N\}$.
The projection and residual parts of each pair are
\[
\begin{array}{c|c|c}
 &\text{projection at observation }i&\text{residual weight}\\ \hline
 w\text{, full population}&m_w(y,P_i)-F_w(y)
       &\ind{W_i=w}(1+K_M(i)/M)\\
 1\text{, treated population}&W_i\psi_{1T}(y,P_i)/\pi&W_i/\pi\\
 0\text{, treated population}&W_i\psi_{0T}(y,P_i)/\pi
       &(1-W_i)K_{M,T}(i)/(\pi M).
\end{array}
\]
Lemma \ref{OA-lem:graph_array_moments} justifies replacing $\widehat\pi$
by $\pi$. The projection block is a normalized sum of bounded centered
iid vectors. Conditional on $\mathcal G_N$, the outcome residuals are
independent and centered, with covariance
$m_w(y\wedge y',P_i)-m_w(y,P_i)m_w(y',P_i)$ within arm $w$,
where $y\wedge y'=\min(y,y')$. Different-arm residual cross-products vanish.

The ordinary CLT applies to the projection block. Lemma
\ref{OA-lem:matching_geometry} gives the deterministic limits of all
conditional residual variances and a maximal normalized weight
$o_p(1)$, which implies the conditional Lindeberg condition.
For a projection combination $A_N$ and residual combination $R_N$,
\[
 \E e^{\mathrm i(uA_N+vR_N)}
 =\E\!\left[e^{\mathrm iuA_N}
       \E(e^{\mathrm ivR_N}\mid\mathcal G_N)\right].
\]
The inner characteristic function converges in probability, and hence
in $L_1$ by boundedness, to a nonrandom Gaussian characteristic
function. This proves joint normality of the two blocks, including
singular cases. Their variances add. The full-population projection
covariance is $\Cov\{m_1(y_1,P),m_0(y_0,P)\}$ and its residual
variances are $\E[v_w(y_w,P)a_w(P)]$. For QTT, the projection
covariances are $\pi^{-2}\E[P\psi_{wT}\psi_{vT}]$, and the residual
variances are $\pi^{-2}\E[Pv_1]$ and
$\pi^{-2}\E[v_0b_0]$. These are exactly $\Gamma$ and $\Omega$.
The argument applies to every finite Cram\'er--Wold combination;
Lemma \ref{OA-lem:graph_array_moments} supplies covariance convergence.
\end{proof}

\subsection{Local indicator increments and quantile inversion}\label{OA-oa:local-inversion}

\begin{lemma}[Conditional weighted bound for local indicator increments]\label{OA-lem:weighted_vc_local}
Given $\mathcal G_N$, let $U_{Ni}$ be independent, and let
$\omega_{Ni}$ be finite $\mathcal G_N$-measurable weights. For
deterministic $q=q_N$ and $0\le T<\infty$, set
$I_{N,t}=(q,q+t/\sqrt N]$ for $t\ge0$ and
$I_{N,t}=(q+t/\sqrt N,q]$ for $t<0$, with $I_{N,0}=\varnothing$.
Let $\mathcal I_N(T)=\{I_{N,t}:|t|\le T\}$. Put
\[
\begin{aligned}
 Z_N(I)&=\sum_i\omega_{Ni}
   \{\ind{U_{Ni}\in I}-\Prb(U_{Ni}\in I\mid\mathcal G_N)\},\\
 V_N(T)&=\sup_{I\in\mathcal I_N(T)}
   \sum_i\omega_{Ni}^2\Prb(U_{Ni}\in I\mid\mathcal G_N).
\end{aligned}
\]
Then $\E[\sup_I|Z_N(I)|\mid\mathcal G_N]\le8\sqrt{V_N(T)}$.
In particular, $V_N(T)=o_p(1)$ implies $\sup_I|Z_N(I)|=o_p(1)$.
\end{lemma}

\begin{proof}
Right-continuous conditional CDF versions reduce both suprema to a
countable dense set of $t$'s together with the endpoints. Let
$A_N^\pm=\sum_i\omega_{Ni}^2
\Prb(U_{Ni}\in I_{N,\pm T}\mid\mathcal G_N)$.
Nestedness on each side gives $V_N(T)=\max(A_N^+,A_N^-)$.
Conditional symmetrization introduces independent Rademacher signs
$\epsilon_i$ and bounds the desired expectation by twice the
expectation of $\sup_t|\sum_i\epsilon_i\omega_{Ni}
\ind{U_{Ni}\in I_{N,t}}|$; see
\citet[Section 2.3]{VanderVaartWellner1996}.
Conditional also on the outcomes, order those in the right endpoint
interval increasingly. Each interval sum is a partial sum of the
independent signed weights. Doob's $L_2$ inequality bounds its expected
maximum by $2(\sum_i\omega_{Ni}^2\ind{U_{Ni}\in I_{N,T}})^{1/2}$.
Ties enter together, so the attainable sums form a subset of these partial sums.
Jensen's inequality and the analogous decreasing order on the left give
the bound $4(\sqrt{A_N^+}+\sqrt{A_N^-})\le8\sqrt{V_N(T)}$.
If this conditional expectation is $R_N=o_p(1)$, conditional Markov
gives $\Prb(\sup_I|Z_N(I)|>\varepsilon)
\le\Prb(R_N>a)+a/\varepsilon$. Let $N\to\infty$ and then $a\downarrow0$.
\end{proof}

The conditional increment bound gives the local equicontinuity needed
for quantile inversion. The following lemma, also stated in the main
appendix, combines it with the matching bounds.

\UseMainLemmaNumber{lem:main-local-inversion}
\begin{restatedlemma}[Local CDF inversion; restated]
\label{OA-oa:proof-main-local-inversion}\label{OA-lem:bahadur}
Suppose Assumptions~\ref{ass:sampling}--\ref{ass:quantile} hold
for the fixed true score.
For a bounded deterministic local sequence
$\theta_N=\theta^*+h_N/\sqrt N$, also impose
Assumptions~\ref{ass:parametric_ps} and~\ref{ass:local_ps}(i)--(iii).
For the local QTT statement, impose
Assumption~\ref{ass:local_ps}(iv) as well. In either local case,
Assumption~\ref{ass:pscore} may instead be replaced by
Assumption~\ref{ass:divergingM}, with $M=M_N$.
Take any of the four CDF estimators in Section~\ref{sec:true_score_benchmark}.
Write $\widehat F_N$ for the estimator, $F_N$ for its population CDF,
$q_N$ for the population $\tau$-quantile, $\widehat q_N$ for its
estimated quantile, and $f_N^Y$ for its population density. In the
local cases these objects are evaluated under $P^{\theta_N}$ at its
true score; in particular, for QTT,
$F_N=F_{w\mid W=1,\theta_N}$ and
$q_N=q_{w\tau\mid W=1}(\theta_N)$.
Let $Z_N(y)=\sqrt N\{\widehat F_N(y)-F_N(y)\}$.
Then, for every finite $T$,
\[
 \sup_{|t|\le T}|Z_N(q_N+t/\sqrt N)-Z_N(q_N)|=o_p(1),\qquad
 \sqrt N(\widehat q_N-q_N)=O_p(1).
\]
The largest jump of $\widehat F_N$ in a fixed sufficiently small
neighborhood of $q_N$ is $o_p(N^{-1/2})$, and
\[
 \sqrt N(\widehat q_N-q_N)
 =-\frac{Z_N(q_N)}{f_N^Y(q_N)}+o_p(1).
\]
\end{restatedlemma}

\begin{proof}
First consider the fixed true score. Write $F,q,f^Y$ for
$F_N,q_N,f_N^Y$ and $\widehat q_\tau=\widehat q_N$. Fixed-threshold tightness,
local centered-CDF equicontinuity, and a largest relevant jump of
$o_p(N^{-1/2})$ give the inversion. Assumptions~\ref{ass:sampling}
and~\ref{ass:pscore} supply the matching bounds;
Assumption~\ref{ass:cdf_smooth} controls the discrepancy and
indicator increments.
The decompositions above, bounded projection variances, and Lemma
\ref{OA-lem:matching_geometry} give $Z_N(q)=O_p(1)$ without requiring
the full CLT.

For the full-population CDF in arm $w$, set
$y_t=q+t/\sqrt N$,
$\delta_i(t)=m_w(y_t,P_i)-m_w(q,P_i)$,
$\Delta_i(t)=B_i(y_t)-B_i(q)$, and
$\Delta_F(t)=F(y_t)-F(q)$. The centered increment is
\[
\begin{aligned}
 Z_N(y_t)-Z_N(q)
 &=N^{-1/2}\sum_i\{\delta_i(t)-\Delta_F(t)\}\\
 &\quad+N^{-1/2}\sum_i\ind{W_i=w}(1+K_M(i)/M)
                \{\Delta_i(t)-\delta_i(t)\}\\
 &\quad+R_{wN}(y_t)-R_{wN}(q).
\end{aligned}
\]
The conditional-density bound gives
$|\delta_i(t)-\delta_i(s)|+|\Delta_F(t)-\Delta_F(s)|
\le C|t-s|/\sqrt N$. The first line has second moment $O(N^{-1})$
at each fixed $t$ and uniformly bounded Lipschitz constant as a function
of $t$. A finite grid followed by grid spacing tending to zero makes its
supremum on $[-T,T]$ negligible. The second line is covered by
Lemma \ref{OA-lem:weighted_vc_local}, since its variance envelope is
\[
 V_N(T)\le
 \frac{CT}{\sqrt N}\frac1N\sum_i
       \ind{W_i=w}(1+K_M(i)/M)^2=O_p(N^{-1/2}).
\]
The last line is bounded uniformly by twice the Lipschitz constant
times the discrepancy in Lemma \ref{OA-lem:matching_geometry}(i).

For the counterfactual treated CDF, the corresponding three terms are
multiplied by $\widehat\pi^{-1}$; their projection summand is
$W_i\{\delta_i(t)-\Delta_F(t)\}$, their residual weight is
$(1-W_i)K_{M,T}(i)/M$, and their discrepancy is summed over treated observations. The projection is centered because
$\E[W\delta(t)]=\pi\Delta_F(t)$. The same finite-grid bound applies;
Lemma \ref{OA-lem:matching_geometry}(iv) gives the residual envelope
$O_p(N^{-1/2})$ and the discrepancy is negligible.

For the observed treated CDF, use the separate decomposition
\[
\begin{aligned}
 Z_N(y_t)-Z_N(q)
 =\widehat\pi^{-1}N^{-1/2}\sum_i
 \big[W_i\{\delta_i(t)-\Delta_F(t)\}
      +W_i\{\Delta_i(t)-\delta_i(t)\}\big],
\end{aligned}
\]
with $m_1$ and $F_{1\mid W=1}$. The projection is again centered
unconditionally, while the residual is centered conditionally on
$(W_i,P_i)$. The finite-grid and weighted-increment bounds therefore
apply with weight $W_i/\sqrt N$. This verifies the centering explicitly
without treating $W_i$ as a fixed weight in an unconditionally centered
empirical process. In all cases,
\[
 \sup_{|t|\le T}|Z_N(q+t/\sqrt N)-Z_N(q)|=o_p(1).
\]

The positive density and unique quantile in main
Assumption~\ref{ass:quantile} give
$\sqrt N\{F(q\pm C/\sqrt N)-\tau\}=\pm C f^Y(q)+o(1)$.
Tightness and the last display imply opposite signs for the estimated
CDF deviations with probability approaching one as $C\to\infty$.
Monotonicity then gives $\sqrt N(\widehat q_\tau-q)=O_p(1)$.
The conditional density excludes outcome ties near $q$. The relevant
jump sizes are bounded by, respectively,
\[
 \frac1N\max_i(1+K_M(i)/M),\qquad
 \frac1{N_1},\qquad
 \frac1{N_1}\max_i K_{M,T}(i)/M,
\]
all $o_p(N^{-1/2})$. Therefore the generalized inverse satisfies
$\widehat F_N(\widehat q_\tau)-\tau=o_p(N^{-1/2})$.
Evaluating local equicontinuity at the tight random index
$\sqrt N(\widehat q_\tau-q)$ and expanding $F$ at $q$ yields
$0=Z_N(q)+f^Y(q)\sqrt N(\widehat q_\tau-q)+o_p(1)$.

Along deterministic local sequences, main
Assumption~\ref{ass:parametric_ps} gives local overlap and
Assumption~\ref{ass:local_ps} supplies common conditional
distribution bounds.
The matching-geometry conclusions of Lemma
\ref{OA-lem:joint_local_indicator_score} supply the local bounds on matching frequencies
for the inversion argument above. {Assumption~\ref{ass:local_ps}(iv)} keeps the QTT
quantiles and their densities locally regular. When Assumption~\ref{ass:divergingM} replaces the fixed-$M$
score assumption, Lemma~\ref{OA-lem:divM_geometry} supplies negligible discrepancy,
bounded moments of normalized matching frequencies, maximal normalized weight $o_p(1)$,
and bounded quadratic-weight averages. These give exactly the three
inputs above, with the same $O_p(N^{-1/2})$ increment envelope.
\end{proof}

\begin{corollary}[Linearized true-score representation]\label{OA-cor:true_score_linear}
Under main Assumptions~\ref{ass:sampling}--\ref{ass:quantile},
\[
\begin{aligned}
 \sqrt N(\widehat\Delta_\tau^*-\Delta_\tau)
 &=-\frac{D_{1N}(q_{1\tau})}{f_1^Y(q_{1\tau})}
   +\frac{D_{0N}(q_{0\tau})}{f_0^Y(q_{0\tau})}+o_p(1),\\
 \sqrt N(\widehat\Delta_{\tau\mid W=1}^*-\Delta_{\tau\mid W=1})
 &=-\frac{D_{1T,N}(q_{1\tau\mid W=1})}
             {f_{1\mid W=1}^Y(q_{1\tau\mid W=1})}
   +\frac{D_{0T,N}(q_{0\tau\mid W=1})}
             {f_{0\mid W=1}^Y(q_{0\tau\mid W=1})}+o_p(1).
\end{aligned}
\]
The actual variances of the leading statistics converge to $V_\tau^*$
and $V_{\tau\mid W=1}^*$.
\end{corollary}

\begin{proof}\label{OA-app:proof_true_score_linear}
Substitute \eqref{OA-eq:cor1_full_cdf_expansion}--\eqref{OA-eq:cor1_treated_cdf_expansion}
into Lemma \ref{OA-lem:bahadur}. Lemma \ref{OA-lem:true_cdf_array} identifies
the covariance limits, and Lemma \ref{OA-lem:graph_array_moments} ensures
convergence of the actual second moments.
\end{proof}

\section{Estimated propensity scores}\label{OA-app:estimated_qte}\label{OA-oa:estimated-details}

The assignment experiment in main Section~\ref{subsec:estimated_matching}
varies the conditional law of $W$ while keeping the joint law of
$(Y(0),Y(1),X)$ fixed. Write $\theta_N=\theta^*+h_N/\sqrt N$ for a
deterministic local sequence with bounded $h_N$, and put
$P_\theta=p(X;\theta)=F(X'\theta)$, $P_{iN}=F(X_i'\theta_N)$,
and $f=F'$. Matching at $\theta_N$ uses the true propensity score under the local sampling distribution under
$P^{\theta_N}$. The likelihood and joint CDF calculations establish
Lemma~\ref{lem:main-local-score}; the rounded substitution in
Section~\ref{OA-oa:discrete} then gives limits for estimators evaluated
at the rounded fitted parameter.

\subsection{Likelihood expansion}\label{OA-oa:likelihood}

The relevant likelihood is the conditional Bernoulli likelihood for
treatment assignment. Let
$\ell_i(\theta)=W_i\log p(X_i;\theta)
+(1-W_i)\log\{1-p(X_i;\theta)\}$ and
$L_N(\theta)=\sum_i\ell_i(\theta)$. Its individual gradient is
\[
 s_\theta(Y,W,X)
 =Xf(X'\theta)\frac{W-p(X;\theta)}
                       {p(X;\theta)\{1-p(X;\theta)\}}.
\]
Thus $\mathcal S_N(\theta)=N^{-1/2}\sum_i s_\theta(Y_i,W_i,X_i)$
is a $k$-vector, and $I_\theta=\E_\theta(s_\theta s_\theta')$ is
its per-observation information matrix. The argument $Y$ is retained
for consistent observation notation; the assignment score does not
depend on the outcome. Write $S\sim N(0,I_{\theta^*})$ for the
Gaussian limit of the central sequence. This likelihood score is
distinct from the scalar propensity score $p(X;\theta)$.

\begin{lemma}[LAN and asymptotic linearity of the MLE]\label{OA-lem:likelihood_expansion}
Under main Assumptions~\ref{ass:sampling} and
\ref{ass:parametric_ps}, let
$\theta_N=\theta^*+h_N/\sqrt N$ for a deterministic bounded sequence
$h_N$. Write $\Lambda_N(\theta^*\mid\theta_N)
=L_N(\theta^*)-L_N(\theta_N)$. Under $P^{\theta_N}$,
\begin{align}
 \mathcal S_N(\theta_N)&\dto N(0,I_{\theta^*}),
 \label{OA-eq:pa_score_clt}\\
 \sqrt N(\widehat\theta_N-\theta_N)
 &=I_{\theta^*}^{-1}\mathcal S_N(\theta_N)+o_p(1),
 \label{OA-eq:pa_mle_alr}\\
 \Lambda_N(\theta^*\mid\theta_N)
 &=-h_N'\mathcal S_N(\theta_N)-\tfrac12h_N'I_{\theta^*}h_N+o_p(1).
 \label{OA-eq:pa_lan}
\end{align}
The remainders are uniform for local directions in compact sets.
\end{lemma}

\begin{proof}
With $\dot s_\theta=\partial s_\theta/\partial\theta'$ denoting
the $k\times k$ likelihood Hessian, differentiation gives
\[
 \E_\theta(s_\theta\mid X)=0,\quad
 \E_\theta(s_\theta s_\theta'\mid X)
 =-\E_\theta(\dot s_\theta\mid X)
 =\frac{f(X'\theta)^2XX'}{p(X;\theta)\{1-p(X;\theta)\}}.
\]
Compactness, bounded $X$, and positivity of the link give bounded
continuous envelopes for the log likelihood, score, and Hessian on the
relevant parameter neighborhoods. Since $I_{\theta_N}\to I_{\theta^*}$,
the triangular-array Lindeberg--Feller theorem proves the score CLT.

For consistency, the Bernoulli Kullback--Leibler inequality makes
$Q_\vartheta(\theta)=\E_\vartheta\ell_i(\theta)$ uniquely maximal at
$\vartheta$: equality requires $F(X'\theta)=F(X'\vartheta)$ almost
surely, and strict monotonicity and nonsingular $\E[XX']$ imply
$\theta=\vartheta$. A finite-cover uniform LLN for the bounded
equicontinuous likelihood class, compactness, and uniform separation
of the maximum give consistency uniformly for $\vartheta$ near
$\theta^*$. The MLE is consequently interior with probability tending
to one. The same uniform LLN and information identity give
$-N^{-1}\sum_i\dot s_{\theta,i}=I_{\theta^*}+o_p(1)$ uniformly on
shrinking neighborhoods of $\theta^*$ and under compact local laws.
The exact score identity
\[
 0=\mathcal S_N(\theta_N)+
 \left\{\int_0^1N^{-1}\sum_i
 \dot s_{\theta_N+t(\widehat\theta_N-\theta_N),i}\,\dd t\right\}
 \sqrt N(\widehat\theta_N-\theta_N)
\]
proves \eqref{OA-eq:pa_mle_alr}. For $d_N=-h_N/\sqrt N$,
\[
 L_N(\theta_N+d_N)-L_N(\theta_N)
 =d_N'\sum_i s_{\theta_N,i}
  +\int_0^1(1-t)d_N'\left\{\sum_i\dot s_{\theta_N+td_N,i}\right\}
       d_N\,\dd t.
\]
The same Hessian LLN proves \eqref{OA-eq:pa_lan} and uniformity of both
remainders. These integral identities avoid a multivariate mean-value
substitution of different intermediate parameters.
\end{proof}

\subsection{Joint CDF--score limits}\label{OA-oa:fixed-threshold}\label{OA-oa:joint-cdf-score}

The score adjustment involves the conditional outcome distribution
given the full covariate vector. Write
$\mu_w(y,x)=\Prb\{Y(w)\le y\mid X=x\}$.
The joint limit is obtained from linear combinations of the two
matched CDFs. For fixed thresholds $y=(y_1,y_0)$ and coefficients
$a=(a_1,a_0)'$, define bounded indicator transforms
\begin{equation}
 R_a(1;y)=a_1\ind{Y(1)\le y_1},\qquad
 R_a(0;y)=-a_0\ind{Y(0)\le y_0}.
 \label{OA-eq:pa_transformed_outcomes}
\end{equation}
For the full and treated populations, respectively, write the
corresponding matched CDF combinations as
\begin{align}
 \widehat A_N(a,y;\theta)
 &=a_1\widehat F_{1N}(y_1;\theta)+a_0\widehat F_{0N}(y_0;\theta),
 \label{OA-eq:pa_ate_cdf_identity}\\
 \widehat A_{T,N}(a,y;\theta)
 &=a_1\widehat F_{1\mid W=1,N}(y_1)
       +a_0\widehat F_{0\mid W=1,N}(y_0;\theta).
 \label{OA-eq:pa_att_cdf_identity}
\end{align}
Their population contrasts are
$A(a,y)=a_1F_1(y_1)+a_0F_0(y_0)$ and
$A_T(a,y;\theta)=\sum_w a_wF_{w\mid W=1,\theta}(y_w)$.
These combinations allow a common Cram\'er--Wold argument for the
CDF vector. Its proof below derives the conditional indicator
covariances and their covariance with the likelihood score directly. In the joint limits below,
$c_w(y)$ is the QTE CDF--score coefficient, $\dot F_{wT}(y)$ is the
parameter derivative of the treated-population CDF, and
$\widetilde\eta_{0T}(y)$ is the counterfactual CDF--score correction;
all three are the $k$-vectors defined in main
Section~\ref{subsec:estimated_matching}. The matrices $\Gamma(y)$ and
$\Omega(y)$ use the component order $(1,0)$.

\begin{lemma}[Joint local limits for bounded indicator transforms]\label{OA-lem:joint_local_indicator_score}
Suppose main Assumptions~\ref{ass:sampling}, \ref{ass:pscore},
\ref{ass:cdf_smooth}, \ref{ass:parametric_ps}, and
\ref{ass:local_ps}(i)--(iii) hold for fixed $M$. For $M=M_N$,
replace Assumption~\ref{ass:pscore} by
Assumption~\ref{ass:divergingM}. Take any deterministic bounded
local sequence $\theta_N=\theta^*+h_N/\sqrt N$, fixed thresholds
$y=(y_1,y_0)$ in $\mathcal Y$, and a fixed vector $a=(a_1,a_0)'$.
For fixed $M$, use $\Gamma(y),\Omega(y)$ as defined above. For
$M=M_N$, replace them by $\Gamma_\infty(y),\Omega_\infty(y)$,
obtained by replacing $a_1(p),a_0(p),b_0(p)$ in their formulas by
$p^{-1},(1-p)^{-1},p^2/(1-p)$, respectively.
Then, under $P^{\theta_N}$,
\begin{align}
 \begin{pmatrix}
 \sqrt N\{\widehat A_N(a,y;\theta_N)-A(a,y)\}\\
 \mathcal S_N(\theta_N)
 \end{pmatrix}
 &\dto N\left(0,
 \begin{pmatrix}a'\Gamma(y)a&\mathcal C_a(y)'\\
                 \mathcal C_a(y)&I_{\theta^*}\end{pmatrix}\right),
 \label{OA-eq:pa_fixed_ate_joint}\\
 \begin{pmatrix}
 \sqrt N\{\widehat A_{T,N}(a,y;\theta_N)-A_T(a,y;\theta_N)\}\\
 \mathcal S_N(\theta_N)
 \end{pmatrix}
 &\dto N\left(0,
 \begin{pmatrix}a'\Omega(y)a&\mathcal C_{aT}(y)'\\
                 \mathcal C_{aT}(y)&I_{\theta^*}\end{pmatrix}\right).
 \label{OA-eq:pa_fixed_att_joint}
\end{align}
The score covariance vectors are
\begin{align}
 \mathcal C_a(y)&=a_1c_1(y_1)-a_0c_0(y_0),
 \label{OA-eq:pa_ate_cross}\\
 \mathcal C_{aT}(y)
 &=a_1\dot F_{1T}(y_1)
      +a_0\{\dot F_{0T}(y_0)-\widetilde\eta_{0T}(y_0)\}.
 \label{OA-eq:pa_att_cross_closed}
\end{align}
The assertions hold jointly for every fixed finite collection of
thresholds. The cross-covariances of the leading CDF terms with the
score converge to the displayed Gaussian covariances.
\end{lemma}

\begin{proof}
Fix such a deterministic sequence. All matching calculations in this proof
are under $P^{\theta_N}$, at the true score $P_{iN}=F(X_i'\theta_N)$ for
that local sampling distribution. The treated-population local target is retained throughout;
the differentiability condition in Assumption~\ref{ass:local_ps}(iv)
will be used subsequently when the QTT quantiles and target move.

\emph{Local matching geometry.}
Bounded $X$ and the smooth link imply
\[
 \sup_{x\in\mathcal X}|p(x;\theta_N)-p(x;\theta^*)|
 \le C\|\theta_N-\theta^*\|.
\]
Overlap and Bayes' rule give a common compact score range and the density ratio
\[
 \frac{g_{1,\theta_N}(p)}{g_{0,\theta_N}(p)}
 =\frac{p}{1-p}\frac{1-\pi(\theta_N)}{\pi(\theta_N)},
\]
with a bounded continuous extension wherever the densities vanish. The
fixed-$M$ discrepancy bounds and bounds on moments of matching frequencies in
Lemma~\ref{OA-lem:matching_geometry}(i)--(ii) therefore have constants
uniform along the sequence. In particular, for every fixed $s<\infty$,
\[
 \sup_{N,i}\E_{\theta_N}\{K_{M,\theta_N}(i)^s\}<\infty.
\]
The events on which an arm contains fewer than $M$ potential matches have exponentially
small probability, uniformly along the sequence, and can be omitted in the
following comparisons of sets of selected matches.

For completeness, the local density stability in
Assumption~\ref{ass:local_ps}(i) transfers the first two limits of averages involving matching frequencies to
the changing score distributions. Let $g_{P,N}$ denote the marginal density
of $P_{\theta_N}$, with the zero extension specified in that assumption.
The joint density of $(W,P_{\theta_N})$, relative to counting measure in
$w$ and Lebesgue measure in $p$, is
$p^w(1-p)^{1-w}g_{P,N}(p)$. Hence its total variation distance from the
true-law distribution of $(W,P)$ is
\[
 \varepsilon_N=\frac12\int|g_{P,N}(p)-g_P(p)|\,\dd p=o(1).
\]
For this geometry argument, couple independent pairs of observations
$\{(W_{iN},P_{iN}),(W_i^\circ,P_i^\circ)\}$ so that the two marginal
samples have these respective laws and
\[
 \Prb\{(W_{iN},P_{iN})\ne(W_i^\circ,P_i^\circ)\}=\varepsilon_N.
\]
Write $\mathcal D_N$ for the set of differing indices and $K_i,K_i^\circ$ for the
two full-sample matching frequencies. Let $\mathcal U_N$ contain $\mathcal D_N$ and every observation
whose set of matches in either sample contains an index in $\mathcal D_N$. Then
\[
 |\mathcal U_N|\le |\mathcal D_N|+\sum_{i\in \mathcal D_N}(K_i+K_i^\circ).
\]
If an observation lies outside $\mathcal U_N$, both of its sets of matches consist of common
observations. Their scores and treatments agree in the two samples, so the
two sets of $M$ nearest matches agree. Consequently,
\[
 \sum_i|K_i-K_i^\circ|\le 2M|\mathcal U_N|.
\]
For any fixed $s>1$, H\"older's inequality and the uniform bounds on moments of matching frequencies give
\[
 \E\frac{|\mathcal U_N|}{N}
 \le \varepsilon_N+C_s\varepsilon_N^{1-1/s}=o(1).
\]
This bound allows the differing indices to depend on the two score samples;
it does not require independence between $\ind{i\in \mathcal D_N}$ and a matching frequency.

Let $g_N$ be any uniformly bounded and equicontinuous deterministic sequence
of functions on the common compact score range, using constant endpoint
extensions from the score support for that sample size when necessary, and write
$\|g_N\|_\infty=\sup_p|g_N(p)|$. For $r=1,2$, first replace
$(K_i/M)^r$ by $\min(K_i/M,L)^r$, with $L$ fixed. The function
$x\mapsto\min(x,L)^r$ is Lipschitz with constant $rL^{r-1}$. Since $g_N$
and the arm indicators agree at indices outside $\mathcal D_N$, the difference of
the two truncated averages weighted by matching frequencies is bounded by
\[
 C\|g_N\|_\infty
 \left(L^r\frac{|\mathcal D_N|}{N}+rL^{r-1}\frac{|\mathcal U_N|}{N}\right)=o_p(1).
\]
For $s>r$, the discarded tails in either sample satisfy
\[
 \E\left[\frac1N\sum_i
       (K_i/M)^r\ind{K_i/M>L}\right]\le C_sL^{r-s},
\]
and the same bound holds with $K_i^\circ$. Letting $N\to\infty$ and then
$L\to\infty$ therefore transfers the untruncated first and second weighted
averages involving matching frequencies. In the sample under the fixed true distribution, the laws
\eqref{OA-eq:proof_A1_count_first}--\eqref{OA-eq:proof_A1_count_second} extend
to the equicontinuous sequence $g_N$ by a finite uniform-norm
approximation and the bounded sample averages of $1+(K_i^\circ/M)^2$.
Total variation convergence also transfers the bounded deterministic
expectations. With
\[
 \rho_w(p)=\left(\frac{p}{1-p}\right)^{1-2w},\qquad
 \kappa_{w,1}(p)=\rho_w(p),\qquad
 \kappa_{w,2}(p)=\frac{\rho_w(p)}M+
                      \frac{2M+1}{2M}\rho_w(p)^2,
\]
the resulting local laws are
\[
 \frac1N\sum_i\ind{W_{iN}=w}g_N(P_{iN})
              \left(\frac{K_i}M\right)^r
 -\E_{\theta_N}\left[
       \ind{W=w}g_N(P_{\theta_N})\kappa_{w,r}(P_{\theta_N})
                    \right]\pto0,\qquad r=1,2.
\]
Expanding $(1+K_i/M)^2$ gives the local versions of all fixed-$M$
limits of squared-matching-weight averages in Lemma~\ref{OA-lem:matching_geometry}. This coupling
establishes convergence of averages weighted by matching frequencies along deterministic local sequences; it makes
no comparison of sets of selected matches evaluated at a fitted first step on the same sample.
In the diverging-match regime, use instead the discrepancy bounds, bounds on moments of normalized matching frequencies, and limits of weighted averages in
Lemma~\ref{OA-lem:divM_geometry_proof}.

\emph{The projection and conditional blocks.}
Suppress local subscripts for readability and condition on \mbox{$\mathcal G_N=\sigma\{(W_i,P_i):i\le N\}$}. All conditional moments and
$\pi$ in the following calculations under the local sampling distribution are evaluated under
$P^{\theta_N}$. Set
\[
 \bar x(p)=\E_{\theta_N}(X\mid P=p).
\]
\[
 \begin{aligned}
 C_w(y,p)&=\Cov_{\theta_N}\{X,B_y\mid W=w,P=p\}\\
         &=\Cov_{\theta_N}\{X,\mu_w(y,X)\mid P=p\}.
 \end{aligned}
\]
Balancing gives $\E_{\theta_N}(X\mid W,P)=\bar x(P)$. Decompose the score as
\[
 b(w,p)=f\{F^{-1}(p)\}\frac{w-p}{p(1-p)},\qquad
 s_i=\bar s_i+\widetilde s_i,
\]
\[
 \bar s_i=b(W_i,P_i)\bar x(P_i),\qquad
 \widetilde s_i=b(W_i,P_i)\{X_i-\bar x(P_i)\}.
\]
For each threshold in the finite collection,
\begin{equation}
 \E_{\theta_N}[\widetilde s_i\{B_i(y)-m_w(y,P_i)\}
                    \mid W_i=w,P_i]
       =b(w,P_i)C_w(y,P_i).
 \label{OA-eq:direct_conditional_score_covariance}
\end{equation}
Thus the score residual and outcome residual belong in the same conditional
block; they need not be independent within an observation.

The leading QTE CDF terms have projection $m_w(y,P_i)-F_w(y)$ and residual
weight $\ind{W_i=w}(1+K_M(i)/M)$. The QTT projections are
$W_i\{m_w(y,P_i)-F_{w\mid W=1}(y)\}/\pi$, with residual weights $W_i/\pi$
and $(1-W_i)K_{M,T}(i)/(\pi M)$ for the observed and counterfactual
components. The matching-discrepancy bounds just established make their
remainders $o_p(1)$. In QTT, replacing the empirical treatment share by
$\pi$ under the local sampling distribution in these centered leading terms is valid by its law of
large numbers and tightness of the fixed-denominator terms.

The score projections and CDF projections form a bounded, centered,
sum of vectors that are iid at each sample size. Their covariance matrix converges by
Assumption~\ref{ass:local_ps}(iii), so the ordinary triangular-array
CLT applies. Conditional on $\mathcal G_N$, the outcome residuals together
with $\widetilde s_i$ form independent centered vectors across $i$.
The limits of weighted averages of the first and second powers of matching frequencies apply to the conditional Bernoulli
covariance functions and to the link-weighted $C_w(y,p)$, which are bounded
and equicontinuous by Assumption~\ref{ass:local_ps}(ii).
The unweighted conditional score variances use the conditional moments of
$X$ and $XX'$ in part~(iii). That part also identifies the limiting
expectations of every covariance entry. Products of bounded conditional
moments preserve their $L_2$ convergence, and the smooth link weights
converge uniformly on the compact score range.

The largest normalized coefficient in the conditional block is bounded by
\[
 \frac{C}{\sqrt N}\max_i\{1+K_M(i)/M\}=o_p(1).
\]
Since the indicator and score residuals are bounded, this implies the
conditional Lindeberg condition. For a finite Cram\'er--Wold combination,
let $A_N$ be the projection block and $R_N$ the conditional block. Then
\[
 \E_{\theta_N}e^{\mathrm{i}(u'A_N+v'R_N)}
 =\E_{\theta_N}\left[e^{\mathrm{i}u'A_N}
       \E_{\theta_N}(e^{\mathrm{i}v'R_N}\mid\mathcal G_N)\right]
 \longrightarrow\varphi_A(u)\varphi_R(v).
\]
Here the inner conditional characteristic function converges in
probability, and hence in $L_1$ by boundedness, to a nonrandom Gaussian
characteristic function. This proves joint normality with covariance equal
to the sum of the projection and conditional-block covariances, including
singular cases. The moment bounds in Lemma~\ref{OA-lem:graph_array_moments} also justify
convergence of the finite-sample cross-covariances between the leading CDF
terms and the score; joint weak convergence alone would not imply moment
convergence.

\emph{The score cross-covariances.}
The vector $S$ is the Gaussian limit of $\mathcal S_N(\theta_N)$.
Write $\mathbb G_w(y)$ for the limit of
$\sqrt N\{\widehat F_{wN}(y;\theta_N)-F_w(y)\}$ and
$\mathbb G_{wT}(y)$ for the limit of
$\sqrt N\{\widehat F_{w\mid W=1,N}(y;\theta_N)
-F_{w\mid W=1,\theta_N}(y)\}$; the observed treated CDF is independent
of the matching parameter. These CDF variables are scalar and are
jointly Gaussian with the $k$-vector $S$. All expectations in the
remaining limiting displays are under $P^{\theta^*}$. A QTE projection
has zero score covariance because $\E\{b(W,P)\mid P\}=0$.
Equation~\eqref{OA-eq:direct_conditional_score_covariance} and the first
limits of averages involving matching frequencies therefore give
\begin{align*}
 \Cov(S,\mathbb G_1(y))
 &=\E\{f(X'\theta^*)C_1(y,P)/P\}=c_1(y),\\
 \Cov(S,\mathbb G_0(y))
 &=-\E\{f(X'\theta^*)C_0(y,P)/(1-P)\}=-c_0(y).
\end{align*}
For QTT the projection and residual covariances instead add to
\begin{align*}
 \Cov(S,\mathbb G_{1T}(y))
 &=\frac1\pi\E\left[f(X'\theta^*)
   \{\bar x(P)(m_1(y,P)-F_{1\mid W=1}(y))+C_1(y,P)\}\right]
   =\dot F_{1T}(y),\\
 \Cov(S,\mathbb G_{0T}(y))
 &=\frac1\pi\E\left[f(X'\theta^*)
   \left\{\bar x(P)(m_0(y,P)-F_{0\mid W=1}(y))
                       -\frac{P}{1-P}C_0(y,P)\right\}\right]\\
 &=\dot F_{0T}(y)-\widetilde\eta_{0T}(y).
\end{align*}
{
For the second identity, the conditional covariance decomposition gives
\[
\begin{aligned}
 &\E[X\{\mu_0(y,X)-F_{0\mid W=1}(y)\}\mid P]\\
 &\qquad=\bar x(P)\{m_0(y,P)-F_{0\mid W=1}(y)\}+C_0(y,P).
\end{aligned}
\]
Combining this decomposition with $1+P/(1-P)=1/(1-P)$ yields
the factor $f(X'\theta^*)/(1-P)$ in
$\widetilde\eta_{0T}(y)$.
}
These identities prove the off-diagonal blocks in
\eqref{OA-eq:pa_fixed_ate_joint} and \eqref{OA-eq:pa_fixed_att_joint}.
For thresholds in the finite collection,
$B_i(y)B_i(y')=B_i(y\wedge y')$, so the conditional Bernoulli covariance functions
and the same block argument give every asserted finite-dimensional
extension. The constants and convergence conditions used above are uniform
along bounded deterministic local sequences, as required.
\end{proof}

Combining the likelihood expansion with the joint indicator limits
gives the following result. Write $I=I_{\theta^*}$ and
$H_N=\sqrt N(\widehat\theta_N-\theta^*)$ for the information matrix
at the true parameter and the centered first-step statistic.
Superscripts $Q$ and $T$ distinguish the full-population CDF errors
used for QTE from the treated-population errors used for QTT.

\UseMainLemmaNumber{lem:main-local-score}
\begin{restatedlemma}[Joint local CDF--score and likelihood limits; restated]
\label{OA-oa:proof-main-local-score}
The likelihood conclusions below require
Assumptions~\ref{ass:sampling} and~\ref{ass:parametric_ps}.
For the joint CDF conclusions, also impose Assumptions~\ref{ass:pscore},
\ref{ass:cdf_smooth}, and \ref{ass:local_ps}(i)--(iii).
For $M=M_N$, replace Assumption~\ref{ass:pscore} by
Assumption~\ref{ass:divergingM} in this second set of conditions.

Under $P^{\theta_N}$, the likelihood and MLE satisfy
\[
\begin{aligned}
 \mathcal S_N(\theta_N)&\dto N(0,I),\qquad
 H_N=h_N+I^{-1}\mathcal S_N(\theta_N)+o_p(1),\\
 \log\frac{d(P^{\theta^*})^{\otimes N}}{d(P^{\theta_N})^{\otimes N}}
 &=-h_N'\mathcal S_N(\theta_N)-\tfrac12h_N'Ih_N+o_p(1),
\end{aligned}
\]
with remainders uniform on compact sets of local directions.
For fixed $y=(y_1,y_0)$ in the maintained threshold neighborhoods,
define
\[
\begin{aligned}
 G_{wN}^{Q}(y_w)
   &=\sqrt N\{\widehat F_{wN}(y_w;\theta_N)-F_w(y_w)\},\\
 G_{wN}^{T}(y_w)
   &=\sqrt N\{\widehat F_{w\mid W=1,N}(y_w;\theta_N)
                         -F_{w\mid W=1,\theta_N}(y_w)\},\\
 G_N^{A}(y)&=(G_{1N}^{A}(y_1),G_{0N}^{A}(y_0))',\qquad A\in\{Q,T\}.
\end{aligned}
\]
{Here $\widehat F_{1\mid W=1,N}(y;\theta_N)
=\widehat F_{1\mid W=1,N}(y)$, since the observed treated CDF
does not depend on the matching parameter.} Let $\Sigma_Q(y)$ have diagonal entries
$\Gamma_{11}(y_1),\Gamma_{00}(y_0)$ and off-diagonal entry
$\Gamma_{10}(y_1,y_0)$, and define $\Sigma_T(y)$ analogously from
$\Omega$. In the growing-$M_N$ case, use the corresponding entries
$\Gamma_{wv}^{\infty},\Omega_{wv}^{\infty}$ from
Section~\ref{sec:divergingM}. Define the $k\times2$ matrices
\[
 C_Q(y)=(c_1(y_1),-c_0(y_0)),\qquad
 C_T(y)=(\dot F_{1T}(y_1),\dot F_{0T}(y_0)-\widetilde\eta_{0T}(y_0)).
\]
Under the joint CDF conditions, for $A=Q,T$,
\[
 \begin{pmatrix}G_N^{A}(y)\\\mathcal S_N(\theta_N)\end{pmatrix}
 \dto N\!\left(0,
 \begin{pmatrix}\Sigma_A(y)&C_A(y)'\\ C_A(y)&I\end{pmatrix}\right),
\]
jointly for each finite collection of thresholds and along every such
local sequence. The matrices $C_Q,C_T$, and $I$ are the same in the
fixed- and growing-$M$ cases.
\end{restatedlemma}

\begin{proof}
Under Assumptions~\ref{ass:sampling} and
\ref{ass:parametric_ps}, Lemma~\ref{OA-lem:likelihood_expansion}
gives the score limit, the likelihood-ratio expansion, and
\[
 H_N=h_N+\sqrt N(\widehat\theta_N-\theta_N)
     =h_N+I^{-1}\mathcal S_N(\theta_N)+o_p(1).
\]
Its proof supplies the stated uniformity over local directions in compact sets.

Under the additional CDF conditions, apply
Lemma~\ref{OA-lem:joint_local_indicator_score} to every
$a=(a_1,a_0)'$. The exact identities
\eqref{OA-eq:pa_ate_cdf_identity}--\eqref{OA-eq:pa_att_cdf_identity}
identify its scalar first coordinate with $a'G_N^A(y)$, and
\eqref{OA-eq:pa_ate_cross}--\eqref{OA-eq:pa_att_cross_closed} give
\[
 \mathcal C_a(y)=C_Q(y)a,\qquad
 \mathcal C_{aT}(y)=C_T(y)a.
\]
The Cram\'er--Wold device therefore yields the displayed block
covariance matrix. The same argument applies jointly to any finite
threshold collection, as established in that lemma. For growing $M_N$,
the limit for the first power of the matching frequency, and hence $C_Q,C_T$, is unchanged;
the limits for squared matching frequencies replace the CDF covariance
coefficients by $\Gamma^\infty$ and $\Omega^\infty$.
The likelihood block is independent of the match count. No
differentiability of moving QTT quantiles is needed for these
fixed-threshold conclusions.
\end{proof}

\subsection{Rounded substitution}\label{OA-oa:discrete}\label{OA-oa:firststep-sign}

Fix a rounding constant $\delta>0$, a known
$\theta^\dagger\in\Theta$, and a rule for rounding ties. Put
\[
 q_{N,\delta}(v)_j=\frac\delta{\sqrt N}
       \operatorname{round}\!\left(\frac{\sqrt N v_j}\delta\right),
 \qquad
 \bar\theta_N(\delta)=
 \begin{cases}
 q_{N,\delta}(\widehat\theta_N),&q_{N,\delta}(\widehat\theta_N)\in\Theta,\\
 \theta^\dagger,&\text{otherwise}.
 \end{cases}
\]
This rule does not use $\theta^*$. Consistency and interiority make the probability of using the fixed substitute parameter
tend to zero. For $H_N=\sqrt N(\widehat\theta_N-\theta^*)$,
let $r_{N,\delta}$ round to
$\mathcal H_{N,\delta}=\delta\mathbb Z^k-\sqrt N\theta^*$.
When the rounded estimate lies in the parameter space,
$\sqrt N(\bar\theta_N-\theta^*)=r_{N,\delta}(H_N)$, and
$\|r_{N,\delta}(u)-u\|\le\sqrt k\,\delta/2$.
For fixed $\delta$, a parameter neighborhood of radius
$O(N^{-1/2})$ contains a bounded number of lattice points. We can
therefore separate expectations according to the cell containing
$H_N$, apply the joint limit at each deterministic cell center,
and add the resulting contributions. Each center uses its own
sets of selected matches. The next lemma formalizes this argument for
pointwise and functional statistics; the joint limit retains the
dependence between the statistic and the first-step error that
selects the cell. For a set $A$,
$\ell^\infty(A)$ denotes the space of bounded real functions with
supremum norm $\|h\|_A=\sup_{a\in A}|h(a)|$. In the functional case,
$\mathcal T$ denotes the index set; for uniform inference it is the
quantile interval in main Section~\ref{sec:uniform}.

\UseMainLemmaNumber{lem:main-rounded-transfer}
\begin{restatedlemma}[Rounded substitution; restated]
\label{OA-oa:proof-main-rounded-transfer}\label{OA-lem:rounded_gaussian_transfer}
Let $\mathbb D=\R^q$ or $\ell^\infty(\mathcal T)^q$, for a positive
integer $q$, with its Euclidean or supremum norm. Write
$\mathrm{BL}_1(\mathbb D)$ for functions bounded by one with
Lipschitz constant at most one, $\E^*$ and $\E_*$ for outer and inner
expectation, where $\E_*U=-\E^*(-U)$, and $\|\cdot\|$ for the
operator norm of a linear map from $\R^k$ to $\mathbb D$.
Let $(Z,H)$ be a centered tight Borel Gaussian pair,
$H\sim N(0,I^{-1})$, with $I$ positive definite. Suppose bounded
linear maps $K,D:\R^k\to\mathbb D$ satisfy
$R:=Z-KH\perp H$, where $\perp$ denotes independence.
Let $r_{N,\delta}$ be coordinatewise nearest rounding to
$\delta\mathbb Z^k-\sqrt N\theta^*$, with the fixed tie rule of
Section~\ref{subsec:estimated_matching}, and assume
$T_{N,\delta}=T_N\{r_{N,\delta}(H_N)\}$ except on an event of
probability $o(1)$. Suppose, for every deterministic bounded $h_N\to h$,
\[
 (T_N(h_N),H_N)\rightsquigarrow(Z+(D-K)h,H).
\]
In a function space this means joint convergence in outer
bounded-Lipschitz distance with asymptotic measurability; ordinary
joint weak convergence suffices in finite dimensions.
Then, for every fixed $\delta>0$,
\[
\begin{multlined}
 \limsup_{N\to\infty}\sup_{b\in\mathrm{BL}_1(\mathbb D)}
 \max\!\Bigl\{
 |\E^*b(T_{N,\delta})-\E b(R+DH)|,
 |\E_*b(T_{N,\delta})-\E b(R+DH)|\Bigr\}\\
 \le\|D-K\|\sqrt k\,\delta/2.
\end{multlined}
\]
For a single bounded Lipschitz $b$, the corresponding bound is
$\operatorname{Lip}(b)\|D-K\|\sqrt k\,\delta/2$.
\end{restatedlemma}

\begin{proof}
For random elements $U,V$ in $\mathbb D$, with $V$ measurable, write
\[
 d_{\mathrm{BL}}^{\mathrm{out}}(U,V)
 =\sup_{b\in\mathrm{BL}_1(\mathbb D)}
 \max\{|\E^*b(U)-\E b(V)|,|\E_*b(U)-\E b(V)|\}.
\]
Fix $\delta>0$ and a compact box $[-A,A]^k$. Its intersecting lattice
cells have a number bounded independently of $N$. From any subsequence,
extract a further subsequence along which the shift of the rounding grid, the retained
cell centers $h_{N,j}$, and their cube boundaries converge. The sequential
hypothesis applies to each center sequence. For its limiting Gaussian
pair, the first coordinate has the representation
\[
 Z+(D-K)h_j=R+KH+(D-K)h_j.
\]
This representation describes each pair separately and imposes no joint
limit on rematched statistics at different centers.

To pass from paired limits to cell-restricted expectations, bound each
cell indicator above and below by continuous functions of $H_N$ with
transition width $\eta$ at its boundary. The products of these functions
with $b(T_N(h_{N,j}))$, $b\in\mathrm{BL}_1$, have a common
bounded-Lipschitz norm at most $C(1+\eta^{-1})$. Hence their outer and
inner expectations converge uniformly over $b$. For either continuous
cell approximation $\chi_{N,j,\eta}$, boundedness of $b$ gives
\[
 |b(T_N(h_{N,j}))\{\ind{H_N\in C_{N,j}}-\chi_{N,j,\eta}(H_N)\}|
 \le\ind{H_N\in\partial_\eta C_{N,j}},
\]
where $C_{N,j}$ is the corresponding cell and
$\partial_\eta C_{N,j}$ its boundary strip of width $O(\eta)$.
This controls the error even when $b$ takes both signs.
Convergence of $H_N$ and the density of the
nonsingular Gaussian $H$ make its limiting probability vanish with
$\eta$. This proves, uniformly in $b$, convergence of both outer and
inner expectations restricted to every retained cell, including when the
joint Gaussian covariance is singular. Finite sums retain these bounds:
outer expectation is subadditive and inner expectation superadditive,
and the common limiting sum bounds both. Thus no measurability of an
unrestricted function-space statistic is silently assumed.

The omitted cells contribute at most the tail probabilities of $H_N$
and $H$, up to a fixed factor. Tightness sends these bounds to zero as
$A\to\infty$. The event requiring the fixed substitute parameter has probability tending to zero and the same negligible effect.
{
The comparison variable constructed from $(R,H)$ at the original,
possibly changing, shift of the rounding grid has the same subsequential limits.
} The subsequence principle therefore gives
\[
 d_{\mathrm{BL}}^{\mathrm{out}}\left(
 T_{N,\delta},\ R+DH+(D-K)\{r_{N,\delta}(H)-H\}\right)\longrightarrow0.
\]
The last perturbation has norm at most
$\|D-K\|\sqrt k\,\delta/2$. The Lipschitz inequality proves the claim.
{
This comparison law may depend on $N$ at fixed $\delta$; a unique
limit at a fixed rounding constant is not required.
}
\end{proof}

For a scalar local statistic, let $S\sim N(0,I)$,
$H=I^{-1}S$, $\Var(Z)=V$, and $b=\Cov(S,Z)$. Gaussian regression
uses $K h=b'h$, and a target derivative $d$ gives $D h=d'h$.
The lemma's limiting variance is
\[
 \Var(R+d'H)=V-b'I^{-1}b+d'I^{-1}d.
\]
In the pointwise applications, $Z$ is the Gaussian limit of the
true-score leading quantile contrast in
Corollary~\ref{OA-cor:true_score_linear}, and $I=I_{\theta^*}$.
For QTE, $b=-c_\tau$ and $d=0$; for QTT,
$b=c_{\tau T}$ and $d=d_{\tau T}$. These statements are Gaussian
limit identities, not same-sample linear expansions of fitted matching
statistics.

\begin{lemma}[Parameter proximity and matching]\label{OA-lem:score_proximity_not_graph}
For the logit link and $M=1$, there exist deterministic arrays with
uniformly bounded covariates, propensity scores in a fixed compact
subinterval of $(0,1)$, no opposite-arm matching ties, and parameters
$\theta_N,\vartheta_N$ satisfying
$\|\vartheta_N-\theta_N\|=N^{-1/2}$, such that at $y=1/2$,
\[
 \sqrt N\{\widehat F_{0\mid W=1,N}(y;\vartheta_N)
          -\widehat F_{0\mid W=1,N}(y;\theta_N)\}
       \longrightarrow\sqrt2.
\]
\end{lemma}

\begin{proof}
The complete construction is given in main
Appendix~\ref{app:parameter-proximity}. It verifies bounded
covariates, the $N^{-1/2}$ parameter distance, unique nearest matches,
and the nonzero limit by evaluating the two counterfactual CDFs
explicitly. The construction concerns deterministic arrays; it does
not assign a probability to these configurations under iid sampling.
\end{proof}

\subsection{Primitive sufficient conditions}\label{OA-oa:primitive}

The following optional conditions imply main Assumption
\ref{ass:local_ps}. Their $L_1$ extension over the entire support is restrictive:
it is not implied by a correctly specified logit or by smooth outcomes,
and can fail when index conditioning collapses a covariate distribution
at a support endpoint.

\begin{assumption}[Primitive local smooth-index regularity]\label{OA-ass:primitive_local_ps}
Let $\Theta_0\subset\operatorname{int}(\Theta)$ be a compact neighborhood
of $\theta^*$ and $\mathcal Y$ a compact union of neighborhoods of the
pointwise quantiles under consideration.
\begin{enumerate}[label=(\roman*)]
\item After a common coordinate permutation, write $X=(X_k,U')'$.
Its distribution has bounded density $g_X(x,u)$ relative to
$\dd x\,\nu(\dd u)$ on compact $\mathcal X$, where $\nu$ is finite;
extend $g_X$ by zero. Suppose $\inf_{\theta\in\Theta_0}|\theta_k|>0$.
Set
\[
 T_\theta=X'\theta,\quad
 x_\theta(t,u)=\frac{t-u'\theta_{-k}}{\theta_k},\quad
 H_\theta(t,u)=\{x_\theta(t,u),u'\}',
\]
and let $\mathcal I_\theta$ be the support of $T_\theta$.
These supports are intervals in a common compact $\mathcal I_0$,
with endpoints continuous in $\theta$. The index density
\[
 g_{T,\theta}(t)=|\theta_k|^{-1}
     \int g_X\{x_\theta(t,u),u\}\,\nu(\dd u)
\]
has a continuous version on its support, with one-sided continuity at
endpoints. Where it is positive, put
\[
 h_\theta(u\mid t)
 =\frac{|\theta_k|^{-1}g_X\{x_\theta(t,u),u\}}{g_{T,\theta}(t)}.
\]
These functions have continuously differentiable $L_1(\nu)$-valued
extensions to an open neighborhood of
$\{(t,\theta):\theta\in\Theta_0,t\in\overline{\mathcal I_\theta}\}$,
with uniformly bounded norms and first derivatives on a common
neighborhood. Outside the support they are extensions of conditional
moment versions, not asserted probability densities. The measure $\nu$
may include counting measure for finitely many discrete strata.
\item $F$ is strictly increasing and three times continuously
differentiable near $\mathcal I_0$, with
$0<\underline f_F\le f=F'\le\overline f_F<\infty$ and bounded
$f',f''$. Also
$F(\mathcal I_0)\subset[\underline p_0,\overline p_0]\subset(0,1)$.
\item For $w=0,1$, the conditional CDF $\mu_w(y,x,u)$ has density
$f^Y_{w\mid X}(y\mid x,u)=\partial_y\mu_w(y,x,u)$ near $\mathcal Y$.
For $\nu$-almost every $u$, these functions have continuously
differentiable extensions in $(y,x)$ to the neighborhood of the coordinate transformation in (i). Uniformly on that neighborhood,
\[
 |f^Y_{w\mid X}|+|\partial_yf^Y_{w\mid X}|
 +|\partial_x\mu_w|+|\partial_xf^Y_{w\mid X}|\le C.
\]
The conditional-distribution interpretation applies on $\mathcal X$;
outside that support the functions are smooth extensions. No derivative
in a discrete stratum is required.
\item For QTT, each $w,\tau$ has an interval
$[a_{w\tau T},b_{w\tau T}]\subset\operatorname{int}(\mathcal Y)$
and constants $\varepsilon_\tau,\underline f_Y>0$ such that, uniformly
in $\theta\in\Theta_0$,
\[
 F_{w\mid W=1,\theta}(a_{w\tau T})\le\tau-\varepsilon_\tau,
 \qquad
 F_{w\mid W=1,\theta}(b_{w\tau T})\ge\tau+\varepsilon_\tau,
\]
and $f^Y_{w\mid X}(y\mid x,u)\ge\underline f_Y$ throughout this
interval and $\mathcal X$.
\end{enumerate}
\end{assumption}

Part (i) makes conditioning on a nearby index stable, including at
support boundaries; its $L_1$ derivative condition is the substantive
restriction behind this set of sufficient conditions. Part (ii) transfers that
regularity from the index to the propensity score and maintains
overlap. Part (iii) controls changes in both the threshold and the
continuous covariate coordinate, while permitting discrete strata.
Part (iv) applies to QTT: it keeps each treated-population
quantile inside a region of positive density as the treatment
assignment law changes. These conditions are sufficient, rather than
necessary, for the local regularity used in the main results.

\begin{lemma}[Consequences of the primitive local conditions]\label{OA-lem:primitive_local_ps}
Suppose main Assumptions~\ref{ass:sampling} and~\ref{ass:parametric_ps}
and parts (i)--(iii) of Assumption~\ref{OA-ass:primitive_local_ps} hold.
For the QTT differentiability and quantile conclusions, also assume
part (iv) of Assumption~\ref{OA-ass:primitive_local_ps}.
Then main Assumption~\ref{ass:local_ps}(i)--(iii) holds, and
the zero-extended arm densities converge in $L_1$ uniformly on
compact local parameter sets. Under the stated QTT conditions, main
Assumption~\ref{ass:local_ps}(iv) holds and
\[
 \partial_\theta q_{w\tau\mid W=1}(\theta)
 =-\frac{\partial_\theta F_{w\mid W=1,\theta}
             \{q_{w\tau\mid W=1}(\theta)\}}
          {\partial_y F_{w\mid W=1,\theta}
             \{q_{w\tau\mid W=1}(\theta)\}}.
\]
The corresponding Taylor remainders are uniform for
$\theta=\theta^*+h/\sqrt N$ on each compact set of $h$.
\end{lemma}

\begin{proof}\label{OA-oa:proof-primitive-local}
All bounds below hold on a fixed neighborhood of $\theta^*$, so they
are uniform on compact local parameter sets. Restrict $\nu$ to the
compact projection of $\mathcal X$ onto the $U$ coordinates. At fixed
$\theta$, positive-density points are dense in the interval support
of $T_\theta$. The $L_1$ continuity of $h_\theta$ therefore supplies
a nonnegative density of total mass one at every support point,
concentrated on $\{u:H_\theta(t,u)\in\mathcal X\}$. These versions,
including endpoints and any interior zero of $g_{T,\theta}$, are
used in the integrals below.

\emph{Score laws.} Since $F$ is increasing, the score support is
$\mathcal P_\theta=F(\mathcal I_\theta)$, and with $t(p)=F^{-1}(p)$,
\begin{equation}
 g_{P,\theta}(p)=g_{T,\theta}\{t(p)\}/f\{t(p)\}.
 \label{OA-eq:primitive_score_density}
\end{equation}
The assumptions on the marginal index density and link give continuity
on this support. Bayes' rule yields
\begin{equation}
 g_{1,\theta}(p)=\frac p{\pi(\theta)}g_{P,\theta}(p),\qquad
 g_{0,\theta}(p)=\frac{1-p}{1-\pi(\theta)}g_{P,\theta}(p),
 \label{OA-eq:primitive_arm_densities}
\end{equation}
so both arm supports agree, and their ratio has the extension
\begin{equation}
 \rho_\theta(p)=\frac p{1-p}\frac{1-\pi(\theta)}{\pi(\theta)}.
 \label{OA-eq:primitive_density_ratio}
\end{equation}
Local overlap bounds this extension above and away from zero.

For $\nu$-almost every $u$, continuity of translation and nonzero
dilation in $L_1(\R)$ gives
\[
 \int\left|
 \frac{g_X\{x_\theta(t,u),u\}}{|\theta_k|}
 -\frac{g_X\{x_{\theta^*}(t,u),u\}}{|\theta_k^*|}
 \right|\dd t\longrightarrow0.
\]
Indeed, this continuity first holds for continuous functions of compact
support by dominated convergence, then for all $L_1$ functions by
approximation, since the affine transformations preserve the norm.
The integral is bounded by $2\int g_X(x,u)\dd x$, an integrable
envelope. Integration in $u$ gives
$\|g_{T,\theta}-g_{T,\theta^*}\|_1\to0$.
The common change of variable $p=F(t)$ preserves this distance, hence
$\|g_{P,\theta}-g_{P,\theta^*}\|_1\to0$. The Bayes formulas and
continuity of $\pi(\theta)$ give the same conclusion for both arm
densities. Continuity at $\theta^*$ makes all these convergences
uniform for $\theta=\theta^*+h/\sqrt N$, $h$ in a compact set.

\emph{One conditional-moment calculation.} Under $P^\theta$,
the assignment probability is constant given $T_\theta=t$.
Consequently
\begin{equation}
 \mathcal L_\theta(U\mid W=w,T_\theta=t)
 =\mathcal L(U\mid T_\theta=t).
 \label{OA-eq:primitive_balancing_index}
\end{equation}
For a scalar component $r_0$ of the class in main Assumption
\ref{ass:local_ps}(iii), define
$b_{w,r_0}(y,z)=\E[r_0(Y,W,X)\mid W=w,X=z]$.
These are components of $1,z,zz',\mu_w,z\mu_w,zz'\mu_w$.
Products of indicators reduce to the minimum threshold. For a weight
$a\in\{1,F,1-F,f,f/F,f/(1-F)\}$, a compatible version is
\begin{align}
 R_{w,r_0,a}(y,t,\theta)
 &:=\E_\theta[a(X'\theta)r_0(Y,W,X)\mid W=w,T_\theta=t]\notag\\
 &=a(t)\int b_{w,r_0}\{y,H_\theta(t,u)\}
                  h_\theta(u\mid t)\,\nu(\dd u).
 \label{OA-eq:primitive_general_moment}
\end{align}
The derivatives of the coordinate transformation
\[
 \partial_t x_\theta=1/\theta_k,\qquad
 \partial_{\theta_{-k}}x_\theta=-u/\theta_k,\qquad
 \partial_{\theta_k}x_\theta=-x_\theta/\theta_k
\]
are uniformly bounded. The same holds for $a,a'$, for the integrands
and their continuous-coordinate derivatives, and for the $L_1$
derivatives of $h_\theta$. Differentiating the displayed integral
therefore gives bounded first derivatives in $(t,\theta)$, uniformly
over all listed forms and $y\in\mathcal Y$. Dominated differentiation
also gives joint continuity in the indicated variables.

Taking $r_0=B_y$ and $a=1$ yields
$m_{w,\theta}\{y,F(t)\}=R_{w,B_y,1}(y,t,\theta)$.
Division of its bounded $t$ derivative by $f(t)\ge\underline f_F$
gives the required Lipschitz constant in $p$. Replacing $\mu_w$ by
$f^Y_{w\mid X}$ in the same integral proves the corresponding
boundedness, continuity, and equicontinuity for conditional densities.
The Bernoulli covariance function is
$m_{w,\theta}(y\wedge y',p)-m_{w,\theta}(y,p)m_{w,\theta}(y',p)$;
the score covariance is the difference of the conditional $X\mu_w$
moment and the product of the conditional $X$ and $\mu_w$ moments.
The same bounds apply to each, proving part (ii) of the main assumption.

For its part (iii), put $\Delta=\theta-\theta^*$,
$\theta_s=\theta^*+s\Delta$, and $t_s=X'\theta_s$.
The assumed extensions permit differentiation even at support
boundaries. Along this path,
\[
 \frac\dd{\dd s}R(y,t_s,\theta_s)
 =\partial_tR(y,t_s,\theta_s)X'\Delta
  +\partial_\theta R(y,t_s,\theta_s)'\Delta.
\]
Integration and bounded $X$ give, almost surely,
\begin{equation}
 \sup_{w,r_0,a,y}
 |R_{w,r_0,a}(y,X'\theta,\theta)
   -R_{w,r_0,a}(y,X'\theta^*,\theta^*)|
 \le C\|\theta-\theta^*\|.
 \label{OA-eq:primitive_moment_stability_pointwise}
\end{equation}
Taking $L_2(P^\theta)$ norms proves the asserted local stability.

\emph{Moving QTT quantiles.} Boundedness and smoothness permit
differentiation of
$F_{w\mid W=1,\theta}(y)=\E[F(X'\theta)\mu_w(y,X)]/\pi(\theta)$:
\begin{align}
 \partial_\theta F_{w\mid W=1,\theta}(y)
 &=\frac{\E[f(X'\theta)X
       \{\mu_w(y,X)-F_{w\mid W=1,\theta}(y)\}]}{\pi(\theta)},
 \label{OA-eq:primitive_treated_cdf_theta_derivative}\\
 \partial_y F_{w\mid W=1,\theta}(y)
 &=\frac{\E[F(X'\theta)f^Y_{w\mid X}(y\mid X)]}{\pi(\theta)}.
 \label{OA-eq:primitive_treated_cdf_y_derivative}
\end{align}
Part (iv) bounds this $y$-derivative away from zero on each stated
interval and brackets the quantile strictly inside it. The solution is
unique, and the implicit-function theorem gives the displayed quantile
derivative. Its continuity gives a Taylor remainder uniform on compact
local parameter sets. This proves the remaining conclusion.
\end{proof}

The set of sufficient conditions does not require a positive lower bound on the
marginal score density. Stronger density restrictions for nuisance
estimation and diverging neighborhoods, and the separate process
conditions for uniform inference, remain as stated in the main paper.

\section{Technical results for analytical variance estimation}\label{OA-app:variance}

The fixed- and diverging-match variance estimators are constructed in
main Section~\ref{sec:variance}. Their separate proofs
are in main Appendices~\ref{oa:proof-variance-consistency}
and~\ref{oa:proof-diverging-variance}; both use the same finite-sample
quadratic identities. The lemmas below establish uniform local-moment
consistency, weighted threshold replacement, the quadratic expansions,
and transfer to the rounded propensity-score parameter estimator. Conditional calculations use a
true propensity score under the deterministic local parameter; estimated thresholds, outcome-density values at the quantiles, and
the rounded parameter are substituted after those calculations.

\subsection{Local moment and threshold replacement bounds}\label{OA-oa:variance-local-moments}

For an observation $i$ at which a conditional moment is estimated, let $H_{L,w}^{(-i)}(i,\theta)$ contain
the $L$ nearest observations in arm $w$, ordered by
$(|p(X_j;\theta)-p(X_i;\theta)|,j)$ and excluding $i$ when it belongs
to that arm. Let $H_{L,w}(i,\theta)$ use the same rule with $i$ eligible.
The variance neighborhood is $H_{Q_N}(i,\theta)=H_{Q_N,W_i}(i,\theta)$;
tied scores are still ordered by observation index.
Thus $L$ counts neighbors for conditional-moment estimation, whereas $M$ counts
opposite-arm matches used for point estimation. The first lemma
controls local moment estimates over all evaluation observations and thresholds.
The second controls indicator changes at estimated thresholds when
the observations are weighted by their matching frequencies.

The local-moment result is part~(i) of main
Lemma~\ref{lem:main-variance-local-inputs}.
Assumptions~\ref{ass:sampling} and~\ref{ass:parametric_ps}
supply iid sampling, local overlap, and bounded covariates;
Assumption~\ref{ass:variance}(ii)--(iii) supplies the density,
continuity, and neighborhood-rate conditions. Uniformity over the
threshold permits evaluation at sample quantiles in the stated
neighborhoods. Multiplying an error by a common arm-specific
$O_p(1)$ scale factor preserves convergence to zero; this observation
will justify the estimated outcome-density values at the quantiles in the variance formulas.

\begin{lemma}[Uniform consistency of same-arm local moments]
\label{OA-lem:samearm_local_moments}
Suppose the observations at sample size $N$ are iid under $P^{\theta_N}$,
where $\theta_N$ is deterministic. Assume local overlap, bounded
$X$, and the uniform score-density and conditional-moment
conditions of Assumption~\ref{ass:variance}(ii). Let the number of neighbors for conditional-moment estimation satisfy
\[
 Q_N\longrightarrow\infty,\qquad
 \frac{\log N}{Q_N}\longrightarrow0,\qquad
 \frac{Q_N}{N}\longrightarrow0.
\]
For a uniform conclusion over bounded local directions, impose these
conditions with common bounds and continuity moduli. Form all
neighborhoods at the true propensity score under the local sampling distribution $P_i=p(X_i;\theta_N)$.
Let $\mathcal R_0$ be the class in Assumption~\ref{ass:local_ps},
with thresholds in the compact neighborhoods of the moment conditions,
and define
\[
 \begin{aligned}
 R_{w,N}(r_0,p)
 &=\mathbb E_{\theta_N}\{r_0(Y,W,X)\mid W=w,P_{\theta_N}=p\},\\
 \widehat R_{w,i,N}^{(-i)}(r_0)
 &=\frac1{Q_N}\sum_{j\in H_{Q_N,w}^{(-i)}(i,\theta_N)}
       r_0(Y_j,W_j,X_j).
 \end{aligned}
\]
Define $\widehat R_{w,i,N}(r_0)$ by allowing observation $i$ in the
neighborhood, and set these local averages to zero when a group has too few eligible observations.
Then
\[
\begin{aligned}
 \max_{i,w}\sup_{r_0\in\mathcal R_0}
 \left|\widehat R_{w,i,N}^{(-i)}(r_0)-R_{w,N}(r_0,P_i)\right|
 &=o_{P^{\theta_N}}(1),\\
 \max_{i,w}\sup_{r_0\in\mathcal R_0}
 \left|\widehat R_{w,i,N}(r_0)-R_{w,N}(r_0,P_i)\right|
 &=o_{P^{\theta_N}}(1).
\end{aligned}
\]
The local sample variances of $B_y$ and sample covariances of $(X,B_y)$
are uniformly consistent over the same evaluation observations and thresholds.
\end{lemma}

\begin{proof}
Choose $c>0$ below the uniform lower bound for both treatment-arm
probabilities. A binomial tail bound gives
\[
 \Pr_{\theta_N}\{\min(N_0,N_1)<cN\}\le C_0e^{-c_0N}.
\]
Let $\mathcal B_N=\{\min(N_0,N_1)\ge cN\}$ and
$r_N=CQ_N/N$. The lower bound
$g_{w,\theta_N}\ge\underline g>0$ on the common interval support
implies, uniformly over scores $p$ at which the moment is evaluated in that support, that
an arm-$w$ observation lies within $r_N$ of $p$ with probability
at least $\underline g r_N$ for all large $N$. This remains
valid at an endpoint, using the one-sided portion of the
interval. The uniform upper density bound ensures a positive
lower bound for the support length, while $r_N\to0$.
Conditional on the treatment labels and the score of observation $i$, the
other arm-$w$ scores are independent draws from $g_{w,\theta_N}$.
There are at least $cN-1$ of them. Choose $C$ sufficiently
large that the expected number within $r_N$ is at least $2Q_N$.
A binomial Chernoff bound, followed by a union bound over the
$N$ evaluation observations and two treatment groups, gives
\[
 \Pr_{\theta_N}\!\left[
 \mathcal B_N\cap\left\{
 \max_{i,w}\max_{j\in H_{Q_N,w}^{(-i)}(i,\theta_N)}
 |P_j-P_i|>CQ_N/N
 \right\}\right]
 \le 2Ne^{-c_1Q_N}=o(1).
\]
For all large $N$, every neighborhood exists on $\mathcal B_N$.
Combining the two probability bounds shows that all the required
neighborhoods exist and have radius at most $CQ_N/N$ with
probability tending to one.

We next bound the stochastic part of a local average uniformly
over thresholds. Conditional on
$\mathcal G_N=\sigma\{(W_i,P_i):i\le N\}$, the remaining
observation coordinates are independent across $i$, and each
neighborhood is a fixed set of indices. Every indicator-indexed
component has the form
$a(X_j)\mathbf1\{Y_j\le y\}$, where $a$ is a coordinate
monomial of degree at most two and $|a|\le B$ for a common
finite $B$. For a neighborhood $A$ of size $Q_N$, define
\[
 T_A(y)=\frac1{Q_N}\sum_{j\in A}
 \left[
 a(X_j)\mathbf1\{Y_j\le y\}
 -\mathbb E_{\theta_N}
   \{a(X_j)\mathbf1\{Y_j\le y\}\mid\mathcal G_N\}
 \right].
\]
Conditional symmetrization with independent Rademacher signs
$\varepsilon_j$ yields
\[
 \mathbb E_{\theta_N}\{\sup_y|T_A(y)|\mid\mathcal G_N\}
 \le\frac2{Q_N}\mathbb E_{\theta_N}
 \left[
 \mathbb E_\varepsilon
 \sup_y\left|\sum_{j\in A}
 \varepsilon_j a(X_j)\mathbf1\{Y_j\le y\}\right|
 \,\middle|\,\mathcal G_N
 \right].
\]
After conditioning also on the observations, order the indices
in $A$ by $(Y_j,j)$. A threshold sum is a partial sum in this
order. Doob's $L_2$ maximal inequality for the independent signs
therefore bounds its expected maximum by
$2\{\sum_{j\in A}a(X_j)^2\}^{1/2}\le2B\sqrt{Q_N}$.
It follows that the preceding conditional expectation is at
most $4B/\sqrt{Q_N}$. The suprema are measurable: the empirical
threshold functions and their conditional means have
right-continuous versions, so rational thresholds suffice on
the real line.

Changing one of the $Q_N$ conditional observations changes
$\sup_y|T_A(y)|$ by at most $2B/Q_N$. The bounded-differences
inequality consequently gives
\[
 \Pr_{\theta_N}\!\left\{
 \sup_y|T_A(y)|>\frac{4B}{\sqrt{Q_N}}+t
 \,\middle|\,\mathcal G_N
 \right\}
 \le \exp\{-Q_Nt^2/(2B^2)\}.
\]
The components without an indicator satisfy the same type of
bound by Hoeffding's inequality. There are finitely many
coordinate forms and at most $2N$ neighborhoods, one per observation and treatment group.
Taking a union bound with
$t=C_2\sqrt{\log N/Q_N}$ proves
\[
 \max_{i,w}\sup_{r_0\in\mathcal R_0}
 \left|
 \frac1{Q_N}\sum_{j\in H_{Q_N,w}^{(-i)}(i,\theta_N)}
 \{r_0(Y_j,W_j,X_j)-R_{w,N}(r_0,P_j)\}
 \right|
 =O_{P^{\theta_N}}\!\left(\sqrt{\frac{\log N}{Q_N}}\right).
\]
For a common modulus of continuity $\omega$, the conditional
mean bias on the radius event is bounded by
$\omega(CQ_N/N)=o(1)$. This proves the uniform first-moment
conclusion.

The raw products required for the stated variances and
covariances already belong to $\mathcal R_0$:
$B_y^2=B_y$, and the coordinate-weighted indicators and
products of two coordinates are included. For example,
\[
 \widehat C_{w,i}(y)
 =\frac{Q_N}{Q_N-1}
 \{\overline{XB}_{w,i}(y)
       -\overline X_{w,i}\,\overline B_{w,i}(y)\}.
\]
Uniform consistency of its factors and $Q_N/(Q_N-1)\to1$
give the covariance result; the variance calculation uses
$\overline B-\overline B^2$. The uniform bounds permit
substitution of random thresholds in the stated neighborhoods.
Multiplication by a common arm-specific random factor that is
$O_p(1)$ preserves an $o_p(1)$ error; this supplies the
versions divided by the corresponding outcome densities once the reciprocal density estimates
are bounded in probability. This algebra does not assert
conditional independence of the fitted, scaled outcomes.

{For $w\ne W_i$, the neighborhoods including or excluding observation $i$
coincide. For $w=W_i$, allowing observation $i$ replaces at most one
observation, changing a bounded local average by at most
$2B/Q_N$. The preceding conclusions therefore hold with either
convention.} All constants
and the modulus are uniform over the stated local sequences,
which proves the claimed uniformity.
\end{proof}

The next bound allows the estimated threshold and the weights determined by matching frequencies
to depend on the same sample. It is part~(ii) of main
Lemma~\ref{lem:main-variance-local-inputs}. In the applications,
quantile inversion supplies the threshold rate, and the matching
bounds supply the empirical moment of the weights. The moving local
QTT quantiles remain inside their fixed regularity neighborhoods.

\begin{lemma}[Replacing estimated thresholds in averages weighted by matching frequencies]
\label{OA-lem:weighted_threshold_replacement}
Suppose the observations at each sample size are iid under $P^{\theta_N}$,
where $\theta_N$ is deterministic. Let $q_N$ be deterministic, and
assume that, for some fixed $\eta>0$ and $C_f<\infty$, the marginal density of $Y$ under the local sampling distribution is bounded by $C_f$ on
$(q_N-\eta,q_N+\eta)$ for all sufficiently large $N$. Suppose
$\widehat q_N-q_N=O_{P^{\theta_N}}(N^{-1/2})$, and let the arbitrary
sample-dependent weights $A_{Ni}\ge0$ satisfy, for some fixed $s>1$,
\[
 \frac1N\sum_{i=1}^N A_{Ni}^s=O_{P^{\theta_N}}(1).
\]
For a uniform conclusion over bounded local directions, require the
density neighborhood, density bound, and stochastic bounds to be
uniform. Under these conditions, jointly for any fixed finite
collection of thresholds and weights,
\[
 \frac1N\sum_{i=1}^N A_{Ni}
 \left|\mathbf1\{Y_i\le\widehat q_N\}
             -\mathbf1\{Y_i\le q_N\}\right|
 =o_{P^{\theta_N}}(1).
\]
\end{lemma}

\Needspace{4\baselineskip}
\begin{proof}
Fix $C<\infty$. On
$\{\sqrt N|\widehat q_N-q_N|\le C\}$, each changed indicator
is bounded by $\mathbf1\{|Y_i-q_N|\le C/\sqrt N\}$.
For all sufficiently large $N$,
\[
 \mathbb E_{\theta_N}\left[
 \frac1N\sum_i\mathbf1\{|Y_i-q_N|\le C/\sqrt N\}
 \right]
 =
 \Pr_{\theta_N}\{|Y-q_N|\le C/\sqrt N\}
 \le \frac{2C_fC}{\sqrt N}.
\]
Markov's inequality thus gives
\[
 \frac1N\sum_i\mathbf1\{|Y_i-q_N|\le C/\sqrt N\}
 =O_{P^{\theta_N}}(N^{-1/2}).
\]
No independence between a weight, the threshold estimate, and
an observation is needed for the following pathwise
application of H\"older's inequality:
\[
 \begin{split}
 &\frac1N\sum_i A_{Ni}
 \left|\mathbf1\{Y_i\le\widehat q_N\}
             -\mathbf1\{Y_i\le q_N\}\right|\\
 &\qquad\le
 \left(\frac1N\sum_i A_{Ni}^s\right)^{1/s}
 \left(\frac1N\sum_i
       \mathbf1\{|Y_i-q_N|\le C/\sqrt N\}\right)^{(s-1)/s}
 =o_{P^{\theta_N}}(1)
 \end{split}
\]
on that event. The root-$N$ tightness assumption lets the
probability of its complement be made arbitrarily small by
then taking $C$ large. A finite union proves the joint
version, and the same inequalities prove the uniform version
when their constants and input stochastic bounds are uniform.
\end{proof}

The two preceding results give the local inputs used together in
the analytical-variance proof. Their hypotheses are kept separate
in the following restatement.

\UseMainLemmaNumber{lem:main-variance-local-inputs}
\begin{restatedlemma}[Local moments and moving thresholds; restated]
\label{OA-oa:proof-main-variance-local-inputs}
Consider an iid sample with true propensity scores $P_{iN}$ evaluated at the deterministic local parameter.
For part~(i), assume Assumptions~\ref{ass:sampling},
\ref{ass:parametric_ps}, and~\ref{ass:variance}(ii)--(iii). Let
$\mathcal R_0$ be the class in Assumption~\ref{ass:local_ps}, with
thresholds in the stated compact neighborhoods, and define
\[
 R_{w,N}(r_0,p)=\E_{\theta_N}[r_0(Y,W,X)\mid W=w,P_{\theta_N}=p].
\]
For part~(ii), let $q_N$ be deterministic and assume that the marginal outcome density under the local sampling distribution is uniformly bounded on a fixed neighborhood
of $q_N$, that $\widehat q_N-q_N=O_p(N^{-1/2})$, and that the
sample-dependent weights $A_{Ni}\ge0$ satisfy
$N^{-1}\sum_iA_{Ni}^s=O_p(1)$ for some fixed $s>1$.
For uniform versions, require the respective constants, continuity
moduli, and stochastic bounds to be uniform over the bounded local
sequences under consideration. Then the following conclusions hold
under their respective premises:
\begin{enumerate}[label=(\roman*)]
\item The local averages that exclude observation $i$ satisfy
\[
 \max_{i,w}\sup_{r_0\in\mathcal R_0}
 \left|\frac1{Q_N}\sum_{j\in H_{Q_N,w}^{(-i)}(i,\theta_N)}
 r_0(Y_j,W_j,X_j)-R_{w,N}(r_0,P_{iN})\right|=o_p(1).
\]
The same bound holds with $H_{Q_N,w}^{(-i)}$ replaced by $H_{Q_N,w}$.
Local variances of $B_y$ and covariances of $(X,B_y)$ are uniformly
consistent over the same thresholds.
\item For any fixed finite collection of such thresholds and weights,
\[
 \frac1N\sum_i A_{Ni}
   |\ind{Y_i\le\widehat q_N}-\ind{Y_i\le q_N}|=o_p(1).
\]
\end{enumerate}
\end{restatedlemma}

\begin{proof}
For part~(i), Assumptions~\ref{ass:sampling} and
\ref{ass:parametric_ps} give iid sampling, local overlap,
and bounded covariates. Assumption~\ref{ass:variance}(ii)
supplies the density and continuity conditions in
Lemma~\ref{OA-lem:samearm_local_moments}, while
part~(iii) implies $Q_N\to\infty$, $(\log N)/Q_N\to0$, and
$Q_N/N\to0$. That lemma proves both neighborhood versions.
Applying its raw-moment conclusion to $B_y$, $X$, and $XB_y$
and then subtracting the corresponding products of means proves
the variance and covariance assertions. The class
$\mathcal R_0$ is the notation from
Assumption~\ref{ass:local_ps}; no additional part of that
assumption is used here.

{For part~(ii), the stated density, root-$N$ rate, and
empirical-weight-moment premises are those of
Lemma~\ref{OA-lem:weighted_threshold_replacement}.
Its pathwise H\"older argument gives the asserted convergence
without an independence condition on the weights and outcomes.
The lemma also supplies the finite-collection and uniform versions.}
\end{proof}

\subsection{Quadratic matching averages}\label{OA-oa:variance-quadratic}
The quadratic expansions in main
Lemma~\ref{lem:main-quadratic-matching} retain the dependence
created by repeated use of observations as matches. Their matching premises follow from
Lemmas~\ref{OA-lem:matching_geometry} and
\ref{OA-lem:joint_local_indicator_score} for fixed $M$, or from
Lemma~\ref{OA-lem:divM_geometry_proof} for growing $M_N$.
Overlap ensures that both groups contain enough observations for matching with probability tending to one, and that the treated share has a positive limit.

\UseMainLemmaNumber{lem:main-quadratic-matching}
\begin{restatedlemma}[Quadratic matching averages; restated]
\label{OA-oa:proof-main-quadratic-matching}\label{OA-lem:quadratic_matching_average}
For an iid sample under the local sampling distribution, let $M\ge1$ be a deterministic integer and let
$Z_i=\zeta_N(Y_i,W_i,X_i)$ for a nonrandom uniformly bounded function
$\zeta_N$. At the true propensity score under the local parameter define
$z_w(p)=\E_{\theta_N}[Z_i\mid W_i=w,P_{iN}=p]$,
$\sigma_i^2=\Var_{\theta_N}(Z_i\mid W_i,P_{iN})$, and
$h_i=z_1(P_{iN})-z_0(P_{iN})$. Suppose $z_w$ is uniformly Lipschitz,
$\widehat\pi$ converges to a positive limit,
$\Prb_{\theta_N}\{\min(N_0,N_1)\ge M\}\to1$, and
\[
\begin{gathered}
 \frac1N\sum_i\frac1M\sum_{j\in J_M(i,\theta_N)}
 |P_{jN}-P_{iN}|=o_p(1),\\
 \frac1N\sum_i(1+K_i/M)^2=O_p(1),\qquad
 \max_i(1+K_i/M)=o_p(\sqrt N).
\end{gathered}
\]
On samples with fewer than $M$ observations in either arm, use empty
sets of matches and set the statistics below to zero. On the remaining samples,
set
\[
 \begin{aligned}
 D_i&=(2W_i-1)\left(Z_i-\frac1M\sum_{j\in J_M(i,\theta_N)}Z_j\right),&
 \bar D&=\frac1N\sum_iD_i,&\bar h&=\frac1N\sum_i h_i,\\
 D_i^T&=W_i\left(Z_i-\frac1M\sum_{j\in J_M(i,\theta_N)}Z_j\right),&
 \bar D_T&=\frac1{N_1}\sum_iD_i^T,&
 \bar h_T&=\frac1{N_1}\sum_iW_i h_i.
 \end{aligned}
\]
Then
\[
\begin{aligned}
 \frac1N\sum_i(D_i-\bar D)^2
 &=\frac1N\sum_i(h_i-\bar h)^2
   +\frac1N\sum_i(1+K_i/M^2)\sigma_i^2+o_p(1),\\
 \frac{N}{N_1^2}\sum_iW_i(D_i^T-\bar D_T)^2
 &=\frac1{N\widehat\pi^2}\sum_i
 \left[W_i(h_i-\bar h_T)^2+
 \{W_i+(1-W_i)K_{T,i}/M^2\}\sigma_i^2\right]+o_p(1).
\end{aligned}
\]
\end{restatedlemma}

\begin{proof}
Suppress local subscripts in this proof: $P_i=P_{iN}$,
$J_M(i)=J_M(i,\theta_N)$, $K_M(i)=K_i$, and
$K_{M,T}(i)=K_{T,i}$. All conditional expectations and variances are under
$P^{\theta_N}$. Condition on
$\mathcal G_N=\sigma\{(W_i,P_i):i\le N\}$ and set
$e_i=Z_i-z_{W_i}(P_i)$. Because the transform is observationwise and
nonrandom, the $e_i$ are conditionally independent across $i$, centered,
and uniformly bounded. The sets of selected matches and all the conditional moments are
$\mathcal G_N$-measurable. Work on the event that both treatment groups are large
enough and $N_1/N$ is bounded away from zero. The stated group-size
and treated-share conditions make its probability tend to one.

\emph{Full-sample quadratic average.}
Write $s_i=2W_i-1$, and define the matching-weight and signed-difference matrices
\[
 A_{ij}=M^{-1}\ind{j\in J_M(i)},\qquad
 B=\operatorname{diag}(s_1,\ldots,s_N)(I_N-A).
\]
Here $I_N$ is the $N\times N$ identity matrix. With
$D=(D_1,\ldots,D_N)'$, $h=(h_1,\ldots,h_N)'$, and
$e=(e_1,\ldots,e_N)'$, the vector decomposition is $D=h+Be+b$,
where the matching discrepancy is exactly
\[
 b_i=s_i\left\{z_{1-W_i}(P_i)
      -M^{-1}\sum_{j\in J_M(i)}z_{1-W_i}(P_j)\right\}.
\]
Uniform Lipschitz continuity and the discrepancy bounds give
\[
 \frac1N\sum_i|b_i|
 \le\frac{L}{N}\sum_i\frac1M
                  \sum_{j\in J_M(i)}|P_j-P_i|=o_p(1).
\]
The vectors $h$, $b$, and $Be$ have uniformly bounded coordinates.
Consequently every normalized product containing $b$ is negligible; in
particular, $N^{-1}\|b\|^2=o_p(1)$.

Set $\kappa_i=1+K_M(i)/M$ and $\kappa_{\max}=\max_i\kappa_i$.
The bounds on moments of matching frequencies imply
\[
 \frac1N\sum_i\kappa_i^2=O_p(1),\qquad
 \kappa_{\max}=o_p(\sqrt N).
\]
The absolute row sums of $B$ are two and its absolute column sums are
$\kappa_i$. Its Frobenius norm therefore satisfies
\[
 \|B\|_\infty=2,\qquad \|B\|_1=\kappa_{\max},\qquad
 \|B\|_F^2=N(1+M^{-1})\le2N.
\]
Here $\|\cdot\|_1$ and $\|\cdot\|_\infty$ are the maximum absolute
column-sum and row-sum norms, $\|\cdot\|_F$ is the Frobenius norm,
and $\|\cdot\|_{\mathrm{op}}$ is the Euclidean operator norm.
It follows that
\[
 \|B\|_{\mathrm{op}}^2\le2\kappa_{\max},\qquad
 \|B'B\|_F^2\le\|B\|_{\mathrm{op}}^2\|B\|_F^2
                 \le4N\kappa_{\max}.
\]

The full Gram matrix accounts for dependence created by matching.
Indeed,
\[
 B'B=I_N-A-A'+A'A.
\]
The terms $-A-A'$ retain directed and reciprocal matches, and $A'A$
records pairs of matches selected for the same observation. Repeated matching also makes
different rows of $Be$ correlated; independence is invoked for the original
residuals $e_i$, not for those matched rows. The diagonal is
\[
 (B'B)_{ii}=1+\frac{K_M(i)}{M^2},
\]
because $A_{ii}=0$ and each of the $K_M(i)$ uses of observation $i$ as a match contributes
$M^{-2}$. Conditional independence makes the off-diagonal products have
mean zero. The next bound controls their fluctuations.

For any symmetric $\mathcal G_N$-measurable matrix $H$, direct expansion gives
\begin{align*}
 \Var(e'He\mid\mathcal G_N)
 &=\sum_i H_{ii}^2
    \{\E(e_i^4\mid\mathcal G_N)-(\sigma_i^2)^2\}
    +4\sum_{i<j}H_{ij}^2\sigma_i^2\sigma_j^2\\
 &\le C\|H\|_F^2.
\end{align*}
This identity uses conditional independence and centering, and permits
different conditional distributions for the coordinates. Taking $H=B'B$
yields
\[
 \Var(N^{-1}e'B'Be\mid\mathcal G_N)
 \le C\frac{\kappa_{\max}}N=o_p(1),
\]
while
\[
 \E(N^{-1}e'B'Be\mid\mathcal G_N)
 =\frac1N\sum_i\left(1+\frac{K_M(i)}{M^2}\right)\sigma_i^2.
\]
Conditional Chebyshev proves concentration about this conditional mean.
Explicitly, if the displayed conditional variance is $v_N=o_p(1)$, the
unconditional deviation probability is bounded by
$\E[\min\{1,v_N/\varepsilon^2\}]\to0$ for each $\varepsilon>0$.
Thus convergence of an unconditional variance bound is unnecessary.

The conditional mean of $h'Be$ is zero, and
\[
 \Var(N^{-1}h'Be\mid\mathcal G_N)
 \le C N^{-2}\|B\|_{\mathrm{op}}^2\|h\|^2
 \le C\frac{\kappa_{\max}}N=o_p(1).
\]
To justify centering, the signed column sums are
$\sum_jB_{ji}=s_i\kappa_i$, because every observation matched to observation $i$ is
in the opposite treatment arm. Therefore
\[
 \Var\left(N^{-1}\sum_i(Be)_i\,\middle|\,\mathcal G_N\right)
 =\frac1{N^2}\sum_i\kappa_i^2\sigma_i^2=O_p(N^{-1}).
\]
Together with the discrepancy bound, this gives
$\bar D-\bar h=o_p(1)$. Expand
$N^{-1}\sum_iD_i^2-\bar D^2$, remove the negligible discrepancy and cross
terms, and subtract $\bar h^2$. This gives
\begin{equation}
 \frac1N\sum_i(D_i-\bar D)^2
 =\frac1N\sum_i(h_i-\bar h)^2
   +\frac1N\sum_i\left(1+\frac{K_M(i)}{M^2}\right)\sigma_i^2+o_p(1).
 \label{OA-eq:quadratic_full_graph}
\end{equation}

\emph{Treated-row quadratic average.}
Let $B_T$ be the $N_1\times N$ submatrix of $B$ containing the treated
rows, whose entries are
$\ind{i=j}-M^{-1}\ind{j\in J_M(i)}$. Write $h_T$ and $b_T$ for the
corresponding subvectors. For treated rows,
$D_T=h_T+B_Te+b_T$. The same discrepancy bound gives
$N^{-1}\sum_{i:W_i=1}|b_i|=o_p(1)$, and
\[
 \|B_T\|_{\mathrm{op}}^2\le2\kappa_{\max},\qquad
 \|B_T\|_F^2=N_1(1+M^{-1})\le2N.
\]
A treated column has one nonzero entry, from its own outcome, whereas
a control column contributes once for each treated observation matched to that control observation.
Hence
\[
 (B_T'B_T)_{ii}
 =W_i+(1-W_i)\frac{K_{M,T}(i)}{M^2}.
\]
Applying the preceding quadratic-form identity to $B_T'B_T$ and the
cross-term bound to $h_T'B_Te$ gives
\[
 \frac1N e'B_T'B_Te
 =\frac1N\sum_i
       \left\{W_i+(1-W_i)\frac{K_{M,T}(i)}{M^2}\right\}\sigma_i^2
       +o_p(1),\qquad
 N^{-1}h_T'B_Te=o_p(1).
\]
The column sums of $B_T$ are
$W_i-(1-W_i)K_{M,T}(i)/M$, so
\[
 \Var\left(N_1^{-1}\sum_{i:W_i=1}(B_Te)_i
                  \,\middle|\,\mathcal G_N\right)
 =\frac1{N_1^2}\sum_i
       \left\{W_i+(1-W_i)\left(\frac{K_{M,T}(i)}M\right)^2\right\}
       \sigma_i^2
 =O_p(N^{-1}).
\]
Here $(B_Te)_i$ is indexed by the treated observation being matched. Since
$N_1/N$ is bounded away from zero with probability tending to one,
$\bar D_T-\bar h_T=o_p(1)$. Expanding the centered sum over the treated
rows consequently gives
\begin{align*}
 \frac1N\sum_iW_i(D_i^T-\bar D_T)^2
 &=\frac1N\sum_iW_i(h_i-\bar h_T)^2\\
 &\quad+\frac1N\sum_i
       \left\{W_i+(1-W_i)\frac{K_{M,T}(i)}{M^2}\right\}\sigma_i^2
       +o_p(1).
\end{align*}
Multiplication by $\widehat\pi^{-2}=O_p(1)$ gives
\begin{equation}
\begin{aligned}
 \frac{N}{N_1^2}\sum_iW_i(D_i^T-\bar D_T)^2
 &=\frac1{\widehat\pi^2}\frac1N\sum_iW_i(h_i-\bar h_T)^2\\
 &\quad+\frac1{\widehat\pi^2}\frac1N\sum_i
     \left\{W_i+(1-W_i)\frac{K_{M,T}(i)}{M^2}\right\}\sigma_i^2
     +o_p(1),
\end{aligned}
 \label{OA-eq:quadratic_treated_graph}
\end{equation}
because $N^{-1}\widehat\pi^{-2}=N/N_1^2$.
Every bound in this proof remains uniform when its stated inputs
are uniform over bounded local directions.
\end{proof}

\emph{Corrections for repeated matching and feasible application.}
The correction coefficients follow from exact algebra. For every full-sample
matching frequency $K$,
\[
 1+\frac{K}{M^2}+\left(\frac KM\right)^2
       +\frac{2M-1}{M}\frac KM
 =\left(1+\frac KM\right)^2.
\]
For each control observation in the treated-population calculation,
\[
 \frac{K_T}{M^2}+\frac{K_T(K_T-1)}{M^2}
 =\left(\frac{K_T}M\right)^2.
\]
Thus adding the prescribed corrections produces the squared residual
weights in the CDF linearizations, for either matching regime. Replacing
$\sigma_i^2$ in the correction sums by uniformly consistent local variance
estimates changes those sums by $o_p(1)$: the uniform error is multiplied
by an $O_p(1)$ average of absolute correction coefficients, as follows
from the first two moments of normalized matching frequencies. No independence of the
local variance estimates and the sets of selected matches is required for this bound.

The conditional proof applies directly to deterministic thresholds and
division by the outcome densities at the quantiles, including their deterministic local movement, whenever
the stated uniform bounds hold. For the sample quantiles and estimated
densities, the weighted replacement argument in the proof of
Proposition~\ref{prop:variance_consistency}, based on
Lemma~\ref{OA-lem:weighted_threshold_replacement}, is applied after these
quadratic expansions using population thresholds and outcome densities have been established.

\subsection{Transfer to the rounded propensity-score parameter estimator}\label{OA-oa:variance-rounded}

The preceding arguments use a deterministic true score under each local
law. Lemma~\ref{lem:main-rounded-consistency}, restated below,
transfers their measurable error bounds to the rounded fitted parameter
under the original law. Its change-of-law argument uses
Assumptions~\ref{ass:sampling} and
\ref{ass:parametric_ps} in the local assignment experiment.

\UseMainLemmaNumber{lem:main-rounded-consistency}
\begin{restatedlemma}[Transfer of consistency to a rounded parameter; restated]
\label{OA-oa:proof-main-rounded-consistency}\label{OA-lem:rounded_nuisance_transfer}
In the assignment experiment of Section~\ref{subsec:estimated_matching}, suppose
Assumptions~\ref{ass:sampling} and~\ref{ass:parametric_ps} hold and
$\sqrt N(\widehat\theta_N-\theta^*)=O_{P^{\theta^*}}(1)$.
Let $\mathcal E_N(\theta)\ge0$ be jointly measurable, with the
stated definitions on samples where the statistic would otherwise be undefined included, and fix
$\delta>0$. Consider either of the following separate premises, each
required for every bounded deterministic sequence $h_N$, with
$\theta_N=\theta^*+h_N/\sqrt N$:
\[
 \text{(i)}\quad\mathcal E_N(\theta_N)=o_{P^{\theta_N}}(1),
 \qquad
 \text{(ii)}\quad\mathcal E_N(\theta_N)=O_{P^{\theta_N}}(1).
\]
The corresponding conclusions under the original law are
\[
 \text{(i)}\quad\mathcal E_N\{\bar\theta_N(\delta)\}=o_{P^{\theta^*}}(1),
 \qquad
 \text{(ii)}\quad\mathcal E_N\{\bar\theta_N(\delta)\}=O_{P^{\theta^*}}(1).
\]
\end{restatedlemma}

\begin{proof}
First make the change of law uniform on a bounded local
parameter set. Write
$\theta_N(h)=\theta^*+h/\sqrt N$,
$p_h(X)=p\{X;\theta_N(h)\}$, and $p_*(X)=p(X;\theta^*)$.
For $\|h\|\le B$, bounded covariates, the smooth link,
and local overlap give
\[
 \sup_x|p_h(x)-p_*(x)|\le CB/\sqrt N,\qquad
 \inf_xp_h(x)\{1-p_h(x)\}\ge c>0
\]
for all large $N$, where the supremum and infimum are over
the covariate support. The law of $X$ and the conditional law
of the observed outcome given $(W,X)$ are invariant in this
assignment experiment. Its sample likelihood ratio is
therefore
\[
 \mathcal L_{N,h}
 =\frac{\mathrm d(P^{\theta^*})^{\otimes N}}
        {\mathrm d(P^{\theta_N(h)})^{\otimes N}}
 =\prod_{i=1}^N
 \left\{\frac{p_*(X_i)}{p_h(X_i)}\right\}^{W_i}
 \left\{\frac{1-p_*(X_i)}{1-p_h(X_i)}\right\}^{1-W_i}.
\]
For one factor, its conditional second moment under the
local law equals
\[
 \frac{p_*(X)^2}{p_h(X)}
 +\frac{\{1-p_*(X)\}^2}{1-p_h(X)}
 =
 1+\frac{\{p_*(X)-p_h(X)\}^2}
          {p_h(X)\{1-p_h(X)\}}.
\]
Independence across observations gives
\[
 \sup_{\|h\|\le B}
 \mathbb E_{\theta_N(h)}(\mathcal L_{N,h}^2)
 \le (1+CB^2/N)^N\le e^{CB^2}.
\]
The reciprocal likelihood ratios satisfy the analogous
bound. In particular, for any measurable event $A$,
Cauchy--Schwarz yields
\[
 \Pr_{\theta^*}(A)
 \le e^{CB^2/2}\Pr_{\theta_N(h)}(A)^{1/2},
 \qquad \|h\|\le B.
\]
This is a uniform form of the local contiguity used here.

For part~(i), the deterministic-sequence premise implies, for every
$B,\varepsilon>0$,
\[
 \sup_{\|h\|\le B}
 \Pr_{\theta_N(h)}
 \{\mathcal E_N(\theta_N(h))>\varepsilon\}\longrightarrow0.
\]
Otherwise one could choose a violating bounded deterministic
sequence of directions on a subsequence of sample sizes,
contradicting the premise. The likelihood-ratio bound transfers
this uniform convergence to $P^{\theta^*}$.
For part~(ii), the same selection argument gives
\[
 \lim_{L\to\infty}\limsup_{N\to\infty}
 \sup_{\|h\|\le B}
 \Pr_{\theta_N(h)}\{\mathcal E_N(\theta_N(h))>L\}=0.
\]
Indeed, failure of uniform tightness supplies
$N_j\to\infty$, $L_j\to\infty$, and bounded $h_{N_j}$ for
which the tail probabilities stay positive, contradicting
tightness along that deterministic sequence. The preceding
Cauchy--Schwarz bound also transfers uniform tightness to
$P^{\theta^*}$.

Fix $\delta>0$. On
$\{\|\sqrt N(\widehat\theta_N-\theta^*)\|\le R\}$ and
the event that the rounded estimate lies in the parameter space,
\[
 \left\|\sqrt N\{\bar\theta_N(\delta)-\theta^*\}\right\|
 \le B_{R,\delta}:=R+\sqrt k\,\delta/2.
\]
The possible scaled values lie in
$\delta\mathbb Z^k-\sqrt N\theta^*$ intersected with this
bounded ball. There are at most
$C_k(1+R/\delta)^k$ such points, independently of $N$ and
of the shift of the rounding grid. Consequently,
\[
 \begin{split}
 &\Pr_{\theta^*}
 \{\mathcal E_N(\bar\theta_N(\delta))>\varepsilon\}\\
 &\quad\le
 \Pr_{\theta^*}\{\|\sqrt N(\widehat\theta_N-\theta^*)\|>R\}
 +\Pr_{\theta^*}(\text{fixed substitute parameter used})\\
 &\qquad+
 C_k(1+R/\delta)^k
 \sup_{\|h\|\le B_{R,\delta}}
 \Pr_{\theta^*}
 \{\mathcal E_N(\theta_N(h))>\varepsilon\}.
 \end{split}
\]
For fixed $(R,\delta)$ the last term tends to zero.
The probability of using the fixed substitute parameter tends to zero because $\theta^*$
is interior and the first step is consistent. Taking
$N\to\infty$ and then $R\to\infty$ proves consistency.

For tightness, first choose $R$ so that the first probability
is small. Keep $(R,\delta)$ fixed, replace $\varepsilon$
by $L$, and use the transferred uniform tightness to make
the finite-union term small by taking $L$ large. The
term for using the fixed substitute parameter remains negligible. At no stage is
independence asserted conditional on the fitted parameter.
\end{proof}

\section{Diverging matching neighborhoods}\label{OA-app:divergingM}\label{OA-oa:diverging-details}
\subsection{Matching geometry}\label{OA-oa:div-geometry}

Represent each selected match by the ordered pair $i\to j$
for $j\in J_M(i,\theta_N)$; this means that observation $j$
is used as a match for observation $i$. Throughout this section these matches
are formed at the true propensity score $P_{iN}=F(X_i'\theta_N)$ under the deterministic local sampling law $P^{\theta_N}$, where $\theta_N=\theta^*+h_N/\sqrt N$ and $h_N$ is bounded. Local overlap supplies $\epsilon_P>0$ such that both arm probabilities lie in $[\epsilon_P,1-\epsilon_P]$. Set $C_1=\epsilon_P/2$, $C_2=1-\epsilon_P/2$, and
\[
 \mathcal A_N=\{C_1N\le N_0\le C_2N\}.
\]
Hoeffding's inequality bounds the probability of its complement by $2\exp(-\epsilon_P^2N/2)$, uniformly along bounded local sequences. On $\mathcal A_N$, both arms eventually supply $M_N$ matches. Use the common tie rule and the stated definitions on samples where matching is unavailable; expressions requiring a nonempty group are assigned zero off $\mathcal A_N$.

Lemma~\ref{lem:main-diverging-geometry} is restated below;
its proof also records the arm-size conditional moment bound
\eqref{OA-eq:pd_reuse_moments} and the arm-normalized limit of averages involving matching frequencies
\eqref{OA-eq:divM_geometry_reuse}.
The density conditions in Assumptions~\ref{ass:local_ps}(i) and
\ref{ass:divergingM} control distances and repeated use of observations as matches;
Assumption~\ref{ass:local_ps}(ii) converts distances to CDF
increments. The conditional-moment convergence in part~(iii) is
used in the main distribution and variance proofs to identify their
limits, and is not needed for the matching bounds themselves.

\UseMainLemmaNumber{lem:main-diverging-geometry}
\begin{restatedlemma}[Matching distances and frequencies with an increasing number of matches; restated]
\label{OA-oa:proof-main-diverging-geometry}\label{OA-lem:divM_geometry}\label{OA-lem:divM_geometry_proof}
Suppose Assumptions~\ref{ass:sampling}, \ref{ass:parametric_ps},
\ref{ass:local_ps}(i)--(ii), and~\ref{ass:divergingM} hold, and let
$M=M_N$. For $w=0,1$, put
\[
 p_1(p)=p,\quad p_0(p)=1-p,\quad
 \rho_w(p)=\frac{p_{1-w}(p)}{p_w(p)},\quad
 a_{w,\infty}(p)=\frac1{p_w(p)},\quad
 b_{0,\infty}(p)=\frac{p^2}{1-p}.
\]
Let $s\ge1$ be fixed, let $j\in\{1,2\}$, and let $g_N$ be any uniformly bounded,
equicontinuous deterministic sequence on the common compact score
range. The suprema over $y$ below range over the compact target
neighborhoods. With the stated definitions on exceptional samples, the
following conclusions hold uniformly along bounded deterministic local
sequences, with a finite constant $C_s$ for each bound on their directions:
\[
\begin{gathered}
 D_{N,w}:=\frac1{\sqrt N}\sum_{i:W_i=1-w}\frac1M
                 \sum_{j\in J_M(i,\theta_N)}|P_{jN}-P_{iN}|=o_p(1),\\
 \sup_y\frac1{\sqrt N}\sum_{i:W_i=1-w}\frac1M
   \sum_{j\in J_M(i,\theta_N)}
   |m_{w,\theta_N}(y,P_{jN})-m_{w,\theta_N}(y,P_{iN})|=o_p(1),\\
 \sup_i\E_{\theta_N}(1+K_i/M)^s\le C_s,\qquad
   \frac1N\sum_i(1+K_i/M)^s=O_p(1),\\
   \frac{\max_i(1+K_i/M)}{\sqrt N}=o_p(1).
\end{gathered}
\]
Moreover,
\[
 \frac1N\sum_i\ind{W_i=w}g_N(P_{iN})(K_i/M)^j
 -\E_{\theta_N}\!\left[
 p_w(P_{\theta_N})g_N(P_{\theta_N})\rho_w(P_{\theta_N})^j
 \right]=o_p(1),
\]
and
\[
\begin{aligned}
 &\frac1N\sum_i\ind{W_i=w}(1+K_i/M)^2g_N(P_{iN})
 -\E_{\theta_N}[a_{w,\infty}(P_{\theta_N})g_N(P_{\theta_N})]=o_p(1),\\
 &\frac1N\sum_i(1-W_i)(K_{T,i}/M)^2g_N(P_{iN})
 -\E_{\theta_N}[b_{0,\infty}(P_{\theta_N})g_N(P_{\theta_N})]=o_p(1).
\end{aligned}
\]
\end{restatedlemma}

\subsection{Proof of the geometry lemma}\label{OA-oa:proof-diverging-geometry}

\begin{proof}
Fix $R<\infty$ and restrict the local directions to $\|h_N\|\le R$.
Constants may depend on $R$ and on the order of a moment, but not on
$N$ or the direction. Write $g=g_N$; in an arm-normalized average,
$a_{N,w}$ denotes any uniformly bounded, equicontinuous deterministic
sequence of weights.

\textit{Step 1: catchment intervals and moment bounds.}
First restrict to treatment-label configurations in $\mathcal A_N$,
so $M\le\min(N_0,N_1)$ for all sufficiently large $N$.
Condition on all treatment labels. In arm $w$, let $n=N_w$,
$n'=N_{1-w}$, and denote the score distributions in the matching group and
opposite group by $G_w$ and $G_{1-w}$.
Their densities are $g_w$ and $g_{1-w}$. The candidate matches are iid
from $G_w$, the observations being matched are iid from $G_{1-w}$, and the
two samples are independent. These statements concern the
true propensity score under the deterministic local parameter.

Write the ordered scores of candidate matches as $x_{(1)}<\cdots<x_{(n)}$
on their common support $[a,b]$. The scores of observations for
which the candidate of rank $j$ is one of the $M$ closest matches form,
up to endpoints of probability zero, the interval
$\mathcal C_j=[L_j,R_j]$, where
\[
 L_j=\begin{cases}
 a,&j\le M,\\
 (x_{(j-M)}+x_{(j)})/2,&j>M,
 \end{cases}
 \qquad
 R_j=\begin{cases}
 (x_{(j)}+x_{(j+M)})/2,&j+M\le n,\\
 b,&j+M>n.
 \end{cases}
\]
This follows by counting candidate matches closer than $x_{(j)}$
on either side of the observation being matched. It also gives the exact
boundary convention. Put
$U_{(j)}=G_w(x_{(j)})$, $U_{(0)}=0$, $U_{(n+1)}=1$,
$a_j=\max(0,j-M)$, and $b_j=\min(n+1,j+M)$. The probability of this catchment interval under $G_w$ satisfies
\[
 G_w(\mathcal C_j)\le T_j:=U_{(b_j)}-U_{(a_j)},
 \qquad b_j-a_j\le2M.
\]
For every fixed positive integer $s$, uniform-order-statistic
spacings give
\[
 \mathbb E(T_j^s\mid W_1,\ldots,W_N)
 =\prod_{\ell=0}^{s-1}\frac{b_j-a_j+\ell}{n+1+\ell}
 \le C_s(M/n)^s.
\]
The formula includes the degenerate full-interval spacing.
The density-ratio bound implies
$\alpha_j:=G_{1-w}(\mathcal C_j)\le C T_j$.
Conditional on the scores of candidate matches and treatment labels, the
matching frequency of this observation is binomial with parameters
$(n',\alpha_j)$. Its falling-factorial moments therefore
satisfy
\[
 \mathbb E\{(K_j)_s\mid W_1,\ldots,W_N\}
 =(n')_s\mathbb E(\alpha_j^s\mid W_1,\ldots,W_N)
 \le C_s(n'M/n)^s.
\]
Here $(z)_s=z(z-1)\cdots(z-s+1)$. Expressing an ordinary
integer moment as a finite sum of falling-factorial moments
shows that
\[
 \sup_j\mathbb E\{(K_j/M)^r\mid W_1,\ldots,W_N\}
 \le C_r\sum_{s=1}^r M^{s-r}(n'/n)^s\le C'_r
\]
when both arm sizes are proportional to $N$. An observation identified by its original index
has a uniform rank independent of the ordered scores
in its treatment group, so the same bound holds for each observation
conditional on $W_i=w,N_0=n_0$, uniformly over
$C_1N\le n_0\le C_2N$. Thus the stronger arm-size conditional
bound is
\begin{equation}
 \sup_{\substack{w\in\{0,1\}\\ n_0\in\mathbb Z,\ C_1N\le n_0\le C_2N}}
 \E_{\theta_N}\!\left[
 \left.\left\{\frac{K_{M,\theta_N}(i)}M\right\}^{r}
 \right|W_i=w,N_0=n_0\right]\le C_{r,R}.
 \label{OA-eq:pd_reuse_moments}
\end{equation}
It also holds conditional on $W_i=w,\mathcal A_N$, by averaging
over the admissible counts. Noninteger moments follow by
raising to the next integer moment and applying
Lyapunov's inequality. Since $K_j/M\le N$ and
$P^{\theta_N}(\mathcal A_N^c)$ is exponentially small,
the matching frequencies, with the stated zero values off this event, also have uniformly bounded fixed
moments without conditioning on $\mathcal A_N$. Adding one to the
normalized count preserves those bounds. Markov's inequality
therefore gives every empirical fixed-moment bound in the lemma.

\textit{Step 2: limits of weighted averages of matching frequencies at the fixed distribution.}
First take $\theta_N=\theta^*$, leaving $M=M_N$ free to grow.
This fixed-law step uses a modulus of continuity for an arm density:
each fixed density $g_w$ is continuous and positive on its compact
interval, hence uniformly continuous. Step 3 transfers the result to
the samples under the local distributions by coupling.
The density ratio
\[
 \lambda_w(p)=\frac{g_{1-w}(p)}{g_w(p)}
 =\frac{\pi_w}{\pi_{1-w}}\rho_w(p),
 \qquad \pi_w=P^{\theta^*}(W=w),
\]
is also bounded and uniformly continuous.

Work conditionally on group sizes satisfying $\mathcal A_N$, so each group contains a fixed positive fraction of the sample. For the interior
ranks $M<j\le n-M$, put
$S_j=U_{(j+M)}-U_{(j-M)}$. The beta-spacing mean and variance
imply, uniformly in these ranks,
\[
 \mathbb E\left[\left\{\frac{nS_j}{2M}-1\right\}^2
          \,\middle|\,W_1,\ldots,W_N\right]
 =O(M^{-1}+n^{-2}).
\]
Let $D_n$ be the largest distance between propensity scores between an
observation and either of its rank-$M$ neighbors, using
$a$ or $b$ at a missing boundary rank. The inverse CDF is
Lipschitz by the lower density bound. The uniform empirical
CDF bound, together with $M/n\to0$, thus gives $D_n=o_p(1)$,
uniformly for group sizes satisfying $\mathcal A_N$. For example, after
transformation to uniforms, each such distance in CDF scale
is at most $2M/n+2\|G_{w,n}-G_w\|_\infty+2/n$, where
$G_{w,n}(p)=n^{-1}\sum_{j=1}^n\ind{x_{(j)}\le p}$ is the empirical
CDF of scores in the matching group.

For a modulus $\omega_w$ of the fixed density, comparison
of the two halves of each catchment interval gives
\[
 \left|G_w(\mathcal C_j)-\tfrac12 S_j\right|
 \le C\omega_w(D_n)S_j,
 \qquad M<j\le n-M.
\]
The spacing moment bounds in Step 1 show that
$n^{-1}\sum_j(nS_j/M)^2=O_p(1)$ over the interior ranks.
The preceding display and the beta mean-square bound
therefore give the interior part of
\[
 \frac1n\sum_{j=1}^n
       \left\{\frac{nG_w(\mathcal C_j)}M-1\right\}^2=o_p(1).
\]
There are at most $2M$ boundary ranks. Step 1 bounds their
individual scaled catchment second moments uniformly, so
their expected contribution to this average is $O(M/n)$.
This proves the display including the boundaries.

The modulus of $\lambda_w$ gives
\[
 |\alpha_j-\lambda_w(x_{(j)})G_w(\mathcal C_j)|
 \le \omega_{\lambda_w}(D_n)G_w(\mathcal C_j).
\]
Consequently,
\[
 \frac1n\sum_j
 \left\{\frac{n\alpha_j}M-\lambda_w(x_{(j)})\right\}^2=o_p(1).
\]
Although the matching frequencies are dependent across candidate matches,
their individual conditional binomial variances suffice:
\[
 \mathbb E\left[
 \frac1n\sum_j\left\{\frac{K_j-n'\alpha_j}M\right\}^2
        \,\middle|\,W_1,\ldots,W_N,x_{(1)},\ldots,x_{(n)}\right]
 \le\frac{n'}{nM}.
\]
The bound uses the exact identity $\sum_j\alpha_j=M$,
since every observation in the opposite group selects exactly $M$ matches.
Since $M\to\infty$, the preceding conditional bounds yield
\[
 \frac1{N_w}\sum_{i:W_i=w}
 \{K_{M,\theta^*}(i)/M-(N_{1-w}/N_w)\lambda_w(P_i)\}^2=o_p(1),
\]
uniformly over group counts satisfying $\mathcal A_N$. For the actual iid
fixed-law sample, the unconditional arm-count law of large
numbers gives $N_{1-w}/N_w\to\pi_{1-w}/\pi_w$.
Combining these two facts with the negligible probability
that the group counts violate $\mathcal A_N$ shows that
\[
 \frac1{N_w}\sum_{i:W_i=w}
       \{K_{M,\theta^*}(i)/M-\rho_w(P_i)\}^2=o_p(1).
\]
The last display is an unconditional probability statement.
For any deterministic uniformly bounded weights $a_N$,
Cauchy--Schwarz and the empirical second-moment bound now
allow $K/M$ and $(K/M)^2$ to be replaced in the corresponding
averages weighted by matching frequencies by $\rho_w$ and $\rho_w^2$.
An iid triangular-array law of large numbers for the bounded
variables $\mathbf1\{W=w\}a_N(P)\rho_w(P)^r$ supplies the
population averages. This step does not require a common
modulus for $a_N$.

\textit{Step 3: transfer to the deterministic local laws.}
Let $g_{P,N}$ and $g_P$ be the zero-extended marginal score
densities under the local and fixed laws. Because the score
is the true propensity score under the local parameter, the two joint densities of
$(W,P)$ are $p g_{P,N}(p)$ and $(1-p)g_{P,N}(p)$, and
likewise at the fixed law. Thus their total-variation
distance is
\[
 \varepsilon_N=\tfrac12\int|g_{P,N}(p)-g_P(p)|\,\mathrm dp=o(1)
\]
uniformly along the specified local sequences, by
Assumption~\ref{ass:local_ps}(i).
Couple the $N$ local observations $(W_i^N,P_i^N)$ and
$N$ fixed-law observations $(W_i^*,P_i^*)$ independently
across $i$, using a maximal coupling for each pair.
Let $\mathcal D_N$ be the set of mismatched pairs. Then
$|\mathcal D_N|/N=o_p(1)$.

Form the sets of selected matches in both samples with the same $M_N$ and tie rule. On the
event that both samples have group sizes satisfying $\mathcal A_N$, an unchanged observation
has the same ordering of all unchanged candidate matches.
In each sample its selected unchanged matches form an initial
segment of this common ordering. Hence the number of
changed ordered matched pairs is at most
\[
 2M|\mathcal D_N|
 +2\sum_{i\in\mathcal D_N}(K_i^N+K_i^*).
\]
The first term accounts for changed observations being matched. For an
unchanged observation, the symmetric difference of its two
sets of matches is at most twice the total number of changed
matches selected in the two samples, which gives the second
term after summing over observations being matched. With
$x_i^N=K_i^N/M$ and $x_i^*=K_i^*/M$, this implies
\[
 \frac1N\sum_i|x_i^N-x_i^*|
 \le 2\frac{|\mathcal D_N|}N
       +\frac2N\sum_{i\in\mathcal D_N}(x_i^N+x_i^*)
 =o_p(1).
\]
The last assertion follows from H\"older's inequality and
the uniform empirical fixed-moment bounds in Step 1.
The group-size event $\mathcal A_N$ has probability tending to one for both samples.

For squared counts, truncate at $L<\infty$. The part where
both normalized counts are at most $L$ is bounded by
$2L N^{-1}\sum_i|x_i^N-x_i^*|$. The remaining absolute
difference is at most twice the sum of the two squared
tails. For any fixed $s>2$, their expected averages are
bounded by $C_sL^{2-s}$. Taking $N\to\infty$ and then
$L\to\infty$ proves
\[
 \frac1N\sum_i|(x_i^N)^2-(x_i^*)^2|=o_p(1).
\]
For a uniformly bounded deterministic weight, the weights
$\mathbf1\{W_i=w\}a_N(P_i)$ agree outside
$\mathcal D_N$. H\"older's inequality, now with a moment
strictly exceeding $r$, controls the weighted $r$th-power
terms on $\mathcal D_N$, for $r=1,2$. The local and
fixed-law averages weighted by matching frequencies therefore differ by
$o_p(1)$. A bounded extension of a weight outside its
score support under the local sampling distribution may be used for this comparison;
its values there do not change a quantity under the local sampling distribution.

The corresponding population averages differ by at most
a constant times $\varepsilon_N$, because $\rho_w$ and
the weights are bounded on the fixed overlap region.
Combining this observation with Step 2 proves
\begin{equation}
\begin{aligned}
 &\frac1N\sum_{i=1}^N\mathbf1\{W_i=w\}g_N(P_{iN})
       \left\{\frac{K_{M,\theta_N}(i)}M\right\}^{r}
 \\
 &\quad-\mathbb E_{\theta_N}
       \{\mathbf1\{W=w\}g_N(P_{\theta_N})\rho_w(P_{\theta_N})^r\}
 =o_{P^{\theta_N}}(1),\qquad r=1,2.
\end{aligned}
 \label{OA-eq:pd_reuse_graph_law}
\end{equation}
In particular, this holds for the bounded equicontinuous
families in the statement. No continuity modulus for the
local arm densities was used in the transfer, and no
rate for $\varepsilon_N$ relative to $M_N$ is needed.

\textit{Step 4: the variance forms and maximum weights.}
Expanding $(1+K/M)^2$, applying
\eqref{OA-eq:pd_reuse_graph_law}, and using the ordinary
bounded-variable law of large numbers for the constant
term give \eqref{OA-eq:pd_reuse_treated} and
\eqref{OA-eq:pd_reuse_control}, since under each local law
\[
 \mathbb E_{\theta_N}
 \{Wg_N(P_{\theta_N})/P_{\theta_N}^2\}
 =\mathbb E_{\theta_N}\{g_N(P_{\theta_N})/P_{\theta_N}\},
\]
\[
 \mathbb E_{\theta_N}
 \{(1-W)g_N(P_{\theta_N})/(1-P_{\theta_N})^2\}
 =\mathbb E_{\theta_N}
 \{g_N(P_{\theta_N})/(1-P_{\theta_N})\}.
\]
For a control observation, $K_{M,T,\theta_N}(i)=K_{M,\theta_N}(i)$;
it is selected as a match only for treated observations. The $w=0,r=2$
case of \eqref{OA-eq:pd_reuse_graph_law} therefore gives, together
with the two preceding identities,
\begin{align}
 \frac1N\sum_iW_i\left\{1+\frac{K_{M,\theta_N}(i)}M\right\}^{2}g(P_{iN})
 -\E_{\theta_N}\!\left[\frac{g(P_{\theta_N})}{P_{\theta_N}}\right]&=o_p(1),
 \label{OA-eq:pd_reuse_treated}\\
 \frac1N\sum_i(1-W_i)\left\{1+\frac{K_{M,\theta_N}(i)}M\right\}^{2}g(P_{iN})
 -\E_{\theta_N}\!\left[\frac{g(P_{\theta_N})}{1-P_{\theta_N}}\right]&=o_p(1),
 \label{OA-eq:pd_reuse_control}\\
 \frac1N\sum_i(1-W_i)\left\{\frac{K_{M,T,\theta_N}(i)}M\right\}^{2}g(P_{iN})
 -\E_{\theta_N}\!\left[\frac{P_{\theta_N}^2g(P_{\theta_N})}{1-P_{\theta_N}}\right]&=o_p(1).
 \label{OA-eq:pd_reuse_qtt}
\end{align}
For a fixed $r>2$, the uniform
moment bound and the union bound give
\[
 P^{\theta_N}\!\left\{\max_iK_{M,\theta_N}(i)/M
                                      >\epsilon\sqrt N\right\}
 \le C_r\epsilon^{-r}N^{1-r/2}\longrightarrow0.
\]
Adding $1/\sqrt N$ or using $K_{M,T}\le K_M$ gives
\begin{equation}
 \max_i\frac{1+K_{M,\theta_N}(i)/M}{\sqrt N}=o_p(1),\qquad
 \max_i\frac{K_{M,T,\theta_N}(i)/M}{\sqrt N}=o_p(1).
 \label{OA-eq:pd_max_weight}
\end{equation}

\textit{Step 5: matching distances and CDF discrepancy.}
Condition on the treatment labels and on an observation in the opposite treatment group
with score $p$. The scores of its candidate matches are independent
draws from $G_w$. If $D_{M,w}(p)$ is the distance to its
$M$th nearest match, the lower density bound ensures that an
interval of radius $t$ around $p$, intersected with the
score support, has probability under $G_w$ at least
$\underline g t$ for $0\le t\le b-a$. This also holds
at the endpoints. A binomial Chernoff bound gives
\[
 P^{\theta_N}\{D_{M,w}(p)>t\mid W_1,\ldots,W_N,p\}
 \le e^{-cN_wt},\qquad t\ge CM/N_w,
\]
within this range, with zero probability beyond the
support diameter. Integrating the tail yields
\[
 \mathbb E_{\theta_N}\{D_{M,w}(p)
                      \mid W_1,\ldots,W_N,p\}
 \le C M/N_w
\]
uniformly in $p$ and group sizes satisfying $\mathcal A_N$. The average
distance to the first $M$ matches is no larger.
Consequently, the expectation of the left side of
\eqref{OA-eq:pd_distance}, multiplied by
$\mathbf1\{\mathcal A_N\}$, is $O(M/\sqrt N)=o(1)$.
Markov's inequality and the negligible complement of
$\mathcal A_N$ give
\begin{equation}
 \frac1{\sqrt N}\sum_{i:W_i=1-w}\frac1M
 \sum_{j\in J_M(i,\theta_N)}|P_{jN}-P_{iN}|=o_{P^{\theta_N}}(1).
 \label{OA-eq:pd_distance}
\end{equation}
Finally, the common Lipschitz constant in
Assumption~\ref{ass:local_ps}(ii) bounds the left
side of \eqref{OA-eq:pd_cdf_discrepancy} by this distance
sum times that constant. Hence
\begin{equation}
 \sup_y\frac1{\sqrt N}\sum_{i:W_i=1-w}\frac1M
 \sum_{j\in J_M(i,\theta_N)}
 |m_{w,\theta_N}(y,P_{jN})-m_{w,\theta_N}(y,P_{iN})|=o_{P^{\theta_N}}(1).
 \label{OA-eq:pd_cdf_discrepancy}
\end{equation}
To obtain the arm-normalized statement
\eqref{OA-eq:divM_geometry_reuse}, divide
\eqref{OA-eq:pd_reuse_graph_law} by $N_w/N$. The bounded-variable law of
large numbers gives $N_w/N-\pi_{w,N}=o_p(1)$, where
$\pi_{w,N}=P^{\theta_N}(W=w)$ is bounded away from zero. The resulting
population ratio gives, for $r=1,2$,
\begin{equation}
 \mathbf1\{\mathcal A_N\}\left[
 \frac1{N_w}\sum_{i:W_i=w}a_{N,w}(P_{iN})
       \left\{\frac{K_{M,\theta_N}(i)}M\right\}^{r}
 -\E_{\theta_N}\{a_{N,w}(P_{\theta_N})\rho_w(P_{\theta_N})^r\mid W=w\}
 \right]\pto0.
 \label{OA-eq:divM_geometry_reuse}
\end{equation}
The full-sample limit of averages involving matching frequencies in the lemma is
\eqref{OA-eq:pd_reuse_graph_law}, using
$\E_{\theta_N}[\ind{W=w}\,u(P_{\theta_N})]
=\E_{\theta_N}[p_w(P_{\theta_N})u(P_{\theta_N})]$.
All bounds are uniform over the stipulated local sequences,
completing the proof.
\end{proof}

The limits of weighted averages involving matching frequencies require $M_N\to\infty$ and $M_N/N\to0$; the uncorrected CDF discrepancy additionally uses $M_N/\sqrt N\to0$, implied by the maintained polynomial rate. No fourth moment of $Y$ is needed because the indicator residuals are bounded. The local-law transfer above uses $L_1$ density stability and normalized counts of ordered matched pairs, without a common modulus for the local arm densities or a rate condition relating that density distance to $M_N$.

Theorem~\ref{thm:divergingM_qte_qtt} combines this geometry with
Lemmas~\ref{OA-lem:joint_local_indicator_score} and~\ref{OA-lem:bahadur};
main Appendix~\ref{oa:proof-diverging-limit} derives the two
limiting variances and the rounded score adjustment explicitly.
Main Appendix~\ref{oa:proof-diverging-variance} proves the
growing-match variance result separately, using these limits of averages involving matching frequencies and
the finite-sample quadratic identities proved in
Lemma~\ref{OA-lem:quadratic_matching_average}.

\section{Supplement to main Section~\ref{sec:uniform}: Uniform inference}
\label{OA-app:uniform}\label{OA-oa:uniform-implementation}

Main Appendix Sections~\ref{oa:proof-uniform-processes}
and~\ref{oa:proof-uniform-bands} prove
Theorems~\ref{thm:uniform_qte_qtt}
and~\ref{thm:feasible_uniform_bands}. This section proves the
CDF, inverse-map, and multiplier lemmas used there and gives the
covariance functions and conditions on the estimated observation contributions in detail.
The CDF argument evaluates matching at a deterministic parameter
under its local assignment law. The conditions on the estimated observation contributions hold
at each fixed rounding constant $\delta>0$ under the original law. Sampling and
coverage limits retain the order $N\to\infty$ followed by
$\delta\downarrow0$.

\subsection{Covariance functions of matched CDFs and functional convergence}
\label{OA-oa:matched-cdf-fclt}

Throughout this section, $\mathcal T=[\tau_L,\tau_U]\subset(0,1)$
is the compact interval of quantile indices in main
Section~\ref{sec:uniform}.
Let $r\in\{M,\infty\}$ label the fixed- and diverging-match regimes,
respectively, and put $M_r=M$ for $r=M$ and $M_r=M_N$ for $r=\infty$.
The fixed-match
coefficients are $a_w^M=a_w$ and $b_0^M=b_0$ from the main paper; their
limits are
\[
 a_1^\infty(p)=p^{-1},\qquad a_0^\infty(p)=(1-p)^{-1},\qquad
 b_0^\infty(p)=p^2/(1-p).
\]
Define
$\zeta_w(y,y';p)=m_w(y\wedge y',p)-m_w(y,p)m_w(y',p)$ and
${\psi_{wT}}(y,p)=m_w(y,p)-F_{w\mid W=1}(y)$.
The QTE CDF covariance functions are
\begin{align}
 \Gamma_{ww}^r(y,y')
 &=\Cov\{m_w(y,P),m_w(y',P)\}
       +\E\{\zeta_w(y,y';P)a_w^r(P)\},\quad w=0,1,\notag\\
 \Gamma_{10}(y,y')&=\Cov\{m_1(y,P),m_0(y',P)\}.
 \label{OA-eq:uniform-cdf-kernels-qte}
\end{align}
For QTT they are
\begin{align}
 \Omega_{11}(y,y')&=\pi^{-2}\E\!\left[
 P\{\zeta_1(y,y';P)+{\psi_{1T}}(y,P){\psi_{1T}}(y',P)\}\right],\notag\\
 \Omega_{00}^r(y,y')&=\pi^{-2}\E\!\left[
 P {\psi_{0T}}(y,P){\psi_{0T}}(y',P)+\zeta_0(y,y';P)b_0^r(P)\right],\notag\\
 \Omega_{10}(y,y')&=\pi^{-2}\E\{P {\psi_{1T}}(y,P){\psi_{0T}}(y',P)\}.
 \label{OA-eq:uniform-cdf-kernels-qtt}
\end{align}
Write $\Gamma_{10}^r=\Gamma_{10}$, $\Omega_{10}^r=\Omega_{10}$,
and $\Omega_{11}^r=\Omega_{11}$, and set
$\Gamma_{01}^r(y,y')=\Gamma_{10}(y',y)$ and
$\Omega_{01}^r(y,y')=\Omega_{10}(y',y)$.

For a normed function space $\mathbb D$, let $\mathrm{BL}_1(\mathbb D)$
be the real functions bounded by one with Lipschitz constant at most one,
and define
\[
 d_{\mathrm{BL}}^*(Z_N,Z)
 =\sup_{\varphi\in\mathrm{BL}_1(\mathbb D)}
       |\E^*\varphi(Z_N)-\E\varphi(Z)|.
\]
Here $\E^*$ denotes outer expectation and $\E_*U=-\E^*(-U)$.
Because the test class contains $-\varphi$, this distance controls
both expectations and their gap. Process convergence below has the
Hoffmann--J\o rgensen interpretation, with tight Borel limits; see
\citet{VanderVaartWellner1996}.

Lemma~\ref{lem:main-functional-cdf}, restated below, extends
the finite-threshold limits to the outcome index set needed for all
four quantile curves.

\UseMainLemmaNumber{lem:main-functional-cdf}
\begin{restatedlemma}[Local functional limits for matching CDFs; restated]
\label{OA-oa:proof-main-functional-cdf}\label{OA-lem:matched_cdf_fclt_main}
Fix $A\in\{Q,T\}$ and $r\in\{M,\infty\}$. Suppose
Assumptions~\ref{ass:sampling}, \ref{ass:cdf_smooth},
\ref{ass:parametric_ps}, and~\ref{ass:uniform} hold. Require
Assumption~\ref{ass:local_ps}(i)--(iii) for $A=Q$ and
Assumption~\ref{ass:local_ps}(i)--(iv) for $A=T$, together with
Assumption~\ref{ass:pscore} for $r=M$ or
Assumption~\ref{ass:divergingM} for $r=\infty$.
Let $\theta_N=\theta^*+h_N/\sqrt N$, with $h_N$ a bounded deterministic
sequence, and evaluate matching at $\theta_N$ under $P^{\theta_N}$.
The outcome set $\mathcal Y$ in Assumption~\ref{ass:local_ps} contains
compact neighborhoods of all four quantile ranges on $\mathcal T$.
For $w=0,1$, define
\[
\begin{aligned}
 \mathbb G_{wN}^{r,Q}(y)
   &=\sqrt N\{\widehat F_{wN}^{r}(y;\theta_N)-F_w(y)\},\\
 \mathbb G_{wN}^{r,T}(y)
   &=\sqrt N\{\widehat F_{w\mid W=1,N}^{r}(y;\theta_N)
                            -F_{w\mid W=1,\theta_N}(y)\}.
\end{aligned}
\]
Then, in joint outer bounded-Lipschitz distance with asymptotic
measurability, uniformly over local directions in each compact subset
of $\R^k$,
\[
 (\mathbb G_{0N}^{r,A},\mathbb G_{1N}^{r,A},\mathcal S_N(\theta_N))
 \rightsquigarrow(\mathbb G_0^{r,A},\mathbb G_1^{r,A},S)
 \quad\text{in }\ell^\infty(\mathcal Y)^2\times\R^k.
\]
The limit is centered Gaussian with {continuous paths in the outcome index} and
$S\sim N(0,I_{\theta^*})$. Its CDF covariance functions are
$\Gamma_{wv}^r$ for $A=Q$ and $\Omega_{wv}^r$ for $A=T$, as defined
in Section~\ref{sec:uniform}; its CDF--score covariances are
\[
\begin{aligned}
 \Cov\{S,\mathbb G_1^{r,Q}(y)\}&=c_1(y),&
 \Cov\{S,\mathbb G_0^{r,Q}(y)\}&=-c_0(y),\\
 \Cov\{S,\mathbb G_1^{r,T}(y)\}&=\dot F_{1T}(y),&
 \Cov\{S,\mathbb G_0^{r,T}(y)\}
     &=\dot F_{0T}(y)-\widetilde\eta_{0T}(y).
\end{aligned}
\]
\end{restatedlemma}

\begin{proof}
Assumption~\ref{ass:sampling} supplies independent sampling and
overlap. The local density condition in Assumption~\ref{ass:local_ps}(i),
together with~\ref{ass:pscore} or~\ref{ass:divergingM},
supplies the bounds on matching distances and frequencies.
Assumptions~\ref{ass:cdf_smooth} and~\ref{ass:local_ps}(ii)
control conditional CDF increments, while part~(iii) identifies their
local covariance limits. For QTT, part~(iv) supplies the differentiable
treated-population center and its derivative.
Assumption~\ref{ass:uniform} supplies compact neighborhoods of
the quantile ranges on which these bounds apply.
Assumption~\ref{ass:parametric_ps}
supplies the bounded finite-dimensional likelihood-score block.
These conditions give the finite-threshold joint limit in
Lemma~\ref{OA-lem:joint_local_indicator_score}; the argument below adds
uniform remainder control and tightness.

All quantities initially use the deterministic local law
$P^{\theta_N}$. Let $\mathcal Y$ be a finite union of compact intervals
within the stated neighborhoods, put
$P_{iN}=p(X_i;\theta_N)$,
$m_{w,N}(y,p)=\Prb_{\theta_N}(Y\le y\mid W=w,P_{\theta_N}=p)$,
and $\pi_N=\Prb_{\theta_N}(W=1)$.
Write $F_{wT,N}=F_{w\mid W=1,\theta_N}$ and
$B_i(y)=\ind{Y_i\le y}$. For a fixed $c>0$ below the uniform overlap
bound, $\mathcal A_N=\{\min(N_0,N_1)\ge cN\}$ has exponentially small
complement, uniformly along bounded local sequences. Use the stated definitions
on exceptional samples, and define residual weights to be zero off
$\mathcal A_N$ without evaluating unavailable sets of matches.

\emph{Uniform decompositions.}
With every matching count evaluated at $\theta_N$, define
\[
\begin{aligned}
 \mathbb A_{wN}(y)&=N^{-1/2}\sum_i\{m_{w,N}(y,P_{iN})-F_w(y)\},\\
 \mathbb A_{wT,N}(y)&=(\pi_N\sqrt N)^{-1}
       \sum_iW_i\{m_{w,N}(y,P_{iN})-F_{wT,N}(y)\}.
\end{aligned}
\]
{Index the four residual CDF contributions by
$b\in\{0,1,0T,1T\}$, where $0,1$ refer to the full population
and $0T,1T$ to the treated population. Let
$\mathbb R_{bN}^r(y)=N^{-1/2}\sum_i\omega_{bi,N}^r
\{B_i(y)-m_{W_i,N}(y,P_{iN})\}$, with}
\begin{align*}
 \omega_{wi,N}^r&=\ind{\mathcal A_N}\ind{W_i=w}
                         \{1+K_{M_r}(i)/M_r\},\quad w=0,1,\\
 \omega_{1T,i,N}&=\ind{\mathcal A_N}W_i/\pi_N,\qquad
 \omega_{0T,i,N}^r=\ind{\mathcal A_N}
                    (1-W_i)K_{M_r,T}(i)/(\pi_NM_r).
\end{align*}
{The weight and residual for $b=1T$ do not depend on $r$,
so their superscripts are suppressed.}
Exact matching algebra on $\mathcal A_N$ gives
\begin{align}
 \mathbb G_{wN}^r&:=\sqrt N(\widehat F_{wN}^r-F_w)
       =\mathbb A_{wN}+\mathbb R_{wN}^r+\rho_{wN}^r,
       \quad w=0,1,\label{OA-eq:fclt-qte-decomp}\\
 \mathbb G_{1T,N}&:=\sqrt N(\widehat F_{1\mid W=1,N}-F_{1T,N})
       =\frac{\pi_N}{\widehat\pi}
                   (\mathbb A_{1T,N}+\mathbb R_{1T,N}),
       \label{OA-eq:fclt-qtt-treated}\\
 \mathbb G_{0T,N}^r&:=\sqrt N(\widehat F_{0\mid W=1,N}^r-F_{0T,N})
       =\frac{\pi_N}{\widehat\pi}
                   (\mathbb A_{0T,N}+\mathbb R_{0T,N}^r)+\rho_{0T,N}^r,
       \label{OA-eq:fclt-qtt-control}
\end{align}
where $\widehat\pi=N_1/N$. Uniform Lipschitz continuity in the score
argument bounds each QTE discrepancy by
\[
 \|\rho_{wN}^r\|_{\mathcal Y}
 \le \frac C{\sqrt N}\sum_{i:W_i=1-w}\frac1{M_r}
                      \sum_{j\in J_{M_r}(i)}|P_{jN}-P_{iN}|.
\]
The QTT bound has the additional $O_p(1)$ factor $\widehat\pi^{-1}$.
The fixed-match local geometry in
Lemma~\ref{OA-lem:joint_local_indicator_score}, using
Lemma~\ref{OA-lem:matching_geometry}, makes these bounds $o_p(1)$.
Lemma~\ref{OA-lem:divM_geometry_proof} does so for
$M_N=o(\sqrt N)$. This proves a supremum remainder bound directly,
rather than inferring one from fixed-threshold expansions.

\emph{Finite-dimensional limits and moment inputs.}
Lemma~\ref{OA-lem:joint_local_indicator_score} applies to every finite
collection of thresholds and the score. Its limits for matching averages under deterministic local parameters and conditional-moment stability identify the covariance functions
above in both matching regimes. In particular, conditional on
$\mathcal G_N=\sigma\{(W_i,P_{iN}):i\le N\}$, the treated QTE residual
covariance on $\mathcal A_N$ is
\[
 N^{-1}\sum_i W_i\{1+K_{M_r}(i)/M_r\}^2
 \zeta_{1,N}(y,y';P_{iN}),
\]
whose limit is $\E\{\zeta_1(y,y';P)a_1^r(P)\}$.
The other residual blocks give the $a_0^r$ and $b_0^r$ terms.
The likelihood-score residual and outcome residual within one
observation remain in the same conditional covariance block;
conditional independence across observations does not remove this
within-observation covariance.

The conditional density bound gives, on each outcome interval,
$|m_{w,N}(y,p)-m_{w,N}(y',p)|\le C_Y|y-y'|$ uniformly along local
sequences. The same bound applies to the relevant population CDFs.
The matching geometry lemmas also give, for each residual weight array and every
fixed $s>2$, $\max_i\E_{\theta_N}|{\omega_{bi,N}^r}|^s\le C_s$.
Suppress its index and set
$A_N^2=N^{-1}\sum_i\omega_{Ni}^2$ and
$b_N=N^{-1/2}\max_i\omega_{Ni}$.
Then $A_N=O_p(1)$ and
\[
 \Prb_{\theta_N}\{b_N(\log N)^2>\varepsilon\}
 \le C_s\varepsilon^{-s}N^{1-s/2}(\log N)^{2s}\longrightarrow0.
\]

\emph{Tightness.}
Each projection process is a normalized sum of independent centered
functions at each sample size. An individual increment is bounded by
$C|y-y'|$, including the uniformly bounded $W_i/\pi_N$ factor for QTT.
The fourth-moment expansion gives
$\E_{\theta_N}|\mathbb A(y)-\mathbb A(y')|^4\le C|y-y'|^4$.
Together with bounded variance at one threshold, this proves tightness
of the continuous projection processes on each compact interval.

For a residual process $R_N$, conditional on $\mathcal G_N$ the
weights are fixed and observations independent. Bernstein's inequality
therefore gives
\[
 \Prb_{\theta_N}\{|R_N(y')-R_N(y)|>t\mid\mathcal G_N\}
 \le 2\exp\!\left[-\frac{t^2}
 {2\{C_YA_N^2|y-y'|+b_Nt/3\}}\right].
\]
This uses a true propensity score under the deterministic local parameter, not conditioning on an
estimated parameter. Rescale one outcome interval to $[0,1]$.
For its dyadic grid $\mathcal D_j$ of spacing $2^{-j}$, let
$\Delta_j$ be the largest adjacent-grid increment. A union bound yields
\[
 \Prb_{\theta_N}\{\Delta_j>
 C(A_N\sqrt{j2^{-j}}+b_Nj)\mid\mathcal G_N\}\le2e^{-j}.
\]
Take $L_N=\lceil2\log_2N\rceil$. Except on a conditional event of
probability at most $Ce^{-j_0}$, this bound holds for
$j_0\le j\le L_N$. For a finest cell $[u,v]$, nonnegative weights
and monotonicity of the uncentered weighted CDF imply
\[
 \sup_{y\in[u,v]}|R_N(y)-R_N(u)|
 \le \Delta_{L_N}
       +2C_Y(v-u)N^{-1/2}\sum_i\omega_{Ni}
 \le\Delta_{L_N}+C\sqrt N A_N2^{-L_N}.
\]
Chaining nested grids, including these within-cell increments, gives
\[
 \sup_{|y-y'|\le2^{-j_0}}|R_N(y)-R_N(y')|
 \le C\{A_N\sqrt{j_0 2^{-j_0}}+b_NL_N^2
                              +\sqrt N A_N2^{-L_N}\}.
\]
Taking $N\to\infty$ and then $j_0\to\infty$ proves asymptotic
equicontinuity in outer probability. The finite-grid bounds themselves
are measurable, and the fixed-threshold variance is bounded by
$\E A_N^2$. A finite union handles all residual arrays and outcome
intervals. Tightness now permits replacement of $\pi_N$ by
$\widehat\pi$ in the QTT decompositions.

\emph{Joint convergence and local uniformity.}
Interpolate the CDF processes on a fixed finite grid, leaving the
finite-dimensional score unchanged. These Borel interpolations have
the joint finite-dimensional limit; their supremum errors are bounded
by twice the oscillation over one cell. The preceding bounds make
those errors negligible as the grid is refined after $N\to\infty$.
The limiting Gaussian increments have variance at most $C|y-y'|$
and fourth moment at most $C|y-y'|^2$, so they have continuous versions.
Their interpolation errors vanish as well. The bounded-Lipschitz
triangle inequality proves joint functional convergence,
asymptotic measurability, and a tight Borel continuous-path limit.

All bounds apply along every bounded deterministic $h_N$.
A failure of local uniformity over a compact set would select a
deterministic sequence along a subsequence with nonvanishing
bounded-Lipschitz distance, contradicting the result just proved.
This argument concerns uniformity across local sampling laws; it
does not assert continuity of realized sets of selected matches in $\theta$.
Finally, the covariance block in Lemma~\ref{OA-lem:joint_local_indicator_score}
gives, at $\theta^*$,
\begin{equation}
\begin{aligned}
 \Cov\{S,\mathbb G_1^r(y)\}&=c_1(y),&
 \Cov\{S,\mathbb G_0^r(y)\}&=-c_0(y),\\
 \Cov\{S,\mathbb G_{1T}(y)\}&=\dot F_{1T}(y),&
 \Cov\{S,\mathbb G_{0T}^r(y)\}&=\dot F_{0T}(y)-\widetilde\eta_{0T}(y).
\end{aligned}
\label{OA-eq:pu-cdf-score-cov}
\end{equation}
The covariance identities persist in the functional limit because each
finite set of CDF evaluations and the score has the same joint limit.
\end{proof}

\subsection{Uniform inversion and true-score quantile covariance functions}
\label{OA-oa:uniform-inverse}

The inverse expansion accommodates jumps in the estimated CDF.
Lemma~\ref{lem:main-uniform-inverse} gives the deterministic
derivative and its joint stochastic consequence; it is restated here
before the proof.

\UseMainLemmaNumber{lem:main-uniform-inverse}
\begin{restatedlemma}[Uniform derivative of quantile inversion; restated]
\label{OA-oa:proof-main-uniform-inverse}\label{OA-lem:uniform_inverse_map}
Let $G$ be a CDF and let the interior of a compact interval $\mathcal Y$
contain $q_\tau=G^{-1}(\tau)$ for every $\tau\in\mathcal T$.
Suppose $G$ is continuously differentiable near $\mathcal Y$, with
$g=G'$ bounded above and away from zero along the quantile curve.
Write $C(\mathcal Y)$ for the continuous real functions on $\mathcal Y$
and $\|u\|_{\mathcal Y}=\sup_{y\in\mathcal Y}|u(y)|$.
In the deterministic setting, let $G_N$ be CDFs, $t_N\downarrow0$,
and $h\in C(\mathcal Y)$ satisfy
$\|(G_N-G)/t_N-h\|_{\mathcal Y}\to0$.
For the stochastic assertion, let $\widehat G_N$ be random CDFs
and $V_N\in\R^d$ a statistic of fixed dimension such that
\[
 (\sqrt N(\widehat G_N-G),V_N)
 \rightsquigarrow(\mathbb G,V)
 \quad\text{in }\ell^\infty(\mathcal Y)\times\R^d,
\]
where $\mathbb G$ has continuous paths.
Then the deterministic inverse expansion is
\[
 \sup_{\tau\in\mathcal T}
 \left|\frac{G_N^{-1}(\tau)-q_\tau}{t_N}
                  +\frac{h(q_\tau)}{g(q_\tau)}\right|\to0,
\]
and the stochastic inverse limit is
\[
 (\sqrt N(\widehat G_N^{-1}-G^{-1}),V_N)
 \rightsquigarrow(-\mathbb G(q_\cdot)/g(q_\cdot),V)
 \quad\text{in }\ell^\infty(\mathcal T)\times\R^d.
\]
\end{restatedlemma}

\begin{proof}
The inverse-function theorem makes $q_\tau$ continuous. Its compact
range lies inside an interval $\mathcal Y_0\subset\operatorname{int}
(\mathcal Y)$ on which $g\ge g_0>0$. Integration gives, uniformly in
$\tau$ for small $\epsilon>0$,
$G(q_\tau+\epsilon)-\tau\ge g_0\epsilon$ and
$\tau-G(q_\tau-\epsilon)\ge g_0\epsilon$.
Put $q_{N\tau}=G_N^{-1}(\tau)$ and
$r_N=\|G_N-G\|_{\mathcal Y}=O(t_N)$. Monotonicity and these
inequalities give
$\sup_\tau|q_{N\tau}-q_\tau|\le2r_N/g_0=O(t_N)$, with equality of
quantiles when $r_N=0$. For large $N$, the endpoints of $\mathcal Y$
bracket all target probabilities, so local CDF control suffices.

Put $e_N=(G_N-G)/t_N-h$. Continuity of $G,h$ bounds the largest
jump of $G_N$ on $\mathcal Y_0$ by
$2t_N\|e_N\|_{\mathcal Y}=o(t_N)$.
The generalized-inverse inequalities consequently give
$G_N(q_{N\tau})-\tau=o(t_N)$ uniformly in $\tau$.
Uniform continuity of $g$ and $h$ now yields
\[
 0=g(q_\tau)(q_{N\tau}-q_\tau)+t_Nh(q_\tau)+o(t_N)
 \quad\text{uniformly on }\mathcal T.
\]
Division by $t_Ng(q_\tau)$ gives
\begin{equation}
 \sup_{\tau\in\mathcal T}
 \left|\frac{G_N^{-1}(\tau)-q_\tau}{t_N}
                       +\frac{h(q_\tau)}{g(q_\tau)}\right|\to0.
 \label{OA-eq:pu-inverse-derivative}
\end{equation}
Applying this expansion to every admissible convergent direction
shows that the inverse map is Hadamard differentiable, tangentially
to $C(\mathcal Y)$, with derivative
$h\mapsto-h(q_\cdot)/g(q_\cdot)$. The derivative is continuous on
$C(\mathcal Y)$ because $g(q_\tau)$ is uniformly positive.
The stochastic conclusion follows by applying this derivative to the
CDF limit with $t_N=N^{-1/2}$. Joint convergence follows from the
continuous product map $(h,z)\mapsto(-h(q_\cdot)/g(q_\cdot),z)$,
which leaves the auxiliary finite-dimensional coordinate unchanged.
\end{proof}

\subsubsection*{True-score processes and their covariance functions}
\label{OA-oa:true-score-processes}
Under deterministic local laws, the preceding CDF limit and inverse
derivative give the locally centered quantile--score limits
\begin{align}
 \mathbb Z_{\Delta,0}^r(\tau)
 &=-\frac{\mathbb G_1^r(q_{1\tau})}{f_1^Y(q_{1\tau})}
   +\frac{\mathbb G_0^r(q_{0\tau})}{f_0^Y(q_{0\tau})},
       \label{OA-eq:pu-true-qte-process}\\
 \mathbb Z_{T,0}^r(\tau)
 &=-\frac{\mathbb G_{1T}(q_{1\tau\mid W=1})}
               {f_{1\mid W=1}^Y(q_{1\tau\mid W=1})}
   +\frac{\mathbb G_{0T}^r(q_{0\tau\mid W=1})}
               {f_{0\mid W=1}^Y(q_{0\tau\mid W=1})}.
       \label{OA-eq:pu-true-qtt-process}
\end{align}
The local QTT center is $\Delta_{\tau\mid W=1}(\theta_N)$.
The uniform expansion and cancellation of its deterministic change in the treated-population CDF are derived in the proof of main
Theorem~\ref{thm:uniform_qte_qtt}, Appendix
Section~\ref{oa:proof-uniform-processes}.
All quantities in the following limiting covariance functions are at $\theta^*$.
With $s_1=-1$, $s_0=1$, bilinearity gives
\begin{align}
 K_\Delta^r(\tau,\tau')
 &=\sum_{w,v=0}^1
 \frac{s_ws_v\,\Gamma_{wv}^r(q_{w\tau},q_{v\tau'})}
      {f_w^Y(q_{w\tau})f_v^Y(q_{v\tau'})},
       \label{OA-eq:pu-qte-kernel}\\
 K_T^r(\tau,\tau')
 &=\sum_{w,v=0}^1
 \frac{s_ws_v\,\Omega_{wv}^r(q_{w\tau\mid W=1},q_{v\tau'\mid W=1})}
      {f_{w\mid W=1}^Y(q_{w\tau\mid W=1})
       f_{v\mid W=1}^Y(q_{v\tau'\mid W=1})}.
       \label{OA-eq:pu-qtt-kernel}
\end{align}
In particular, the covariance functions evaluated at equal quantile indices reproduce the pointwise variances.
Equation~\eqref{OA-eq:pu-cdf-score-cov} gives
\begin{equation}
 \Cov\{S,\mathbb Z_{\Delta,0}^r(\tau)\}=-c_\tau,\qquad
 \Cov\{S,\mathbb Z_{T,0}^r(\tau)\}=c_{\tau T}.
 \label{OA-eq:pu-quantile-score-cov}
\end{equation}
Continuous Gaussian paths imply mean-square continuity, so these
coefficient functions are continuous and bounded on $\mathcal T$.
No QTE--QTT cross-covariance function is needed for the separate band statements.

\subsection{Estimated observation contributions to the multiplier process}\label{OA-oa:uniform-arrays}

Use the definitions of the estimated auxiliary quantities in main Section~\ref{sec:variance}, with
$\vartheta_N=\bar\theta_N(\delta)$,
$\widehat P_i=p(X_i;\vartheta_N)$, and
$\widehat s_i=s_{\vartheta_N}(Y_i,W_i,X_i)$.
Every matching set and neighborhood uses this same parameter and $M_r$.
The regular event requires
$\min(N_0,N_1)\ge\max(M_r,Q_N+1,J_N+1)$, invertible $\widehat I$,
and four positive estimated outcome-density denominators uniformly
along the estimated quantile curves. On its complement set all
observation contributions to the multiplier process, and any otherwise undefined point estimates, to
zero without evaluating an unavailable inverse or denominator.
The covariance is then zero and its standardizing factor is
$\sqrt{\underline v_N}$. The assumptions below make this definition on exceptional samples
asymptotically immaterial; a numerical lower bound for variance does not replace an
outcome-density denominator.

With the same deterministic tie rule, define the leave-one-out
conditional-CDF estimate
\[
 \widehat m_{w,i}(y)=J_N^{-1}
   \sum_{j\in H_{J_N,w}^{(-i)}(i,\vartheta_N)}\ind{Y_j\le y},
 \qquad J_N\to\infty,\quad J_N/N\to0,\quad(\log N)/J_N\to0.
\]
When there are too few eligible observations, set the neighborhood to the empty set and its
local CDF to zero. The conditional-CDF count $J_N$ need not equal the
variance/covariance count $Q_N$. The estimates
$\widehat C_{w,i},\widehat c_\tau,\widehat c_{\tau T},
\widehat d_{\tau T}$ retain their definitions in
Section~\ref{sec:variance}, including divisor $Q_N-1$ for
local covariance. Suppress the common parameter and matching count
in estimated quantiles.

The following estimated observation contributions form the CDF multiplier process and retain the observed matching frequencies:
\begin{align*}
 \widehat\phi_{wi}^r(y)
 &=\widehat m_{w,i}(y)-\widehat F_{wN}(y;\vartheta_N)
  +\ind{W_i=w}\{1+K_{M_r,\vartheta_N}(i)/M_r\}
                   \{B_i(y)-\widehat m_{w,i}(y)\},\quad w=0,1,\\
 \widehat\phi_{1T,i}(y)
 &=\frac{W_i}{\widehat\pi}\{B_i(y)-\widehat F_{1\mid W=1,N}(y)\},\\
 \widehat\phi_{0T,i}^r(y)
 &=\frac{W_i}{\widehat\pi}
       \{\widehat m_{0,i}(y)-\widehat F_{0\mid W=1,N}(y;\vartheta_N)\}
   +\frac{(1-W_i)K_{M_r,T,\vartheta_N}(i)}{\widehat\pi M_r}
       \{B_i(y)-\widehat m_{0,i}(y)\}.
\end{align*}
The QTT counterfactual contribution includes the term reflecting variation in the composition of the treated population.
The corresponding estimated observation contributions for quantile effects are
\begin{align*}
 \widehat\psi_{\Delta i}^r(\tau)
 &=-\frac{\widehat\phi_{1i}^r(\widehat q_{1\tau})}
             {\widehat f_1^Y(\widehat q_{1\tau})}
   +\frac{\widehat\phi_{0i}^r(\widehat q_{0\tau})}
             {\widehat f_0^Y(\widehat q_{0\tau})}
   +\widehat c_\tau'\widehat I^{-1}\widehat s_i,\\
 \widehat\psi_{Ti}^r(\tau)
 &=-\frac{\widehat\phi_{1T,i}(\widehat q_{1\tau\mid W=1})}
             {\widehat f_{1\mid W=1}^Y(\widehat q_{1\tau\mid W=1})}
   +\frac{\widehat\phi_{0T,i}^r(\widehat q_{0\tau\mid W=1})}
             {\widehat f_{0\mid W=1}^Y(\widehat q_{0\tau\mid W=1})}
   +(\widehat d_{\tau T}-\widehat c_{\tau T})'
                                      \widehat I^{-1}\widehat s_i.
\end{align*}
Center them as
$\widetilde\psi_{ai}^r=\widehat\psi_{ai}^r-
N^{-1}\sum_j\widehat\psi_{aj}^r$, $a=\Delta,T$.
For independent standard Gaussian $\xi_i$, independent of the sample,
\begin{equation}
 \widehat{\mathbb Z}_a^{*,r}(\tau)
   =N^{-1/2}\sum_i\xi_i\widetilde\psi_{ai}^r(\tau),\qquad
 \widehat K_a^{*,r}(\tau,\tau')
   =N^{-1}\sum_i\widetilde\psi_{ai}^r(\tau)
                   \widetilde\psi_{ai}^r(\tau').
 \label{OA-eq:pu-multiplier-cov-exact}
\end{equation}
Its conditional covariance is exactly $\widehat K_a^{*,r}$.
Use $\widehat s_a^r(\tau)^2=
\max\{\widehat K_a^{*,r}(\tau,\tau),\underline v_N\}$ consistently for
standardization of both the multiplier and sampling statistics. Its diagonal and the
closed-form analytical variance estimate the same limit under their
respective conditions, but need not agree in a finite sample.

\paragraph{Measurability.}
Each estimated quantile is a step function with finitely many
data-dependent breakpoints. All other $\tau$-dependence in the estimated observation contributions above is through
those quantiles, using the formulas for estimating auxiliary quantities in main
Section~\ref{sec:variance}. These estimated observation contributions,
standardizing factors, and multiplier processes are therefore step functions on a common finite
partition of $\mathcal T$. Include each endpoint and one representative
from each nonempty open interval. Evaluation on this measurably chosen
set gives the exact supremum, including values at jumps.
The tie rule makes both breakpoints and evaluations measurable.
The supremum is consequently jointly measurable in data and
multipliers, and its conditional law and lower conditional quantile
are measurable. {
This supplies the conditionally separable versions in main
Assumption~\ref{ass:uniform_feasible}(ii). The asymptotic
increment bound is a separate requirement in
Section~\ref{OA-oa:uniform-feasible-conditions}.
}

\paragraph{Population counterparts of the observation contributions.}\label{OA-oa:oracle-arrays}
Choose a fixed regular neighborhood $\mathcal V$ of $\theta^*$ on
which the population quantiles and positive outcome densities at those quantiles are
defined and $I_\theta$ is nonsingular. At deterministic
$\theta\in\mathcal V$, form the same sets of matches, with the stated definitions when matching is unavailable, from
$P_{i,\theta}=p(X_i;\theta)$ and the same observed $W_i,B_i$.
Define $\psi_{ai}^{r,\circ}(\tau;\theta)$ by the displayed CDF and
quantile-contribution formulas with the following exact substitutions:
\[
\begin{array}{c@{\quad\mapsto\quad}l}
 \widehat m_{w,i}(y)&m_{w,\theta}(y,P_{i,\theta})\\
 \widehat F_{wN}(y)&F_w(y)\\
 \widehat F_{w\mid W=1,N}(y)&F_{w\mid W=1,\theta}(y)\\
 \widehat\pi,\ \widehat I,\ \widehat s_i&
       \pi(\theta),\ I_\theta,\ s_\theta(Y_i,W_i,X_i)\\
 \widehat q_{w\tau},\ \widehat q_{w\tau\mid W=1}&
       q_{w\tau},\ q_{w\tau\mid W=1}(\theta)\\
 \widehat f_w^Y(\widehat q_{w\tau})&
       f_w^Y(q_{w\tau})\\
 \widehat f_{w\mid W=1}^Y(\widehat q_{w\tau\mid W=1})&
       f_{w\mid W=1,\theta}^Y(q_{w\tau\mid W=1}(\theta))\\
 \widehat c_\tau,\ \widehat c_{\tau T},\ \widehat d_{\tau T}&
       c_\tau(\theta),\ c_{\tau T}(\theta),\ d_{\tau T}(\theta).
\end{array}
\]
The last three functions are the main-paper covariance and
target-derivative formulas under $P^\theta$ at their corresponding
quantiles. Use compatible measurable conditional-moment versions.
Outside $\mathcal V$, set these population-based contributions to zero without
evaluating population quantities there. Since
$\bar\theta_N(\delta)\to_p\theta^*$, the probability of this exceptional definition tends to zero at
each fixed rounding constant $\delta>0$. The centered population counterparts are
\[
 \psi_{ai}^r(\tau)
 =\psi_{ai}^{r,\circ}(\tau;\vartheta_N)
       -N^{-1}\sum_j\psi_{aj}^{r,\circ}(\tau;\vartheta_N).
\]
These population counterparts retain the observed sets of matches. They define the approximations of the estimated auxiliary quantities and
covariance function; they do not assert a same-sample asymptotic
linear representation of matching at a randomly fitted score.

\subsection{Conditions on the estimated observation contributions and an entropy criterion}
\label{OA-oa:uniform-feasible-conditions}

{
The following requirements are imposed in main
Assumption~\ref{ass:uniform_feasible}, for each fixed
$\delta>0$ under $P^{\theta^*}$, with every score-dependent object
at $\vartheta_N=\bar\theta_N(\delta)$. Retain the $Q_N$ conventions
and rates in Section~\ref{sec:variance}, and the stated $J_N$
rates. These uniform requirements are additional to the earlier
pointwise variance results.
}

First, the four weighted outcome-density estimates are uniformly
consistent along the estimated quantile curves for the population
density values specified in the population counterparts above. Those values are bounded away from zero
in the fixed regular neighborhood $\mathcal V$. This is a uniform
weighted-density consistency requirement, not a consequence of
bandwidth rates alone. Second, for each $a=\Delta,T$, require
\begin{align}
 e_{aN}&:=\sup_{\tau\in\mathcal T}
 \left[N^{-1}\sum_i
       |\widetilde\psi_{ai}^r(\tau)-\psi_{ai}^r(\tau)|^2\right]^{1/2}
       =o_p(1),\label{OA-eq:uniform-feasible-l2}\\
 &\sup_{\tau,\tau'\in\mathcal T}
 |\widehat K_a^{*,r}(\tau,\tau')
            -K_{a,\mathrm{adj}}^r(\tau,\tau')|=o_p(1).
       \label{OA-eq:uniform-feasible-kernel}
\end{align}
All stochastic orders involving possibly nonmeasurable sample suprema
are interpreted in outer probability. The second display identifies
the covariance function at every pair of indices and is an additional requirement. Indeed, with
$B_{aN}=\sup_\tau\{N^{-1}\sum_i\psi_{ai}^r(\tau)^2\}^{1/2}$,
\[
 \sup_{\tau,\tau'}\left|\widehat K_a^{*,r}(\tau,\tau')
       -N^{-1}\sum_i\psi_{ai}^r(\tau)\psi_{ai}^r(\tau')\right|
 \le e_{aN}(2B_{aN}+e_{aN}).
\]
{
This bound transfers a uniform covariance limit for the population counterparts when that
limit has been verified and $B_{aN}=O_p(1)$; empirical-$L_2$
approximation does not itself identify the limiting covariance function.
Lemma~\ref{OA-lem:samearm_local_moments} provides local-moment ingredients
under its density and moment conditions, including main
Assumption~\ref{ass:variance}(ii) over the relevant threshold
range. The $Q_N$ rates referenced in
Assumption~\ref{ass:uniform_feasible} do not impose those
conditions. Once a complete supremum error converges to zero along
every bounded deterministic local sequence under its corresponding
local sampling distribution and its definition on exceptional samples is jointly measurable in the data and
parameter, Lemma~\ref{OA-lem:rounded_nuisance_transfer} transfers the bound
to each fixed rounding constant $\delta>0$. Closeness of the parameter estimates alone does not
justify replacing their sets of selected matches.
}

For either collection of centered estimated observation contributions, define its empirical semimetric,
the conditional standard deviation of a multiplier increment, by
\[
 \rho_N(\tau,\tau')^2=N^{-1}\sum_i
       \{\widetilde\psi_i^r(\tau)-\widetilde\psi_i^r(\tau')\}^2.
\]
The required conditional increment condition is, for every
$\varepsilon>0$,
\begin{equation}
 \lim_{\eta\downarrow0}\limsup_{N\to\infty}
 \Prb^*\!\left[
 \E_\xi\!\left\{\sup_{\rho_N(\tau,\tau')\le\eta}
 \left|N^{-1/2}\sum_i\xi_i
   \{\widetilde\psi_i^r(\tau)-\widetilde\psi_i^r(\tau')\}\right|\right\}
 >\varepsilon\right]=0.
 \label{OA-eq:uniform-multiplier-increments}
\end{equation}
The construction using step functions on a finite partition makes this conditional supremum
measurable. Uniform consistency of the covariance function gives asymptotic total
boundedness in the empirical semimetric; the displayed condition
provides the additional tightness. Standard Gaussian multipliers
are already Gaussian in every finite dimension, so no separate
Lindeberg condition is used.

Finally, impose positive limiting variances and the strict quantile condition that ensures a unique limiting Gaussian critical value in
Assumption~\ref{ass:uniform_feasible}(iii).
Uniform consistency of the covariance function and the positive lower variance bound
also make the exceptional samples on which all contributions are set to zero negligible: their covariance function is
identically zero. Neighborhood growth, overlap, and uniform
density and information consistency give an interpretation of that event in terms of the estimated auxiliary quantities.

{
The next lemma gives a sufficient entropy criterion for the
increment condition. Applying it here entails verifying its
hypotheses for the full collection of centered estimated observation contributions, in the
empirical semimetric that accommodates jumps.
}

\begin{lemma}[An entropy condition allowing empirical jumps]
\label{OA-lem:uniform_entropy_check}
Let the Gaussian multiplier process be conditionally separable with
canonical semimetric $\rho_N$, and suppose its empirical diameter
$\sup_{\tau,\tau'\in\mathcal T}\rho_N(\tau,\tau')$ is $O_p(1)$.
Write $N(\epsilon,\mathcal T,\rho_N)$ for the smallest number of
$\rho_N$-balls of radius $\epsilon$ needed to cover $\mathcal T$;
this covering number is distinct from the sample size $N$.
Suppose there are a fixed $0\le v<\infty$ and random
$A_N,B_N\ge1$ with $A_N,B_N=O_p(1)$ such that, on events with
probability tending to one,
\begin{equation}
 N(\epsilon,\mathcal T,\rho_N)
       \le B_N(1+A_N/\epsilon)^v,\qquad0<\epsilon\le1.
 \label{OA-eq:uniform_holder_semimetric}
\end{equation}
Then $(\mathcal T,\rho_N)$ is asymptotically totally bounded and,
for every deterministic $\eta_N\downarrow0$,
\begin{equation}
 \int_0^{\eta_N}
       \sqrt{\log N(\epsilon,\mathcal T,\rho_N)}\,\dd\epsilon
       \pto0.
 \label{OA-eq:uniform_entropy_vanish}
\end{equation}
The Gaussian increment condition
\eqref{OA-eq:uniform-multiplier-increments} also holds.
\end{lemma}

\begin{proof}
On $\{A_N\le A,B_N\le B\}$ the integrand is bounded by
$\{\log B+v\log(1+A/\epsilon)\}^{1/2}$, which is integrable at zero.
Its integral to $\eta_N$ tends to zero, and the covering number at
each fixed radius is bounded. Tightness of $A_N,B_N$ proves the
first two assertions.

Conditionally on the data, the canonical semimetric is exactly
$\rho_N$. Index the increment process by pairs
$(\tau,\tau')$ with $\rho_N(\tau,\tau')\le\eta$.
Every increment variance is at most $\eta^2$, and its canonical
distance between two pairs is at most the sum of their coordinate
distances. Product nets use at most
$N(\epsilon/4,\mathcal T,\rho_N)^2$ elements.
Gaussian chaining therefore gives, for a universal $C$,
\[
 \E_\xi\sup_{\rho_N(\tau,\tau')\le\eta}
       |\widehat{\mathbb Z}^*(\tau)-\widehat{\mathbb Z}^*(\tau')|
 \le C\int_0^{C\eta}
       \sqrt{\log\{2N(\epsilon/C,\mathcal T,\rho_N)\}}\,\dd\epsilon .
\]
This follows by chaining the product nets and bounding each finite
Gaussian maximum by its largest standard deviation times the square
root of twice the log of twice its cardinality; see
\citet[Section~2.2]{VanderVaartWellner1996}.
On the event with fixed $A,B$, the bound tends to zero as
$\eta\downarrow0$, uniformly in $N$. Taking $N\to\infty$,
then $\eta\downarrow0$, and finally making that event arbitrarily
likely proves the increment condition.
\end{proof}

The criterion permits empirical jumps. An exact bound
$\rho_N(\tau,\tau')\le A_N|\tau-\tau'|^{1/2}$ for every pair is
generally false for unsmoothed indicators or empirical quantiles.
For the building block $z_i(y)=a_i\ind{Y_i\le y}$, however,
\[
 d_N(y,y')^2=N^{-1}\sum_i a_i^2
       \ind{\min(y,y')<Y_i\le\max(y,y')},\qquad
 V_N=N^{-1}\sum_i a_i^2.
\]
Selecting covering points in increasing threshold order gives a set of at most $1+2V_N/\epsilon^2$ points:
represent attained threshold vectors by cumulative squared weight
and select a new attained level whenever its increment from the
last selection reaches $\epsilon^2/2$. Every skipped level is within
radius $\epsilon$, and large jumps are selected individually.
Sample centering is an orthogonal projection in empirical Euclidean
norm and cannot increase distance. {
This verifies the covering bound
for the weighted-indicator building block. Applying the criterion to
the full collections of estimated observation contributions also involves all estimated auxiliary quantities; their uniform approximation and increment conditions
remain imposed above.
}

\subsection{Conditional multiplier convergence}
\label{OA-oa:uniform-multiplier-clt}

{
Conditional on the observations, the multiplier process is Gaussian.
The full covariance and increment requirements in main
Assumption~\ref{ass:uniform_feasible}(i)--(ii) identify its
functional limit at each fixed rounding constant. The next lemma
establishes main Lemma~\ref{lem:main-multiplier-process}
under those requirements; their verification is separate from this
conditional approximation. Part~(iii) of
Assumption~\ref{ass:uniform_feasible} supplies the
positive-variance and critical-value conditions used in the main
paper's standardization and coverage argument.
}

\Needspace{6\baselineskip}
\UseMainLemmaNumber{lem:main-multiplier-process}
\begin{restatedlemma}[Conditional Gaussian multiplier approximation; restated]
\label{OA-oa:proof-main-multiplier-process}\label{OA-lem:uniform_multiplier_clt}
Suppose the conditions of Theorem~\ref{thm:uniform_qte_qtt} and
Assumption~\ref{ass:uniform_feasible}(i)--(ii) hold. Fix
$\delta>0$, $a\in\{\Delta,T\}$, and $r\in\{M,\infty\}$.
Let $\mathrm{BL}_1$ be the class of functions on
$\ell^\infty(\mathcal T)$ bounded by one with Lipschitz constant
at most one, let $\E_\xi$ denote expectation conditional on the sample,
and let $\mathbb Z_a^r$ be the Gaussian limit in
Theorem~\ref{thm:uniform_qte_qtt}. Then, under $P^{\theta^*}$,
\[
 \sup_{g\in\mathrm{BL}_1}
 \left|\E_\xi g(\widehat{\mathbb Z}_a^{*,r})
                       -\E g(\mathbb Z_a^r)\right|=o_p(1)
 \quad\text{in outer probability}.
\]
\end{restatedlemma}

\begin{proof}
Suppress $a,r,\delta$ and write $K=K_{a,\mathrm{adj}}^r$ for
the covariance function of $\mathbb Z_a^r$.
Given the sample, every finite vector of
$\widehat{\mathbb Z}^*$ is exactly centered Gaussian, with
covariance~\eqref{OA-eq:pu-multiplier-cov-exact}.
The uniform convergence of the covariance function in
Assumption~\ref{ass:uniform_feasible}(i) therefore gives conditional
finite-dimensional convergence in probability.
Let
\[
 \rho(\tau,\tau')^2=
 K(\tau,\tau)+K(\tau',\tau')-2K(\tau,\tau').
\]
The limiting process has continuous paths and continuous coefficient
functions, so $\rho$ is continuous on the compact square and
$(\mathcal T,\rho)$ is totally bounded. It also has a version
uniformly continuous in $\rho$. To verify this from the continuous
paths, pairs at zero canonical distance agree almost surely,
first simultaneously on a countable dense subset of their closed
set and then everywhere by path continuity. Compactness then gives
uniform $\rho$-continuity.

Uniform convergence of the covariance function implies
$\sup_{\tau,\tau'}|\rho_N^2-\rho^2|=o_p(1)$.
Thus, on events with probability tending to one,
$\rho(\tau,\tau')\le\eta$ implies
$\rho_N(\tau,\tau')\le2\eta$.
Assumption~\ref{ass:uniform_feasible}(ii), equivalently
\eqref{OA-eq:uniform-multiplier-increments}, consequently yields
conditional asymptotic equicontinuity in the fixed semimetric $\rho$.
Choose a finite $\rho$-net and map each $\tau$ to its nearest net
point using a deterministic tie rule. The bounded-Lipschitz
comparison between each process and its net projection is bounded
by the conditional expected oscillation, truncated at two.
The preceding increment bound makes the multiplier error negligible
as the net is refined; uniform $\rho$-continuity and bounded
convergence do the same for the limiting process.
On the finite net the Gaussian vector laws converge in
bounded-Lipschitz distance by covariance convergence. The triangle
inequality proves the asserted conditional functional limit,
uniformly over unit-Lipschitz tests. Equivalently,
\begin{equation}
 \widehat{\mathbb Z}_a^{*,r}
   \rightsquigarrow_\xi\mathbb Z_a^r
       \quad\text{in probability in }\ell^\infty(\mathcal T).
 \label{OA-eq:pu-conditional-multiplier-fclt}
\end{equation}
Measurability of the conditional suprema and distributions follows
from the construction using step functions on a finite partition.
\end{proof}

Main Appendix Section~\ref{oa:proof-uniform-bands} combines this
lemma with iterated sampling convergence to prove simultaneous coverage.
The exact multiplier supremum can be computed on the finite
data-dependent partition described above. A fixed, prespecified
quantile grid gives a simultaneous statement for that grid;
continuum coverage requires control of the additional grid
approximation. Conditional quantiles estimated from finitely many
draws have Monte Carlo error. Letting the draw count tend to infinity
is one sufficient route to consistent conditional critical values
under the strict quantile condition. A fixed-draw rank or randomized
calibration requires its own coverage calculation and is not
asserted by the theorem.

\section{Additional numerical details}\label{OA-oa:numerical}
\subsection{Monte Carlo designs and tuning}\label{OA-oa:mc-designs}

The six data-generating processes and the powers-of-two matching grid follow \citet{HeHan2024} and build on the estimated-propensity-score designs of \citet{AbadieImbens2016}. Write $\operatorname{logit}(p)=\log\{p/(1-p)\}$. In every design, $U_0$ and $U_1$ are mutually independent standard normal variables and are independent of the covariates.  In Designs 1, 2, 3, and 6, $(X_1,X_2)$ are independent and uniform on $[-1/2,1/2]$.  The outcome and assignment equations for Designs 1, 2, and 6 are
\begin{align*}
\mathrm{D1}:\quad
&Y(0)=3X_1-3X_2+U_0,\qquad
  Y(1)=5+5X_1+X_2+U_1,\\[-0.2em]
&\operatorname{logit}\{p(X)\}=X_1+2X_2;\\[0.35em]
\mathrm{D2}:\quad
&Y(0)=10X_1+U_0,\qquad
  Y(1)=5-10X_1+U_1,\\[-0.2em]
&\operatorname{logit}\{p(X)\}=2X_2;\\[0.35em]
\mathrm{D6}:\quad
&Y(0)=2X_1+4X_2+U_0,\qquad
  Y(1)=5-X_1-2X_2+U_1,\\[-0.2em]
&\operatorname{logit}\{p(X)\}=X_1+2X_2.
\end{align*}
Design 3 has the potential outcomes and true assignment mechanism of Design 2, but matching is performed using a logit model indexed by $(X_2+1/2)^2$.  Because this index is one-to-one in $X_2$ on $[-1/2,1/2]$, it provides a simulation in which the score model is misspecified but its index remains a valid balancing score for matching point estimation.  It is not a correctly specified propensity-score likelihood, however.  Design 3 is therefore excluded from the main estimated-score coverage summaries and from the principal uniform-inference results.  Normalized IPW based on this misspecified scalar is also not a valid benchmark because its fitted value is not the treatment probability.

Design 4 retains the outcome and assignment equations of Design 1 but sets $X_1=B_1V_1$ and $X_2=B_2V_2$, where $B_1,B_2\in\{-1,1\}$ satisfy $\Pr(B_1=-1)=0.7$ and $\Pr(B_2=-1)=0.6$, $V_1\sim U[0,0.5]$, and $V_2$ is exponential with rate one truncated to $[0,0.5]$.  Design 5 uses three independent $U[-1/2,1/2]$ covariates and
\begin{align*}
Y(0)&=3X_1-3X_2+4X_3+U_0,\\
Y(1)&=5+5X_1+X_2+2X_3+U_1,\\
\operatorname{logit}\{p(X)\}&=X_1+2X_2-X_3.
\end{align*}

In Design 6 the two conditional outcome distributions depend on the covariates through $X_1+2X_2$, the treatment index. This supplies the distributional single-index structure used for the conditional variance-bound comparison. It does not remove the other assumptions in that comparison. In particular, projecting a multivariate compactly supported covariate distribution onto one index can produce a score density that approaches zero at its support endpoints. Designs 1, 4, 5, and 6 therefore provide finite-sample evidence in settings where the stronger full-support lower-density restrictions used for growing nuisance and matching neighborhoods are not automatically satisfied. Design 4 also has a piecewise covariate density. The term ``correctly specified score designs'' in the main simulation discussion refers to the assignment likelihood, not to a certification of all primitive conditions.

The fitted parametric bases, including their intercepts, are $(1,X_1,X_2)'$ in Designs 1, 4, and 6, $(1,X_2)'$ in Design 2, $(1,(X_2+1/2)^2)'$ in Design 3, and $(1,X_1,X_2,X_3)'$ in Design 5. The degree-three series-logit comparator instead uses all monomials of total degree at most three in the original two or three covariates, including the constant. Its fitted score is not rounded. The same-score IPW comparators use the unrounded or rounded parametric score, as indicated by their labels. All IPW CDFs are normalized by their respective weight sums before inversion.

\subsection{Population values and simulation design}\label{OA-oa:mc-reference}

To calculate the population values, write $\ell_w(x)=\E[Y(w)\mid X=x]$ for the linear outcome mean specified by each design and let $\Phi$ and $\varphi$ denote the standard normal CDF and density. The population CDFs are
\[
 F_w(y)=\E[\Phi\{y-\ell_w(X)\}],\qquad
 F_{w\mid W=1}(y)=\frac{\E[p(X)\Phi\{y-\ell_w(X)\}]}{\E[p(X)]}.
\]
Replacing $\Phi$ by $\varphi$ gives the corresponding densities. Quantiles are obtained by root finding. Product Gauss--Legendre rules with 120 nodes per dimension for two-dimensional designs and 45 per dimension for Design 5 are compared with rules using 160 and 60 nodes, respectively. The finer values are retained. Design 4 integrates separately over the four sign combinations and transforms a uniform integration variable through the truncated-exponential quantile function. Across the population CDF, quantile, and density calculations, the largest refinement difference is below $9\times10^{-14}$. The population QTT derivative is also checked by refinement. It serves as a diagnostic and does not enter the feasible standard errors. Designs 2 and 3 have QTE and QTT equal to five throughout the quantile grid.

The experiment uses 2,000 replications for each of six designs and five sample sizes. The sample sizes are $512$, $1024$, $2048$, $4096$, and $8192$, and the matching grid is $\{2^j:0\le j\le\lfloor\log_2(N)/2\rfloor\}$. The distinct selected inference values are $(1,8,16)$, $(1,8,16,32)$, $(1,16,32)$, $(1,16,32,64)$, and $(1,16,32,64)$, in this sample-size order. Point estimation is evaluated over the full matching grid for the unrounded score and the primary rounded score, and at the selected values for the finer rounded score. Pointwise summaries use the three quartiles; at $N=8192$, the selected matching choices additionally have pointwise calculations on the entire 17-point band grid.

A deterministic data seed is assigned to each design--sample-size--replication triple, with separate multiplier seeds and 60,000 distinct data seeds in total. Alternative propensity-score parameter estimates and choices for estimating auxiliary quantities are evaluated on the same data within each triple. Each of the 30 design--sample-size cells contains 2,000 replications, with no missing point-estimation or inference results for the stated configurations. No samples were redrawn to replace unsuccessful estimates.

\subsection{Neighborhoods, densities, and estimator settings compared on the same samples}\label{OA-oa:mc-tuning}

The primary score is obtained by coordinatewise rounding of the logit estimate to a grid with spacing $\delta/\sqrt N$, with $\delta=0.01$. A deterministic half-up rule resolves rounding ties. The resulting scores, information matrix, likelihood contributions, sets of selected matches, and neighborhoods for conditional-moment estimation are recomputed at that parameter. The second rounding choice uses $\delta=0.001$. The matching rule breaks equal score distances by observation index. The simulation records whether the available observations limit a neighborhood size and how frequently ties occur.

The primary variance and covariance neighborhood size is
\[
 Q_N=\lfloor N^{1/3}\rfloor,
\]
which equals $8$, $10$, $12$, $16$, and $20$ at the five sample sizes. The conditional-CDF neighborhood size is $J_N=\max\{20,\lfloor N^{1/3}\rfloor\}$. The $Q_N$ variance neighborhood follows $H_{Q_N}$ in Section~\ref{sec:variance}, while the covariance and conditional-CDF neighborhoods follow the corresponding leave-one-out definitions. The covariance divisor is $Q_N-1$ in both pointwise standard-error and multiplier-band calculations. Neighborhood sizes would be reduced to the number of eligible observations if necessary, but no such reductions occurred in the experiment. In particular, changing $M$ does not change the rule for conditional-moment neighborhoods.

For normalized CDF weights $\widetilde\omega_i$, let $\bar Y_\omega=\sum_i\widetilde\omega_iY_i$, define $\widehat\sigma_\omega^2=\sum_i\widetilde\omega_i(Y_i-\bar Y_\omega)^2$, and let $\widehat{\mathrm{IQR}}_\omega$ be the difference between its weighted third and first quartiles. The outcome-density bandwidth is
\[
 b_{Y,N}=2.34\min\left\{\widehat\sigma_\omega,
 \frac{\widehat{\mathrm{IQR}}_\omega}{1.349}\right\}
 n_{\mathrm{eff}}^{-1/5},\qquad
 n_{\mathrm{eff}}=\left(\sum_i\widetilde\omega_i^2\right)^{-1},
\]
with Epanechnikov kernel $\mathcal K(u)=\tfrac34(1-u^2)\ind{|u|\le1}$. The weighted generalized inverse is applied to outcomes having positive mass. The numerical lower bounds for densities and variances are $10^{-6}$ and $N^{-2}$, respectively; neither was activated. These finite-sample tuning choices do not establish the separate uniform density-consistency condition in the theory.

The unrounded and primary rounded propensity-score parameter estimates are each evaluated with the growing-$Q_N$ rule and with a fixed four-neighbor variance/covariance neighborhood. This comparison sets the variance/covariance neighborhood size to four, holding the $J_N$ rule and its leave-one-out convention fixed. The paired comparisons therefore isolate the first-step choice and the variance/covariance neighborhood size.

For the first 200 replications at $N=8192$, the primary rounded implementation is also evaluated with $\lfloor0.5N^{1/3}\rfloor$ and $\lfloor2N^{1/3}\rfloor$ variance/covariance neighbors and bandwidth multipliers 0.8 and 1.2. Each comparison retains its corresponding baseline on precisely the same subset. Gaussian multipliers are generated through the symmetric square root of the empirical covariance matrix, using 499 draws per replication. This is conditionally equivalent to observation-level Gaussian multiplication. The critical values use order statistic $\lceil(B+1)(1-\alpha)\rceil$ among the $B=499$ simulated suprema, without interpolating the maximum statistic.

\subsection{Additional pointwise and matching results}\label{OA-oa:mc-pointwise}

To describe the concentration of matching frequencies for QTT, define $k_i=K_{M,T}(i)$ for controls and let $S_T=\sum_{i:W_i=0}k_i$. The effective number of control observations used as matches and the Gini coefficient of their matching frequencies are
\[
 D_{T,\mathrm{eff}}=\frac{S_T^2}{\sum_{i:W_i=0}k_i^2},\qquad
 G_T=\frac{\sum_{i,j:W_i=W_j=0}|k_i-k_j|}{2N_0S_T}.
\]
Eligible controls never selected as matches are included. For full-population matching, the effective number of observations used as matches is computed from $K_M(i)$ over all observations. These measures describe concentration of the matching frequencies; they do not treat repeated uses of an observation as independent new observations.

Table~\ref{OA-tab:oa_mc_byN} extends Table~\ref{OA-tab:mc_pointwise_summary} across sample sizes. Average coverage is near the nominal level, while the minimum and maximum columns retain the design--quantile variation rather than hiding it in an overall mean. The distance summaries show the accompanying increase in matching discrepancies. Concentration of matching frequencies is reported through effective numbers of observations used as matches and valid arm-specific Gini measures. These summaries describe the sets of selected matches in the sample and do not supply independent-observation counts or a universal acceptable-distance threshold.

\begin{table}[htbp]
\centering
\caption{Pointwise coverage across sample sizes}
\label{OA-tab:oa_mc_byN}
{\small
\setlength{\tabcolsep}{4pt}
\begin{tabular}{r l r r r r}
\toprule
$N$ & Target & Mean 95\% coverage & Minimum & Maximum & Mean SE / MC SD \\
\midrule
512 & QTE & 0.9549 & 0.9395 & 0.9660 & 1.036 \\
512 & QTT & 0.9532 & 0.9410 & 0.9670 & 1.031 \\
1024 & QTE & 0.9553 & 0.9415 & 0.9660 & 1.031 \\
1024 & QTT & 0.9542 & 0.9305 & 0.9655 & 1.029 \\
2048 & QTE & 0.9517 & 0.9410 & 0.9625 & 1.016 \\
2048 & QTT & 0.9520 & 0.9410 & 0.9620 & 1.018 \\
4096 & QTE & 0.9534 & 0.9385 & 0.9635 & 1.021 \\
4096 & QTT & 0.9537 & 0.9430 & 0.9640 & 1.025 \\
8192 & QTE & 0.9548 & 0.9445 & 0.9655 & 1.018 \\
8192 & QTT & 0.9538 & 0.9450 & 0.9640 & 1.020 \\
\bottomrule
\end{tabular}
}
\begin{minipage}{0.97\textwidth}
\footnotesize\emph{Notes:} Within each sample size and estimand, entries summarize Designs 1, 2, 4, 5, and 6, the distinct selected matching choices, and the three quantiles $0.25$, $0.50$, and $0.75$. Each underlying cell has 2,000 replications. The mean gives equal weight to these cells; it is not a pooled binomial experiment. All entries use $\delta=0.01$ and the growing-$Q_N$ implementation.
\end{minipage}
\end{table}

\subsection{Rounding and standard-error comparisons}\label{OA-oa:mc-rounding}

Table~\ref{OA-tab:oa_mc_paired} gives the paired comparisons of pointwise coverage at $\tau=0.50$ underlying the main discussion. The standard error of a paired coverage difference is computed as the sample standard deviation of the within-replication difference in coverage indicators divided by the square root of the number of pairs. In particular, it does not treat the two coverage estimates as independent. The changes in the sets of matches in Table~\ref{OA-tab:oa_mc_graph} are compatible with small changes in quantile effects: changing some selected matches need not change a weighted empirical quantile by a large amount. Conversely, small numerical changes in this experiment do not establish an asymptotic equivalence result for the unrounded MLE.

\begin{table}[htbp]
\centering
\caption{Paired differences in pointwise coverage at $\tau=0.50$}
\label{OA-tab:oa_mc_paired}
{\footnotesize
\setlength{\tabcolsep}{4pt}
\begin{tabular}{l l r r r}
\toprule
Design & Target & Four to twenty neighbors & MLE to rounded & Finer rounding-grid spacing  \\
\midrule
D1 & QTE & 0.00 (0.00) & 0.05 (0.05) & 0.00 (0.00) \\
D1 & QTT & -0.10 (0.07) & -0.05 (0.09) & 0.05 (0.09) \\
D2 & QTE & -0.10 (0.07) & 0.00 (0.00) & 0.00 (0.00) \\
D2 & QTT & 0.00 (0.07) & 0.00 (0.00) & 0.00 (0.00) \\
D4 & QTE & 0.05 (0.09) & 0.00 (0.00) & 0.00 (0.00) \\
D4 & QTT & -0.05 (0.05) & 0.05 (0.09) & -0.05 (0.09) \\
D5 & QTE & -0.05 (0.09) & -0.15 (0.09) & 0.15 (0.09) \\
D5 & QTT & 0.15 (0.09) & 0.00 (0.00) & -0.05 (0.05) \\
D6 & QTE & 0.10 (0.07) & 0.00 (0.00) & 0.00 (0.00) \\
D6 & QTT & 0.20 (0.10) & 0.05 (0.05) & -0.05 (0.05) \\
\bottomrule
\end{tabular}
}
\begin{minipage}{0.97\textwidth}
\footnotesize\emph{Notes:} Coverage differences and, in parentheses, their paired Monte Carlo standard errors, in percentage points. Settings are $N=8192$, $M=32$, $\tau=0.50$, with 2,000 paired replications. The first comparison holds $\delta=0.01$ fixed. The second holds the growing-$Q_N$ rule fixed. The third compares $\delta=0.001$ with $\delta=0.01$, also at growing $Q_N$. A reported zero standard error means no discordant coverage indicators were observed in that paired comparison; it is not a claim of zero population uncertainty.
\end{minipage}
\end{table}
\begin{table}[htbp]
\centering
\caption{Changes in matching after rounding, $N=8192$ and $M=32$}
\label{OA-tab:oa_mc_graph}
{\footnotesize
\setlength{\tabcolsep}{4pt}
\begin{tabular}{l r r r r}
\toprule
Design & Changed match sets (\%) & Changed pairs (\%) & Mean max QTE change & Mean max QTT change \\
\midrule
D1 & 1.964 & 0.0614 & 0.00190 & 0.00183 \\
D2 & 0.000 & 0.0000 & 0.00000 & 0.00000 \\
D4 & 2.020 & 0.0632 & 0.00182 & 0.00183 \\
D5 & 2.836 & 0.0887 & 0.00257 & 0.00257 \\
D6 & 1.993 & 0.0623 & 0.00143 & 0.00158 \\
\bottomrule
\end{tabular}
}
\begin{minipage}{0.97\textwidth}
\footnotesize\emph{Notes:} The rounded score with $\delta=0.01$ is compared with the unrounded-MLE score on the same 2,000 samples. The changed-match-set column gives the fraction of observations whose set of matches changes; the changed-pair column gives the fraction of ordered observation--match pairs that change. The last two columns average, across replications, the maximum absolute effect-estimate change over the 17-point grid. These are not maximum changes across all replications.
\end{minipage}
\end{table}

\subsection{Simultaneous coverage, covariance comparisons, and sensitivity}\label{OA-oa:mc-uniform-diagnostics}

The simultaneous bands use the estimated observation contributions in Section~\ref{OA-oa:uniform-arrays}. Their covariance matrices retain the weights determined by matching frequencies and both relevant first-step corrections. The average estimated covariance is compared with the empirical covariance of estimation errors across replications. The average estimated covariance matrices on the quantile grid and the empirical Monte Carlo covariance matrices are symmetric and positive semidefinite to numerical precision. This property is an algebraic check, whereas agreement with empirical sampling covariance checks how closely the covariance estimates describe sampling variation in finite samples. The estimated diagonal is somewhat larger than the empirical variance in many quantile cells, consistent with the conservative coverage observed for several designs.

At $N=8192$ and $M=32$, the paired change from four to twenty variance/covariance neighbors leaves QTE grid coverage unchanged in Designs 1, 2, 4, 5, and 6 and changes QTT grid coverage by at most 0.05 percentage points.

Preselected checks use 200 replications. In these comparisons, halving or doubling the variance/covariance neighborhood size leaves the recorded simultaneous coverage unchanged at $M=32$, while bandwidth perturbations generate small changes relative to the Monte Carlo standard errors for the paired differences. Varying the tuning parameters for estimating auxiliary quantities in these comparisons leaves the point estimates unchanged by construction. These sensitivity subsets are not substituted for the principal 2,000-replication sample.

For the grid-resolution check, the first 100 samples at $N=8192$ and $M=16$ are evaluated on $\{0.10,0.11,\ldots,0.90\}$. Each coarse-grid draw is obtained by restricting the same 81-dimensional Gaussian draw to the 17-point subgrid. The finer grid gives higher mean critical values, with imprecise coverage differences. A larger grid changes both the set of covered quantiles and the critical value, so the sign of the realized coverage difference is not constrained. Neither grid experiment certifies the additional continuum-indexed approximation conditions.

\subsection{Misspecified-likelihood diagnostic}\label{OA-oa:mc-d3}

Design 3 separates the balancing-score property from correct specification of the treatment likelihood. Its fitted scalar can support matching point estimation without being the true propensity score used by normalized IPW. Its matching outputs, including descriptive coverage calculations, are kept outside the principal inference summaries. Favorable numerical coverage under this design is not used to extend the likelihood-based adjustment beyond its maintained scope.

\begin{figure}[p]
\centering
\includegraphics[width=0.88\textwidth]{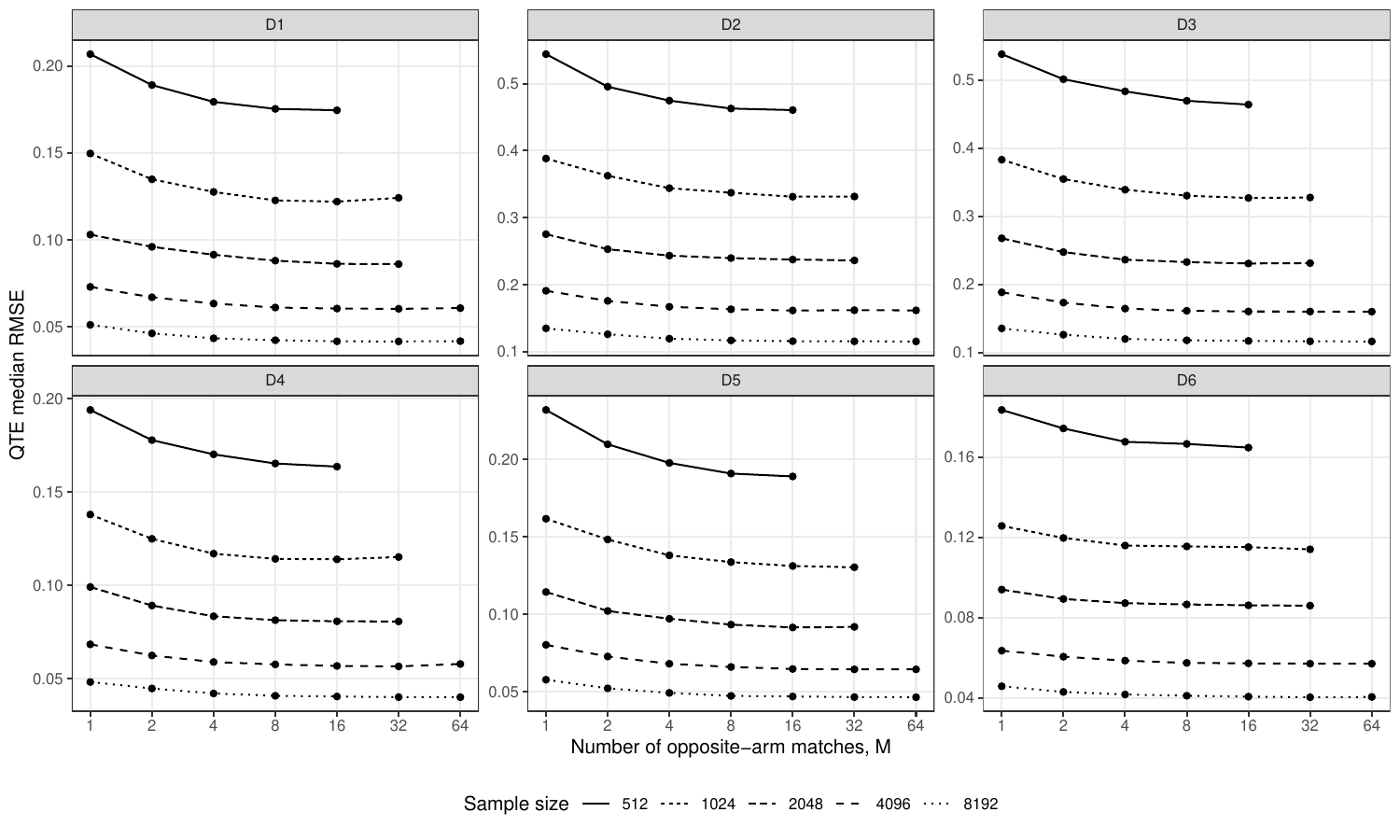}
\par\medskip
\includegraphics[width=0.88\textwidth]{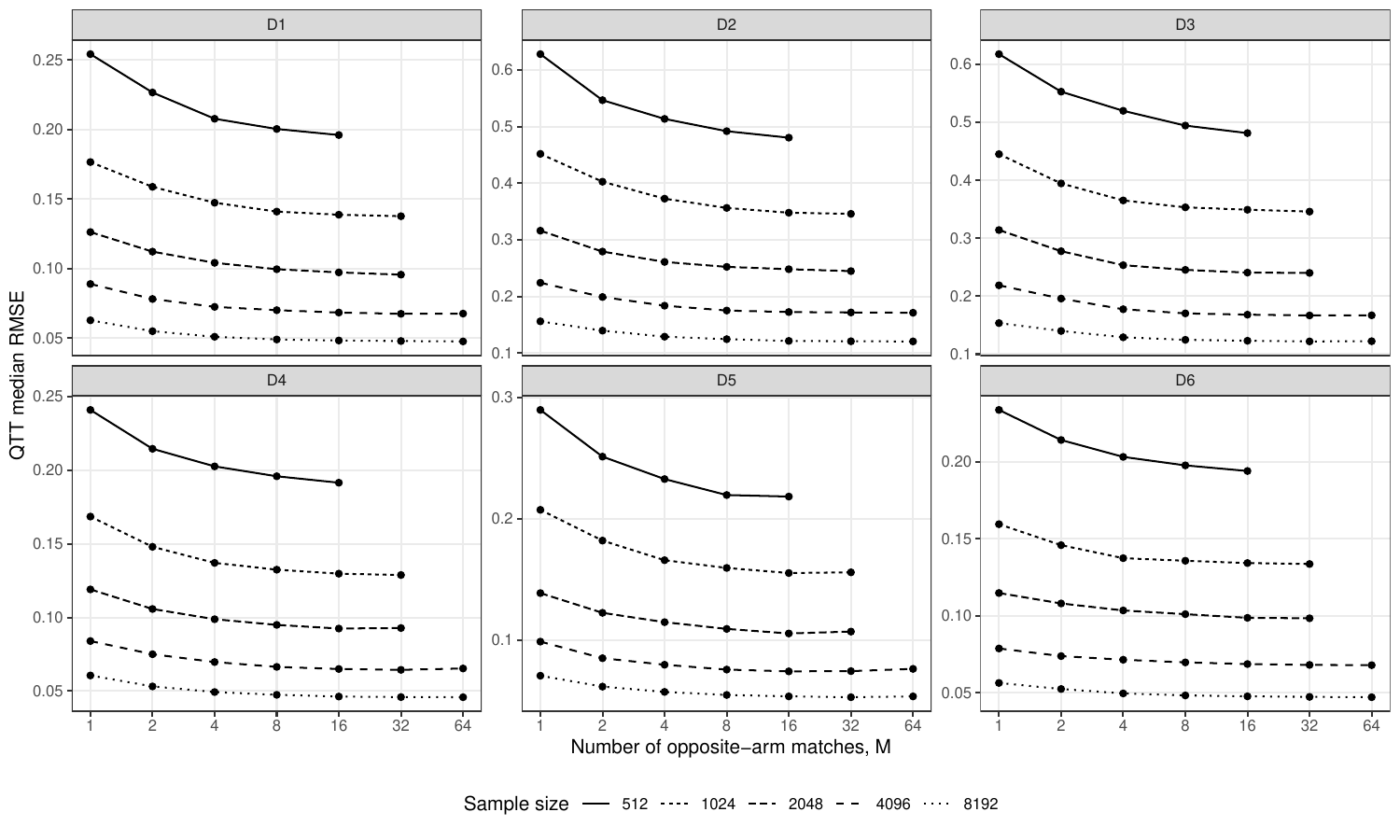}
\caption{RMSE at $\tau=0.50$ for rounded propensity-score matching over the sample-size and matching grids. The upper and lower panels report QTE and QTT, respectively. The score uses $\delta=0.01$. Design 3 examines matching point estimation with a misspecified propensity-score model whose index remains a valid balancing score.}
\label{OA-fig:mc_rmse_grid_final}
\end{figure}

\begin{figure}[htbp]
\centering
\includegraphics[width=0.95\textwidth]{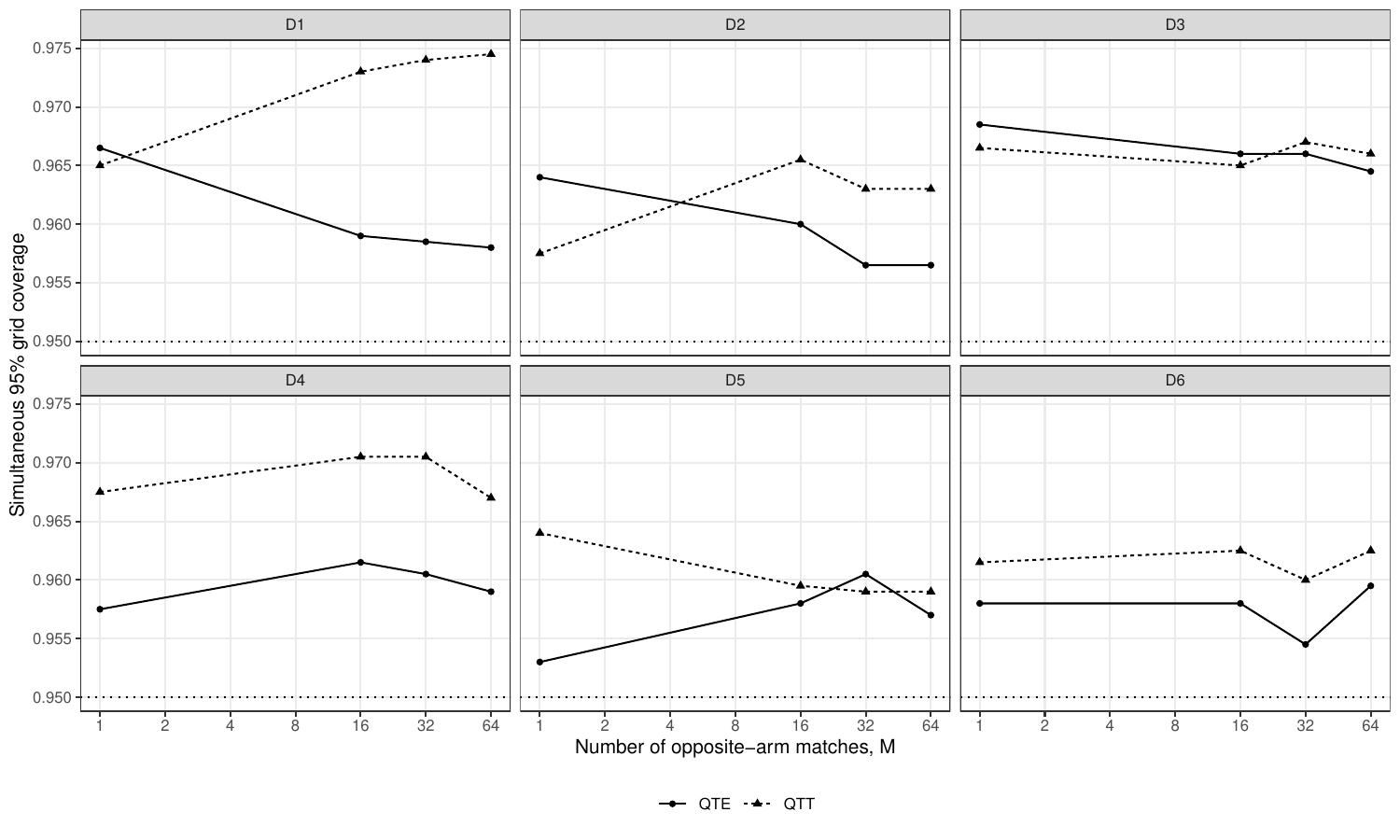}
\caption{Simultaneous coverage of 95 percent PSM bands over the 17-point quantile grid at $N=8192$. The primary implementation uses the rounded score and growing-$Q_N$ estimates of auxiliary quantities. The dotted horizontal line marks 0.95. Design 3 is displayed as a misspecified-likelihood diagnostic, not as evidence under the estimated-score assumptions.}
\label{OA-fig:mc_uniform_psm_by_M}
\end{figure}

\paragraph{Additional numerical summaries.}
Figure~\ref{OA-fig:mc_rmse_grid_final} reports median RMSE; Tables~\ref{OA-tab:mc_M_tradeoff}, \ref{OA-tab:mc_pointwise_summary}, and~\ref{OA-tab:mc_method_rmse} give matching diagnostics, pointwise performance, and the weighting comparison. Table~\ref{OA-tab:mc_uniform_psm} and Figure~\ref{OA-fig:mc_uniform_psm_by_M} give simultaneous grid coverage. Additional preselected nuisance, bandwidth, and grid-resolution tables are available from the authors upon request.
\begin{table}[htbp]
\centering
\caption{Matching precision and concentration of matching frequencies at $N=8192$}
\label{OA-tab:mc_M_tradeoff}
{\footnotesize
\setlength{\tabcolsep}{4pt}
\begin{tabular}{r r r r r r r r}
\toprule
& \multicolumn{2}{c}{RMSE reduction (\%)} & \multicolumn{2}{c}{95th-percentile distance} & \multicolumn{2}{c}{Effective number} & Control  \\
\cmidrule(lr){2-3}\cmidrule(lr){4-5}\cmidrule(lr){6-7}
$M$ & QTE & QTT & All targets & Treated & All & QTT & Gini \\
\midrule
1 & 0.0 & 0.0 & 0.0003 & 0.0003 & 2,586 & 1,302 & 0.674 \\
16 & 15.4 & 21.7 & 0.0024 & 0.0026 & 5,269 & 2,684 & 0.380 \\
32 & 15.8 & 22.4 & 0.0047 & 0.0049 & 5,451 & 2,780 & 0.361 \\
64 & 15.8 & 22.5 & 0.0092 & 0.0096 & 5,544 & 2,830 & 0.351 \\
\bottomrule
\end{tabular}
}
\begin{minipage}{0.97\textwidth}
\footnotesize\emph{Notes:} The primary procedure uses the rounded propensity-score parameter estimator with $\delta=0.01$. RMSE reductions are measured relative to $M=1$ within each design--quantile cell and then averaged over Designs 1, 2, 4, 5, and 6 and $\tau\in\{0.25,0.50,0.75\}$. Distances are absolute differences in the fitted scores; their within-replication 95th percentiles are averaged over replications and the five designs. For nonnegative matching frequencies $k_i$, the effective number of observations used as matches is $(\sum_i k_i)^2/\sum_i k_i^2$. ``All'' uses full-sample matching frequencies, whereas ``QTT'' uses control matching frequencies for treated targets. The Gini column is computed within eligible controls, including controls never selected as matches. These are diagnostics of concentration in matching frequencies, not independent-sample sizes.
\end{minipage}
\end{table}
\begin{table}[htbp]
\centering
\caption{Pointwise performance at $N=8192$ and $M=32$}
\label{OA-tab:mc_pointwise_summary}
{\small
\setlength{\tabcolsep}{4pt}
\begin{tabular}{l l r r r r r r}
\toprule
Design & Target & $|$Bias$|$ & RMSE & MC SD & Mean SE & 90\% coverage & 95\% coverage  \\
\midrule
D1 & QTE & 0.0019 & 0.0439 & 0.0439 & 0.0459 & 0.9127 & 0.9600 \\
D1 & QTT & 0.0023 & 0.0487 & 0.0487 & 0.0508 & 0.9120 & 0.9573 \\
D2 & QTE & 0.0009 & 0.1066 & 0.1067 & 0.1067 & 0.9012 & 0.9505 \\
D2 & QTT & 0.0016 & 0.1116 & 0.1116 & 0.1116 & 0.9032 & 0.9517 \\
D4 & QTE & 0.0016 & 0.0435 & 0.0435 & 0.0437 & 0.9042 & 0.9535 \\
D4 & QTT & 0.0008 & 0.0488 & 0.0488 & 0.0492 & 0.9020 & 0.9513 \\
D5 & QTE & 0.0006 & 0.0498 & 0.0498 & 0.0504 & 0.9045 & 0.9527 \\
D5 & QTT & 0.0040 & 0.0562 & 0.0560 & 0.0567 & 0.9028 & 0.9525 \\
D6 & QTE & 0.0003 & 0.0425 & 0.0425 & 0.0435 & 0.9087 & 0.9588 \\
D6 & QTT & 0.0020 & 0.0486 & 0.0486 & 0.0498 & 0.9113 & 0.9558 \\
\bottomrule
\end{tabular}
}
\begin{minipage}{0.97\textwidth}
\footnotesize\emph{Notes:} Entries average the three separately evaluated quantiles $0.25$, $0.50$, and $0.75$ within each design and estimand. The bias column averages absolute Monte Carlo biases, rather than allowing signed biases to cancel. MC SD is the Monte Carlo standard deviation of the estimator; Mean SE is the average adjusted analytical standard error. Each underlying design--quantile cell contains 2,000 replications. Results use $\delta=0.01$ and the growing $Q_N$ neighborhood for conditional-moment estimation.
\end{minipage}
\end{table}
\begin{table}[htbp]
\centering
\caption{RMSE at $\tau=0.50$: matching and normalized weighting at $N=8192$}
\label{OA-tab:mc_method_rmse}
{\footnotesize
\setlength{\tabcolsep}{4pt}
\begin{tabular}{l l r r r r}
\toprule
Design & Target & PSM, $M=16$ & IPW, same rounded score & Series-logit IPW & PSM / series \\
\midrule
D1 & QTE & 0.0416 & 0.0416 & 0.0409 & 1.019 \\
D1 & QTT & 0.0481 & 0.0467 & 0.0458 & 1.050 \\
D2 & QTE & 0.1156 & 0.1150 & 0.1118 & 1.035 \\
D2 & QTT & 0.1215 & 0.1199 & 0.1473 & 0.825 \\
D4 & QTE & 0.0406 & 0.0398 & 0.0392 & 1.036 \\
D4 & QTT & 0.0463 & 0.0449 & 0.0444 & 1.044 \\
D5 & QTE & 0.0471 & 0.0472 & 0.0453 & 1.039 \\
D5 & QTT & 0.0537 & 0.0531 & 0.0510 & 1.052 \\
D6 & QTE & 0.0407 & 0.0410 & 0.0405 & 1.006 \\
D6 & QTT & 0.0476 & 0.0477 & 0.0470 & 1.013 \\
\bottomrule
\end{tabular}
}
\begin{minipage}{0.97\textwidth}
\footnotesize\emph{Notes:} PSM and same-score IPW use the identical logit estimate rounded with $\delta=0.01$. The series benchmark uses all monomials of total degree at most three of the original covariates and an unrounded logit fit. RMSE is evaluated at $\tau=0.50$ using 2,000 paired samples. The final column divides PSM RMSE by series-IPW RMSE.
\end{minipage}
\end{table}
\begin{table}[htbp]
\centering
\caption{Simultaneous PSM bands on the 17-point grid, $N=8192$ and $M=32$}
\label{OA-tab:mc_uniform_psm}
{\footnotesize
\setlength{\tabcolsep}{4pt}
\begin{tabular}{l r r r r r r r r}
\toprule
& \multicolumn{4}{c}{QTE} & \multicolumn{4}{c}{QTT} \\
\cmidrule(lr){2-5}\cmidrule(lr){6-9}
Design & \shortstack[r]{95\%\\coverage} & \shortstack[r]{90\%\\coverage} & Width & Critical value & \shortstack[r]{95\%\\coverage} & \shortstack[r]{90\%\\coverage} & Width & Critical value \\
\midrule
D1 & 0.9585 & 0.9205 & 0.274 & 2.823 & 0.9740 & 0.9330 & 0.301 & 2.803 \\
D2 & 0.9565 & 0.9105 & 0.583 & 2.761 & 0.9630 & 0.9205 & 0.617 & 2.761 \\
D4 & 0.9605 & 0.9175 & 0.263 & 2.826 & 0.9705 & 0.9265 & 0.294 & 2.806 \\
D5 & 0.9605 & 0.9090 & 0.305 & 2.836 & 0.9590 & 0.9185 & 0.342 & 2.817 \\
D6 & 0.9545 & 0.9140 & 0.253 & 2.776 & 0.9600 & 0.9200 & 0.286 & 2.746 \\
\bottomrule
\end{tabular}
}
\begin{minipage}{0.97\textwidth}
\footnotesize\emph{Notes:} For QTE and QTT separately, coverage is simultaneous over $\{0.10,0.15,\ldots,0.90\}$. It does not refer to every point in a continuum. Width is the mean length of the 95 percent band, averaging first over grid points and then over 2,000 replications. Critical value is the mean simulated 95 percent critical value. Each replication uses 499 Gaussian multiplier draws, $\delta=0.01$, and the growing-$Q_N$ variance/covariance rule together with the leave-one-out conditional-CDF rule using $J_N$.
\end{minipage}
\end{table}

\subsection{Empirical implementation, diagnostics, and sensitivity}\label{OA-oa:empirical-sensitivity}

This subsection supplements the family-CEO application in Section~\ref{sec:empirical} of the main paper. It reports the sample and first step, the construction of the empirical distributions, diagnostics for the two target populations, analytical variance components, sensitivity to the matching count, and simultaneous inference on the specified quantile grid. {
A separate comparison varies the conditional-CDF neighborhood while holding the matching estimates fixed.
} All estimates retain the units of the recorded change in OROA.

\subsubsection{Sample and first-step implementation}

The analysis uses all 335 observations with complete outcome, treatment, and covariate values: 122 family-CEO successions and 213 unrelated-CEO successions. The outcome is the change in three-year average industry- and performance-adjusted OROA across the transition. The covariates are prior industry-adjusted OROA, board ownership, and the indicator for an above-median family-director share, as defined in Table~\ref{OA-tab:empirical_variables}. Table~\ref{OA-tab:empirical_descriptive_oa} reports their unweighted distributions by treatment arm. These descriptive differences are not estimates of causal effects.

\begin{table}[htbp]
\centering
\caption{Variables used in the empirical application}
\label{OA-tab:empirical_variables}
\small
\begin{tabularx}{\textwidth}{@{}llX@{}}
\toprule
Notation & Data variable & Description \\
\midrule
$Y$ & \texttt{chxs\_opass} & Change in three-year average industry- and performance-adjusted OROA \\
$W$ & \texttt{heir} & Indicator for a family-related incoming CEO \\
$X_{\mathrm{perf}}$ & \texttt{uxs\_opass} & Industry-adjusted OROA one year before the transition \\
$X_{\mathrm{own}}$ & \texttt{bown} & Ownership share held by officers and directors \\
$X_{\mathrm{fam}}$ & \texttt{highfamd} & Indicator for an above-median family-director share \\
\bottomrule
\end{tabularx}
\end{table}
\begin{table}[htbp]
\centering
\caption{Unweighted sample characteristics by succession type}
\label{OA-tab:empirical_descriptive_oa}
\small
\begin{tabular}{lcc}
\toprule
 & Family CEO & Unrelated CEO \\
\midrule
Observations & 122 & 213 \\
Change in OROA & $-0.0059$ $(0.0623)$ & $0.0146$ $(0.0711)$ \\
Prior OROA & $0.0334$ $(0.0839)$ & $0.0311$ $(0.1007)$ \\
Board ownership & $0.3190$ $(0.2186)$ & $0.2337$ $(0.1846)$ \\
Family-director indicator & $0.8852$ $(0.3200)$ & $0.2535$ $(0.4361)$ \\
\bottomrule
\end{tabular}
\par\smallskip
\begin{minipage}{0.92\textwidth}
\footnotesize\emph{Notes:} Entries after the observation counts are means with sample standard deviations in parentheses. Standard deviations use the within-arm sample-size-minus-one divisor. All 335 observations are complete for the variables used. Outcome and covariate definitions are given in Table~\ref{OA-tab:empirical_variables}.
\end{minipage}
\end{table}

For the logit specification in the main paper, the unrounded-MLE coefficient vector, ordered as intercept, prior OROA, board ownership, and the family-director indicator, is
\[
 \widehat\theta_N=
 (-2.583453,\;1.133358,\;0.512267,\;3.080703)'.
\]
The fitted likelihood converges with a full-rank four-parameter design. Covariates are entered in their recorded units. No truncation of fitted propensity scores, diagonal regularization of the information matrix, or trimming is applied. The unrounded-MLE sample mean fitted probability equals $122/335$ to numerical precision. Conditional on a zero family-director indicator, there are 14 treated and 159 control observations, with scores ranging from 0.043910 to 0.118099. Conditional on an indicator of one, there are 108 treated and 54 control observations, with scores ranging from 0.565561 to 0.745814. Although all treated scores fall inside the global control-score range, that range includes a large gap between these two clusters. Within the second cluster, the minimum treated score is 0.565561, below the minimum control score of 0.593029. Global range overlap therefore gives an incomplete description of local matching support.

The rounded calculation applies the coordinatewise rule from Section~\ref{OA-oa:discrete} to the same fitted coefficients:
\[
 \ell_{N,\delta}=\frac{\delta}{\sqrt N},\qquad
 \bar\theta_{Nj}(\delta)
 =\ell_{N,\delta}\left\lfloor\frac{\widehat\theta_{Nj}}{\ell_{N,\delta}}+\frac12\right\rfloor,
 \qquad \delta=0.01.
\]
Here $\ell_{N,\delta}=0.0005463584$, and the rounded coefficients are
\[
 \bar\theta_N(0.01)=
 (-2.583182,\;1.133147,\;0.512484,\;3.080915)'.
\]
Every score-dependent quantity is evaluated at the parameter for its own implementation. Unrounded and rounded matching select the same matches from the opposite treatment group for every observation at $M=1,6,13$. All 102 corresponding QTE and QTT point estimates on the 17-point grid agree exactly; the largest absolute analytical-standard-error difference is $2.03\times10^{-6}$. The rounded mean fitted probability is 0.364249 and need not equal the treated share. These are realized sensitivity comparisons at one rounding-grid spacing. They do not replace the assumptions or the iterated-limit qualification of the rounded-estimator theory.

\subsubsection{Empirical distributions, balance, and concentration of matching frequencies}

Let $\vartheta_N$ denote the parameter used for the calculation, and suppress it in the matching frequencies $K_M(i)=K_{M,\vartheta_N}(i)$ and $K_{M,T}(i)=K_{M,T,\vartheta_N}(i)$. Each observation has $M$ distinct matches from the opposite treatment group, and the same observation may be selected for more than one set of matches. Ties are ordered by absolute fitted-score distance and then observation index. No boundary distance ties occur in these matching calculations.

The normalized observation weights for the QTE distributions are
\[
 \omega_{1i}=\frac{W_i}{N}\left(1+\frac{K_M(i)}M\right),
 \qquad
 \omega_{0i}=\frac{1-W_i}{N}\left(1+\frac{K_M(i)}M\right).
\]
For the QTT distributions they are
\[
 \omega_{1T,i}=\frac{W_i}{N_1},
 \qquad
 \omega_{0T,i}=\frac{(1-W_i)K_{M,T}(i)}{MN_1}.
\]
Each set of weights sums to one. For any of these four distributions, indexed here by $a\in\{1,0,1T,0T\}$, the CDF and its quantile are
\[
 \widehat F_a(y)=\sum_{i=1}^N\omega_{ai}\ind{Y_i\le y},
 \qquad
 \widehat q_{a\tau}=\inf\{y:\widehat F_a(y)\ge\tau\}.
\]
Quantiles are left inverses of the weighted empirical CDFs, without interpolation between observations. The QTE is $\widehat q_{1\tau}-\widehat q_{0\tau}$ and the QTT is $\widehat q_{1T,\tau}-\widehat q_{0T,\tau}$. At a CDF jump, $\widehat F_a(\widehat q_{a\tau})$ can exceed $\tau$. The derivative calculations entering the QTT adjustment use these actual CDF values.

For the balance calculation, let $\omega_i^{(w)}$ be the relevant within-arm weights, or one for every observation in the unweighted comparison. Define
\begin{align*}
 \bar X_{wk}^{\omega}
 &=\frac{\sum_{i:W_i=w}\omega_i^{(w)}X_{ik}}
 {\sum_{i:W_i=w}\omega_i^{(w)}},\\
 s_{wk,\omega}^2
 &=\frac{\sum_{i:W_i=w}\omega_i^{(w)}(X_{ik}-\bar X_{wk}^{\omega})^2}
 {\sum_{i:W_i=w}\omega_i^{(w)}},\\
 \operatorname{ASMD}_k
 &=\frac{|\bar X_{1k}^{\omega}-\bar X_{0k}^{\omega}|}
 {\{(s_{1k,\omega}^2+s_{0k,\omega}^2)/2\}^{1/2}}.
\end{align*}
The weighted variances in this diagnostic use the sum of weights as their divisor. This convention differs from the usual unweighted sample standard deviations in Table~\ref{OA-tab:empirical_descriptive_oa}. Table~\ref{OA-tab:empirical_balance_oa} keeps QTE and QTT balance separate because their CDFs use different weights. At $M=13$, the largest QTE ASMD is 0.041, whereas the QTT ASMD for board ownership is 0.099. Neither small mean differences nor equality of the weighted binary-covariate mean establishes unconfoundedness.

\begin{table}[htbp]
\centering
\caption{Covariate balance under QTE and QTT weights}
\label{OA-tab:empirical_balance_oa}
\small
\begin{tabular}{lrrrr}
\toprule
Weighting & $M$ & Prior OROA & Board ownership & Family directors \\
\midrule
Unweighted & -- & 0.026 & 0.423 & 1.657 \\
QTE & 1 & 0.113 & 0.122 & 0.000 \\
QTE & 6 & 0.052 & 0.097 & 0.000 \\
QTE & 13 & 0.030 & 0.041 & 0.000 \\
QTT & 1 & 0.094 & 0.099 & 0.000 \\
QTT & 6 & 0.035 & 0.015 & 0.000 \\
QTT & 13 & 0.013 & 0.099 & 0.000 \\
\bottomrule
\end{tabular}
\par\smallskip
\begin{minipage}{0.96\textwidth}
\footnotesize\emph{Notes:} Absolute standardized mean differences using matches selected with the rounded parameter estimate, which are identical to those selected with the unrounded MLE. QTE and QTT weights are defined in the text; the unweighted row assigns one to every observation. The denominator is the square root of the average of the two within-arm weighted variances. A displayed zero denotes equality to three decimals. Figure~\ref{OA-fig:empirical_overlap_balance} displays the densities of the unrounded scores and the unweighted and QTE balance rows; the matching weights also apply when the rounded parameter estimate is used.
\end{minipage}
\end{table}

For any normalized CDF weights, define their concentration summary by
\[
 n_{\mathrm{eff},a}=\frac{1}{\sum_{i=1}^N\omega_{ai}^2}.
\]
This is the number of equally weighted observations that would have the same sum of squared weights. It is not an estimate of an independent sample size for matching inference. The QTT treated weights give $n_{\mathrm{eff},1T}=122$ for every $M$. Table~\ref{OA-tab:empirical_reuse_oa} reports the other three summaries, the number of distinct controls used for QTT, and the score differences between observations and their selected matches from the opposite treatment group. Using more matches per observation spreads matching across more observations in this application but increases score distances. At $M=13$, the largest matching frequency over both arms is 159 and the largest control matching frequency for treated observations is 37. The maximum score distance over all ordered matched pairs is 0.0751. These diagnostics qualify the information supplied by global score-range overlap and covariate mean balance.

\begin{table}[htbp]
\centering
\caption{CDF-weight concentration and matching distances}
\label{OA-tab:empirical_reuse_oa}
\small
\begin{tabular}{crrrrrr}
\toprule
 & \multicolumn{3}{c}{CDF-weight $n_{\mathrm{eff}}$} & QTT controls & \multicolumn{2}{c}{Score distance} \\
\cmidrule(lr){2-4}\cmidrule(lr){6-7}
$M$ & QTE treated & QTE control & QTT control & Used & 95th pct. & Maximum \\
\midrule
1 & 35.4 & 115.6 & 29.0 & 53 & 0.0056 & 0.0274\\
6 & 39.0 & 154.4 & 55.2 & 124 & 0.0170 & 0.0551\\
13 & 45.0 & 161.3 & 62.4 & 178 & 0.0279 & 0.0751\\
\bottomrule
\end{tabular}
\par\smallskip
\begin{minipage}{0.96\textwidth}
\footnotesize\emph{Notes:} Matches are selected using the rounded propensity-score parameter estimate. The concentration summary is $n_{\mathrm{eff},a}=1/\sum_i\omega_{ai}^2$ for normalized CDF weights. The QTT treated distribution has $n_{\mathrm{eff}}=122$ for every $M$. The number of controls used counts distinct control observations selected as matches for treated observations, out of 213 controls. Distances are absolute propensity-score differences over all $NM$ ordered pairs of observations and their matches from the opposite treatment group, retaining repeated uses of observations. The concentration summaries are not independent sample sizes.
\end{minipage}
\end{table}

\begin{figure}[htbp]
\centering
\includegraphics[width=0.48\textwidth]{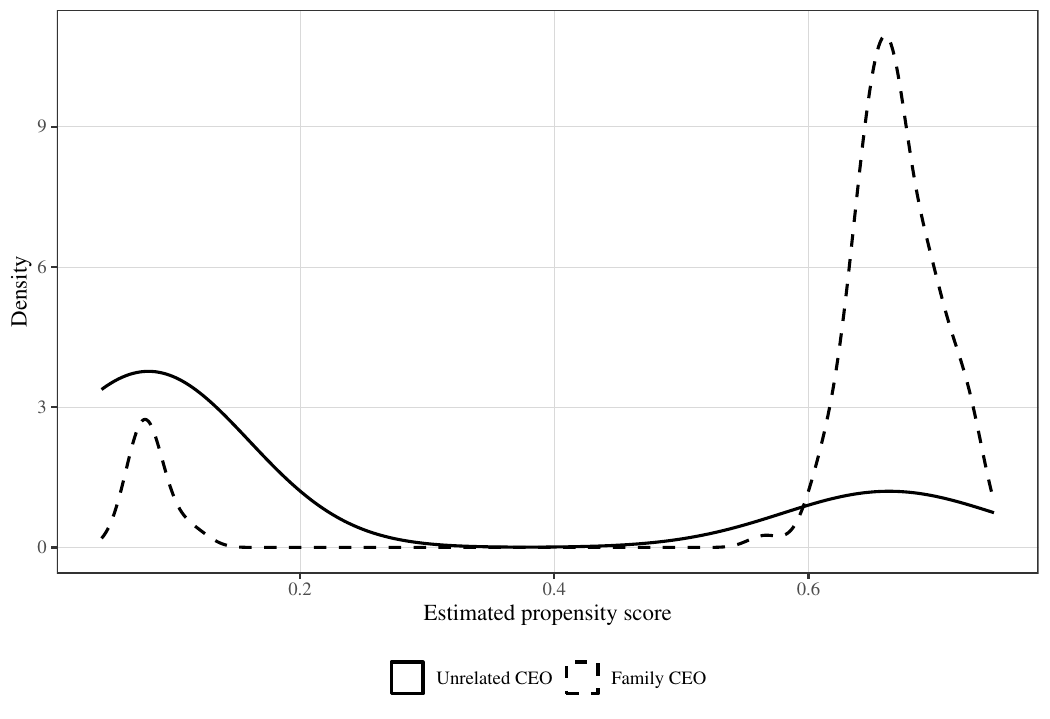}\hfill
\includegraphics[width=0.48\textwidth]{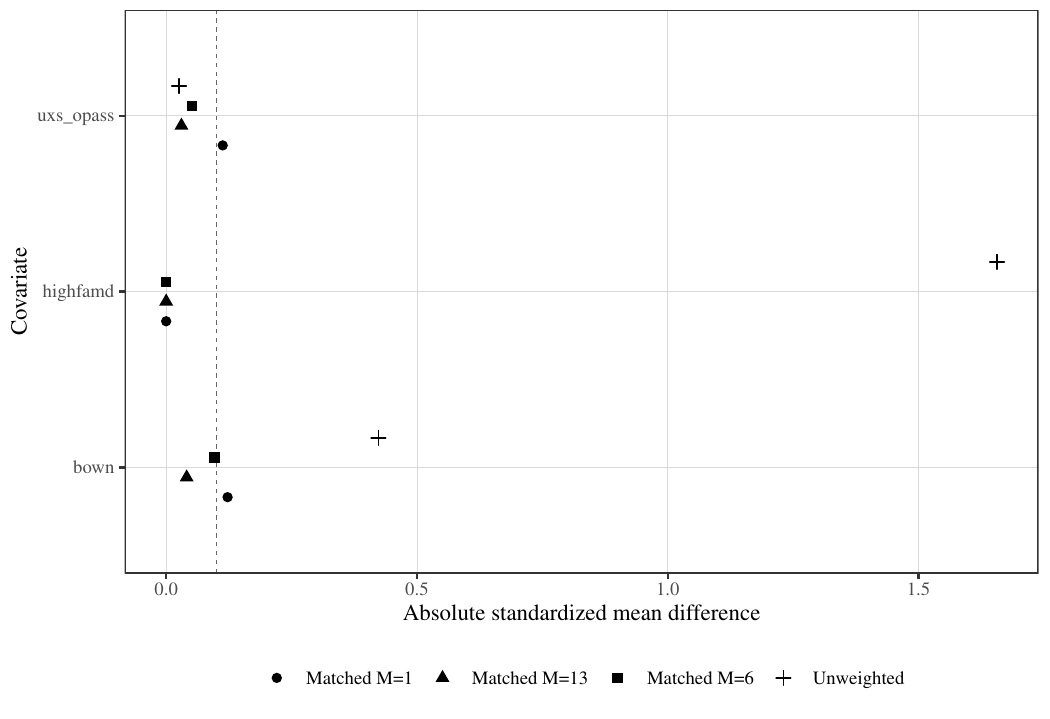}
\caption{Estimated propensity-score distributions and covariate balance. The left panel plots fitted-score densities by treatment status using the unrounded logit MLE. The right panel reports absolute standardized mean differences before matching and under the QTE CDF weights for $M=1,6,13$. QTT balance uses different weights and is reported in Table~\ref{OA-tab:empirical_balance_oa}.}
\label{OA-fig:empirical_overlap_balance}
\end{figure}

Figure~\ref{OA-fig:empirical_overlap_balance} retains the unrounded-MLE score diagnostic; its matching weights also apply to the rounded procedure.
\paragraph{Score distances in conditional-CDF estimation.}\label{OA-oa:empirical-locality}
{
For the rounded fit, the gap between the two score clusters is 0.4476. At $J_N=20$, each of the 159 lower-score control observations uses six higher-score treated observations to estimate the treated conditional CDF; each of the 14 lower-score treated observations uses seven after excluding itself. These higher-score observations account for 30 and 35 percent of the respective neighborhoods. The matches selected from the opposite treatment group remain within the clusters for every $M\in\{1,6,13\}$: their largest score distance is 0.0751 at $M=13$. QTE observation contributions use both conditional CDFs, whereas the observed-treated QTT component uses the treated empirical distribution and its counterfactual component uses the control conditional CDF; see Section~\ref{OA-oa:uniform-arrays}. The control conditional-CDF neighborhoods stay within the clusters even at $J_N=20$. Section~\ref{OA-oa:empirical-J-sensitivity} examines how reducing $J_N$ affects these score distances and the resulting bands.
}

\subsubsection{Analytical variance implementation}\label{OA-oa:empirical-variance}
{
Primary pointwise intervals evaluate the construction in main Section~\ref{sec:variance} at $\bar\theta_N(0.01)$, with $Q_N=6$ independently of $M$. The conditional-CDF size $J_N$ is used in the observation contributions to the multiplier process.
} The observation at which the variance is evaluated is eligible for the variance neighborhood when it belongs to the required treatment group; the covariance and conditional-CDF neighborhoods exclude that observation before ranking. Variance and covariance divisors are $Q_N-1$. The weighted Epanechnikov density rule in Section~\ref{OA-oa:mc-tuning} is applied separately to each distribution. Quantiles are weighted generalized inverses; actual CDF values at their jumps enter the estimated derivative used to account for changes in the treated-population target.

The logit information estimate is $N^{-1}\sum_i\widehat P_i(1-\widehat P_i)X_iX_i'$, evaluated at the rounded fit. Finite-$M$ corrections and the QTT normalization are retained. All variance components are on the $\sqrt N$ scale; standard errors divide the adjusted variance by $N$ before taking the square root. Pointwise 95 percent intervals add and subtract $z_{0.975}$ standard errors, where $z_{0.975}=\Phi^{-1}(0.975)$ is the standard normal quantile. No numerical lower bound for densities or variances is active.

Table~\ref{OA-tab:empirical_variance_components_oa} displays the components for $M=13$. The QTE correction lowers the estimated variance. For QTT, the addition due to the change in the treated-population target exceeds the covariance subtraction at $\tau=0.2$ and is smaller at the other three displayed quantiles; either sign of the net QTT correction is compatible with its variance formula.

\begin{table}[htbp]
\centering
\caption{Analytical variance components in the family-CEO application ($M=13$)}
\label{OA-tab:empirical_variance_components_oa}
\small
\begin{tabular}{crrrr}
\toprule
$\tau$ & Matching component & Subtraction & Target term & Adjusted variance \\
\midrule
\multicolumn{5}{l}{\textit{QTE}}\\
0.2 & 0.060963 & 0.000221 & 0.000000 & 0.060742\\
0.4 & 0.057879 & 0.000528 & 0.000000 & 0.057351\\
0.6 & 0.045828 & 0.000340 & 0.000000 & 0.045488\\
0.8 & 0.039825 & 0.000040 & 0.000000 & 0.039785\\
\addlinespace
\multicolumn{5}{l}{\textit{QTT}}\\
0.2 & 0.062507 & 0.000444 & 0.000589 & 0.062652\\
0.4 & 0.052538 & 0.000244 & 0.000064 & 0.052359\\
0.6 & 0.043520 & 0.000211 & 0.000098 & 0.043407\\
0.8 & 0.065331 & 0.002045 & 0.000541 & 0.063827\\
\bottomrule
\end{tabular}
\par\smallskip
\begin{minipage}{0.96\textwidth}
\footnotesize\emph{Notes:} Rounded propensity-score parameter estimator, $\delta=0.01$; $N=335$. The matching column reports $\widehat V_\tau^*$ for QTE and $\widehat V_{\tau\mid W=1}^*$ for QTT. The subtraction is the corresponding $\widehat c'\widehat I^{-1}\widehat c$; the QTT addition due to the change in the treated-population target is $\widehat d_{\tau T}'\widehat I^{-1}\widehat d_{\tau T}$. All entries are on the $\sqrt N$ variance scale and are rounded to six decimals, so displayed components may not sum exactly. No numerical lower bound for densities or variances is active.
\end{minipage}
\end{table}

\subsubsection{Sensitivity to the number of matches}\label{OA-oa:empirical-matching-sensitivity}

Table~\ref{OA-tab:empirical_M_sensitivity_oa} reports selected quantiles for $M=1,6,13$. The eighth-decile QTE estimates are $-0.0275$, $-0.0294$, and $-0.0285$, respectively. The corresponding QTT estimates are $-0.0149$, $-0.0255$, and $-0.0236$, with all three pointwise 95 percent intervals including zero. These comparisons describe sensitivity to the number of matches and do not identify an optimal choice of $M$.

At $M=6$ and $\tau=0.9$, the QTT estimate is $-0.046940$ and its rounded-score pointwise 95 percent interval is $[-0.093613,-0.000268]$, narrowly excluding zero. The corresponding rounded-score simultaneous 95 percent band on the grid $\{0.10,0.15,\ldots,0.90\}$ contains zero at this quantile, with bounds $[-0.116638,0.022757]$. Pointwise and simultaneous statements therefore remain distinct, and the comparison does not establish variation of treatment effects across quantiles.

\begin{table}[htbp]
\centering
\caption{Selected quantiles across matching counts: rounded estimates and pointwise intervals}
\label{OA-tab:empirical_M_sensitivity_oa}
\small
\begin{tabular}{lcccc}
\toprule
Target & $\tau$ & $M=1$ & $M=6$ & $M=13$\\
\midrule
QTE & 0.5 & $-0.0176$ & $-0.0220$ & $-0.0163$\\
 & & $[-0.0458,\,0.0106]$ & $[-0.0486,\,0.0046]$ & $[-0.0401,\,0.0074]$\\
QTE & 0.8 & $-0.0275$ & $-0.0294$ & $-0.0285$\\
 & & $[-0.0525,\,-0.0026]$ & $[-0.0498,\,-0.0090]$ & $[-0.0499,\,-0.0072]$\\
QTE & 0.9 & $-0.0336$ & $-0.0575$ & $-0.0578$\\
 & & $[-0.0570,\,-0.0102]$ & $[-0.0843,\,-0.0306]$ & $[-0.0832,\,-0.0323]$\\
QTT & 0.5 & $-0.0105$ & $-0.0143$ & $-0.0049$\\
 & & $[-0.0402,\,0.0193]$ & $[-0.0397,\,0.0111]$ & $[-0.0281,\,0.0183]$\\
QTT & 0.8 & $-0.0149$ & $-0.0255$ & $-0.0236$\\
 & & $[-0.0486,\,0.0189]$ & $[-0.0537,\,0.0027]$ & $[-0.0506,\,0.0035]$\\
QTT & 0.9 & $-0.0064$ & $-0.0469$ & $-0.0390$\\
 & & $[-0.0478,\,0.0349]$ & $[-0.0936,\,-0.0003]$ & $[-0.0782,\,0.0001]$\\
\bottomrule
\end{tabular}
\par\smallskip
\begin{minipage}{0.96\textwidth}\footnotesize
\emph{Notes:} Each estimate is followed by its analytical 95 percent pointwise interval; $\delta=0.01$, $Q_N=6$. Comparisons are not jointly calibrated. Complete quantile-by-matching-count sensitivity tables are available from the authors upon request.
\end{minipage}
\end{table}

\subsubsection{Simultaneous inference on the quantile grid}
\label{OA-oa:empirical-grid-bands}

The {
baseline
} grid bands use the rounded propensity-score parameter estimator, $\delta=0.01$, and $\mathcal T_G=\{0.10,0.15,\ldots,0.90\}$. Each target and $M\in\{1,6,13\}$ has a separate calibration. The estimated observation contributions in Section~\ref{OA-oa:uniform-arrays}, including their definitions on exceptional samples, are centered by their sample means; their empirical covariance diagonal supplies both multiplier standardization and estimator-scale interval width, as in main Section~\ref{sec:uniform}. It has a different finite-sample construction from the analytical pointwise variance.

The selected matches and estimates of auxiliary quantities remain fixed across 499 Gaussian draws. The critical value is the $\lceil(499+1)(1-\alpha)\rceil$th ordered standardized supremum: rank 450 for 90 percent and 475 for 95 percent, without interpolation. The exact conditional-quantile theory is approximated numerically. Calibration on the evaluated quantile grid does not by itself establish coverage between grid points or joint coverage across targets and matching counts. No numerical lower bound is active.

The small number of treated observations in the lower-score cluster, described in Section~\ref{OA-oa:empirical-locality}, limits the information available for estimating the conditional CDFs used in the bands; neither mean balance nor global score overlap verifies the needed conditional-CDF approximation.

\begin{table}[htbp]
\centering
\caption{Rounded-score estimates and 95 percent simultaneous grid bands ($M=13$)}
\label{OA-tab:empirical_grid_bands_oa}
\small
\begin{tabular}{ccccc}
\toprule
$\tau$ & QTE & 95\% grid band & QTT & 95\% grid band \\
\midrule
0.10 & $-0.0080$ & $[-0.0543, 0.0383]$ & $-0.0187$ & $[-0.0707, 0.0332]$ \\
0.15 & $-0.0164$ & $[-0.0611, 0.0282]$ & $-0.0158$ & $[-0.0665, 0.0349]$ \\
0.20 & $-0.0072$ & $[-0.0447, 0.0302]$ & $-0.0184$ & $[-0.0559, 0.0192]$ \\
0.25 & $-0.0194$ & $[-0.0572, 0.0185]$ & $-0.0248$ & $[-0.0603, 0.0106]$ \\
0.30 & $-0.0225$ & $[-0.0612, 0.0162]$ & $-0.0214$ & $[-0.0570, 0.0143]$ \\
0.35 & $-0.0241$ & $[-0.0629, 0.0147]$ & $-0.0156$ & $[-0.0515, 0.0202]$ \\
0.40 & $-0.0206$ & $[-0.0572, 0.0160]$ & $-0.0181$ & $[-0.0533, 0.0170]$ \\
0.45 & $-0.0163$ & $[-0.0514, 0.0189]$ & $-0.0082$ & $[-0.0425, 0.0260]$ \\
0.50 & $-0.0163$ & $[-0.0507, 0.0181]$ & $-0.0049$ & $[-0.0387, 0.0289]$ \\
0.55 & $-0.0205$ & $[-0.0543, 0.0133]$ & $-0.0047$ & $[-0.0378, 0.0283]$ \\
0.60 & $-0.0120$ & $[-0.0469, 0.0228]$ & $-0.0020$ & $[-0.0344, 0.0305]$ \\
0.65 & $-0.0159$ & $[-0.0517, 0.0200]$ & $-0.0111$ & $[-0.0450, 0.0229]$ \\
0.70 & $-0.0180$ & $[-0.0555, 0.0196]$ & $-0.0156$ & $[-0.0517, 0.0205]$ \\
0.75 & $-0.0269$ & $[-0.0646, 0.0107]$ & $-0.0269$ & $[-0.0667, 0.0129]$ \\
0.80 & $-0.0285$ & $[-0.0625, 0.0055]$ & $-0.0236$ & $[-0.0616, 0.0145]$ \\
0.85 & $-0.0396$ & $[-0.0737, -0.0055]$ & $-0.0236$ & $[-0.0649, 0.0177]$ \\
0.90 & $-0.0578$ & $[-0.0971, -0.0184]$ & $-0.0390$ & $[-0.0984, 0.0204]$ \\
\bottomrule
\end{tabular}
\par\smallskip
\begin{minipage}{0.96\textwidth}
\footnotesize\emph{Notes:} Bands use the rounded logit first step with $\delta=0.01$, $M=13$ matches, and 499 Gaussian multiplier draws. Each target's critical value is calibrated over all 17 quantiles in $\mathcal T_G$. The QTE and QTT critical values are 2.7333 and 2.8042, respectively. Entries retain the outcome's source-data units and are rounded to four decimal places. Whether a band excludes zero is assessed using its unrounded endpoints.
\end{minipage}
\end{table}

Table~\ref{OA-tab:empirical_grid_bands_oa} shows negative QTE estimates at every evaluated quantile, with nominal 95 percent grid bands below zero at $\tau=0.85$ and $\tau=0.90$. At these two quantiles the estimates are $-0.0396$ and $-0.0578$, and the corresponding bands are $[-0.0737,-0.0055]$ and $[-0.0971,-0.0184]$. The QTT bands contain zero at every grid point. Table~\ref{OA-tab:empirical_band_sensitivity_oa} shows that the bands exclude zero at the same quantiles for $M=1$ and $M=6$. The same pattern holds at the 90 percent level for all three matching counts.

\begin{table}[htbp]
\centering
\caption{Sensitivity of simultaneous grid inference to the number of matches}
\label{OA-tab:empirical_band_sensitivity_oa}
\small
\begin{tabular}{ccccc}
\toprule
& \multicolumn{2}{c}{95\% critical value}
& \multicolumn{2}{c}{Quantiles excluding zero at 95\%} \\
\cmidrule(lr){2-3}\cmidrule(lr){4-5}
$M$ & QTE & QTT & QTE & QTT \\
\midrule
1 & 2.6545 & 2.7359 & $0.85,\ 0.90$ & None \\
6 & 2.6565 & 2.9109 & $0.85,\ 0.90$ & None \\
13 & 2.7333 & 2.8042 & $0.85,\ 0.90$ & None \\
\bottomrule
\end{tabular}
\par\smallskip
\begin{minipage}{0.96\textwidth}
\footnotesize\emph{Notes:} Each entry uses a separate target- and matching-count-specific calibration on $\mathcal T_G$. All listed exclusions are negative. At 90 percent, the excluded QTE quantiles are again $0.85$ and $0.90$ for every $M$, and no QTT band excludes zero. Agreement across matching counts is a sensitivity comparison; coverage is not calibrated jointly across the three specifications.
\end{minipage}
\end{table}

The distinction from pointwise inference matters at $\tau=0.80$. For $M=13$, the rounded-score QTE estimate is $-0.0285$, with a pointwise 95 percent interval $[-0.0499,-0.0072]$. Its 95 percent grid band is $[-0.0625,0.0055]$. The wider band reflects both simultaneous calibration and the different finite-sample variance construction; the pointwise result alone does not imply exclusion by a simultaneous grid band. The nominal bands exclude zero at the two upper evaluated quantiles, subject to the approximation limitation described above, while including zero at the other quantiles. These calculations do not test constancy or differences in effects across quantiles.

{
\subsubsection{Sensitivity to the conditional-CDF neighborhood}
\label{OA-oa:empirical-J-sensitivity}

At the rounded fit, we compare the baseline $J_N=20$ with the smaller neighborhoods $J_N=10$ and $8$, keeping the sample, sets of selected matches, $Q_N=6$, density estimates, and quantile grid fixed. Conditional CDFs and observation contributions to the multiplier process are recomputed, while point estimates and analytical intervals are unchanged. Both smaller neighborhoods use only observations from the same propensity-score cluster. For lower-score control observations, the median distance to the farthest treated-CDF neighbor falls from 0.5333 to 0.0111 and 0.0078, respectively.

The comparison uses 9,999 observation-level Gaussian draws shared across neighborhood choices, targets, and matching counts, with the baseline 499 draws as their initial segment. The 95 percent critical value is the 9,500th ordered standardized supremum. Table~\ref{OA-tab:empirical_J_sensitivity_oa} reports the $M=13$ bands, including recalculated $J_N=20$ bands at this common draw count.

\begin{table}[htbp]

\centering
\caption{Conditional-CDF neighborhood sensitivity at $M=13$}
\label{OA-tab:empirical_J_sensitivity_oa}
\footnotesize
\setlength{\tabcolsep}{4pt}
\begin{tabular}{@{}lcrccc@{}}
\toprule
Target & $J_N$ & \shortstack{95\% critical\\value} & Band at $\tau=0.80$ & Band at $\tau=0.85$ & Band at $\tau=0.90$ \\
\midrule
QTE & 20 & 2.7264 & $[-0.0624,\,0.0054]$ & $[-0.0736,\,-0.0056]$ & $[-0.0970,\,-0.0185]$ \\
QTE & 10 & 2.7497 & $[-0.0598,\,0.0027]$ & $[-0.0731,\,-0.0060]$ & $[-0.0955,\,-0.0200]$ \\
QTE & 8 & 2.7382 & $[-0.0595,\,0.0025]$ & $[-0.0730,\,-0.0062]$ & $[-0.0949,\,-0.0206]$ \\
\addlinespace
QTT & 20 & 2.7558 & $[-0.0610,\,0.0139]$ & $[-0.0642,\,0.0170]$ & $[-0.0974,\,0.0194]$ \\
QTT & 10 & 2.7479 & $[-0.0630,\,0.0159]$ & $[-0.0664,\,0.0193]$ & $[-0.1002,\,0.0222]$ \\
QTT & 8 & 2.7475 & $[-0.0622,\,0.0151]$ & $[-0.0661,\,0.0190]$ & $[-0.0994,\,0.0214]$ \\
\bottomrule
\end{tabular}
\par\smallskip
\begin{minipage}{0.98\textwidth}
\footnotesize\emph{Notes:} Rounded fit with $\delta=0.01$; $M=13$ and $Q_N=6$. $J_N=20$ is the baseline; $J_N=10$ and $8$ are sensitivity checks. Each 95 percent band uses 9,999 common Gaussian draws, with separate calibration over all 17 quantiles in $\mathcal T_G$ for each target and $J_N$. Coverage is not joint across these choices. Entries retain outcome units and are rounded to four decimals; whether a band excludes zero is determined using its unrounded endpoints. Numerical lower bounds are inactive. Baseline tables above use 499 draws.
\end{minipage}
\end{table}

For every tested $J_N$ and $M\in\{1,6,13\}$, the 95 percent QTE grid bands exclude zero at $\tau=0.85,0.90$, whereas the QTT bands include zero throughout the grid, with either draw count. At $M=13$, the QTE band at $\tau=0.80$ still includes zero. These are finite-sample sensitivity comparisons. With 14 lower-score treated outcomes remaining, they do not establish the approximation of the estimated observation contributions by their population counterparts in main Assumption~\ref{ass:uniform_feasible} or finite-sample coverage. The theory retains the growing-neighborhood conditions in main Section~\ref{sec:uniform}.
}

\end{document}